\documentclass[rmp,twocolumn]{revtex4-2}
\usepackage{graphicx}
\graphicspath{{figures/}{../figures/}}
\usepackage[dvipsnames]{xcolor}
\usepackage{amsmath}
\usepackage{amssymb}
\usepackage{subfiles}
\usepackage{bm}
\usepackage[normalem]{ulem}
\usepackage{accents}
\usepackage{microtype}
\usepackage{subfigure}
\usepackage{comment}
\usepackage{hyperref}
\usepackage[capitalise]{cleveref}
\crefname{section}{Sec.}{Secs.}
\Crefname{section}{Sec.}{Secs.}
\definecolor{DarkBlue}{rgb}{.1, 0, 0.65}

\hypersetup{
    unicode=false, pdftoolbar=true, pdfmenubar=true, pdffitwindow=false, pdfstartview={FitH}, pdfsubject={}, pdfcreator={}, pdfproducer={}, pdfkeywords={} {} {}, pdfnewwindow=true, colorlinks=true, linkcolor=DarkBlue, citecolor=blue, filecolor=magenta, urlcolor=blue
}

\providecommand{\vex}[1]{\bm{\mathrm{#1}}}

\providecommand{\cmark}{\checkmark}
\providecommand{\xmark}{\times}

\providecommand{\sigh}{{\sigma}}
\providecommand{\sigb}{{\bm\sigma}}

\providecommand{\kah}{{\kappa}}

\providecommand{\cH}{\hat{\mathcal{H}}}

\providecommand{\cL}{{\mathcal{L}}}

\providecommand{\bk}{{\mathbf{k}}}

\providecommand{\bsigma}{{\boldsymbol{\sigma}}}
\providecommand{\bnabla}{{\boldsymbol{\nabla}}}

\DeclareMathOperator{\sgn}{sgn}

\begin{document}

\title{Disordered Dirac-Weyl Fermions}

\author{Piet W. Brouwer}
\affiliation{Dahlem Center for Complex Quantum Systems, Fachbereich Physik, and Halle-Berlin-Regensburg Cluster of Excellence CCE, Freie Universit\"at Berlin, Arnimallee 14, 14195 Berlin, Germany}

\author{Matthew S. Foster}
\affiliation{Department of Physics and Astronomy, Rice University, Houston, Texas 77005, USA}

\author{J. H. Pixley}
\affiliation{Department of Physics and Astronomy, Center for Materials Theory, Rutgers University, Piscataway, New Jersey 08854, USA}
\affiliation{Center for Computational Quantum Physics, Flatiron Institute, New York, New York 10010, USA}

\author{Leo Radzihovsky}
\affiliation{Department of Physics and Center for Theory of Quantum Matter, University of Colorado, Boulder, Colorado 80309, USA}

\author{Bitan Roy}
\affiliation{Department of Physics, Lehigh University, Bethlehem, Pennsylvania 18015, USA}

\author{Justin H. Wilson}
\affiliation{Department of Physics and Astronomy, Louisiana State University, Baton Rouge, Louisiana 70803, USA}
\affiliation{Center for Computation and Technology, Louisiana State University, Baton Rouge, Louisiana 70803, USA}

\date{\today}

\begin{abstract}
  Dirac and Weyl fermions have become an integral part of condensed matter physics in graphene, topological insulators, Dirac and Weyl semimetals, and moir\'e materials.
  These systems are notable in part due to the vanishing density of states at the Dirac node, as well as the intrinsic spin-orbit coupling embedded in the Dirac equation.
  The interplay between spin, symmetry, topology, and disorder gives rise to novel phenomena in Dirac and Weyl systems that enriches and goes beyond the electron diffusion and Anderson localization familiar from metals.
  This review covers the effects of disorder in Dirac and Weyl materials in both two and three dimensions, combining insights drawn from the perturbative renormalization group, numerics, instanton calculus, and field-theoretic methods.
  At the Weyl node in three dimensions, a perturbative critical point separates ballistic semimetal and diffusive metallic regimes.
  In the symmetry classes studied to date, rare-region effects in the density of states and transport imply that this critical point is avoided, giving way to a crossover; nonetheless, perturbative renormalization-group scaling of observables persists over a broad range.
  For disordered 2D Dirac systems, symmetry and topology decide localization, antilocalization, or criticality.
  The same ingredients determine the fate of surface states, from surfaces of topological insulators and superconductors to Fermi arcs of bulk Dirac and Weyl systems.
  The review also covers the extended family of Dirac systems, from nodal-line and multi-Weyl semimetals to quasiperiodic inhomogeneity in place of random disorder, as well as materials and engineered platforms relevant for experimental realizations.
\end{abstract}

\maketitle

\tableofcontents

\ifSubfilesClassLoaded{%
\setcounter{section}{0} }{}

\section{Introduction}
\label{sec:introduction}

The Dirac and Weyl equations were formulated to describe fundamental, relativistic high-energy fermions.
The Dirac equation did two things at once: It linked the spin and orbital structures of relativistic fermions, and it also revealed the existence of antimatter, as holes in a filled negative-energy ``sea.''
Weyl's simplification for massless spin-1/2 fermions~\cite{Weyl1929} was proposed as an equation for the neutrino, only to be later abandoned with the discovery of the neutrino mass~\cite{FukudaYoung1998}.
In recent decades, both equations have found a vibrant new home in condensed matter physics, where spin-orbit coupling or symmetries of lattices lead to long-wavelength Dirac or Weyl Hamiltonians.
Here, a maximum band velocity functions as an effective ``speed of light.''

Electronic systems can be grouped into two categories based upon their single-particle excitation spectrum: gapped (or massive) and gapless (or massless).
Gapless systems are further divided into semimetals with a vanishing density of states at the Fermi energy, and metals with a nonzero density of states.
\emph{Weyl} and \emph{Dirac} semimetals possess electron band structures with nodal points well-approximated by the massless relativistic equations.
In two dimensions (2D), graphene~\cite{CastroNetoGeim2009} is the paradigmatic 2D Dirac semimetal; three-dimensional (3D) topological insulators also host 2D Dirac fermions on their surfaces~\cite{HasanKane2010,QiZhang2011}. 2D nodal Dirac \emph{quasiparticle} fermions have been studied for over three decades, where they arise via $d$-wave superconductivity in the high-$T_c$ cuprate superconductors \cite{Hussey2002,AltlandZirnbauer2002}.
The subsequent discovery of three-dimensional bulk Dirac and Weyl semimetals in the 2010s~\cite{LiuChen2014b,LiuChen2014a,Neupaneothers2014,LvDing2015a,Xuothers2015a} sparked massive progress in understanding the properties of these systems.

The original Dirac and Weyl equations describe the propagation of relativistic fermions through empty spacetime.
As effective low-energy descriptions of solid-state systems, however, additional factors come into play.
Chief among them is the role of sample imperfection (\emph{quenched disorder}).
The interplay between the matrix structure of the Dirac equation (often linked to nontrivial topology) and spatial inhomogeneity produces a host of novel phenomena and theoretical puzzles.
In this review, we aim to provide the most up-to-date understanding of the effects of disorder on Dirac and Weyl fermions in two and three dimensions; this has developed concomitantly with significant conceptual advances and numerical methods.
In what follows, we motivate why sample heterogeneity is a fundamental aspect of the Dirac-Weyl story, highlight some key recent developments reviewed here, and delineate the scope of the rest of the review.

\subsection{Phenomenology of dirty Dirac and Weyl materials: Some key recent developments}

Perfect materials are often the theorist's dream but rarely the experimental fact.
Real materials harbor a whole host of imperfections whose nature and character evolve as crystal growth and substrate engineering improve.
In this review, we mostly focus on ``short-range'' forms of spatial inhomogeneity that arise in a variety of physical settings.
These are broadly classified as charge-neutral defects that can take the form of vacancies, interstitials, adatoms, or externally screened Coulomb impurities.
External screening can occur due to a proximate gate electrode in a 2D Dirac material.
Another example is the structured (typically quasiperiodic) inhomogeneity of interlayer tunneling in \emph{multilayer} moir\'e materials \cite{Zhu2020,Uri2023}.

In two dimensions, vacancy states trap power-law resonances~\cite{BalatskyZhu2006} that give rise to quasi-localized wavefunctions that fall off like $1/r$ from the impurity site and a log-divergent local density of states near the resonance energy.
These impurity states have been directly observed in STM experiments on the surface of graphite~\cite{UgedaGomezRodriguez2010} and in the van der Waals cuprate superconductor Bi$_2$Sr$_2$CaCu$_2$O$_{8+\delta}$ with Zn impurities~\cite{PanDavis2000}.
Adatoms in graphene~\cite{NetoUchoa2009} produce qualitatively distinct effects from conventional quantum impurity problems, such as the pseudo-relativistic ``fall to the center,'' in which an electron collapses to the center of the atom while a hole escapes.
Last, $sp^3$ defects (with an additional atom vertically bonded to a carbon atom in graphene) arise when graphene is hydrogenated, fluorinated, chlorinated, and oxidized, which produce local distortions in both the random potential and tunneling amplitude~\cite{YangNg2018}.

The qualitative disorder landscape has shifted as samples have improved: both graphene and TMDs are remarkably clean in the monolayer limit when using hBN as a substrate, with transport revealing mean free paths of graphene reaching on the order of tens of micrometers and TMDs on the order of $500$~nm; older experiments instead used SiO$_2$ as a substrate, which trapped charge and induced puddle-like physics that ``hid'' the Dirac cone.
Moir\'e materials such as twisted bilayer graphene \cite{AndreiMacDonald2020,NuckollsYazdani2024} are formed by placing one 2D material twisted upon another in a generally metastable state.
A great deal of reconstruction occurs when the two layers interact; in addition to the local atomic relaxation captured by density functional theory, a novel disorder effect arises because the twist angle is not uniform throughout the sample~\cite{WilsonPixley2020b}, an effect measured by SQUID-on-tip microscopy at a resolution of $\sim 60$~nm~\cite{UriZeldov2020}.
These examples in 2D are only a small portion of disorder effects: A complete catalogue of platforms and their characteristic disorder is deferred to \cref{sec:materials-platforms}.

\subsubsection{The Dirac point and the ballistic-to-diffusive crossover}

The quantum nature of electrons in a random potential is one of the quintessential condensed matter problems dating back to Anderson's seminal work~\cite{Anderson1958,AbrahamsRamakrishnan1979}.
The system is nontrivial even in the absence of interactions, being driven by the quantum interference of de Broglie waves scattered by the random potential. When the scattering is sufficiently strong (or generically in $d = 1,2$ dimensions), destructive interference can produce Anderson localization \cite{LeeRamakrishnan1985,KramerMacKinnon1993,Efetov1999,EversMirlin2008}.
Low-temperature transport in bulk metallic systems, 2D electron gases, and mesoscopic devices with a finite density of states at the Fermi level is often governed by localization and its decoherence, as well as related interaction-mediated interference effects \cite{AleinerGershenson1999,Imry2002}.

A noninteracting Anderson localization transition is typically associated with a mobility edge that occurs in an electronic band at a disorder-dependent single-particle energy; the density of states across the edge is non-critical and finite.
In qualitative contrast, the phenomenology of nondegenerate semi-metallic materials with a power-law vanishing density of states— with Dirac and Weyl materials being a prominent class of such systems— appears to differ strikingly, as explored extensively (via renormalization group (RG), large-$N$, self-consistent, scaling, and numerical methods) in the last decade~\cite{NandkishoreSondhi2014,SyzranovRadzihovsky2018,RoyDasSarma2016b,PixleyDasSarma2016c,PixleyDasSarma2016b,SbierskiBrouwer2014a}.
The original problem comes from \textcite{Fradkin1986c,Fradkin1986a}, when he computed how disorder affects a semi-metallic spectrum with vanishing density of states and whether, in dimensions $d>2$, it can drive the semimetal into a diffusive metal.
In two dimensions, arbitrarily weak disorder typically produces a finite density of states at the Dirac point~\cite{FisherFradkin1985}; for $d>2$, a self-consistent calculation gave a transition at finite disorder strength (Sec.~\ref{sec:dos-transport}).
The discovery of 3D Dirac and Weyl semimetals brought this problem back into focus three decades later.
In fact, for Dirac and Weyl materials with their relativistic-like dispersion, sufficiently strong disorder reorganizes the states near the Dirac point so that a sharp crossover from semi-metallic to metallic behavior occurs (perturbatively appearing as a quantum phase transition).
At this point, there are singular corrections even in average quantities such as the global density of states, independent of Anderson interference effects.

The vanishing of the density of states in a power-law fashion in the vicinity of Dirac and Weyl points means that disorder effects are \emph{qualitatively weaker} than in conventional Fermi liquids for such semimetals, above a certain lower critical dimension.
For a linear dispersion, the lower-critical dimension is \emph{two}.
Above the lower-critical dimension, an effective random potential at sufficiently long length-scale is perturbatively subdominant to the kinetic energy of states with comparable wavelengths.
This dimensional contrast is sharpest in the transport at the nodal point: in the critical case of two dimensions, one can define a universal conductivity $\sigma(E\!=\!0) = e^2 / \pi h$ at the nodal point even in the clean limit \cite{LudwigGrinstein1994,OstrovskyMirlin2006} (observable at low temperature in a sufficiently small mesoscopic device \cite{Miao2007}).
In three dimensions, however, a single Weyl cone at weak disorder has a vanishingly small conductivity $\sigma(E\!=\!0) \approx 0$ (that is exponentially small in the disorder strength when rare-region effects are taken into account, see \cref{sec:rare-region-conductivity}) up until the sharp crossover occurs and the conductivity begins to grow notably larger that is described in Sec.~\ref{sec:transportnumerics}.

The bound state problem is a well-known example of a non-perturbative solution to the Schr\"odinger equation that can pull a localized level out of a continuum of states.
In a gapped material this places a state inside the gap, and disorder can create rare spatial regions that look like such wells.
Given an extensive system, these rare regions occur with a density, even when they are exponentially unlikely locally.
These localized states occur within band gaps and create Lifshitz tails~\cite{Lifshitz1963,Lifshitz1964,HalperinLax1966} and as a function of energy from band-gap to band, an Anderson transition occurs from localized to extended states.
In contrast, for a Dirac and Weyl semimetal the gap vanishes and the bound states weaken from exponential to a power-law form that falls off like $\sim 1/r^2$ (in three dimensions), which allows for the system to become metallic as opposed to localized.
This sharpens the contrast of conventional semiconductors with Dirac and Weyl fermions in solids and makes it clear that the sharp crossover (perturbative quantum phase transition) predicted for potential disorder in Dirac/Weyl systems doped to the Dirac point is \emph{a priori} unrelated to the celebrated Anderson transition.

\subsubsection{Localizable topological surface states and spectrum-wide quantum criticality}

From a broader point of view, to understand the role of disorder-driven phenomena in Dirac and Weyl systems, symmetry and topology provide an organizing language.
The Dirac pseudospin structure, valley degeneracy, and physical symmetries preserved by typical disorder realizations can be classified according to the 10-fold way~\cite{Zirnbauer1996,AltlandZirnbauer1997,BernardLeClair2002,SchnyderLudwig2008}.
Different classes of disordered 2D Dirac fermions realized by combinations of symmetries exhibit very different physics, much of which was understood long before 2010 (see \onlinecite{EversMirlin2008} for a detailed review and Sec.~\ref{sec:rev2010} for a summary).
For example, non-interacting graphene with only time-reversal symmetry Anderson localizes at large length scales.
In the absence of intervalley scattering, however, the system ``fractionalizes'' into independent cones.
A time-reversal invariant, single 2D Dirac cone resists localization due to topological protection \cite{OstrovskyMirlin2007,RyuFurusaki2007}, since it can only be \emph{exactly realized} at the boundary of a bulk topological insulator.
These surface states have been observed \cite{XiaHasan2009,XuHasan2011}, and can persist to large disorder provided the bulk gap does not close~\cite{SchubertVojta2012}.

In the absence of 10-fold way symmetries, all states localize in 2D; the only exception is when the system is tuned to the plateau transition of the integer quantum Hall effect \cite{Huckestein1995,EversMirlin2008}, realized by an external magnetic field or at the topological phase transition in the disordered Chern insulator~\cite{MorenoGonzalezAltland2023}. This can be understood as a consequence of spectral flow \cite{Laughlin1981,Halperin1982}, where protected edge states of a topological phase that arise at spatially distant boundaries are linked by at least one Anderson-delocalized bulk state.
Spectral flow is also crucially important for understanding the protection of low-dimensional edge or surface states from the otherwise Anderson localizing effects of disorder.
This is especially true given that sample boundaries are most prone to disorder, inhomogeneity, and reconstruction.
In a topological phase with spectral flow, the continuous connection of bulk and boundary spectra ensures that no boundary state can be Anderson localized.

 It turns out that most surface states of \emph{most} topological 10-fold way symmetry classes in 3D are \emph{fragile} to disorder effects, and this is precisely due to the \emph{absence} of a spectral flow principle.
In \textcite{AltlandTrifunovic2024}, it was demonstrated that all 1D and most 3D topological insulator or superconductor phases are ``localizable,'' while all phases in 2D are ``non-localizable.''
Localizable phases lack a spectral-flow principle, and are characterized by very different, but intertwined, notions of localizability even as \emph{zero-energy} surface states remain robustly protected~\cite{Essin2015,Schulz-BaldesBook}. The predicted absence of robust surface states may partly explain the dearth of experimental evidence for bulk topological superconductivity (with the possible notable exception of UTe$_2$), see Sec.~\ref{sec:SWQC}.

A surprising twist is that the 2D Dirac equation used to model surface states of bulk localizable phases \emph{fails} to predict surface-state fragility; it is necessary to instead invoke a UV completion, such as a lattice model for the bulk topological phase. The 2D Dirac equation predicts that surface states of localizable topological phases realize an exotic ``multifractal metal'' phase, wherein wave functions show critical fluctuations linked to the quantum-Hall plateau transition
\cite{GhorashiFoster2018,SbierskiFoster2020,GhorashiFoster2020,KarcherFoster2021} (Sec.~\ref{sec:SWQC}).
This phenomenon called ``spectrum-wide quantum criticality'' (SWQC) can occur at the boundary of a localizable topological phase when the disorder distribution obeys a statistical symmetry (reminiscent of weak topological insulators \cite{RingelStern2012}), see Sec.~\ref{sec:fragile}. SWQC can also be \emph{approximately simulated} in quasiperiodic multilayer moir\'e materials (such as twisted trilayer graphene \cite{Zhu2020,Uri2023}, Sec.~\ref{sec:TTG}). In this case SWQC may enable robust superconductivity, see Sec.~\ref{sec:QPInst}.

\begin{table*}
  \caption{\label{tab:notation} Notation and conventions used throughout this review.}
  \begin{ruledtabular}
    \begin{tabular}{ll}
      Symbol & Meaning \\
      \colrule
      $\vex{k},\vex{r},\vex{q},\dots$ & spatial and momentum vectors (boldface) \\
      $V(\vex{r})$, $P[V(\vex{r})]$ & random scalar potential (single disorder realization), and its distribution \\
      $\overline{(\cdots)}$ & disorder average \\
      $W, W_c$ & disorder strength and its critical value \\
      $\overline{V(\vex{r})V(\vex{r}')}=W^2 f(\vex{r}-\vex{r}')$
      & disorder correlator, with $f(\vex{r}-\vex{r}')=a^d\,\delta(\vex{r}-\vex{r}')$ for white noise \\
      $\Delta=W^2a^d$ & white-noise disorder variance in the SCBA and RG (Sec.~\ref{sec:dos-transport}, Eq.~\eqref{varianceU}) \\
      $\Delta$ & dimensionless disorder coupling after RG rescaling (Sec.~\ref{sec:beyondoneloop}) \\
      $\Delta_M$ & disorder coupling for the bilinear $\bar{\Psi} M \Psi$ (Table~\ref{Tab:All_disorder}) \\
      $\hat g,\ \hat g_c$ & dimensionless (renormalized) disorder coupling; its critical value \\
      $\beta_G \equiv dG/d\ell$ & (infrared) RG flow of a running coupling $G$, with $\ell$ the logarithm of the RG length scale \\
      $\delta=(W-W_c)/W_c$ & reduced disorder strength (distance to the transition) \\
      $\Delta,\,\Delta(\vex{r}),\,\Delta_\alpha$ & superconducting pairing amplitude, its local value, and the gap in eigenstate $\alpha$ \\
      $\Delta_{AB},\,\Delta_{\mathrm{SOC}}$ & sublattice asymmetry and spin-orbit coupling in transition metal dichalcogenides \\
      $M_{\mathrm{W}}$ & Weyl/band-insulator tuning mass \\
      $v,\ v_F$ & Fermi velocity (generic analytic; materials-specific) \\
      $E,\ E_F,\ \omega$ & energy, Fermi energy, frequency \\
      $\rho(E)$ & density of states \\
      $\epsilon=d-2$ & dimensional expansion parameter ($\varepsilon,\varepsilon_0$ reserved for energy/dispersion scales) \\
      $\sigma,\ \tau,\ \eta,\ s$ & Pauli matrices: sublattice/pseudospin, valley/chirality, Nambu, spin \\
      $\gamma_\mu,\ \Gamma$ & relativistic/composite Dirac matrices \\
      $\sigma_{xx},\ \sigma_{xy},\ \sigma(E)$ & conductivity (always carrying indices/argument) \\
      $z,\ \nu,\ \eta$ & dynamical, correlation-length, and anomalous-dimension critical exponents \\
      $C,\ w$ & Chern number, winding number \\
      $d,\ d_{lc},\ N_d$ & spatial dimension, lower-critical dimension, number of nodes \\
      $a,\ L,\ \xi,\ \ell_B,\ \mu$ & lattice spacing, system size, correlation length, magnetic length, chemical potential \\
    \end{tabular}
  \end{ruledtabular}
\end{table*}

\subsection{Scope of the review}

The purpose of this review is to collect our current understanding of the effects of disorder on Dirac and Weyl fermions as relevant to the modern understanding of topological materials in two and three dimensions in the bulk and on the surface.
Therefore, this review is largely restricted to non-interacting disordered Dirac and Weyl fermions.
For \emph{noninteracting} electrons, we can work at a single energy $E$, rather than having to work with the more general dynamical action.
We further distinguish two regimes: perturbatively weak disorder, considering only its typical configurations, explicitly neglecting effects of our second regime, rare regions of strong disorder in the tails of the probability distribution (both have influence on the physics at small, moderate and strong disorder).

Methods-wise, the self-consistent Born approximation (SCBA), renormalization group (RG), instantons, the kernel polynomial method (KPM), transfer matrices, and Landauer/Kubo transport appear throughout; we refer the reader to other resources to learn these methods and provide here only those method details specific to Weyl and Dirac systems.

\subsection{The roadmap}

The review is organized as follows.
Section~\ref{sec:sym_top_anom} presents the tenfold way for disordered Dirac and Weyl fermions and whether disorder localizes them in two dimensions, by symmetry class.
It also covers the clean Fermi arc solution and spectral flow as compared to localizable phases.

Sections~\ref{sec:dos-transport} and \ref{sec:rare-regions-avoided-criticality} deal with short-range disorder for bulk Dirac and Weyl semimetals.
Section~\ref{sec:dos-transport} is the perturbative theory, including Imry-Ma, SCBA, and the renormalization group, as well as the numerics for the density of states and transport.
It closes with Anderson localization at strong disorder, vector potential disorder, and multifractality.
Section~\ref{sec:rare-regions-avoided-criticality} includes the effects of rare regions.
In three dimensions, the density of states at the Fermi energy $\rho(0)>0$ for any disorder strength for short-range disorder with an unbounded distribution, so the critical point of \cref{sec:dos-transport} is avoided and becomes a crossover.

Sections~\ref{sec:magnetic-fields-response} and \ref{sec:surface-states-boundary-criticality} turn to the effects of fields and boundaries.
Section~\ref{sec:magnetic-fields-response} considers the chiral anomaly with disorder, higher-order responses such as the circular photogalvanic effect, and disorder-driven quantum oscillations.
Section~\ref{sec:surface-states-boundary-criticality} considers the effects of disorder on the Fermi arcs of Weyl semimetals, then the two-dimensional Dirac surface states of topological insulators and superconductors.
At the surfaces of topological superconductors, disorder gives an $E=0$ conformal field theory and can realize the spectrum-wide quantum criticality (SWQC) phenomenology at nonzero energies, with states that seemingly avoid localization, while the surface conductances stay quantized. The failure of the Dirac equation to capture surface-state fragility for localizable topological phases is reviewed.

Section~\ref{sec:beyond-minimal-model} moves to the extended family of materials, including nodal-line semimetals, tilted cones of type I and type II, multi-Weyl semimetals, the Weyl semimetal to band insulator critical point, $k^\alpha$ dispersions, and quasiperiodic potentials, which in the 3D Weyl model remove rare-region effects.
It also covers moir\'e Dirac systems such as twisted multilayer graphene, and closes with interactions and instabilities.

Section~\ref{sec:materials-platforms} surveys the materials and engineered platforms, along with the types of disorder that can be present, including point defects and long-range Coulomb disorder.
Section~\ref{sec:conclusions} ends the review with a concluding summary and open questions.

\subsection{Notation and conventions}
\label{sec:notation}

For ease of reference, the mathematical notation used consistently throughout this review is collected in Table~\ref{tab:notation}.

\ifSubfilesClassLoaded{%
\bibliography{master}
}{}

\end{document}

\ifSubfilesClassLoaded{%
\setcounter{section}{1} }{}

\section{Symmetries, Topology, and Anomalies}\label{sec:sym_top_anom}

\subsection{Dirac-Weyl materials and the 10-fold way}

The 10-fold way (or Altland-Zirnbauer classification)~\cite{Zirnbauer1996,AltlandZirnbauer1997} has become a ubiquitous tool for categorizing \emph{system ensembles} in quantum many-body physics.
This scheme is relevant whenever one wants to study physical characteristics that are robust ensemble-wide attributes, rather than non-universal details that depend upon particular realizations.
The 10-fold way classifies gapped electronic materials by topology~\cite{SchnyderLudwig2008,Kitaev2009,RyuLudwig2010} and gapless ones by the effects of disorder~\cite{EversMirlin2008}.
An intricate dance unfolds in a given class between \emph{both} topology and disorder when one considers the effects of the latter on gapless (``topologically protected'') edge or surface states of bulk topological phases.
The same interplay arises for carriers in gapless, disordered bulk topological semimetals, a major topic of this review.
The 10-fold way is summarized in Table~\ref{Table:10foldway}.

In the case of Dirac-Weyl materials, the 10-fold way encompasses massive topological bulk phases [such as the 2D Chern insulator (class A)~\cite{Haldane1988} and quantum spin-Hall effect (class AII)~\cite{KaneMele2005a,KaneMele2005b}], as well as the massless 2D Dirac surface states of strong topological insulators (AII, CII)~\cite{SchnyderLudwig2008,Kitaev2009,HasanKane2010,QiZhang2011,BernevigHughes2013} and superconductors (CI, AIII, and DIII)~\cite{RyuLudwig2010}.
Gapless 3D semimetals with Weyl and Dirac points or nodal lines have also been classified~\cite{Matsuura2013}.

Due to fermion doubling~\cite{NielsenNinomiya1983}, chiral Weyl points always occur in pairs in one- and three-dimensional lattice models; in 1D this simply means that right- and left-moving carriers always appear together.
By contrast, in the quantum Hall effect or a Chern insulator, a purely chiral (e.g., right-moving) edge mode arises at the sample boundary.
Equivalently, one can view the 2D topological bulk as peeling apart the left- and right-moving modes of a normal 1D system; these remain linked through the bulk via the principle of spectral flow (discussed more in Sec.~\ref{sec:SpecFlowLoc}, below) and the associated chiral anomaly.
A pair of left- and right-handed 3D Weyl points are similarly linked, the key ingredient in the chiral magnetic effect~\cite{ArmitageVishwanath2018}.
Single Dirac points can occur in 2D lattice band structures, but only with broken time-reversal symmetry.
This is a consequence of the parity anomaly~\cite{Redlich1984,Semenoff1984,Haldane1988}, which also links single 2D Dirac-cone surface states through the bulk of time-reversal invariant 3D class-AII topological insulators~\cite{Qi2010,Mulligan2013}.

\begin{table}
  \setlength{\tabcolsep}{5pt}
  \begin{tabular}{crrrcc}
    \textbf{Class} & $T$ & $P$ & $S$ & $d = 2$ & $d = 3$ \\
    \hline \hline
    C       & 0 & -1 & 0 & $2 \mathbb{Z}$ & 0 \\
    A       & 0 &  0 & 0 & $\mathbb{Z}$ & 0 \\
    D       & 0 & +1 & 0 & $\mathbb{Z}$ & 0 \\
    \hline
    CI      & +1 & -1 & 1 & 0 & $2 \mathbb{Z}$  \\
    AIII    &  0 &  0 & 1 & 0 & $\mathbb{Z}$  \\
    DIII    & -1 & +1 & 1 & $\mathbb{Z}_2$ & $\mathbb{Z}$  \\
    \hline
    AI      & +1 & 0 & 0 & 0 & 0  \\
    AII     & -1 & 0 & 0 & $\mathbb{Z}_2$ & $\mathbb{Z}_2$  \\
    BDI     & +1 & +1 & 1 & 0 & 0  \\
    CII     & -1 & -1 & 1 & 0 & $\mathbb{Z}_2$  \\
    \hline
  \end{tabular}
  \caption{The 10-fold way and topology~\cite{SchnyderLudwig2008,Kitaev2009,RyuLudwig2010}.
  Here $T$, $P$, and $S$ denote time-reversal, particle-hole, and chiral or sublattice symmetries, respectively.
  $T$ and $P$ symmetries square to $\pm 1$, with $T^2 = -1$ the fundamental time-reversal operation for spin-1/2 electrons.
  Particle-hole and chiral symmetries naturally arise in superconductors, or can be realized by engineered hopping patterns in crystals.
  Different \emph{effective} $T$ or $P$ symmetries can arise due to additional continuous symmetries such as spin SU(2).
  The $d = 2,3$ columns specify the possible topology for a 2,3-D strong (gapped) topological phase in each class.
  Classes C, A, and D host the spin-, charge-, and thermal-quantum Hall effects, with the first and last proposed to occur in 2D $d+id$ and $p+ip$ superconductors, respectively~\cite{ReadGreen2000,SenthilFisher2000,Kagalovsky1999}.
  $\mathbb{Z}_2$ topological insulators in 2D and 3D reside in class AII.
  Classes CI, AIII, and DIII could be realized as bulk topological superconductors~\cite{SchnyderLudwig2008,Kitaev2009} with 2D Dirac or Majorana surface cones.
  The charge-neutral fermionic topological superfluid $^3$He-$B$ exemplifies class DIII~\cite{Mizushima2016}.
  Classes A, AI, and AII constitute the ``classic'' Wigner-Dyson classes well-known from random matrix theory~\cite{Wigner1951b,Dyson1962,Mehta1991,Haake1991}, a.k.a.\ the unitary, orthogonal, and symplectic ensembles, respectively. }~\label{Table:10foldway}
\end{table}

Multiple valleys or layers give rise to additional internal ``color'' or ``flavor'' indices labeling low-energy carriers near degenerate Dirac or Weyl points.
Disorder in materials couples to Dirac and Weyl electrons through the myriad of matrix-valued potentials that can be synthesized from combinations of Clifford (Dirac) algebra and color or flavor matrices.
This structure allows many or all of the 10-fold way classes to be realized in lattice models that feature a minimal number of bulk Dirac or Weyl cones.

The disordered Dirac equation itself played a formative role in early applications of the ten-fold way to quantum materials, with many topological premonitions.
A decade before the 2004 discovery of graphene~\cite{CastroNetoGeim2009}, 2D Dirac models in different classes had already arisen in studies of disorder effects in the high-$T_c$ cuprate superconductors~\cite{NersesyanWenger1994,SenthilFisher1999,AltlandZirnbauer2002} and in attempts to unravel the nature of the integer quantum Hall plateau transition~\cite{LudwigGrinstein1994,Huckestein1995}.
A key early development was the \emph{refined} 13-fold classification of 2D Dirac fermions~\cite{BernardLeClair2002}, in which it was noted that certain classes are ``doubled'' in 2D. This was linked to the presence or absence of a Wess-Zumino-Novikov-Witten (WZNW) term~\cite{Tsvelik1995,MudryWen1996,CauxTsvelik1996,BhaseenTsvelik2001,DiFrancescoSenechal1997,AltlandSimons2023} in the non-linear sigma model description for dirty 2D Dirac materials in classes CI, AIII, and DIII.
These classes (and the associated WZNW terms for surface theories) turn out to be crucial for the physics of bulk topological superconductors and their Dirac surface states with disorder (see Sec.~\ref{sec:surface-states-boundary-criticality}), as well as multilayer moir\'e graphene as reviewed in Secs.~\ref{sec:TBGex} and \ref{sec:TTG} here.
The 2D class-AIII WZNW nonlinear sigma model also arises in ongoing efforts to unravel the nature of the quantum criticality at the class-A quantum Hall plateau transition~\cite{BhaseenTsvelik2000,Zirnbauer2019,Zirnbauer2021,SbierskiGruzberg2021}.

\subsection{2D Dirac electrons: Planar systems and topological surface states}

\subsubsection{10-fold way: Spinless graphene \label{sec:10graphene}}

Graphene~\cite{CastroNetoGeim2009}, although not a material that exhibits robust intrinsic topology,\footnote{Graphene can be gapped by an inversion-breaking sublattice-staggered charge-density wave (CDW) that does not mix the valleys, see Table~\ref{Table:GrapheneBil}.} provides a simple way to understand how the different 10-fold way classes arise from combinations of microscopic and/or emergent symmetries.
In this section, we review the two-valley 2D Dirac description of spinless graphene in order to (i) tie matrix perturbations to physical deformations in a concrete lattice model, (ii) classify these according to robust discrete symmetries, and (iii) illustrate how different 10-fold way classes arise.
We will also discuss how emergent symmetries appear in the absence of intervalley coupling and the concomitant ``fractionalization'' into topological surface-state-like sectors.
In a subsequent subsection, we briefly summarize the known disorder physics that arises in the Dirac realizations of the classes identified here.

We define the sublattice and valley spinor [see e.g.\ \cite{CastroNetoGeim2009} for a review]
\begin{align}\label{eq:GrapheneSpinor}
  &\,
  \psi^\mathsf{T}(\vex{k})
  \equiv
  \nonumber\\
  &\quad
  \left[
  c_A(\vex{k} + \vex{Q})
  \;
  c_B(\vex{k} + \vex{Q})
  \;
  c_B(\vex{k} - \vex{Q})
  \;
  - c_A(\vex{k} - \vex{Q})
  \right],
\end{align}
where $c_{A,B}(\vex{q})$ annihilate honeycomb lattice electrons on sublattices $A$ or $B$ with momentum $\vex{q}$.
In the above, $\vex{Q}$ is the momentum vector to the $K$-valley Dirac point, Fig.~\ref{Fig--GrapheneBZ}.
Then the first (last) two components of $\psi(\vex{k})$ originate from the $K$ ($K'$) expansion of the lattice dispersion; $k$ is a long-wavelength momentum measured from each of the Dirac points.
With this ordering, the kinetic Dirac Hamiltonian is
\begin{equation}\label{eq:H0graphene}
  H_0 = \int d^2 \vex{r} \, \psi^\dagger(\vex{r}) \, h_0 \, \psi(\vex{r}),
  \quad
  h_0 = - i v \, \sigb \cdot \vex{\nabla},
\end{equation}
where $v$ is the Fermi velocity, $\vex{\nabla} = \hat{x} \, \partial_x + \hat{y} \, \partial_y$ is the 2D gradient, $\sigh^{1,2,3}$ act on sublattice space $\{A,B\}$, and an identity matrix in valley space is left implicit.
Eq.~\eqref{eq:H0graphene} is explicitly invariant under intervalley SU(2) rotations $\psi \rightarrow \exp(- i \kappa^i \phi^i / 2) \psi$, where the Pauli matrices $\kah^{1,2,3}$ act on valley space and repeated indices are summed.

\begin{figure}[b!]
  \centering
  \includegraphics[width=0.45\textwidth]{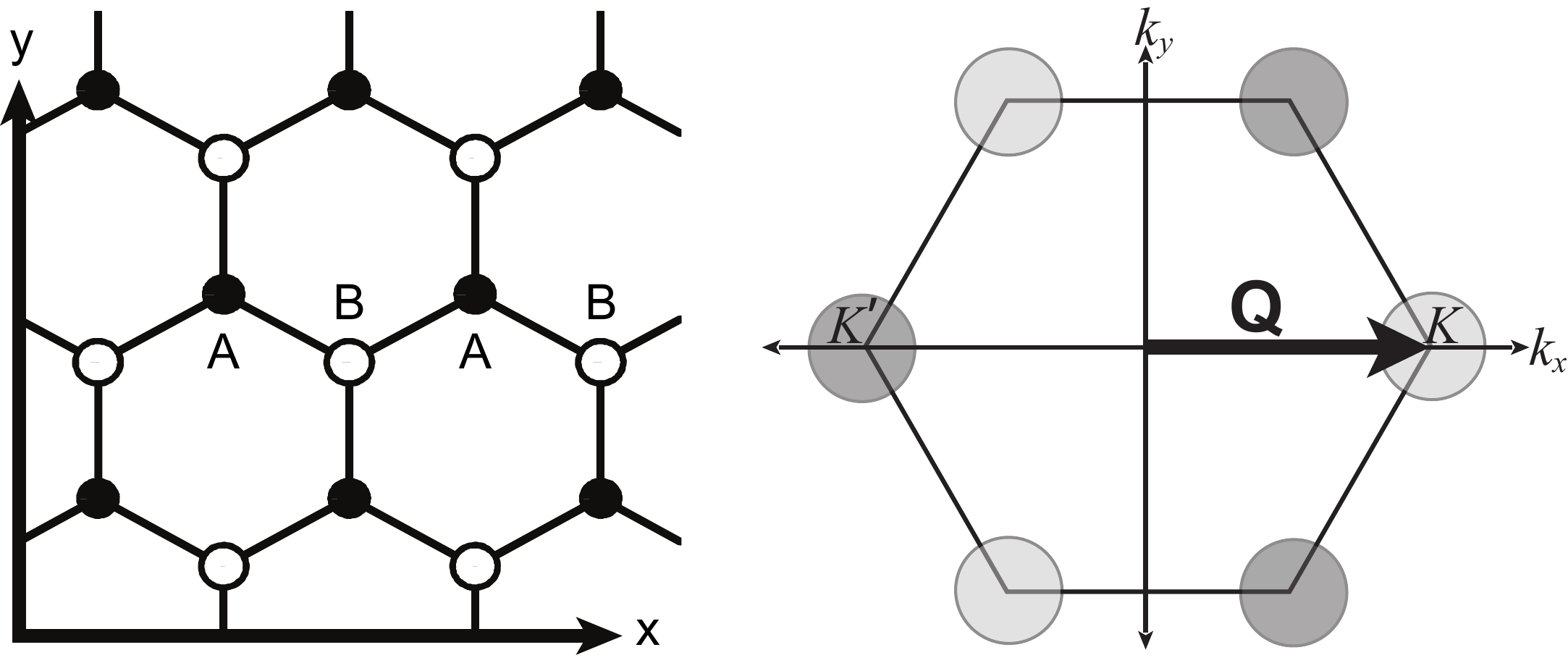}
  \caption{Honeycomb lattice (with $A$ and $B$ sublattices indicated) and the loci of low-energy Dirac modes near the $K$ and $K'$ points of the Brillouin zone in graphene. }
  \label{Fig--GrapheneBZ}
\end{figure}

Discrete lattice symmetries are encoded as follows:
\begin{subequations}\label{eq:Graphenesym}
  \begin{enumerate}
    \item{$T^2 = +1$ spinless time-reversal symmetry
    \begin{align}\label{eq:T2one}
      &\,
      c_{\sigma} \rightarrow c_{\sigma},
      \;
      i \rightarrow - i
      \;
      \Rightarrow
      \;
      {M}_T \, {h}^* \, {M}_T = {h},
      \;
      {M}_T = \sigh^2 \kah^2,
    \end{align}
    }
    \item{$P^2 = +1$ lattice particle-hole symmetry
    \begin{align}\label{eq:P2one}
      &\,
      c_{\sigma} \rightarrow \zeta_\sigma \, c^\dagger_{\sigma}
      \;
      \Rightarrow
      \;
      - {M}_P \, {h}^{\mathsf{T}} \, {M}_P = {h},
      \;
      {M}_P = \sigh^1 \kah^1,
    \end{align}
    }
    \item{lattice sublattice $S = P T$ symmetry
    \begin{align}\label{eq:S}
      &\,
      c_{\sigma} \rightarrow \zeta_\sigma \, c^\dagger_{\sigma},
      \;
      i \rightarrow - i
      \;
      \Rightarrow
      \;
      - {M}_S \, {h} \, {M}_S = {h},
      \;
      {M}_S = \sigh^3 \kah^3.
    \end{align}
    }
  \end{enumerate}
\end{subequations}
In these equations, the lattice operator transformations are made locally on each site, $\sigma \in \{A,B\}$ denotes the sublattice, $\zeta_\sigma = +1$ ($-1$) for sublattice $A$ ($B$), and ${h}$ is the single-particle Dirac Hamiltonian as in Eq.~\eqref{eq:H0graphene}, which can in addition incorporate uniform or spatially inhomogeneous matrix perturbations.
The time-reversal and sublattice symmetry transformations are antiunitary in terms of the field operators, while time-reversal and particle-hole give antiunitary conditions on the single-particle Dirac Hamiltonian ${h}$.

The three microscopic symmetries encoded at the Dirac level in Eq.~\eqref{eq:Graphenesym} already realize classes A, AI, BDI, D, and AIII of the Cartan classification in Table~\ref{Table:10foldway}.
Additional classes can be obtained by assuming the absence of intervalley coupling.
Then ${h}$ commutes with $\kah^{1,2,3}$, and Eq.~\eqref{eq:T2one} transmogrifies into a $\bar{T}^2 = -1$ \emph{effective} single-valley time-reversal symmetry
\begin{equation}\label{eq:T2mone}
  {M}_{\bar{T}} \, {h}^* \, {M}_{\bar{T}} = {h},
  \quad
  {M}_{\bar{T}} = \sigh^2.
\end{equation}
In isolation, this gives class AII, while combining with $P^2 = + 1$ realizes class DIII.
Both classes are topological in 2D and 3D, with the former (latter) describing quantum spin-Hall insulators (superfluid Helium 3B).
Single 2D Dirac cones with these symmetries can be realized in isolation (i.e., without a decoupled partner $K'$ valley) only on the surface of a 3D bulk topological superconductor or insulator, and its partner with opposite chirality is on the opposing surface.
Graphene without intervalley scattering \emph{simulates} decoupled ``top'' and ``bottom'' surface states, coexisting in the same 2D lattice model.
This decoupling is however not robust to generic disorder perturbations in any 2D crystal.
Eq.~\eqref{eq:T2mone} can only be an approximate symmetry when a disordered Dirac theory is realized in the purely 2D spinless graphene model, because intervalley scattering cannot be \emph{completely suppressed} by fine-tuning random lattice-scale inhomogeneity~\cite{MorpurgoGuinea2006}.\footnote{For a 2D crystal with long-wavelength disorder and multiple low-energy, momentum-separated Dirac valleys, residual intervalley coupling will always arise through \emph{irrelevant} operators in the Dirac theory.
Under the RG, these eventually generate \emph{relevant} intervalley couplings that change the physics, although the length scale for this can be exponentially large.}

We can classify all matrix perturbations to ${h}$ via the microscopic symmetry operations in Eq.~\eqref{eq:Graphenesym}; results are shown in Table~\ref{Table:GrapheneBil}, along with physical interpretations in the spinless graphene model.
Note that for 2D Dirac fermions, all possible bilinear perturbations take the form of mass, scalar, or vector potentials.
Given the valley-symmetric choice for the Dirac matrices in Eq.~\eqref{eq:H0graphene}, these are proportional to $\sigh^3$, ${\sigh}^0$, or $\sigh^{1,2}$, respectively.
(Here ${\sigh}^0$ denotes the identity in $\sigma$-space, a notation borrowed from Weyl fermions~\cite{Peskin1995} and used throughout this review.)
Although generically broken by disorder, additional space-group symmetries on the lattice can be translated into the continuum Dirac language, and used to further clarify the physical interpretation of Dirac bilinears.
For example, elementary triangular Bravais lattice translations in graphene involve $\pm (4 \pi/3)$ $\kah^3$-rotations in valley space.
Bilinears incorporating intervalley matrices $\kah^{1,2}$ (such as the Kekul\'e mass terms~\cite{HouMudry2007, RoyHerbut2010}, see Fig.~\ref{Fig--Kekule}) tripartition the lattice into three interpenetrating sublattices.

\begin{table}
  \setlength{\tabcolsep}{5pt}
  \begin{tabular}{crrrl}
    \textbf{Matrix ${M}$} & $T$ & $P$ & $S$ & Interpretation \\
    \hline
    \hline
    $\sigh^0$                          & + & - & - & Density $J^0$ \\
    $\sigh^{1,2}$                      & - & - & + & Current $J^{1,2}$  \\
    $\sigh^3$                          & - & + & - & Haldane (Chern insulator) mass \\
    \hline
    $\sigh^{1,2} \kah^3$               & + & + & + & Elastic strain  \\
    $\sigh^3 \kah^{1,2}$                & + & +  & + & Kekul\'e distortion masses \\
    \hline
    $ \sigh^{1,2} \kah^{1,2}$           & + & - & - & Tripartite vector potentials \\
    $\sigh^3 \kah^{3}$                 & + & -  & - & Sublattice CDW mass \\
    \hline
    $\kah^3$                            & - & + & - & Valley (axial) density\\
    $\kah^{1,2}$                        & - & - & +  & Intervalley potential\\
    \hline
  \end{tabular}
  \caption{Matrix perturbations to the Dirac Hamiltonian ${h}$ encoding the spinless graphene model.
  These define local fermion bilinears $\psi^\dagger(\vex{r}) \, {M} \, \psi(\vex{r})$ that can be added to the bare Hamiltonian in Eq.~\eqref{eq:H0graphene} as either homogeneous or spatially inhomogeneous perturbations via appropriate coupling functions.
  The signs indicate whether a perturbation is even (+) or odd (-) under the symmetry transformation.
  Note that the matrix representations $M$ are basis dependent; here we employ the basis specified via Eq.~\eqref{eq:GrapheneSpinor}.
  Perturbations that modulate only nearest-neighbor hopping amplitudes on the honeycomb lattice preserve either $P$ or $S$ (or both).
  On-site potentials preserve only $T$.
  Although it features imaginary next-nearest-neighbor hopping, the Haldane (Chern insulator) mass~\cite{Haldane1988} also preserves $P$.
  }~\label{Table:GrapheneBil}
\end{table}

\begin{figure}[b!]
  \centering
  \includegraphics[width=0.35\textwidth]{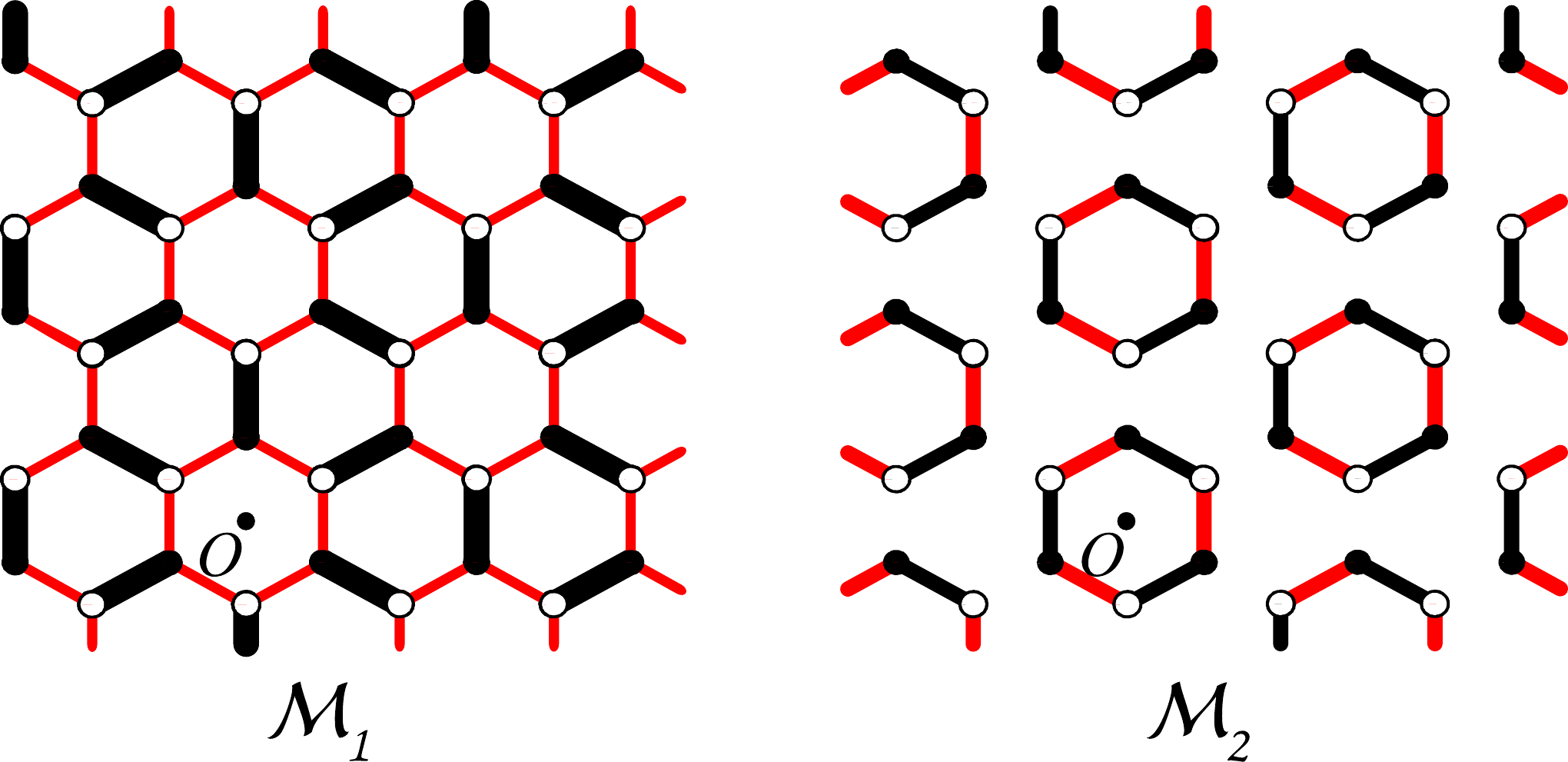}
  \caption{Homogeneous Kekul\'e mass hopping patterns on the honeycomb lattice for spinless graphene: $\mathcal{M}_{1,2}$ is associated with the fermion bilinear $\sigh^{3} \kah^{1,2}$ in Table~\ref{Table:GrapheneBil}.
  Here black and red bonds respectively carry positive and negative weights; absent bonds are not modulated.
  Here A (B) sublattice sites are indicated in black (white)~\cite{HouMudry2007, RoyHerbut2010}.
  }
  \label{Fig--Kekule}
\end{figure}

\subsubsection{10-fold way: Twisted bilayer graphene \label{sec:TBGex}}

As a more modern application of the symmetry classification, we consider the low-energy description of twisted bilayer graphene.
Twisted multilayer (moir\'e) graphene gives another illustrative example of how different symmetry classes (with different potential ``topological'' implications) can be realized in the same Dirac model, with varying levels of approximation.
Consider twisted bilayer graphene (TBG).
The continuum Bistritzer-MacDonald (BM) model~\cite{dosSantos2007,Bistritzer2011} for $K$-point Dirac electrons coupled by interlayer tunneling can be expressed as
\begin{align}\label{eq:BM}
  h
  =&\,
  h_0
  +
  \alpha
  \,
  U_0(\vex{r}) \, \kah^+ \left[c_{1/2} + i s_{1/2} \, \sigh^3\right]
  \nonumber\\&\,
  +
  \alpha
  \,
  U_{1}^*(-\vex{r}) \, \sigh^+ \, \kah^+
  +
  \alpha
  \,
  U_{1}(\vex{r}) \, \sigh^- \, \kah^+
  +
  \textrm{H.c.},
\end{align}
where H.c.\ denotes the Hermitian conjugate.
Here ${h}_0$ is the bare Dirac kinetic term in Eq.~\eqref{eq:H0graphene}, while the matrices $\kah^{1,2,3}$ now act on layer (not valley) space.
The potentials $U_{0}(\vex{r})$ and $U_{1}(\vex{r})$ encode triangular moir\'e lattice-modulated $AA$ and $AB$ site interlayer tunneling, respectively.
The parameters $c_{1/2} \equiv \cos(\theta_\mathsf{tw}/2)$, $s_{1/2} \equiv \sin(\theta_\mathsf{tw}/2)$, and $\alpha \propto 1/s_{1/2}$ encode the twist angle $\theta_\mathsf{tw}$.

The 10-fold way class of the BM model can be discerned by cataloging the symmetries of the bilinear perturbations using Table~\ref{Table:GrapheneBil}.\footnote{The physical interpretation of the bilinears in Eq.~\eqref{eq:BM} is of course different than those enumerated in Table~\ref{Table:GrapheneBil}.}
The full model in Eq.~\eqref{eq:BM} preserves neither $T$, $P$, nor $S$, and therefore resides in the unitary class A.
[The effective $T^2 = -1$ time-reversal in Eq.~\eqref{eq:T2mone} can be combined with a spatial rotation to give a $C_6 T$ symmetry~\cite{Zou2018};
we focus here upon symmetries that do not involve the point or space group, as the latter are destroyed by disorder or \emph{quasiperiodicity}, see Sec.~\ref{sec:TTG}].
The term in Eq.~\eqref{eq:BM} proportional to $s_{1/2} \, \sigh^3$ is small for small twists; it arises from the misorientation of the kinetic terms in the two layers (after a canonical transformation).
If this term is neglected, then the remaining Hamiltonian is invariant under an \emph{emergent} $\bar{P}^2 = -1$ particle-hole symmetry,
\begin{equation}\label{eq:P2mone}
  - {M}_{\bar{P}} \, {h}^* \, {M}_{\bar{P}} = {h},
  \quad
  {M}_{\bar{P}} = \sigh^1 \kah^2.
\end{equation}
This realizes class C in Table~\ref{Table:10foldway}.
The importance of this (approximate) particle-hole symmetry is key to the distinction between ``fragile''~\cite{Zou2018,Po2019} and ``stable'' 2D topology~\cite{Song2019} in the context of Wannierizability of the moir\'e bands.

In TBG, AA interlayer hopping is parametrically weaker than that in AB regions.
Neglecting AA tunneling entirely sets $U_0 = 0$ in Eq.~\eqref{eq:BM}.
This is the so-called chiral limit, argued to be a good starting point for understanding TBG~\cite{Tarnopolsky2019}.
Then ${h}$ is invariant under both $T$ [Eq.~\eqref{eq:T2one}] and $\bar{P}$ [Eq.~\eqref{eq:P2mone}], as well as their product.
This gives class CI in Table~\ref{Table:10foldway}.
In fact, this realization of class CI with two Dirac cones [instead of four, as occurs in the $d$-wave cuprates~\cite{AltlandZirnbauer2002}] is \emph{effectively topological}, in that it takes the same form as the 2D surface theory for a bulk class-CI topological superconductor~\cite{SchnyderLudwig2008,ZhangFoster2025}.
Corresponding results on $C_4$ symmetric lattices can be found in \textcite{FuPixley2020,ChouPixley2020,FuPixley2021,CanoWilson2021}.

In Sec.~\ref{sec:TTG}, we discuss the interplay of inevitable quasiperiodicity in multilayer moir\'e graphene and topology, and we review the implications for robust superconductivity in Sec.~\ref{sec:QPInst}~\cite{ZhangFoster2025,ZhangFoster2026}.

\subsubsection{Localization and surface-state criticality in 2D: Long-established and recent results \label{sec:rev2010}}

Different classes of disordered 2D Dirac fermions realized by the various combinations of the lattice [Eq.~\eqref{eq:Graphenesym}] or effective time-reversal [Eq.~\eqref{eq:T2mone}] symmetries exhibit very different physics, much of which was understood long before 2010; see \textcite{EversMirlin2008} for a detailed review.
Graphene with $T^2 = +1$ only (orthogonal class AI, including intervalley scattering) always Anderson localizes at large length scales~\cite{Altland2006}.
If valley symmetry is preserved, pure potential disorder (class AII) ultimately produces antilocalization and symplectic metal behavior.
In the absence of $T$, $P$ or $S$ symmetries (class A), states typically localize.
For the graphene model with intravalley and intervalley scattering, the only exception is when the system is tuned to the plateau transition of the integer quantum Hall effect, realized by an external magnetic field or at the topological phase transition in the disordered~\cite{ProdanAndrei2010,BiancoResta2011,Prodan2011,MorenoGonzalezAltland2023} and quasiperiodic~\cite{HeGong2019,FuPixley2021} Chern insulators.

Classes BDI and AIII, protected by the chiral condition in Eq.~\eqref{eq:S} and realized by engineering random real or complex intersublattice hopping in the graphene model, exhibit a strongly divergent low-energy density of states, delocalized (but strongly multifractal) wave functions at zero energy, and Anderson localization at all nonzero energies~\cite{EversMirlin2008}.
A different version of class AIII, corresponding to a topological surface theory, is effectively simulated within a single valley in the chiral limit of twisted trilayer graphene~\cite{ZhangFoster2026}.
In this case, \emph{quasiperiodicity} plays the main role of momentum mixing (instead of disorder), and eigenstates at all energies can exhibit critical delocalization (``spectrum-wide quantum criticality,'' SWQC)~\cite{KarcherFoster2021}.
This scenario for topological surface states and multilayer moir\'e materials is reviewed in Secs.~\ref{sec:surface-states-boundary-criticality} and \ref{sec:TTG}, below.

Finally, we highlight the unusual fact that most of the physics of the above-described dirty 2D Dirac 10-fold way classes obtains from \emph{non-perturbative and/or exact} analytical methods.
For an isolated Dirac cone on the surface of a bulk class-AII topological insulator, the effective field theory is the class-AII nonlinear sigma model with a $\mathbb{Z}_2$ topological term~\cite{OstrovskyMirlin2007,RyuFurusaki2007} that prevents Anderson localization of surface states at any energy in the bulk gap.
Results exact to all orders in perturbation theory for zero-energy delocalized BDI and AIII models were computed via current-algebra techniques~\cite{GuruswamyLudwig2000}, with additional refinements via a Coulomb-gas functional renormalization group~\cite{CarpentierLeDoussal2001,MudryFurusaki2003}.
Exact results for WZNW topological surface states at zero energy obtain via 2D conformal field theory~\cite{LudwigGrinstein1994,MudryWen1996,CauxTsvelik1996}.
\emph{Finite-energy} surface states and the phenomenon of SWQC were studied only recently; their fate is discussed in Sec.~\ref{sec:surface-states-boundary-criticality}.

\begin{figure}[t!]
  \includegraphics[scale=0.65]{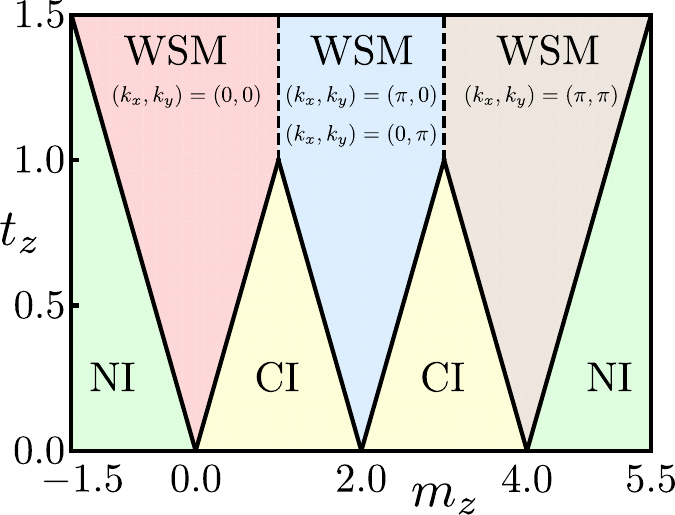}
  \caption[]{The phase diagram of the clean noninteracting Bloch Hamiltonian defined through Eqs.~\eqref{two-band-WSM} and~\eqref{eq:NvectorWeyllattice} on a cubic lattice for $t_0=1$.
  Here, NI (CI) and WSM represent three-dimensional trivial or normal (Chern) insulator and Weyl semimetal, respectively~\cite{ChenXie2015, RoyJuriccicc2018}.
  Weyl nodes in the WSM phase are always located along the $k_z$ direction, see Eq.~\eqref{node_solution}, while their positions on the $(k_x,k_y)$ plane are mentioned in the legend.
  The transitions between the WSM and insulating phases (solid lines) and the ones between two distinct WSM phases (dashed lines) are continuous.
  Adapted from \onlinecite{RoyJuriccicc2018}. }~\label{TB_PD}
\end{figure}

\subsection{Bulk Weyl semimetals}
\label{sec:bulkWeylsemimetals_properties}

A simple yet canonical model can capture the essential properties of 3D chiral Weyl fermions~\cite{ChenXie2015, RoyJuriccicc2018}. This minimal description contrasts with conventional Weyl materials, including binary alloys and semiconductors such as TaAs and NbP, where Weyl fermions originate from intricate band structures of noncentrosymmetric lattices hosting multiple pairs of Weyl nodes~\cite{WengDai2015,Huangothers2015,ArmitageVishwanath2018}. The corresponding Bloch Hamiltonian on a cubic lattice reads
\begin{equation}\label{two-band-WSM}
  H_{\mathrm{Weyl}}^{\mathrm{Bloch}}=\sum_{\vex{k}} \psi^\dagger_{\vex{k}} \left[ \vex{N}(\vex{k}) \cdot \sigb \right] \psi_{\vex{k}}
\end{equation}
with
\begin{equation}\label{eq:NvectorWeyllattice}
  \begin{aligned}
    N_1(\vex{k}) &= t \sin (k_x a), \: N_2(\vex{k})=t \sin (k_y a), \: \text{and} \\
    N_3(\vex{k}) &= t_z \cos (k_z a)- m_z + t_0 \sum_{j=x,y} \left[ 1-\cos (k_j a) \right],
  \end{aligned}
\end{equation}
where $a$ is the lattice spacing.
The two-component spinor is defined as $\psi^\top_{\vex{k}}=\left( c_{\vex{k}, \uparrow}, c_{\vex{k}, \downarrow} \right)$, where $c_{\vex{k}, s}$ is the fermionic annihilation operator with momentum $\vex{k}$ and spin or pseudospin projection $s=\uparrow, \downarrow$, and $\sigb$s are standard Pauli matrices.
While the above Hamiltonian breaks the time-reversal symmetry ($T$) and lacks the sublattice symmetry ($S$), it possesses a particle-hole symmetry ($P$), generated by $\sigma_1 {\mathcal K}$, where ${\mathcal K}$ is the complex conjugation, and hence belongs to class D.
With the addition of a particle-hole symmetry breaking term $N_0(\vex{k}) \sigma_0$ to Eq.~\eqref{two-band-WSM} with $N_0(\vex{k})=m_0 + \tilde{t} \left[ \cos(k_x a) + \cos(k_y a)\right]$ the model falls to class A.
As such a term only shifts the energy of the Weyl nodes, we neglect it throughout.
The model also preserves the inversion symmetry ($\Pi$), generated by $\sigma_3$, under which ${\vex{k}} \to - {\vex{k}}$.
The dispersion relation of this model is given by
\begin{equation}
  E_0(\mathbf{k}) = \pm \sqrt{[N_1(\vex{k})]^2 + [N_2(\vex{k})]^2 + [N_3(\vex{k})]^2}.
\end{equation}
The tight-binding Hamiltonian, resulting from Eqs.~\eqref{two-band-WSM} and~\eqref{eq:NvectorWeyllattice}, on a cubic lattice reads as
\begin{equation}\label{eq:TBWeylOriginal}
  \begin{aligned}
    H^{\mathrm{TB}}_{\mathrm{Weyl}} &= \sum_{\vex{r}} \bigg[ (2 t_0 -m_z) \Psi^\dagger_{\vex{r}} \sigma_3 \Psi_{\vex{r}} + \bigg( \sum_{\mu=1,2} \frac{i t}{2} \Psi^\dagger_{\vex{r}} \sigma_\mu \Psi_{\vex{r}+\hat{e}_\mu} \\
    &\quad + \frac{t_z}{2} \Psi^\dagger_{\vex{r}} \sigma_3 \Psi_{\vex{r}+\hat{e}_3}
    - \frac{t_0}{2} \sum_{\mu=1,2} \Psi^\dagger_{\vex{r}} \sigma_3 \Psi_{\vex{r}+\hat{e}_\mu} + \mathrm{H.c.} \bigg) \bigg],
  \end{aligned}
\end{equation}
where $\Psi^\top_{\vex{r}}=(c_{\vex{r},\uparrow}, c_{\vex{r},\downarrow})$ is a two-component spinor on a site located at $\vex{r}$ with $c_{\vex{r},s}$ as the fermionic annihilation operator at $\vex{r}$ with (pseudo)spin projection $s=\uparrow, \downarrow$, and $\hat{e}_\mu$ with $\mu=1,2$, and $3$ are the unit vectors in the $x$, $y$, and $z$ directions, respectively.

With the above choice of $N_3(\vex{k})$ that plays the role of a momentum dependent \emph{Wilson mass} (preserving all crystallographic symmetries), the Weyl nodes (when they exist) are always placed on the $k_z$ axis at $k_z=\pm k^{0}_z$, where
\begin{equation}\label{node_solution}
  \cos (k^0_z a)= \frac{t_0}{t_z}\left[ \frac{m_z}{t_0} + \cos (k_x a)+\cos (k_y a)-2 \right].
\end{equation}
The resulting phase diagram of the above tight-binding model [Eq.~\eqref{eq:NvectorWeyllattice}] is displayed in Fig.~\ref{TB_PD}.
A single pair of Weyl nodes appears at $\vex{k}^0=(0,0,\pm \cos^{-1}(m_z/t_z))$ when $|m_z/t_z|\leq 1$, $-t_0<m_z<t_0$, and $t_z \leq t_0$, which we focus on next.
In the vicinity of these two band touching points the Weyl quasiparticles can be identified as left and right chiral fermions, respectively. The system describes a band insulator for $|m_z/t_z|> 1$ (not considered here).
The insulator can be topologically trivial or describe a 3D \emph{weak} Chern insulator, possessing a quantized first Chern number for any $k_z$, which is a topological invariant of the underlying 2D Chern insulator, as shown in Fig.~\ref{TB_PD}.

\begin{table}[t!]
  \renewcommand{\arraystretch}{1.25}
  \begin{tabular}{|c|c|c|c|c|c|c|}
    \hline
    \textbf{Bilinear} & \textbf{Physical quantity} & $T$ & $\Pi$ & $U_c$ & $P$ & \textbf{Coupling} \\
    \hline \hline
    ${\bar \Psi} \gamma_0 \Psi$ & chemical potential   &  $\checkmark$ & $\checkmark$  & $\checkmark$ &  $\times$ & ${\Delta}_V$    \\
    \hline
    $\bar{\Psi} \gamma_0 \gamma_5 \Psi$ & axial potential  & $\checkmark$  & $\times$ & $\checkmark$ &  $\checkmark$ & $\Delta_A$  \\
    \hline
    $\bar{\Psi}\Psi$ & scalar mass & $\times$  & $\checkmark$  & $\times$ & $\checkmark$ & $\Delta_S$  \\
    \hline
    $\bar{\Psi}i \gamma_5\Psi$ & pseudo-scalar mass & $\checkmark$ & $\times$  & $\times$  & $\checkmark$ & $\Delta_{PS}$ \\
    \hline
    $\bar{\Psi}i \gamma_5 \gamma_j \Psi$ & axial current & $\times$  & $\checkmark$  & $\checkmark$ & $\checkmark$ & $\Delta_{AC}$  \\
    \hline
    $\bar{\Psi}i \gamma_j \Psi$ & current & $\times$  & $\times$  & $\checkmark$ & $\times$ & $\Delta_C$  \\
    \hline
    $\bar{\Psi} i \Sigma_{0j} \Psi$ & temporal tensor & $\times$  & $\times$  & $\times$ & $\times$ & $\Delta_{TT}$ \\
    \hline
    $\bar{\Psi} \Sigma_{jk} \Psi$ & spatial tensor & $\checkmark$  & $\checkmark$  & $\times$ & $\times$ & $\Delta_{ST}$ \\
    \hline \hline
  \end{tabular}
  \caption{
  Different disorder types, described by fermionic bilinears $\bar{\Psi} M \Psi$, with $M$ a four-dimensional matrix, along with their physical interpretations and transformation properties under pseudo time-reversal ($T$), parity ($\Pi$), continuous chiral rotation ($U_c$), and charge-conjugation ($P$)~\cite{RoyJuriccicc2018}. The corresponding disorder strengths are denoted by $\Delta_M$. The Hermitian $\gamma$ matrices obey the Clifford algebra $\left\{ \gamma_\mu, \gamma_\nu \right\}=2\delta_{\mu \nu}$, where $\delta_{\mu \nu}$ denotes the Kronecker delta symbol with their explicit representation given in Sec.~\ref{sec:bulkWeylsemimetals_properties}, and $\Sigma_{\mu \nu}=[\gamma_\mu, \gamma_\nu]/(2i)$, with $\mu, \nu=0, 1,2,3$. The symbols $\checkmark$ and $\times$ indicate even and odd transformation properties under the corresponding symmetry operations, respectively.
  }~\label{Tab:All_disorder}
\end{table}

The effective low energy description of a WSM can be obtained by expanding the lattice-regularized Bloch Hamiltonian [Eqs.~\eqref{two-band-WSM} and~\eqref{eq:NvectorWeyllattice}] around the Weyl nodes at $\vex{k}^0=(0,0,\pm k_z^0)$ with $k_z^0=\cos^{-1}(m_z/t_z)$.
The resulting low energy Hamiltonian reads
\begin{equation}\label{eq:ham-WSM1}
  h^{\mathrm{3D}}_{\mathrm{Weyl}}=v \left[ k_x \; (\tau_0 \sigma_1) + k_y  \; (\tau_0 \sigma_2) \right] + v_z  k_z (\tau_3 \sigma_3),
\end{equation}
where $v=ta$ and $v_z=a\sqrt{t_z^2-m_z^2}$ are the in-plane and $z$ components of the Fermi velocity, respectively, and the momentum $\vex{k}$ is now measured from the respective Weyl nodes.
Two sets of Pauli matrices $\{ \sigma_\mu \}$ and $\{ \tau_\mu \}$ operate on spin or pseudospin and chiral (left and right) indices, respectively. Hereafter, we take the Fermi velocity to be isotropic ($v=v_z$), rendering a rotationally symmetric low energy Hamiltonian. After a unitary rotation with $U=\sigma_0 \oplus \sigma_3$, $h^{\mathrm{3D}}_{\mathrm{Weyl}}$ [Eq.~\eqref{eq:ham-WSM1}] takes a quasirelativistic form $h^{\mathrm{3D}}_{\mathrm{Weyl}}=i \gamma_0 \gamma_j v k_j$ where the Fermi velocity $v$ plays the role of speed of light $c$ with $v \ll c$ in Dirac-Weyl materials. A summation over repeated spatial indices is assumed and $\gamma_0=\tau_1 \sigma_0$ and $\gamma_j=\tau_2 \sigma_j$ for $j=1,2,3$. Together with $\gamma_5=\tau_3 \sigma_0$, \emph{five} four-dimensional Hermitian matrices satisfy the anticommuting Clifford algebra $\{ \gamma_\mu, \gamma_\nu \}=2 \delta_{\mu \nu}$ (Kronecker delta symbol) for $\mu, \nu=0,1,2,3,5$. The low energy Hamiltonian $h^{\mathrm{3D}}_{\mathrm{Weyl}}$ enjoys a variety of \emph{emergent} discrete and continuous symmetries: a pseudo-time-reversal symmetry, generated by anti-unitary operator $T=\gamma_0 \gamma_2 {\mathcal K}$, such that $T^2=-1$, a charge conjugation or particle-hole symmetry, generated by $P=\gamma_2$ such that $P^2=+1$, sublattice symmetry ($S$) generated by $\gamma_0$ and $i \gamma_0 \gamma_5$, and parity or inversion symmetry generated by $\Pi =\gamma_0$. Therefore, the low-energy Hamiltonian for 3D Weyl fermions $h^{\mathrm{3D}}_{\mathrm{Weyl}}$ belongs to class DIII. The Hamiltonian $h^{\mathrm{3D}}_{\mathrm{Weyl}}$ also possesses a global chiral $U(1)$ symmetry, generated by $\gamma_5$, which in the low energy limit corresponds to the generator of translation.

To incorporate the effects of disorder, we find it most convenient to understand how the disorder is realized in the continuum description, based on its symmetries.
We can then straightforwardly put this ``back'' on the lattice model through the onsite or hopping like terms in Eq.~\eqref{eq:TBWeylOriginal}.
To begin, we consider the following minimal continuum imaginary time ($\tau$) action for a dirty WSM
\begin{equation}\label{eq:action}
  S=\int d^d \vex{r} d\tau \left[{\bar \Psi}(\gamma_0\partial_\tau+v\gamma_j\partial_j)\Psi-V_{_M} (\vex{r}) \; ({\bar \Psi}M{ \Psi})\right],
\end{equation}
with $\vex{r}$ as $d$-dimensional spatial coordinates, the four-component spinor $\Psi^\dagger=(u_{\uparrow,+}^\dagger,u_{\downarrow,+}^\dagger,u_{\uparrow,-}^\dagger,u_{\downarrow,-}^\dagger) \equiv (\Psi^\dagger_L, \Psi^\dagger_R)$, where $u^\dagger_{\sigma,\tau}$ is the fermionic creation operator near the Weyl point at $\tau \vex{k}^0$ for $\tau=\pm$ (left/right) and with spin $\sigma=\uparrow,\downarrow$, and $\Psi_R$ and $\Psi_L$ are the two-component spinors for right ($R$) and left ($L$) chiral fermions, respectively.
Various disorder fields $V_{_M}$, coupled to the fermion bilinears, are realized with different choices of $4 \times 4$ matrices, $M$, as shown in Table~\ref{Tab:All_disorder}. Due to distinct microscopic origins of Weyl fermions in various real materials, physical realizations of different fermion bilinears are non universal or unique unlike the situation in graphene.
Therefore, here we have introduced the spinor field ${\bar\Psi}=\Psi^\dagger\gamma_0$ to classify all types of disorder, represented by sixteen four-dimensional matrices $M$ that constitute the basis of all such matrices using the terminology of relativistic quantum field theory~\cite{Peskin1995}.

The same clean Weyl cone can therefore host different disorder problems based on which bilinear is randomized. We demonstrate the lattice realization of \emph{sixteen} possible fermionic bilinears (shown in Table~\ref{Tab:All_disorder}) from the two-band model, defined through Eqs.~\eqref{two-band-WSM} and~\eqref{eq:NvectorWeyllattice}, by setting $m_z=0$.
Since two Weyl nodes are located at $\pm k^{0}_z=\pm \pi/(2a)$, any fermionic bilinear that is \emph{odd} under the exchange of left and right Weyl nodes can be realized in terms of $h_\mu=\sum_{\vex{k}} \psi^\dagger_{\vex{k}} \sin(k_z a) \sigma_\mu \psi_{\vex{k}}$ for $\mu=0,1,2,3$. By contrast, any fermionic bilinear that \emph{couples} left and right Weyl nodes breaks the translational symmetry, which can be realized through a periodic and \emph{commensurate} modulation of the nearest-neighbor hopping amplitude with a resulting two-site unit cell in the $z$ direction.

With these two principles of constructing fermion bilinears, we realize all sixteen of them, grouped into eight categories according to their transformations under the Lorentz group generators as shown in Table~\ref{Tab:All_disorder} by adding the following terms to the tight-binding Hamiltonian [Eq.~\eqref{eq:TBWeylOriginal}]; in particular this takes the form
\begin{equation}
  H = H^{\mathrm{TB}}_{\mathrm{Weyl}}+H_{\Delta}
\end{equation}
where $H^{\mathrm{TB}}_{\mathrm{Weyl}}$ is one of the aforementioned tight-binding models and $H_{\Delta}$ is the disordered contribution that takes values from Table~\ref{Tab:All_disorder} as we now specify below.
First, (1) potential disorder ($\Delta_V$):
\[
  \sum_{\vex{r}} \Psi^\dagger_{\vex{r}} V(\vex{r}) \sigma_0 \Psi_{\vex{r}},
\]
(2) axial (or chiral) chemical potential ($\Delta_A$):
\[
  \sum_{\vex{r}} \left[ \frac{i}{2}\Psi^\dagger_{\vex{r}} V(\vex{r}) \sigma_0 \Psi_{\vex{r}+\hat{e}_3} + \mathrm{H.c.}\right],
\]
(3) Abelian current ($\Delta_C$):
\[
  \sum_{\vex{r}} \left[ \left\{ \frac{i}{2} \Psi^\dagger_{\vex{r}} V(\vex{r}) \sigma_3 \Psi_{\vex{r}+\hat{e}_3} + \mathrm{H.c.} \right\} + \sum_{\mu=1,2} \Psi^\dagger_{\vex{r}} V(\vex{r}) \sigma_\mu \Psi_{\vex{r}}\right],
\]
and (4) axial current ($\Delta_{AC}$):
\[
  \sum_{\vex{r}} \left[ \left\{ \frac{i}{2} \sum_{\mu=1,2} \Psi^\dagger_{\vex{r}} V(\vex{r}) \sigma_\mu \Psi_{\vex{r}+\hat{e}_3} + \mathrm{H.c.} \right\}+ \Psi^\dagger_{\vex{r}} V(\vex{r}) \sigma_3 \Psi_{\vex{r}} \right].
\]
Here $V(\vex{r})$ is a random variable that is chosen from any distribution, such as the box distribution.
These bilinears do not couple two Weyl nodes.
The remaining four bilinears that couple two Weyl nodes with opposite chiralities can be realized in the following way; (5) the temporal components of tensor ($\Delta_{TT}$):
\[
  \sum_{\ell, \vex{r}_{_\perp}} \bigg[ (-1)^{\ell}  \Psi^\dagger_{\vex{r}_{_\perp},\ell \hat{e}_3} V(\vex{r}) \left[\sigma_1 + \sigma_2 + i \sigma_0 \right] \Psi_{\vex{r}_{_\perp}, (\ell+1) \hat{e}_3} + \mathrm{H.c.}\bigg],
\]
(6) the spatial components of tensor ($\Delta_{ST}$):
\[
  \sum_{\ell, \vex{r}_{_\perp}} \bigg[ (-1)^{\ell}  \Psi^\dagger_{\vex{r}_{_\perp},\ell \hat{e}_3} V(\vex{r}) \big[ \sigma_0+ i \sigma_1+i \sigma_2 \big]\Psi_{\vex{r}_{_\perp}, (\ell+1)\hat{e}_3}+ \mathrm{H.c.} \bigg],
\]
(7) the scalar mass ($\Delta_S$):
\[
  \sum_{\ell, \vex{r}_{_\perp}} \bigg[ (-1)^{\ell} \Psi^\dagger_{\vex{r}_{_\perp},\ell \hat{e}_3}\left[ V(\vex{r}) \sigma_3 \right] \Psi_{\vex{r}_{_\perp}, (\ell+1)\hat{e}_3} + \mathrm{H.c.} \bigg],
\]
(8) the pseudo-scalar mass ($\Delta_{PS}$):
\[
  \sum_{\ell, \vex{r}_{_\perp}} \bigg[ (-1)^{\ell} \Psi^\dagger_{\vex{r}_{_\perp},\ell \hat{e}_3} \left[ i V(\vex{r}) \sigma_3 \right] \Psi_{\vex{r}_{_\perp}, (\ell+1)\hat{e}_3} + \mathrm{H.c.} \bigg],
\]
where $\vex{r}=(j,k,\ell)$ with $j$, $k$, $\ell$ denoting the site index in the $x$, $y$, and $z$ directions, respectively, and $\vex{r}_{_\perp}=(j,k)$ denotes the site position on the $xy$ plane.

A similar lattice model that has no Wilson mass terms has also been extensively studied in the literature, obtained by keeping $N_1(\vex{k})$ and $N_2(\vex{k})$ from Eq.~\eqref{eq:NvectorWeyllattice} unchanged, but by taking $N_3(\vex{k})=t \sin(k_z a)$ therein.
Such a model breaks inversion symmetry and the corresponding tight-binding Hamiltonian on a cubic lattice is given by
\begin{equation}
  H_{\mathrm{Weyl}}^{\mathrm{IB}}= \sum_{\mathbf{r},{\mu}={x},{y},{z}}\left( i t_{\mu}\psi_{\mathbf{r}}^{\dag}\sigma_{\mu} \psi_{\mathbf{r}+\hat{\mu}} + \mathrm{H.c.}\right),
  \label{eqn:weylTR}
\end{equation}
where $\psi_r$ is the real space representation of two-component Pauli spinor, and the clean dispersion relation for the isotropic case $t_x=t_y=t_z=t/2$ is given by
\begin{equation}
  E_0(\bk) = \pm t \sqrt{ \sin(k_{x})^2+\sin(k_{y})^2+\sin(k_{z})^2}.
\end{equation}
This demonstrates that this model has eight Weyl/Dirac points at the time reversal invariant momenta in the Brillouin zone.

Although this review primarily focuses on the WSM-to-metal QPT in the presence of disorder, it should be noted that once the system becomes a diffusive metal, increasing disorder ultimately causes a localization transition to an Anderson insulator at much stronger disorder.
This outcome has been shown explicitly for the model from Eq.~\eqref{eq:NvectorWeyllattice}~\cite{RoyJuriccicc2018,WilsonDasSarma2018} and Eq.~\eqref{eqn:weylTR}~\cite{PixleyDasSarma2016c} and with particle-hole symmetry in \textcite{WilsonDasSarma2017} in the presence of random pointlike charge impurities, with similar outcomes found for strongly disordered Dirac semimetals~\cite{PixleyDasSarma2015}.

\subsection{Theory of the Fermi arcs}~\label{sec:FermiarcCleanWSM}

\begin{figure}
  \includegraphics[width=1.0\linewidth]{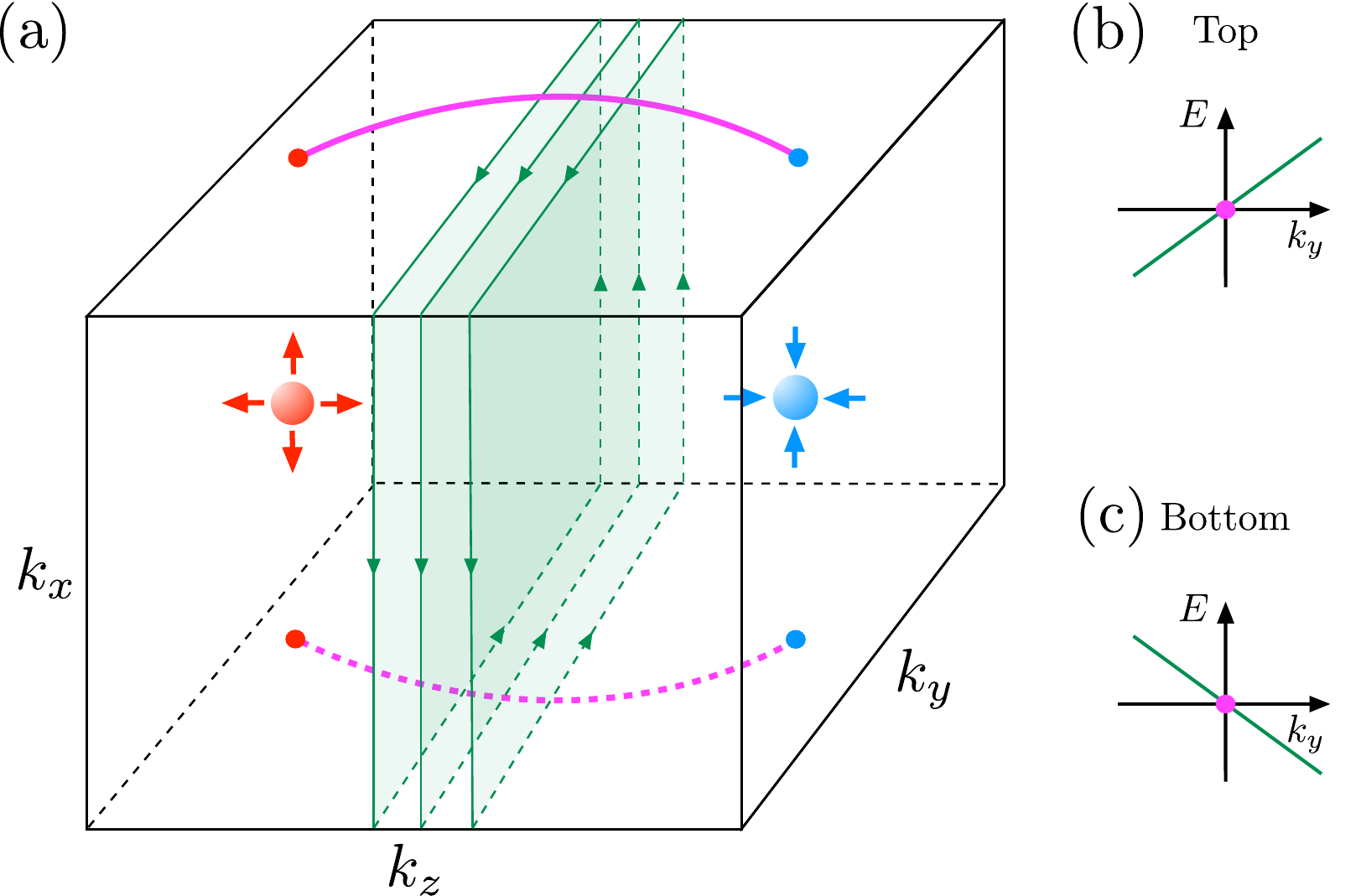}%
  \caption{(a) Topological origin of a Fermi arc [solid (dashed) magenta lines on the top (bottom) surfaces] in a Weyl semimetal, see Eqs.~\eqref{two-band-WSM} and~\eqref{eq:NvectorWeyllattice}.
  Dispersion of one-dimensional chiral edge modes (dark green) on the (b) top and (c) bottom surfaces, occupying the fraction of the surface Brillouin zone in between the projections of the left (red) and the right (blue) chiral Weyl points, which act as a source (with outward arrows) and a sink (with inward arrows) of Abelian Berry curvature, respectively.
  The red and blue dots on the top and bottom surfaces are the projections of the bulk Weyl nodes.
  The Fermi arc is a locus of the zero-energy modes [magenta dots in (b) and (c)] of one-dimensional chiral edge states [shown in dark green with arrow heads in (a)]; see Fig.~\ref{fig:WeylFermiarcdispersion} for explicit results.
  Fermi arcs are also found on the front and back surfaces (not shown here).
  For discussion see Sec.~\ref{sec:FermiarcCleanWSM}.
  Figure and caption adapted from \onlinecite{SlagerRoy2017}. }~\label{fig:FermiArc}
\end{figure}

The canonical two-band model for a Weyl semimetal from Sec.~\ref{sec:bulkWeylsemimetals_properties} on a cubic lattice with lattice spacing $a$ supports Fermi arc surface states.
Fermi arc surface modes emerge in this model when an open boundary condition is introduced along the $x$-direction, as illustrated in Fig.~\ref{fig:FermiArc}(a). Their origin can be understood as follows. Setting $k_z=0$, $t_z=-t_0$, and $m_z=0$ in Eqs.~\eqref{two-band-WSM} and~\eqref{eq:NvectorWeyllattice} reduces the 3D Hamiltonian to a lattice realization of a 2D quantum anomalous Hall insulator (QAHI), characterized by a topologically protected gapless 1D edge mode. Accordingly, the 3D WSM admits an interpretation in terms of stacked 2D QAHI layers along the $k_z$ direction, over the range $-\frac{\pi}{2a} < k_z < \frac{\pi}{2a}$, with each layer hosting a gapless chiral edge mode. Their collective contribution gives rise to gapless surface states in the $(k_z,k_y)$ plane, with energy dispersions $\pm v k_y$ on the top and bottom surfaces, respectively, as depicted in Figs.~\ref{fig:FermiArc}(b) and~\ref{fig:FermiArc}(c). The topologically protected Fermi arc traces the \emph{locus} of zero-energy states associated with such 1D chiral modes, connecting the two Weyl nodes. Similar Fermi arcs also occur on the front and back surfaces in the $(k_z,k_x)$ plane. Here, we restrict to the top surface and impose periodic (open) boundary conditions along the $y$ and $z$ ($x$) directions, respectively, thereby revealing the Fermi arc in the $(k_z,k_y)$ plane.

\begin{figure}
  \centering
  \includegraphics[width=0.34\linewidth,angle=-90]{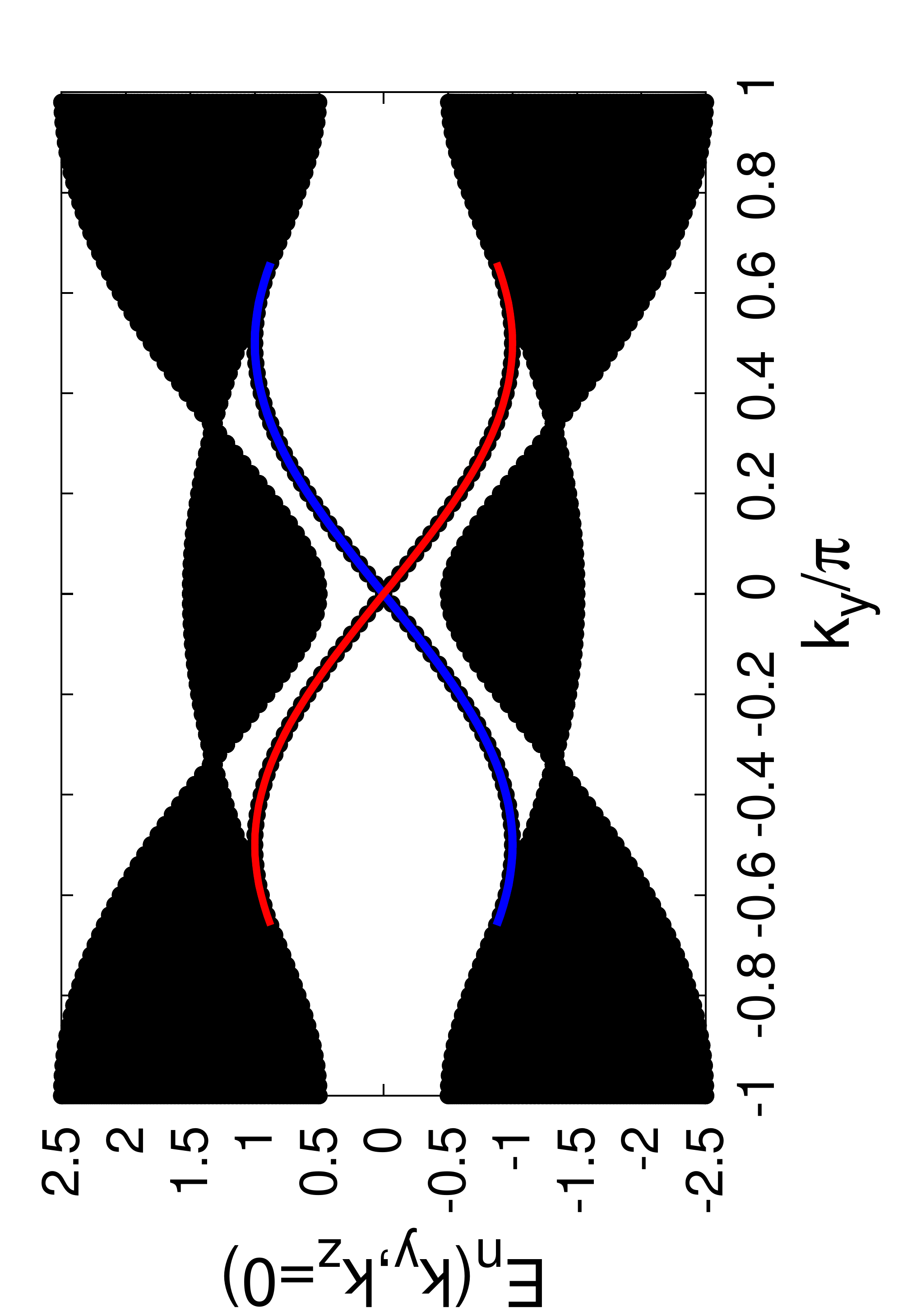}
  \includegraphics[width=0.34\linewidth,angle=-90]{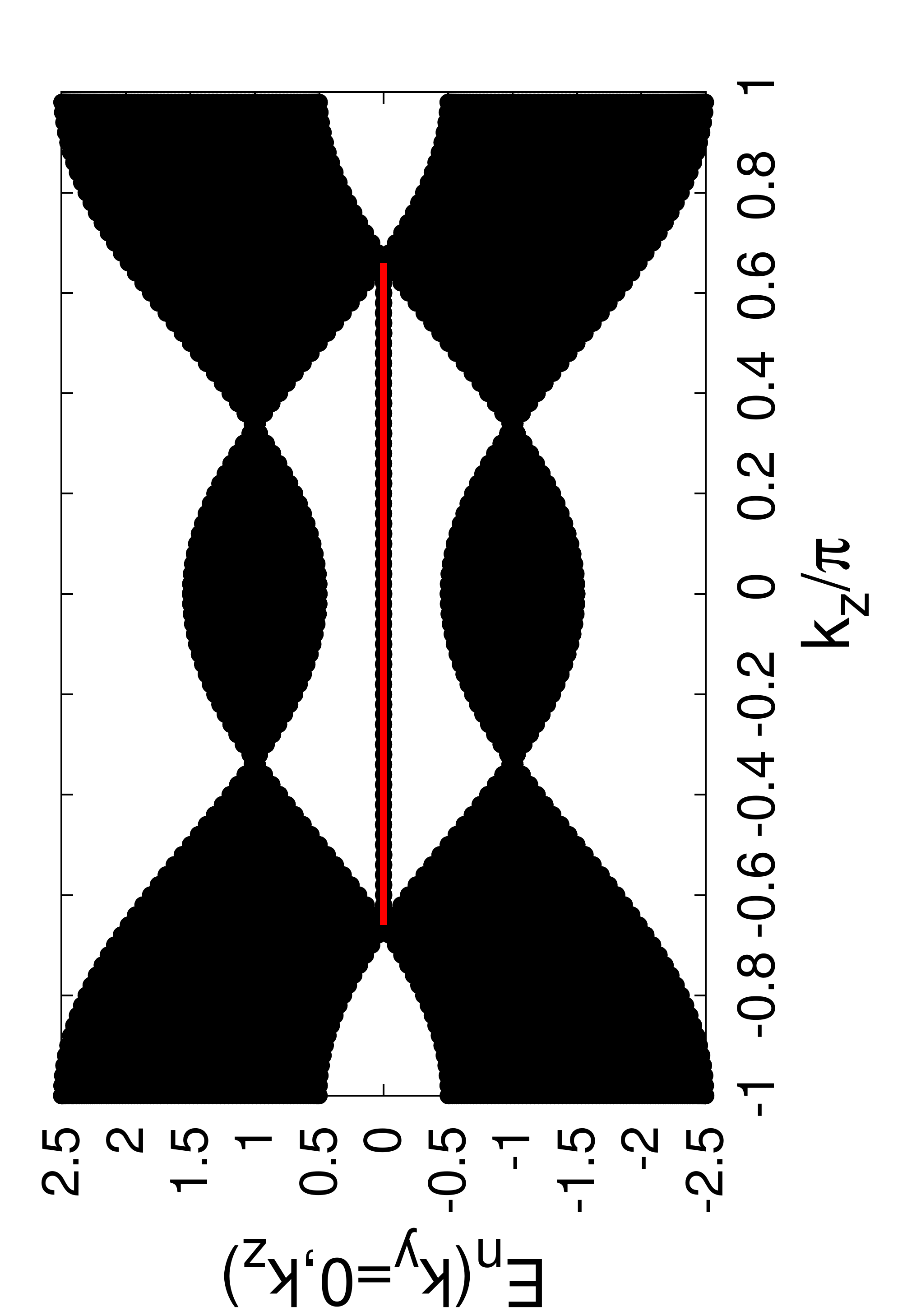}
  \caption{Excitation spectrum of the Weyl semimetal model in Eqs.~\eqref{two-band-WSM} and~\eqref{eq:NvectorWeyllattice} with open boundary conditions in the $x$-direction, black bands are the bulk states and colored bands are the Fermi arc surface states on the top (blue) and bottom (red) surface.
  (Left) Fixing $k_z=0$ (along the arc) and varying $k_y$ displaying the dispersion in Eq.~\eqref{eq:fermiarcdispersion}.
  (Right) Fixing $k_y=0$ and varying $k_z$ we see the Fermi arc displayed as a degenerate line of gapless modes that occur on both surfaces (red and blue lines are overlapping) and terminate at finite momentum, penetrating into the bulk at the Weyl node projected momentum onto the surface.
  Computed with exact diagonalization for a $100^3$ system ($t_0=-t_z=t$, $m_z=t/2$) that has open boundaries in the $x$-direction, allowing \textcite{WilsonDasSarma2018} to only diagonalize a 200 by 200 matrix for each $k_y,k_z$ that remain good quantum numbers. }
  \label{fig:WeylFermiarcdispersion}
\end{figure}

For this model with $t_0=-t_z=t$ and $m_z=0$ we can solve for the Fermi arc solutions exactly, following \textcite{WilsonDasSarma2018}.
This leads to the surface wavefunction
\begin{equation}
  \psi_s(x,y,z) = e^{i(k_y y+k_z z)}f_S(x)\phi
\end{equation}
where
\begin{equation}
  f_S(x)=\sqrt{1-\lambda^{2}}e^{- x\log(1/\lambda)}
  \label{eq:FermiarcSS}
\end{equation}
where $\lambda = -([\cos(k_y)+\cos(k_z)] -2)$ and $\phi^T=(1,\pm i)/\sqrt{2}$ is a two-component spinor.
The dispersion is given by
\begin{equation}
  E_S(\vex{k}_\perp) =\pm t \sin(k_y),
  \label{eq:fermiarcdispersion}
\end{equation}
and the Fermi arcs disperse in the direction perpendicular to the arc itself, as shown clearly in Fig.~\ref{fig:WeylFermiarcdispersion}, and also schematically in Figs.~\ref{fig:FermiArc}(b) and~\ref{fig:FermiArc}(c).
The effects of disorder on the Fermi arc surface states are discussed in Sec.~\ref{sec:bulk-to-surface}.

\subsection{Spectral flow and localizable topological phases \label{sec:SpecFlowLoc}}

The 1D left- and right-moving chiral states that appear along opposite physical edges of a 2D class-A topological phase [integer quantum Hall effect (IQHE) or Chern insulator] are linked through the bulk by the principle of \emph{spectral flow}, as articulated by the Laughlin gauging argument~\cite{Laughlin1981,Halperin1982}.
From the point of view of the 1D effective continuum field theory of the isolated edges, this manifests through the chiral anomaly.
The same anomaly links bulk left- and right-handed Weyl points in 3D, facilitating the chiral magnetic effect (CME) in Weyl semimetals~\cite{ArmitageVishwanath2018,AltlandBagrets2015b}.
The CME is reviewed in Sec.~\ref{sec:parallel_fields}.

Spectral flow is crucially important for understanding the protection of low-dimensional edge or surface states from the otherwise Anderson localizing effects of disorder.
This is especially true given that sample boundaries are most prone to disorder, inhomogeneity, and reconstruction.
In a topological phase with spectral flow, the continuous connection of bulk and boundary spectra ensures that (1) no boundary state can be Anderson localized by disorder and (2) there must exist at least one \emph{bulk} state that evades Anderson localization, and links the boundary spectra.
In the IQHE, the delocalized bulk state occurs at the integer quantum Hall plateau transition~\cite{Huckestein1995}.
Both $\mathbb{Z}_2$ topological (class AII) and 2D Chern (class A) insulators exhibit spectral flow.

\begin{figure}
  \centering
  \includegraphics[width=0.45\textwidth]{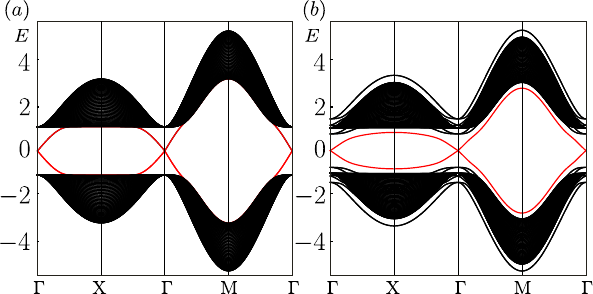}
  \caption{Slab band structure for a bulk class-AIII topological phase~\cite{AltlandTrifunovic2024}.
  The bulk winding number is ${w} = 1$.
  (a) shows the expected single 2D Dirac surface cone, attached to the bulk.
  (b) shows the same, but now deformed by a symmetry-preserving homogeneous surface potential that pushes Berry curvature into the surface states from the bulk-surface interface.
  This opens up a spectral gap (demonstrating the absence of a spectral-flow principle).
  It also allows finite-energy surface states to be localized by arbitrarily weak symmetry-preserving disorder, see Fig.~\ref{Fig--UFO_Localization} in Sec.~\ref{sec:fragile}. }
  \label{Fig--UFOBS}
\end{figure}

\begin{table}[b]
  \setlength{\tabcolsep}{5pt}
  \begin{tabular}{cccc}
    \textbf{Class} & $d = 1$ & $d = 2$ & $d = 3$ \\
    \hline \hline
    C       &   0                       &   $2 \mathbb{Z}^\cmark$        &   0   \\
    A       &   0                       &   $\mathbb{Z}^\cmark$          &   0   \\
    D       &   $\mathbb{Z}_2^\xmark$   &   $\mathbb{Z}^\cmark$          &   0   \\
    \hline
    CI      &   0                       &   0                            & $2 \mathbb{Z}^\xmark$  \\
    AIII    &   $\mathbb{Z}^\xmark$     &   0                            & $\mathbb{Z}^\xmark$  \\
    DIII    &   $\mathbb{Z}_2^\xmark$   &   $\mathbb{Z}_2^\cmark$        & $\mathbb{Z}^{\cmark/\xmark}$  \\
    \hline
    AI      &   0                       &   0                            & 0               \\
    AII     &   0                       &   $\mathbb{Z}_2^\cmark$        & $\mathbb{Z}_2^\cmark$  \\
    BDI     &   $\mathbb{Z}^\xmark$     &   0                            & 0                 \\
    CII     &   $2 \mathbb{Z}^\xmark$   &   0                            & $\mathbb{Z}_2^\xmark$  \\
    \hline
  \end{tabular}
  \caption{Revised 10-fold way table, indicating the presence or absence of topology in each class in $d = 1,2,3$ spatial dimensions, as well as the non-localizability or localizability of the class~\cite{AltlandTrifunovic2024}.
  Localizable (non-localizable) classes are indicated by a cross $\xmark$ (checkmark $\cmark$).
  Class DIII is non-localizable (localizable) in 3D for odd (even) bulk winding numbers. }~\label{Table:10foldwayRev}
\end{table}

Whereas all topological phases in the three Wigner-Dyson classes A, AI, and AII possess a spectral-flow principle, this is not always the case for the non-Wigner-Dyson classes.
The non-Wigner-Dyson classes possess particle-hole or chiral symmetry.
Since these symmetries constrain wavefunctions only at zero energy, they alone cannot protect edge or surface states from localization away from zero energy.
In \textcite{AltlandTrifunovic2024}, it was demonstrated that all (\emph{most}) 1D (3D) topological insulator or superconductor phases are ``localizable,'' while all phases in 2D are ``non-localizable.''
Localizable phases do not possess a spectral-flow principle, and are characterized by distinct, but intertwined notions of localizability:
(1) \emph{All} bulk states can be exponentially Wannier localized, (2) surface states can be \emph{detached} from the bulk in energy (via a direct or indirect gap) with a suitable symmetry-preserving perturbation, and (3) \emph{most} surface states can be Anderson localized by arbitrarily weak disorder.
\emph{Zero-energy} surface states remain robustly protected~\cite{Essin2015,Schulz-BaldesBook,Niwazuki2026}.
Surface-state detachment is exhibited in Fig.~\ref{Fig--UFOBS}.
The refined classification scheme was recently extended to arbitrary spatial dimensions~\cite{Lapierre2026,Nakamura2025,Shiozaki2025}, with connections between detachable boundary states and the classification of \emph{non-Hermitian} topology~\cite{Nakamura2025,Shiozaki2025}.

A revised version of the 10-fold way indicating localizable and non-localizable classes is shown in Table~\ref{Table:10foldwayRev}.
The non-localizable classes (possessing a spectral-flow principle) in 2D are all versions of the quantum Hall effect with chiral boundary modes (C, A, D) or the quantum spin Hall effect (AII, DIII).
In 3D, $\mathbb{Z}_2$ topological insulators (class AII) are non-localizable, as are topological superconductors or superfluids in class DIII with odd winding numbers (such as $^3$He-$B$).
All other 3D phases are localizable, without spectral flow.
As a result, the physics of 2D Dirac surface states for most bulk topological classes is enriched, with behavior spanning anomalous spectrum-wide quantum critical delocalization~\cite{GhorashiFoster2018,SbierskiFoster2020,GhorashiFoster2020,KarcherFoster2021} to surface-state ``destruction'' (Anderson localization of all states except those at zero energy)~\cite{AltlandTrifunovic2024,Niwazuki2026}.
This physics is reviewed below in Sec.~\ref{sec:surface-states-boundary-criticality}.

\ifSubfilesClassLoaded{%
\bibliography{master}
}{}

\end{document}

\providecommand{\pbvr}{\mathbf{r}}
\providecommand{\pbvq}{\mathbf{q}}
\providecommand{\pbvv}{\mathbf{v}}
\providecommand{\pbvj}{\mathbf{j}}
\providecommand{\pbvE}{\mathbf{E}}
\providecommand{\pbvB}{\mathbf{B}}

\ifSubfilesClassLoaded{%
\setcounter{section}{2} }{}

\section{Density of States and Transport in Disordered Nodal Systems}
\label{sec:dos-transport}

The quantum nature of electrons in a random potential is one of the quintessential condensed matter problems dating back to Anderson's seminal work~\cite{Anderson1958,AbrahamsRamakrishnan1979}.
The system is nontrivial even in the absence of interactions, driven by quantum interference of de Broglie waves scattered by a random potential, and when sufficiently strong leads to localization.
Much of the research on the subject and predicted phenomenology naturally focused on a degenerate electron gas at a finite density, with physics dominated by states near Fermi energy $E_F$, where density of states $\rho(E_F)$ is well approximated by a constant.
This average density of states remains smooth and analytic through the Anderson localization transition.

In qualitative contrast, the phenomenology of nondegenerate semi-metallic materials with a vanishing density of states -- with Dirac and Weyl materials a prominent class of such systems -- appears to differ strikingly, as first observed by \textcite{Fradkin1986c,Fradkin1986a} and explored extensively (via renormalization group (RG), large-$N$, self-consistent, scaling and numerical methods) in the last decade~\cite{SyzranovRadzihovsky2015, NandkishoreSondhi2014,SyzranovRadzihovsky2018,RoyDasSarma2016b,PixleyDasSarma2016c,PixleyDasSarma2016b,SbierskiBrouwer2014a}.
As we review here, focusing on scalar potential disorder (from the set of $16$ types classified in Table~\ref{Tab:All_disorder}) in Dirac and Weyl materials, for sufficiently strong disorder, states near a Dirac point experience singular corrections even in average quantities, independent of Anderson interference effects that appear in non-self averaging quantities.
Below we review the physics of the associated phenomena through a scaling analysis, self-consistent Born approximation, RG, complemented by strong disorder rare-regions scaling theory~\cite{SyzranovRadzihovsky2015} and instanton analysis in Sec.~\ref{sec:rare-regions-avoided-criticality}~\cite{NandkishoreSondhi2014,SyzranovRadzihovsky2018,Gurarie2017}.
As we discuss in Sec.~\ref{Sec:kalphaDisperson}, we note that much of the physics also extends more broadly to other low-density semi-metals and nondegenerate semiconductors with nonlinear dispersion, controlled by the interplay of disorder and a vanishing density of states.

The average non-analytic corrections to the density of states inevitably get cut off by non-perturbative effects that arise from rare regions of the random potential that round the transition into a crossover as we discuss in detail in Sec.~\ref{sec:rare-regions-avoided-criticality}.
However, these corrections can be weak enough so that in finite size simulations the transition that is found from the field-theoretical perturbative analysis at one loop agrees reasonably well with the estimates of critical exponents associated with this transition.
\begin{itemize}
  \item \textit{Throughout this section, we refer to the perturbative semimetal-to-diffusive critical point as a transition.
  The nature of the avoidance of the transition due to rare regions of strong disorder and how it is really a crossover is explored in detail in Sec.~\ref{sec:rare-regions-avoided-criticality}.}
\end{itemize}

\subsection{Scaling Imry-Ma analysis}
\label{scalingImryMa}
Before turning to a more detailed technical analysis, we reveal the physics by extending a heuristic Imry-Ma~\cite{ImryMa1975} argument to this disordered electrons problem.
We consider a single-particle Weyl random Hamiltonian,\footnote{Treatment of a random Dirac problem is a straightforward generalization to a pair or more of Weyl problems focused on here.}
\begin{equation}
  \cH= -i v\vex{\sigma}\cdot\vex{\nabla} + V(\vex{r}),
  \label{H}
\end{equation}
where for simplicity of presentation we specialized to an isotropic dispersion with a single velocity $v$,\footnote{A more general anisotropic kinetic energy form that appears in a generic band-crossing is given by $\cH_{\text{kinetic}} = v_{\alpha\beta}\sigma_\alpha\hat p_\beta$.} taking $\hbar=1$.
The kinetic energy exhibits a pseudo-spin structure, as e.g., in 2D graphene and 3D Weyl semi-metals, when expanded around each valley, with $\vex{\sigma}$ a vector of Pauli matrices acting on the conduction-valence pseudo-spinor.
We take the random scalar potential $V(\vex{r})$ \footnote{A random \emph{scalar} potential is our focus here, with other disorder channels classified in \cref{Tab:All_disorder}.} to have a zero mean and to be short-range correlated,\footnote{We will discuss much stronger disorder due to Coulomb impurities in \cref{sec:long-range-coulomb-disorder}.} with a correlation length $\xi_d$, that we take to be a lattice constant $a$
\begin{equation}
  \overline{V(\vex{r})V(\vex{r}')}=W^2 a^d\,\delta(\vex{r}-\vex{r}'),
  \label{varianceU}
\end{equation}
with a variance $W^2 a^d$, expressed in terms of typical microscopic disorder strength $W$.

To assess the importance of the random potential $V(\vex{r})$, we extend the classic Imry-Ma analysis to the present electronic problem.
A typical strength of a weak random potential on the scale of the de Broglie wavelength $\lambda_k \sim k^{-1}$ is given by a spatial average of $V(\vex{r})$ over the volume $\lambda_k^d$,
\begin{equation}
  \begin{aligned}
    V_k^{\text{rms}} \sim \sqrt{\overline{\bigg(\lambda_k^{-d}\int_{\vex{r}}
    V(\vex{r})\bigg)^2}}
    \sim W (k a)^{d/2},
  \end{aligned}
\end{equation}
that by the central limit theorem is reduced below its microscopic strength $W$ by the $1/\sqrt{N_k}$ factor, with $N_k$ a number of correlation volumes $a^d$ inside the de Broglie volume $\lambda_k^d$.

We thus observe that in high dimensions $d > 2 \equiv d_{lc}$ (a lower-critical dimension for the linear Dirac dispersion), an effective random potential at sufficiently long scale $1/k$, i.e., sufficiently close to the Dirac point is perturbatively subdominant to the linear kinetic energy $v k$ of the state $k$.
In contrast, in low dimensions $d < 2$ an arbitrarily weak random potential always dominates over kinetic energy at sufficiently low momenta $k$.

Equivalently, we characterize the effective strength of disorder by a dimensionless $k$-dependent ratio of the random potential at scale $1/k$ to the kinetic energy $\varepsilon_k=v k$
\begin{equation}
  \sqrt{\hat g_k} =  \frac{V^{\text{rms}}_k}{\varepsilon_k} = \frac{W}{\varepsilon_0} (k a)^{d/2
  -1},
  \label{ghat}
\end{equation}
where $\varepsilon_0 = v/a$ is the bandwidth energy scale.
$\hat g_k$ clearly grows (decreases) at long scales $1/k$ for $d < 2$ ($d > 2$).
Above, we also introduced a dimensionless variance of effective disorder, a length scale-dependent dimensionless coupling $\hat g$ that naturally appears in the RG analysis below.
We note in passing that $\hat g$ also coincides with the inverse Ioffe-Regel parameter~\cite{SyzranovRadzihovsky2015} $1/(k\ell_e(k))$, which plays a key role in the theory of transport and localization in disordered systems~\cite{AbrikosovDzyaloshinski1975,Efetov1999}.
The distinguishing feature here is that the elastic scattering length
\begin{equation}
  \ell_e(k) = -\frac{v(k)}{2\:{\text{Im}}\:\Sigma^R(\varepsilon_k)}
  \label{ellk}
\end{equation}
is momentum $k$ dependent, with $\Sigma^R(\varepsilon_k)$ the elastic single-particle self-energy.

Clearly, this \emph{perturbative} Imry-Ma argument breaks down for sufficiently strong random potential, $W > \varepsilon_0$, already at second-order perturbation theory in $V(\vex{r})$, which is expected to modify the plane-wave states even for $d>2$.
Taken together, the $k$-dependent measure of disorder can be restated in terms of a length scale $a e^\ell$ dependent RG coupling $\hat g(\ell)\equiv\hat g_{k=a^{-1}e^{-\ell}}$, that satisfies a flow equation with logarithmic scale $\ell\equiv -\log(k a)$ (not to be confused with elastic scattering length $\ell_e$),
\begin{equation}
  \partial_\ell\hat g=(2-d)\hat g + c\hat g^2+\ldots,
  \label{RGeq}
\end{equation}
where $c$ is a positive constant determined by a detailed calculation, as we describe in Sec.~\ref{RGsec}.
This thus suggests a disorder-driven transition between weak- and strong-disorder phases, a prediction supported by a detailed RG analysis~\cite{GoswamiChakravarty2011,SyzranovGurarie2015,SyzranovRadzihovsky2018,RoyDasSarma2016b}, and first predicted by \textcite{Fradkin1986c,Fradkin1986a} via a self-consistent Born approximation and large $N$ valley flavor expansion.

We emphasize that this disorder-driven density of states transition is a priori unrelated to the Anderson localization transition, as above arguments are independent of whether disorder allows for coherent back-scattering, as discussed and tabulated in Sec.~\ref{sec:sym_top_anom}.
Moreover, this transition appears in average quantities, distinct from Anderson localization that appears in typical, non-self averaging quantities.
This can also be seen by noting that this semi-metallic transition is controlled by length scales shorter than the mean-free path $\ell_e$, while the Anderson localization sets in at scales longer than $\ell_e$~\cite{Efetov1999}.

Thus, these perturbative arguments suggest that Dirac materials undergo a disorder-driven transition in 3D between semi-metallic and metallic phases, corresponding to a vanishing and nonzero average density of states, respectively.
However, as we will discuss below, when non-perturbative effects of disorder are taken into account, this transition is rounded out into a crossover, and the perturbative transition we explore in great detail in this section is avoided in the thermodynamic limit, as we review in Sec.~\ref{sec:rare-regions-avoided-criticality}.
In contrast, in 2D, the above arguments predict disorder to be marginally relevant, leading to a finite density of states without the need to invoke non-perturbative effects, which are also present in 2D.

\subsection{Perturbation theory}
\label{sec:perturbationtheory}
Given that the previous section demonstrated the perturbative irrelevance of the disorder potential, it is quite instructive to work out the leading perturbative corrections to the energy eigenstates as was done in \textcite{PixleyDasSarma2016c}. The leading correction to the energy is given by
\begin{equation}
  E^{(1)}=\frac{1}{L^3}\sum_{\vex{r}}V(\vex{r})\sim \frac{W}{L^{3/2}}(\mathrm{random} \,\,\mathrm{sign})
  \label{eqn:firstorderPT}
\end{equation}
which averages to zero in the thermodynamic limit.
But this will broaden any eigenstate, in agreement with numerical calculations~\cite{PixleyDasSarma2016c}.
The second order correction to the energy produces a non-random correction that goes like $E^{(2)}\sim -W^2/L$, which, when added to the original dispersion by identifying the smallest momentum excitation in a Weyl semimetal with $k\sim 1/L$, reduces the Fermi velocity such that
\begin{equation}
  E_{\pm}(\vex{k})\approx \pm(v-c W^2)|\vex{k}|
\end{equation}
where $c$ is a model-dependent constant.
The second order correction to the energy also produces a random contribution that goes like $E^{(2)}\sim W^2/L^{2}$, which is also in good agreement with numerics after the leading order contribution is removed.
The eigenstates are also perturbatively dressed by disorder, which leads to the leading correction to the wavefunction $\psi=\psi^{(0)}+\psi^{(1)}+\dots$, where $(n)$ reference powers of the perturbation $W$.
As shown by \textcite{PixleyDasSarma2016c}, the leading unperturbed part is a plane wave $\psi_{\mathbf{k},\pm}^{(0)}(\mathbf{r}) = \frac{1}{\sqrt{L^3}}e^{i \mathbf{k} \cdot \mathbf{r}}\phi_{\mathbf{k}}^{\pm}$, where $\phi_{\mathbf{k}}^{\pm}$ is a Weyl spinor, $\bk=2\pi(l,m,n)/L$ (for periodic boundary conditions), and the perturbative correction $\psi^{(1)}$ has a random sign at low energies (where the DOS goes like $\sim E^2$) with magnitude $|\psi^{(1)}(\vex{r})|=|W|$ (up to normalization of $\psi$).
Importantly, the unperturbed plane wave form remains, but is weakly randomized by the potential.

\subsection{Scaling theory of density of states}
\label{scalingDoS}

Independent of detailed calculations, much can be deduced about the behavior of physical observables at a continuous phase transition, that is accompanied by a correlation length $\xi(W)$ and a corresponding correlation time $\tau(W)$ (and the associated vanishing energy scale $E_*\sim 1/\tau$), diverging at the critical point $W_c$,
\begin{equation}
  \xi\sim|W-W_c|^{-\nu}\;,
  \;\;\; \tau\sim \xi^z\sim|W-W_c|^{-z\nu}\;,
  \label{xitau}
\end{equation}
where $\nu$ and $z$ are the correlation-length and dynamical critical exponents, respectively.
Scaling theory, proposed by \textcite{Widom1965} and \textcite{Kadanoff1966} -- that conjectures \footnote{The scaling theory was put on firm footing, derived by Wilson~\cite{Wilson1965,WilsonFisher1972,Fisher1974} and \textcite{Callan1970} and \textcite{Symanzik1970} from their detailed renormalization group calculations, as have been done for the disorder-driven transition here in \textcite{KobayashiHerbut2014, SyzranovRadzihovsky2015,SyzranovRadzihovsky2018}.
} that singular behavior of all physical observables can be expressed in terms of the correlation length $\xi$, with unknown universal critical exponents and scaling functions -- predicts singular properties across the disorder-driven quantum phase transition.
In fact, according to scaling theory, Eqs.~\eqref{xitau} combine into a single correlation length expression,
\begin{equation}
  \xi(W,E)=|W-W_c|^{-\nu}
  \hat\xi_\pm\big[|W-W_c|^{z\nu}/E\big],
  \label{CorrrLength}
\end{equation}
where $\hat\xi_\pm[x]$ are dimensionless scaling functions (above and below $W_c$) that, sufficiently close to the critical point, $W\rightarrow W_c$, give
\begin{equation}
  \xi\propto |E|^{-1/z},\;\;\; \text{for}\; E\gg E_*(W)\;.
  \label{XiE}
\end{equation}

Scaling theory can then be applied to the single-particle density of states,
\begin{equation}
  \rho(E) = \frac{1}{L^d}\sum_n\overline{\delta(E-E_n)}\;,
  \label{densityStates}
\end{equation}
as a central object of interest, where the average is over disorder potential, $V(\vex{r})$ in \eqref{H} as defined by \eqref{varianceU}.
With dimensions of $[\rho(E)]\sim \xi^{-d}/E$, following above scaling paradigm~\cite{Sachdev1999}, one expects the density of states to be given by a scaling form,
\begin{equation}
  \rho(E,W)
  =|E|^{\frac{d}{z}-1}\hat\rho_\pm\big[|W-W_c|^{z\nu}/E\big]\;,
  \label{rhoScalingGeneral}
\end{equation}
where $\hat\rho_\pm[x]$ is a universal, dimensionless scaling function (for $W$ above and below $W_c$, respectively), that is our focus here.

For Dirac materials in $d > 2$, sufficiently close to the nontrivial disorder critical point $W_c$, i.e., inside the critical region, $|W-W_c|\ll |E|^{\frac{1}{z\nu}}$, we find,
\begin{equation}
  \rho(E)\propto |E|^{\frac{d}{z}-1}
  \;,\;\;\; \text{for}\; |W-W_c|\ll |E|^{\frac{1}{z\nu}}\;,
  \label{RhoScalCrit}
\end{equation}
obtained from the critical limit of the scaling function, $\hat\rho_\pm[x\rightarrow0]\rightarrow const.$

Outside the critical region, $|W-W_c|\gg |E|^{\frac{1}{z\nu}}$, the behavior depends on whether $W >W_c$ or $W <W_c$, captured by scaling functions $\hat\rho_\pm[x\gg 1]$, respectively.
For disorder above a critical value, $W > W_c$, states at sufficiently low energies are expected to be smeared, leading to a nonzero density of states, as illustrated in Fig.~\ref{dosFig},
\begin{equation}
  \rho\propto(W-W_c)^{(d-z)\nu}
  \;,\;\;\; \text{for}\; W-W_c\gg |E|^{\frac{1}{z\nu}}\;,
  W > W_c\;,
  \label{RhoScalStr}
\end{equation}
obtained by requiring $\hat\rho_+[x\gg 1]\sim x^{d/z-1}$, so that $\rho(E,W)$ is energy-independent for low energies, above a critical strength of disorder.

For subcritical disorder, $W<W_c$, as we argued above weak random potential is perturbatively irrelevant (but see Sec.~\ref{sec:rare-regions-avoided-criticality} for effects of strong disorder), at long scales corresponding to the semi-metallic phase controlled by a Gaussian fixed point, with Dirac spectrum.

The energy dependence of the density of states must therefore retain the disorder-free form $\propto |E|^{d-1}$.
This requires the scaling function in this regime to behave as $\hat\rho_-[x\gg 1] \sim |x|^{d(1-z)/z}$, which, upon substitution into Eq.~\eqref{rhoScalingGeneral}, gives
\begin{equation}
  \begin{aligned}
    \rho(E,W)&\propto (W_c-W)^{-d\nu (z-1)}
    |E|^{d-1}
    \;, \\
    &\;\;\;\; \text{for}\; W_c-W\gg |E|^{\frac{1}{z\nu}}\;,
    W < W_c\;.
  \end{aligned}
  \label{RhoScalWeak}
\end{equation}
Thus, in this regime the disorder-free density of states is singularly enhanced by a universal prefactor that diverges on approaching the transition from below, $W \rightarrow W_c^-$.

Figure~\ref{dosFig} summarizes the three regimes given by Eqs.~\eqref{rhoScalingGeneral}-\eqref{RhoScalWeak}.

\begin{figure}[h]
  \centering
  \includegraphics[width=0.45\textwidth]{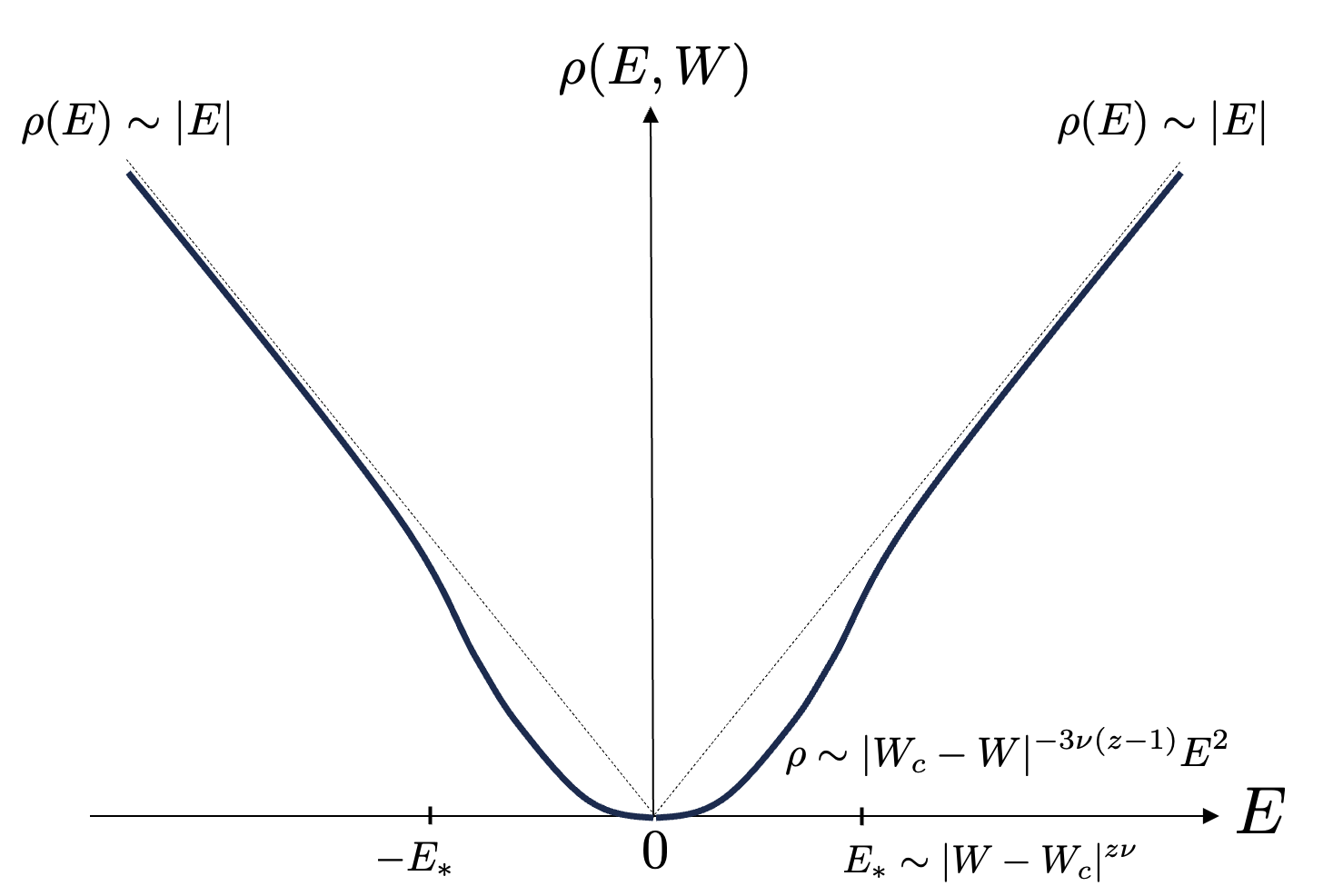}\\[-2pt]
  {\small (a)}\\[6pt]
  \includegraphics[width=0.62\linewidth,angle=-90]{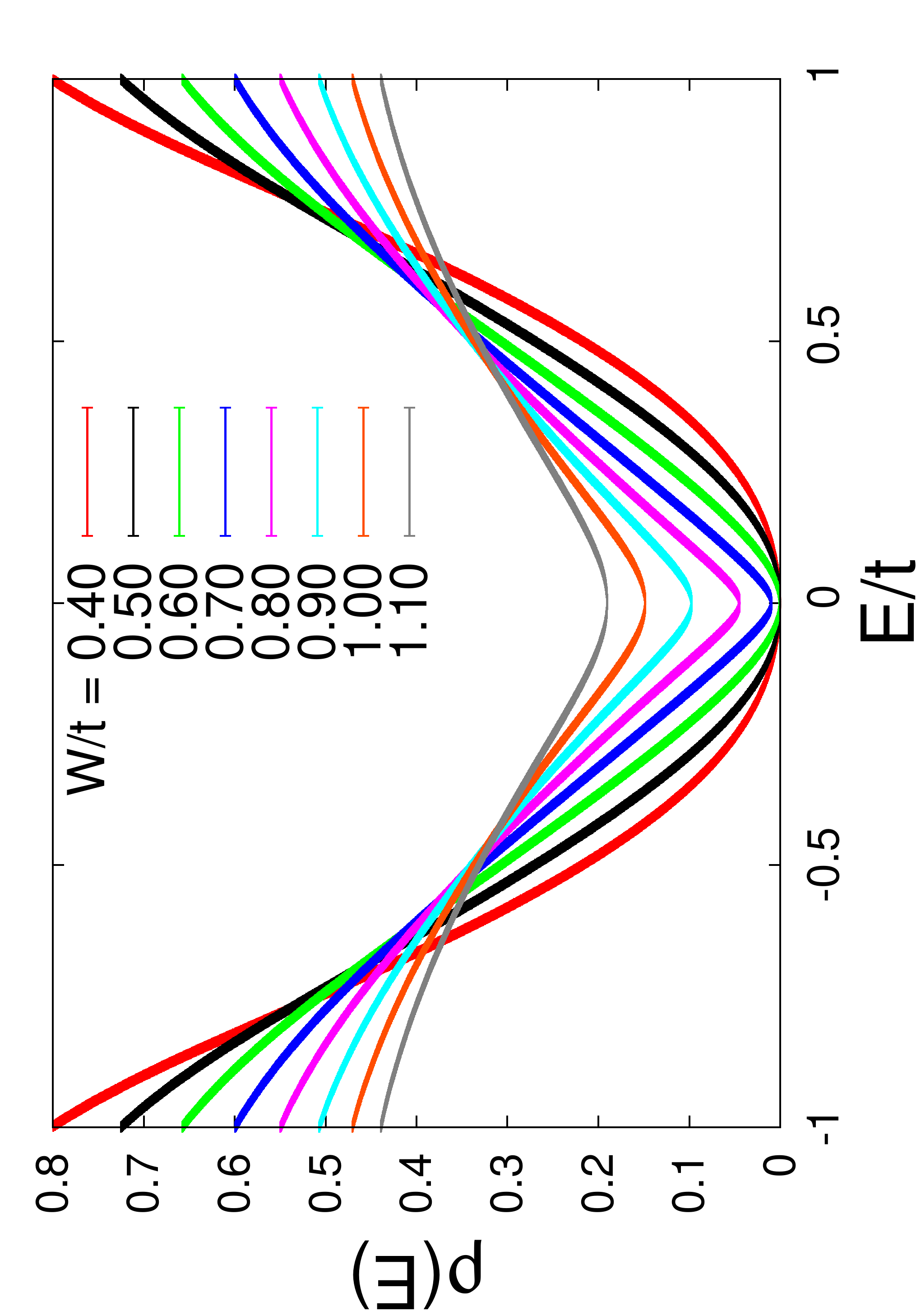}\\[2pt]
  {\small (b)}
  \caption{(a) Average 3D density of states $\rho(E,W)$ of a Dirac/Weyl semi-metal, illustrating a crossover from the bare $E^2$ (with an amplitude that diverges at the critical point) to disorder-renormalized critical $|E|$ dependence separated by crossover scale $E_*\sim |W - W_c|^{z\nu}$, that vanishes at the critical disorder $W_c$.
  In 3D, a one-loop, first-order in $\epsilon = d-2$ calculation gives the dynamical exponent $z\approx 3/2$ and correlation length exponent $\nu\approx 1$.
  (b) Numerical $\rho(E)$ for a lattice model at several disorder strengths $W/t$, passing through the transition at $W\approx 0.75t$, where $\rho(E)\sim |E|$; for larger $W$, $\rho(0)$ is nonzero.
  From \onlinecite{PixleyDasSarma2016c}.}
  \label{dosFig}
\end{figure}

\subsection{Mean-field theory: Self-consistent Born approximation
(SCBA)}
\label{sec:SCBA}

We now turn to a more technical analysis of the semi-metallic transition, first applied to Dirac materials in the classic works by \textcite{Fradkin1986c,Fradkin1986a}.

Above physical arguments are supported by a detailed perturbative computation (via Fermi-Golden Rule and by standard diagrammatic analysis) of the elastic scattering rate $\Gamma^0_E = -2{\text{Im}}\:\Sigma^R(E)$ as a function of the electron energy $E$.
In leading-order perturbation theory (Born approximation) one readily finds $\Gamma^0_E\propto E^{d-1}$.
The dimensionless strength of disorder is then given by $\gamma_E = \Gamma^0_E/E \equiv [k\ell(k)]^{-1} \propto E^{d-2}$, consistent with the above Imry-Ma result $\hat g_{k=E/v}$, and confirms our scaling arguments that in high dimensions $d > 2$, effects of weak disorder become weaker for states approaching the Dirac point, $E\rightarrow 0$.
And, by contrast, below the lower-critical dimension, for $d<2$ disorder dominates and thus cannot be treated perturbatively.

To go beyond above perturbative analysis, \textcite{Fradkin1986c,Fradkin1986a} used a self-consistent Born approximation (SCBA) to predict the disorder-driven transition in Dirac materials.
The approximation~\cite{SyzranovRadzihovsky2018,AleinerEfetov2006,OstrovskyMirlin2006,SyzranovGurarie2015,OminatoKoshino2014} amounts to a self-consistent evaluation of the scattering rate $\Gamma_E \equiv -2\text{Im}\Sigma_E$ using the renormalized Green's function,\footnote{The \emph{real} part of self-energy $\text{Re}[\Sigma_0]$ at $E=0$ vanishes by statistical particle-hole symmetry of disorder distribution.}
$G^R=(E-\varepsilon_{\vex{k}} - \Sigma_E)^{-1}$.
The latter is self-consistently defined by the very same unknown self-energy $\Sigma_E$, that depends on the disorder variance $\Delta \equiv W^2 a^d$ (not to be confused with the gap)
\begin{equation}
  \Sigma_E=\Delta\int\frac{d^dk}{(2\pi)^d}\frac{E-\Sigma_E}
  {(E-\Sigma_E)^2 - v^2 k^2},
  \label{SCBAeq}
\end{equation}

\begin{figure}[t!]
  \includegraphics[width=1.00\linewidth]{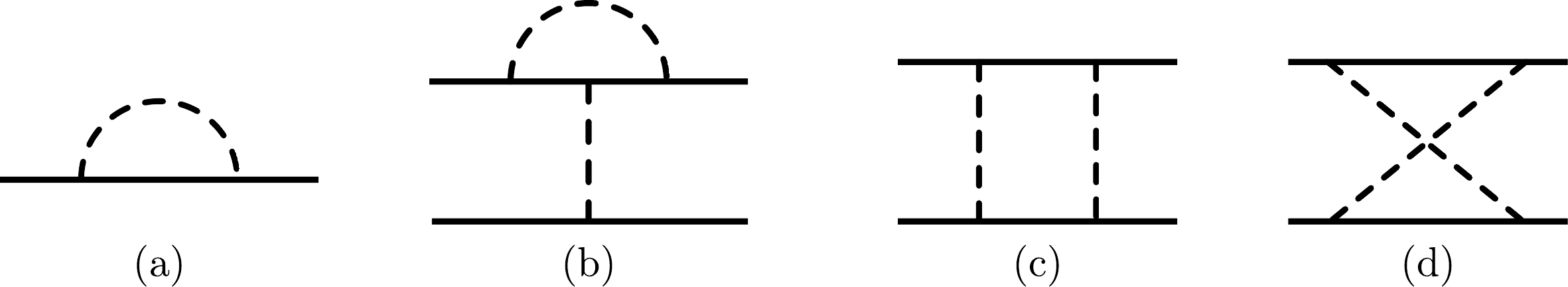}
  \caption{ Feynman diagrams for (a) the self-consistent self-energy $\Sigma_E$, giving Eq.~\eqref{SCBAeq} and (b)-(d) second-order in disorder strength $\Delta$ (not to be confused with the gap), controlling its RG flow in Eq.~\eqref{RGeq}, with diagrams in (c) and (d) canceling each other.}
  \label{fig:SCBA-selfenergy}
\end{figure}

Although SCBA Eq.~\eqref{SCBAeq} is a priori uncontrolled, it can be shown to correspond to the saddle-point solution of a non-linear sigma-model~\cite{Fradkin1986a,Efetov1999} in the presence of $N$ Dirac or Weyl points, and is exact in the $N\rightarrow\infty$ limit (though missing the renormalization of the disorder strength $\Delta$), with $N$-valleys (electron flavors) generalized model, with $1/N$ corrections to SCBA systematically computable.

With the structure of a typical gap equation, the nature of solution for $\Gamma_E$ to Eq.~\eqref{SCBAeq} as a function of disorder strength $\Delta$ depends strongly on the dimensionality $d$.
Focusing on zero energy solution $\Gamma_0\equiv \Gamma_{E=0}$,
\begin{equation}
  1 =\Delta\int\frac{d^dk}{(2\pi)^d}\frac{1}
  {v^2 k^2 + \Gamma_0^2/4},
  \label{SCBAeqE0}
\end{equation}
for $d < 2$ the momentum integral is IR divergent (for $\Gamma_0=0$), and gives a nonzero $\Gamma_0$ for arbitrarily weak disorder strength $\Delta$,
\begin{equation}
  \Gamma_0
  = c\ W\left(\frac{W}{\varepsilon_0}\right)^{d/(2
  -d)},\;\;\text{for}\; d< 2,
  \label{Gamma0d<2}
\end{equation}
where $c$ is a dimensionless constant.
For $d=2$, one finds~\cite{FisherFradkin1985,Fradkin1986a}
\begin{equation}
  \Gamma_0
  = \varepsilon_0e^{-\varepsilon_0^2/W^2},\;\;\text{for}\; d= 2.
  \label{Gamma0d=2}
\end{equation}
As anticipated by RG and scaling theory above, this corresponds to a diffusive metal for all non-zero strength of disorder and the absence of the disorder-driven phase transition for $d \le 2$ (even without strong-disorder effects).
This exponentially small density of states at the Dirac point was obtained already by Fisher and Fradkin for a square lattice with half a flux quantum per plaquette, where they also showed that all states localize~\cite{FisherFradkin1985}.

In contrast, for $d > 2$ the integral is controlled by a UV cutoff $a^{-1}$ and thus there is a critical value of disorder strength set by the bandwidth $\varepsilon_0 = v/a$,
\begin{equation}
  \Delta_c
  =\left[\int_{|\vex{k}|<a^{-1}}\frac{d^d\vex{k}}{(2\pi)^d}\frac{1}
  {v^2k^2}\right]^{-1}  \sim\varepsilon_0^2a^d,
  \label{gammaCritical}
\end{equation}
below which $\Gamma_0(\Delta < \Delta_c) = 0$,\footnote{Here we neglect the strong disorder effects, deferred to Sec.~\ref{sec:rare-regions-avoided-criticality}.} with the system remaining a semi-metal with a vanishing density of states.
We note that $\Delta_c$ vanishes as $d\rightarrow 2^+$, recovering Dirac electrons' lower-critical dimension we deduced from the scaling analysis above.

For $\Delta > \Delta_c$, there is a nonzero $\Gamma_0\neq 0$ solution, with
\begin{equation}
  \Gamma_{0}\sim (\Delta - \Delta_c)^{1/(d-2)}.
  \label{Gamma0}
\end{equation}
Thus, the SCBA predicts a disorder-driven semi-metal ($\Gamma_0 = 0$) to $\Gamma_0 > 0$ diffusive metal phase transition at the critical disorder strength $\Delta_c$.

The SCBA and the (equivalent in the leading order) large-$N$ approach have also been used to analyze disorder-driven criticality for 3D Dirac fermions in \textcite{ShindouMurakami2009} and \textcite{RyuNomura2012} and to compute the conductivity near and above this disorder-driven transition in a Weyl semimetal~\cite{OminatoKoshino2014}; see also \textcite{SyzranovRadzihovsky2018}.
More detailed accounts of the SCBA than we have provided here can be found in \textcite{SinnerZiegler2017,KlierGornyi2019,IsmagambetovOstrovsky2023}.

\subsection{Perturbative renormalization-group analysis}
\label{RGsec}

\subsubsection{$\epsilon$-expansion in $d = 2 + \epsilon$ dimensions}~\label{subsec:lowerciticalSMtometal}

The disorder-driven density-of-states phase transition, predicted above based on the scaling theory and SCBA analysis, can also be studied systematically using a renormalization group (RG) approach~\cite{Callan1970,Symanzik1970,Wilson1965,WilsonFisher1972,Fisher1974,Sachdev1999}, controlled by a small parameter $\epsilon=d-2$~\cite{SyzranovGurarie2015,SyzranovRadzihovsky2016b}.\footnote{Here we use the convention of an expansion about a lower-critical dimension, as in a $\sigma$-model RG.
We alert the reader that this differs by a sign from the convention used in \textcite{SyzranovGurarie2015,SyzranovRadzihovsky2016b}, where instead $\epsilon' \equiv 2-d =-\epsilon$ was used.}

Physical observables (e.g., dc conductivity and the density of states) can be written in terms of a disorder-averaged product of the advanced $G^A(E)$ and retarded $G^R(E)$ single-particle Green's functions at energy $E$ and momentum $\vex{k}$, which in turn can be expressed in terms of functional-integral averages \footnote{For \emph{noninteracting} electrons, that is our focus here, we can work at a single energy $E$, appearing simply as a parameter, rather than having to work with the more general dynamical action.}
$\langle\ldots\rangle = \int [d\psi^\dagger d\psi]\ldots e^{-\cL}$~\cite{Efetov1999}.
The Lagrangian $\cL$ corresponds to a single particle at energy $E$ and Dirac dispersion $\varepsilon_{\vex{k}}=v\vex{k}\cdot\vex{\hat\sigma}$, with a Gaussian average over the short-range-correlated random potential \eqref{varianceU}.
In the supersymmetric~\cite{Efetov1999} and replica~\cite{BelitzKirkpatrick1994} representations (with field operator $\psi$ a super-vector or replica-vector, respectively) it is given by \footnote{To streamline the presentation, we do not explicitly display the replica or supersymmetric structure of $\psi$ here but will do so as needed in the following sections.
For the explicit details, we refer the reader to the original references. }
\begin{equation}
  \cL=-i\int_{\vex{k}} \psi_k^\dagger\left(\lambda E-\varepsilon_{\vex{k}}+i0\cdot\Lambda\right)\psi_k
  +\frac{1}{2}W^2 a^d\int_{\vex{r}}(\psi^\dagger\psi)^2,
  \label{Action}
\end{equation}
where $\Lambda = (\tau_z)_{RA}$ in the retarded-advanced space, and $\lambda$ encodes wavefunction renormalization, whose flow determines the dynamical $z$ exponent, defined by $E\sim k^z$.
The theory can also be equivalently formulated in terms of a Keldysh action~\cite{Kamenev2011}, or more simply as perturbative corrections to the variance $W^2 a^d$ of the random potential $V(\vex{r})$.
With $\cL$ in Eq.~\eqref{Action} exhibiting a $|\psi|^4$ form, its criticality for $E\rightarrow 0$ can be analyzed by the standard coarse-graining momentum-shell or field-theoretic RG, controlled by a single quartic nonlinearity $W^2 a^d$.

For Dirac systems, such RG treatments date back more than three decades to studies of 2D Dirac fermions in the Ising model~\cite{DotsenkoDotsenko1983}.
This approach was subsequently applied to 2D Dirac quasiparticles in integer-quantum-Hall systems~\cite{LudwigGrinstein1994} and $d$-wave superconductors~\cite{BocquetZirnbauer2000,AltlandZirnbauer2002} [see also \onlinecite{GuruswamyLudwig2000,PixleyDasSarma2015,PixleyDasSarma2016b,LouvetFedorenko2017}].
More recently, a comprehensive RG analysis of graphene electrons with various disorder symmetries (fully enumerated in Table~\ref{Tab:All_disorder}) was presented in \textcite{AleinerEfetov2006} and discussed further in \textcite{OstrovskyMirlin2006}.
Although random elastic scattering produces renormalization effects for 2D Dirac quasiparticles, these systems lie at the lower-critical dimension $d_{lc}=2$ ($\epsilon=0$), where arbitrarily weak disorder is always logarithmically relevant, and therefore do not exhibit the disorder-driven transition.

As we discussed above, for $d > 2$, Dirac/Weyl electrons are expected to exhibit the aforementioned disorder-driven density-of-states transition.

It was first analyzed within the RG framework for 3D fermions in \textcite{GoswamiChakravarty2011}, where electron-electron interactions were also included.
More recently, this approach has been applied to Weyl semimetals to investigate the critical behavior of a broad range of observables, including conductivity, the density of states, and multifractality~\cite{SyzranovGurarie2015,SyzranovRadzihovsky2016b,PixleyDasSarma2016b,BeraRoy2016,LouvetFedorenko2017}.

As usual, RG consists of coarse-graining $\cL$ in \eqref{Action} by integrating out the high-momentum degrees of freedom in the infinitesimal shell $\Lambda e^{-\ell}< k < \Lambda$ (set by the bandwidth $\varepsilon_0$ or the inverse of the disorder correlation length), to second order in $W^2 a^d$ given by Feynman diagrams in Fig.~\ref{fig:SCBA-selfenergy}(b)-(d), and rescaling length $x = x' e^{\ell}$ so as to return the UV cutoff back to $\Lambda$.
The result can be encoded in the RG flow of the couplings in $\cL$.
For Dirac dispersion $v k$, to zeroth order (rescaling) this gives $\varepsilon_0(\ell) = \varepsilon_0 e^{(d-1)\ell}$ ($\varepsilon_0 = v/a$) and $W^2(\ell) = W^2\, e^{d\ell}$.
The associated dimensionless coupling $\hat g(\ell) = (2 W^2 C_d/\varepsilon_0^2) e^{(2 - d)\ell}$ (also defined in \eqref{ghat}, with $C_d =1/(2^{d-1}\pi^{d/2}\Gamma(d/2))$ and proportional to the inverse Ioffe-Regel parameter~\cite{SyzranovRadzihovsky2015,SyzranovRadzihovsky2018} $(k\ell(k))^{-1}$, which plays an important role in the theory of transport and localization in disordered systems~\cite{Abrikosov1988,AbrikosovDzyaloshinski1975,Efetov1999}), to one-loop order satisfies the RG flow given by Eq.~\eqref{RGeq}, where the nonuniversal constant $c$ depends on the structure of the system's dispersion.
For Dirac/Weyl the flow of $g(\ell)$ is accompanied by flow of $\lambda(\ell)$ (defined in \eqref{Action}), encoding renormalization of $E$ term and determining the dynamical exponent $z$.
To one-loop order the RG flows are given by~\cite{GoswamiChakravarty2011},
\begin{align}
  \partial_l\lambda &=\hat g\lambda/2,
  \label{lambdaflow1}
  \\
  \partial_l\hat g &=(2 - d)\hat g+\hat g^2.
  \label{gammaflow1}
\end{align}

Thus, RG encoded in these flows, specifically \eqref{gammaflow1}, shows that (as we found earlier based on general Imry-Ma arguments) for $d \le d_{lc} \equiv 2$ weak disorder always grows at long scales and low energies.
In contrast, above the marginal dimension, $d > d_{lc} = 2$, i.e., for small positive values of $\epsilon=d-2$, the disorder strength flows to larger or smaller values, depending on whether or not it exceeds the critical value $\hat g_c=\epsilon$, respectively.
Hence consistent with the scaling arguments of Sec.~\ref{scalingImryMa} this signals the aforementioned disorder-driven quantum phase transition of disordered Dirac and Weyl electrons between a semi-metal -- characterized by a vanishing density of states, and a diffusive metal with a finite density of states~\cite{SyzranovRadzihovsky2018}.

One-loop renormalization-group analysis for Weyl and Dirac fermions, expanding to first-order in $\epsilon$ around $d=2$, toward 3D ($\epsilon=1$) yields the correlation-length exponent $\nu=1$ and the dynamical exponent $z=3/2$~\cite{GoswamiChakravarty2011,SyzranovGurarie2015,SyzranovRadzihovsky2015,RoyDasSarma2016b}.
Numerical simulations of \textcite{KobayashiHerbut2014} and \textcite{LiuShindou2016} predict values of $\nu$ within $15\%$ and $z$ -- within several percent of these one-loop RG results.
A value of $z = 1.49\pm 0.02$ very close to the one-loop result $z=3/2$ has been obtained numerically in \textcite{SbierskiBrouwer2015a}.
However, the same simulations found a value of $\nu = 1.47\pm 0.03$ quite different from the $\nu=1$ one-loop prediction.

\subsubsection{$\epsilon$-expansion beyond one-loop}~\label{sec:beyondoneloop}

To address these discrepancies in $z$ and $\nu$, the RG analysis has been extended to higher-loop orders.
Specifically, using the minimal subtraction scheme, the $\beta$ function in Eqs.~\eqref{lambdaflow1} and~\eqref{gammaflow1} has been extended to the two-loop~\cite{SyzranovRadzihovsky2016b, SyzranovRadzihovsky2016a} and three-loop~\cite{RoyDasSarma2016a, LouvetFedorenko2016} orders, respectively, consistent with those obtained for graphene~\cite{SchuesslerMirlin2009}, for 2D non-Abelian Thirring model~\cite{LudwigWiese2003}, and for Gross-Neveu model~\cite{Wetzel1985, LuperiniRossi1991, TracasVlachos1990, TracasVlachos1991, Gracey1991, Kivel1994}.
These analyses give the correlation length exponent to the third order in $\epsilon$
\begin{equation}
  \nu^{-1} =
  \left[\epsilon+\frac{\epsilon^2}{2}+ \frac{3}{8} \epsilon^3 +\ldots
  \right],
  \label{Nu}
\end{equation}
and dynamic scaling exponent to the second order in $\epsilon$
\begin{equation}
  z =1+\frac{\epsilon}{2}-\frac{\epsilon^2}{8}+\ldots\;,
  \label{Z}
\end{equation}
that in the case of interest of 3D Weyl and Dirac semimetals ($\epsilon=1$) predicts
\begin{equation}
  \nu\approx 0.53, \quad z\approx 1.375.
  \label{eqn:2loop}
\end{equation}
The $\nu$ exponent still shows significant discrepancy with those found in numerics, but perhaps can be accounted for by higher order calculations with Pad\'e resummation, discussed in Sec.~\ref{subsec:paderesummation}.

To carry out the $\epsilon$-expansion beyond the one-loop level, it is convenient to utilize a field-theoretic approach in which the ultraviolet logarithmic divergences of various Feynman diagrams manifest through $1/\epsilon$ poles, instead of keeping an ultraviolet momentum cutoff ($\Lambda$).
Accordingly, we define the imaginary time ($\tau$) $(d+1)$D action for noninteracting massless Weyl or Dirac fermions in $d$ spatial dimensions~\cite{RoyDasSarma2014} as
\begin{equation}
  S_0 = \int d^d\vex{r} d\tau \; \bar{\Psi}(\tau,\vex{r}) \left(\gamma_0 \partial_0 + v \; \gamma_j \partial_j \right) \Psi(\tau,\vex{r}),
\end{equation}
where $v$ is the Fermi velocity of linearly dispersing quasiparticle, a summation over repeated spatial index $j=1, \cdots, d$ is implied, and $\Psi(\tau, \vex{r})$ and $\bar{\Psi} (\tau,\vex{r})=\Psi^\dagger(\tau,\vex{r}) \gamma_0$ are two independent Grassmann fields.
The $\gamma$ matrices satisfy the anticommuting Clifford algebra $\left\{ \gamma_\mu, \gamma_\nu \right\}=2 \delta_{\mu \nu}$ for $\mu,\nu=0,1, \cdots, d$.
The fermionic Green's function is $G (k_0, \vex{k})=\left(i \gamma_0 k_0 + i v \gamma_j k_j \right)^{-1}$.

As in the earlier subsection, disorder is incorporated into the action by adding,
\begin{equation}
  S_D=\int d^d \vex{r} d\tau V(\vex{r})\left[ \bar{\Psi} (\tau,\vex{r}) \gamma_0 \Psi(\tau,\vex{r}) \right],
\end{equation}
capturing the effect of random onsite potential disorder.
Performing the disorder averaging assuming a Gaussian white noise distribution with $\overline{V(\vex{x}) V(\vex{x}')}= \Delta \; \delta^{(d)} (\vex{x}-\vex{x}')$, where $\Delta \equiv W^2 a^d$ is the disorder variance of Eq.~\eqref{varianceU} (throughout this subsection $\Delta$ denotes this quartic coupling and not a gap), we arrive at the following replicated Euclidean action
\begin{equation}\label{replicaS}
  \begin{aligned}
    \bar{S} &= \int d^d\vex{r} d\tau \; \bar{\Psi}_\alpha(\tau,\vex{r}) \left(\gamma_0 \partial_0 + v \gamma_j \partial_j \right) \Psi_\alpha(\tau,\vex{r}) \\
    &- \frac{\Delta}{2} \int d^d\vex{r} d\tau d\tau' \left[ \bar{\Psi}_\alpha \gamma_0 \Psi_\alpha\right]_{(\tau,\vex{r})} \;
    \left[ \bar{\Psi}_\beta \gamma_0 \Psi_\beta\right]_{(\tau',\vex{r})},
  \end{aligned}
\end{equation}
where $\alpha$ and $\beta$ are replica indices with implicit summation over repeated indices.
The scale invariance of $\bar{S}$ dictates the dimensionality of fermionic fields $[\bar{\Psi}]=[\Psi]=d/2$, Fermi velocity $[v]=z-1$, and disorder coupling $[\Delta]=2 z-d$.
Therefore, in 3D Dirac and Weyl semimetals ($d=3$ and $z=1$ at the Gaussian fixed point), weak disorder is an \emph{irrelevant} perturbation due to the negative scaling dimension of the disorder coupling constant $[\Delta]=-1$, reflecting the existence of a semimetal-to-diffusive metal phase transition, controlled by $\epsilon = d-2$ expansion about the lower-critical dimension of $d=2$, found and discussed in the preceding sections.
To establish notation of this field-theoretic approach, we compare the above one-loop momentum-shell results in this complementary imaginary-time approach, with the pertinent Feynman diagrams shown in Fig.~\ref{fig:SCBA-selfenergy}.
The fermionic field renormalization is given by $Z_\Psi=1 + 2\Delta/\epsilon$, which can be traded in favor of the renormalization factor for the Fermi velocity $Z_v=1-2\Delta/\epsilon$, leading to its renormalization condition $Z_v v =v_0$, where $v_0$ ($v$) is the bare (renormalized or running) Fermi velocity in terms of the dimensionless disorder coupling $2 \Delta p^{\epsilon}/(4 \pi)^d \to \Delta$, where $p$ is the running scale (frequency or momentum).
The leading-order RG flow equation of $v$, which corresponds to the inverse flow of $\lambda$ in Eq.~\eqref{lambdaflow1} defined in the renormalized action from Eq.~\eqref{Action}, is given by
\begin{equation}\label{eq:FlowFermiLeadingOrder}
  \beta_v= v \left( z-1 - \Delta \right).
\end{equation}
At the one-loop level only the vertex diagram contributes to the RG flow equation for disorder coupling, and as found in previous subsection, Eq.~\eqref{gammaflow1}, leading to
\begin{equation}\label{eq:RGFlowDisorderCouplingLeadingOrder}
  \beta_\Delta = -\epsilon \Delta + 2 \Delta^2,
\end{equation}
as the contributions from the last two diagrams in Fig.~\ref{fig:SCBA-selfenergy} cancel each other due to a symmetry property of the Green's function $G(-k_0,-\vex{k})=- G(k_0,\vex{k})$.
Eq.~\eqref{eq:RGFlowDisorderCouplingLeadingOrder} features two fixed-point solutions of $\beta_\Delta=0$.
Consistent with earlier analysis, the semimetallic phase is captured by the perturbatively stable fixed point $\Delta=\Delta_\star=0$, while the unstable QCP $\Delta=\Delta_\star=\epsilon/2$ describes the semimetal-to-metal QPT.
To the leading-order in the $\epsilon$ expansion, DSE $z$ at this QCP, obtained from Eq.~\eqref{eq:FlowFermiLeadingOrder}, is
\begin{equation}\label{eq:DSEdef}
  z=1 + \Delta_\star = 1 + \epsilon/2 \to d/2 \:\: \text{for} \:\: \epsilon=d-2
\end{equation}
and the CLE $\nu$, obtained from Eq.~\eqref{eq:RGFlowDisorderCouplingLeadingOrder}, is given by
\begin{equation}\label{eq:CLEdef}
  \nu^{-1}= \frac{d \beta_\Delta}{d\Delta} \Big|_{\Delta=\Delta_\ast} =\epsilon,
\end{equation}
which agree with the results, obtained in the previous subsection through momentum-shell RG with a UV momentum cutoff, $\Lambda$.
Although here we focus on potential disorder, incorporating other disorder types leads, at one-loop order, to a line of critical fixed points in the plane of potential $\Delta_V$ and axial potential $\Delta_A$ disorder, along which the critical exponents $z$ and $\nu$ remain unchanged~\cite{PixleyDasSarma2016b,RoyJuriccicc2018}.

\begin{figure}[t!]
  \centering
  {\small\bfseries I. Two loops ($\epsilon=d-2$)\par}\vspace{3pt}
  \includegraphics[width=0.96\linewidth]{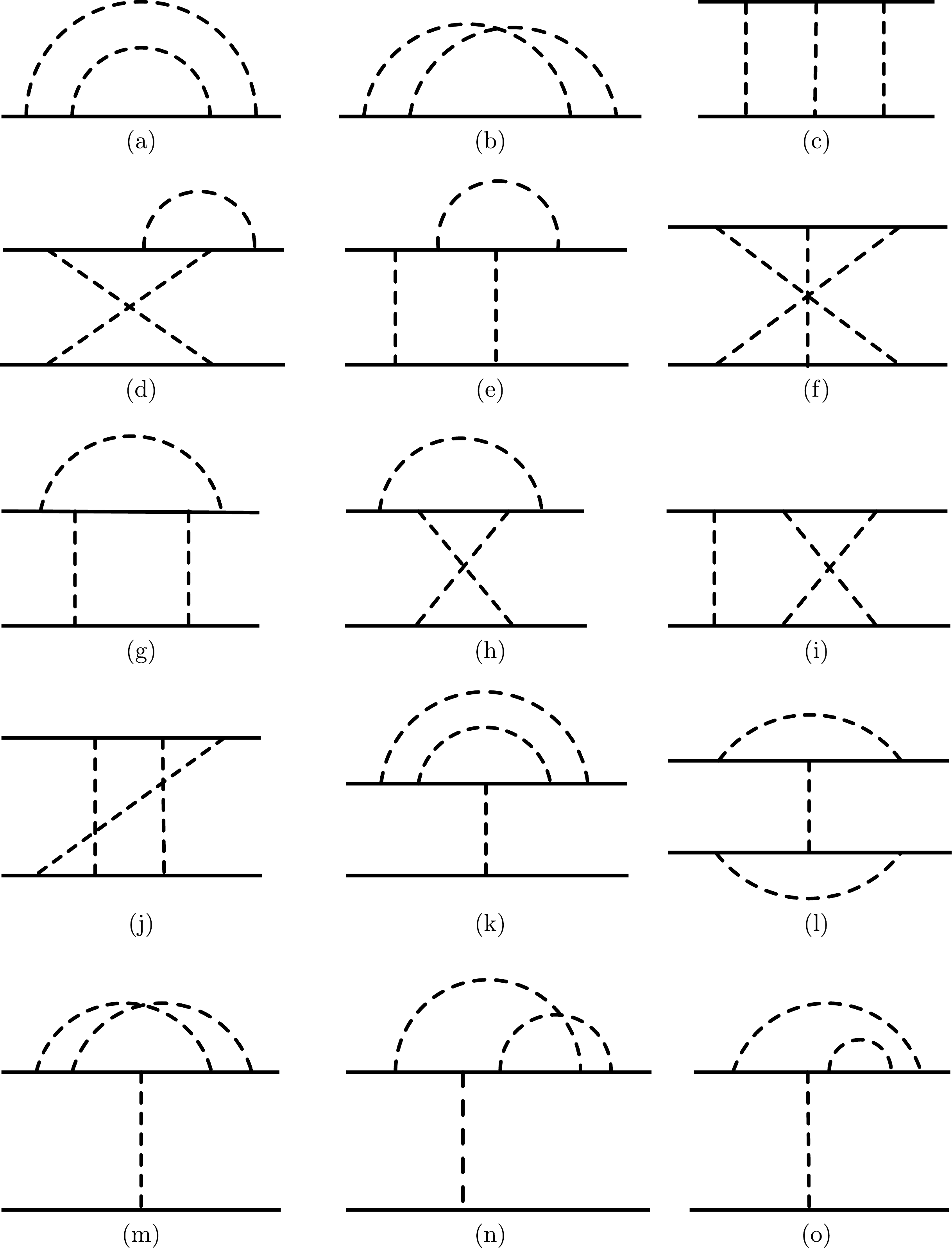}\par
  \vspace{5pt} {\small\bfseries II.
  Three loops ($\epsilon=d-2$)\par}\vspace{3pt}
  \includegraphics[width=0.96\linewidth]{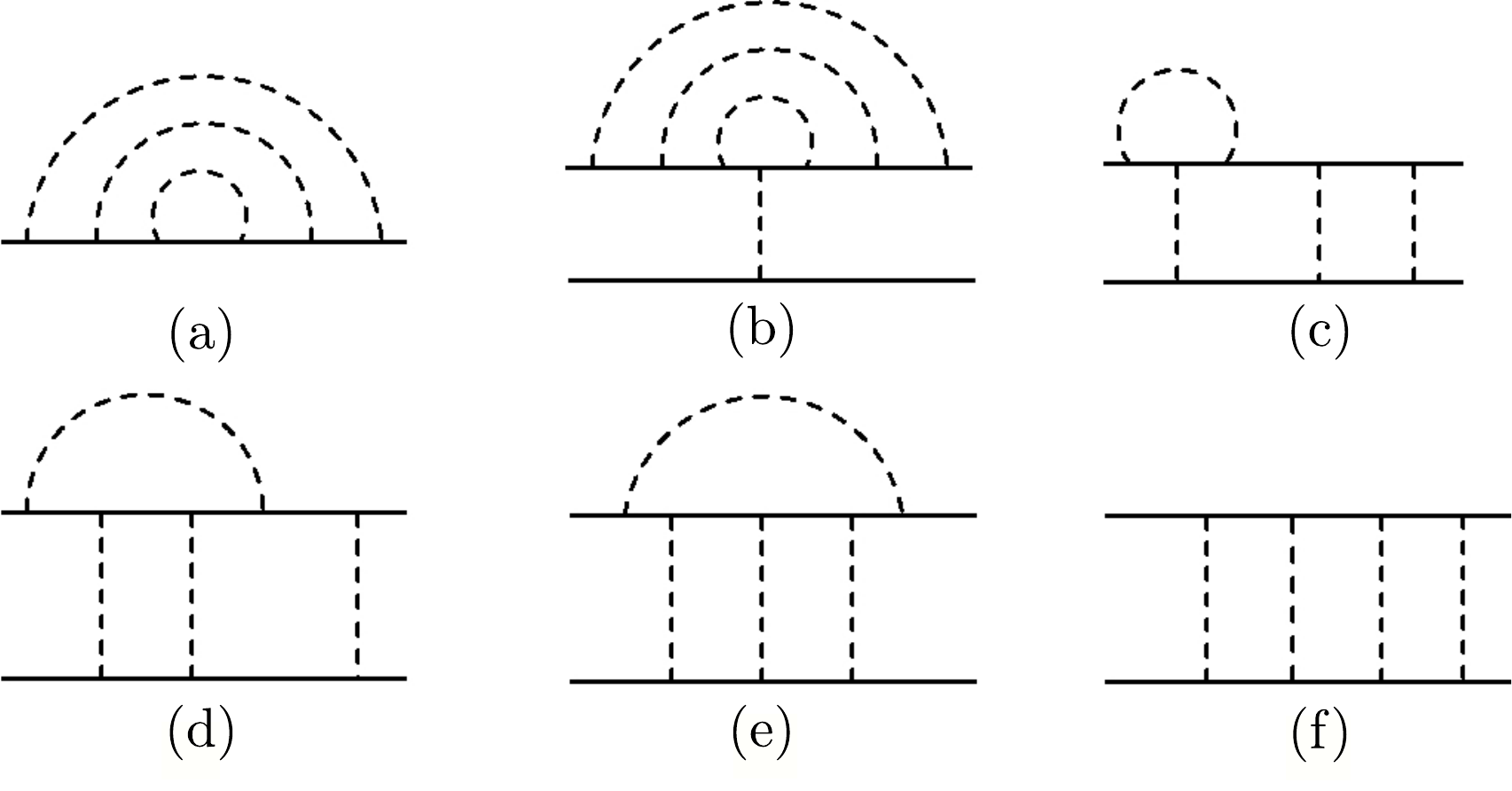}\par
  \vspace{5pt} {\small\bfseries III.
  One loop ($\epsilon_m=1-m$, $d=3$)\par}\vspace{3pt}
  \includegraphics[width=0.72\linewidth]{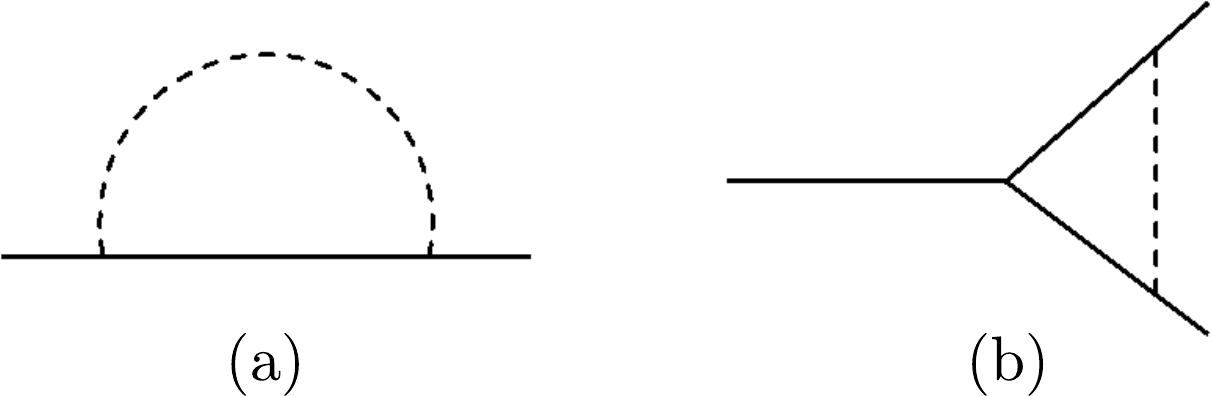}
  \caption{I. Two-loop Feynman diagrams renormalizing self-energy and disorder vertex in the vanishing replica limit.
  II.
  Three-loop Feynman diagrams, showing only representative ones from each class, not the multitude of each diagram.
  III.
  One-loop (a) self-energy and (b) vertex diagrams, yielding ultraviolet divergences in $\epsilon_m$ expansion [Sec.~\ref{sec:epsilon-m-fixed-d3}].
  Solid (dashed) lines represent fermion (disorder) fields.}
  \label{fig:two-loop-disorder}
\end{figure}

Having established the field-theoretic framework on the one-loop level, we next turn to review the higher-order corrections to the RG flow equations for $v$ and $\Delta$ and the corresponding critical exponents, $z$ and $\nu$.
The two-loop and three-loop Feynman diagrams are illustrated in Fig.~\ref{fig:two-loop-disorder} (groups I and II, respectively).
Presently, the RG flow equation for the Fermi velocity is available only to the two-loop order, given by~\cite{SyzranovRadzihovsky2016b, SyzranovRadzihovsky2016a}
\begin{equation}
  \beta_v = v \left( z-1 -\Delta - \frac{\Delta^2}{2}  \right).
\end{equation}
On the other hand, the RG flow equation for the disorder coupling $\Delta$ is known to the three-loop order~\cite{RoyDasSarma2016a, LouvetFedorenko2016}, given by
\begin{equation}\label{eq:RGflowthreeloop}
  \beta_{\Delta} = -\epsilon \Delta + 2 \Delta^2 + 2 \Delta^3 + \frac{7}{2} \Delta^4.
\end{equation}
The two-loop corrections shift the semimetal-to-metal QCP to
\begin{equation}
  \Delta_\star = \frac{1}{2} \left(\sqrt{1+2 \epsilon}-1 \right) = \frac{\epsilon}{2} -\frac{\epsilon^2}{4} + {\mathcal O}(\epsilon^3).
\end{equation}
At this fixed point, the key critical exponents are
\begin{equation}
  z=1+\Delta_\star + \frac{\Delta^2_\star}{2} = 1+ \frac{\epsilon}{2} - \frac{\epsilon^2}{8}
  \:\: \text{and} \:\:
  \nu^{-1}= \epsilon +\frac{\epsilon^2}{2},
\end{equation}
consistent with Eqs.~\eqref{Z} and~\eqref{Nu}, respectively, up to the order $\epsilon^2$.
In $d = 3$ ($\epsilon=1$) these give $z=1.375$ and $\nu=0.67$, which deviate substantially from the one-loop predictions and are still largely inconsistent with the numerical findings.
At the three-loop order [Eq.~\eqref{eq:RGflowthreeloop}] the RG flow equation for disorder coupling exhibits a QCP at
\begin{equation}
  \begin{aligned}
    \Delta_\star &= -\frac{4}{21} + \sqrt{\frac{272}{441}} \; \sinh \left[ \frac{1}{3} \sinh^{-1} \left( \frac{1323 \epsilon + 440}{136\sqrt{17}}\right) \right] \\
    &= \frac{\epsilon}{2}-\frac{\epsilon^2}{4} + \frac{\epsilon^3}{32} + {\mathcal O} (\epsilon^4).
  \end{aligned}
\end{equation}
The corresponding correlation length exponent defined in Eq.~\eqref{eq:CLEdef} is then given by Eq.~\eqref{Nu}, which in 3D ($\epsilon=1$) gives $\nu=0.53$.
Still, both $z$ and $\nu$ exhibit significant discrepancies with corresponding numerical findings.
Specifically, the deviation of $z$ from its one-loop value of $1+\epsilon/2$ stems from the fact that the contributions from a ladder and its complement crossing (obtained by reversing only one fermion propagator) diagrams do not necessarily cancel each other at the higher loop order.

It should, however, be noted that the RG calculation with only potential disorder violates the multiplicative renormalizability of the theory beyond two loop order due to the lack of explicit finite-dimensional representation of the $\gamma$ matrices in noninteger dimension $d$.
Then the Clifford algebra of $\{ \gamma_\mu, \gamma_\nu \}=2 \delta_{\mu \nu}$ leads to the generation of two new disorder vertices at the three loop order, encoded in the action $S^{(3)}_{\mathrm{gen}}=S^{(3,3)}_{\mathrm{gen}}+S^{(3,4)}_{\mathrm{gen}}$, where
\begin{equation}
  S^{(3,n)}_{\mathrm{gen}} = - \frac{\Delta_n}{2} \int d^d\vex{r} d\tau d\tau' \left[ V^{(n)}_\alpha \right]_{(\tau,\vex{r})} \;
  \left[ V^{(n)}_\beta \right]_{(\tau',\vex{r})}
\end{equation}
for $n=3$ and $4$, $V^{(n)}_\alpha=\bar{\Psi}_\alpha \gamma^{(n)}_{1 \cdots n} \Psi_\alpha$ and $\gamma^{(n)}_{1 \cdots n}$ is the antisymmetrized (AS) product of the $\gamma$ matrices~\cite{VasilievKivel1995, VasilevKivel1996a, VasilievKivel1996b, VasilievVyazovskii1997}
\begin{equation}
  \gamma^{(n)}_{i_1 \cdots i_n} = \mathrm{AS} \left[\gamma_1 \gamma_2 \cdots \gamma_n \right]
  \equiv \gamma_{[1} \gamma_2 \cdots \gamma_{n]}.
\end{equation}
For integer $d$, these products truncate since $\gamma_{1 \cdots n}=0$ for $n>d$.
The explicit forms of the coupled $\beta$ functions involving $\Delta$, $\Delta_3$, and $\Delta_4$ at the three-loop order are shown in \textcite{LouvetFedorenko2016}, and the associated QCP shifts to a new location where all three disorder couplings ${\mathcal O}(\epsilon^3)$.
Nonetheless, as two additional disorder couplings ($\Delta_3$ and $\Delta_4$) are generated to the three-loop order, they do not cause corrections to the critical exponents to $\epsilon^3$ order, computed with potential disorder $\Delta$ only~\cite{LouvetFedorenko2016, kleinertSchulte-Frohlinde2001}.
Therefore, armed with these three-loop results, next we utilize Pad\'e resummation to gain insights into the asymptotic behavior of $\nu$ and $z$, when higher-order corrections are included.

\subsubsection{Pad\'e resummation}~\label{subsec:paderesummation}

With the above two-loop computations, a Pad\'e resummation~\cite{BakerGravesMorris1996} can be employed to estimate the asymptotic values of $z$ and $\nu$.
Pad\'e $[1|1]$ approximation thereby yields
\begin{equation}
  z^{[1|1]}= 1 + \frac{\epsilon/2}{1+\epsilon/4}
  \:\: \text{and} \:\:
  \left[ \nu^{-1} \right]^{[1|1]}=\frac{\epsilon}{1-\epsilon/2}.
\end{equation}
In three dimensions ($\epsilon=1$), these give $z^{[1|1]}=1.40$ and $\nu^{[1|1]}=0.5$, with the latter giving the mean-field value of $\nu=0.5$.
To estimate the asymptotic value of $\nu^{-1}$ at the three-loop level, both Pad\'e $[2|1]$ and Pad\'e $[1|2]$ approximations can be employed, respectively yielding
\begin{equation}
  \left[ \nu^{-1} \right]^{[2|1]}= \frac{\epsilon-\epsilon^2/4}{1-3 \epsilon/4}
  \: \text{and} \:
  \left[ \nu^{-1} \right]^{[1|2]}= \frac{\epsilon}{1-\epsilon/2-\epsilon^2/8}.
\end{equation}
In three dimensions ($\epsilon=1$) this gives $\left[ \nu \right]^{[2|1]} \approx 0.33$ and $\left[ \nu \right]^{[1|2]}=0.375$, both of which are smaller than the mean-field value of $\nu=0.5$~\cite{RoyDasSarma2016a}.

Based on above extensive analysis, we conclude that, although the $\epsilon$ expansion about the lower critical dimension of $d=2$ qualitatively captures the disorder-driven Weyl or Dirac semimetal-to-metal QPT, the quantitative accuracy of the critical exponents does not improve in any controlled way (even after the Pad\'e resummation) beyond the leading order in $\epsilon$.
In fact, higher-order corrections become progressively less reliable and show increasing disagreement with numerically obtained values of $z$ and $\nu$.
In contrast, in a complementary controlled $\epsilon$ expansion at fixed $d=3$ discussed in Sec.~\ref{sec:epsilon-m-fixed-d3}, where the disorder field for random charge impurities couples with fermionic degrees of freedom as a non-retarded (frequency-independent) \emph{gauge field}, the dynamic scaling exponent is pinned at an exact value of $z=3/2$ due to the Ward-Takahashi identity.

Although the RG analysis above is quantitatively controlled only for small $\epsilon$, we expect the phase transition and qualitative features it predicts to survive even for $\epsilon$ of order $1$~\cite{SyzranovRadzihovsky2018}.
Indeed, numerical calculations of the DOS in Weyl and Dirac semimetals~\cite{KobayashiHerbut2014,LiuShindou2016,SbierskiBrouwer2015a,PixleyDasSarma2016b,BeraRoy2016} and in chains of trapped ions~\cite{GarttnerRadzihovsky2015} show good agreement with the RG predictions for $\epsilon\sim1$.

\subsubsection{$\epsilon_m$ expansion at fixed $d=3$}~\label{sec:epsilon-m-fixed-d3}

In this section, we review an alternative fixed-dimension perturbative RG approach, complementary to the above $\epsilon=d-2$ expansion for the disorder-driven Weyl semimetal-to-metal QPT.
In this approach, the RG calculation is controlled by a \emph{small} parameter $\epsilon_m = 1-m$ in three dimensions ($d=3$) about a critical power-law of disorder distribution, with the Gaussian white noise recovered for $m \to 0$, where $\epsilon_m=1$~\cite{MoonKim2014, GoswamiChakravarty2017, RoyJuriccicc2018}.
Namely, we take the disorder potential $V(\mathbf{r})$ to be controlled by Gaussian statistics, with its variance given by
\begin{equation}\label{eq:disorder-distribution-realspace}
  \overline{V_M(\vex{r}) V_M(\vex{r}')}={\Delta}_M\frac{1}{|\vex{r}-\vex{r}'|^{d-m}}\:,
\end{equation}
arising from a limiting representation of the $d$-dimensional Dirac $\delta$-function~\cite{Stein1971}
\begin{equation}
  \delta^{(d)}(\vex{r}-\vex{r}')=\lim_{m\rightarrow0} \: \frac{\Gamma\left(\frac{d-m}{2}\right)}{2^m\pi^{d/2}\Gamma(m/2)}\frac{1}{|\vex{r}-\vex{r}'|^{d-m}}.
\end{equation}
As a result, the kernel for the quenched disorder field becomes power-law momentum-dependent $\sim 1/|\vex{k}|^m$.
The effects of disorder on gapless Weyl or Dirac quasiparticles are then captured by the minimal imaginary time ($\tau$) action shown in Eq.~\eqref{eq:action} with different types of disorder tabulated in Table~\ref{Tab:All_disorder}, appearing with different disorder couplings $\Delta_M$ and matrices $M$.
We note that the following discussion and analysis is applicable to generic disorder, with all the details of the RG flow equations and resulting fixed point structure appearing in \textcite{RoyJuriccicc2018}.
However, for brevity here we only quote the final results for potential disorder for which $M=\gamma_0$ and $\Delta_M=\Delta_V$ (denoted by $\Delta$ in the last section).
In that case, the quenched disorder field couples to gapless fermions as a non-retarded (frequency independent) gauge-like field with a momentum-dependent power-law kernel.

The scaling dimensions of momentum $[k]=1$, frequency $[\omega]=z$ (dynamic scaling exponent), and fermionic fields $[\Psi]=[\bar{\Psi}]=d/2$, give the scaling dimensions of the Fermi velocity $[v]=z-1$ and disorder field $[V_M]=z+\eta_{V_M}$.
This leads to $[\Delta_M]=2(z+\eta_{V_M})-d+m$ from Eq.~\eqref{eq:disorder-distribution-realspace}, where $\eta_{V_M}$ is the anomalous dimension of the disorder field, which depends on the choice of $M$ once self-energy corrections are taken into account.
Due to linearly dispersing low-energy quasiparticles, a clean WSM corresponds to a $z=1$ fixed point where $\eta_{V_M}=0$, and in $d=3$ the engineering dimension of the disorder strength is $[\Delta_M]=m-1$.
Therefore, Gaussian white noise disorder ($m=0$) is \emph{irrelevant} close to the WSM fixed point in $d=3$ (consistent with the standard $\epsilon$-expansion analysis of the previous section).
Furthermore, we can employ a new expansion parameter $\epsilon_m=1-m$ about the marginal condition of $m=1$ to study the impact of disorder on WSM, perturbatively in $\epsilon_m$.
The (infrared) $\beta$ function for the disorder coupling $\Delta_M$ in the $\epsilon_m$ expansion is given in terms of its scaling dimension
\begin{equation}\label{eq:beta-function-general}
  \beta_{\Delta_M}=\Delta_M[-\epsilon_m+2(z-1)+2\eta_{V_M}]
\end{equation}
in $d=3$.
The explicit form of the $\beta$-function in terms of the disorder couplings ($\Delta_M$) is obtained upon computing $z$, resulting from the fermionic self-energy diagram [see Fig.~\ref{fig:two-loop-disorder}, III(a)] and $\eta_{V_M}$, stemming from the vertex diagram [see Fig.~\ref{fig:two-loop-disorder}, III(b)].
The ultraviolet divergent parts of these two diagrams appear as $\sim1/\epsilon_m$ poles, analogously to the case of the traditional dimensional regularization where the deviation from the upper or lower critical space-time dimension plays the role of an expansion parameter.

The self-energy correction $\Sigma(i\omega,\vex{k})$ (due to disorder) gives the inverse dressed fermion propagator
\begin{equation}\label{eq:fermion-dressed}
  G^{-1}(i\omega,\vex{k})=G_0^{-1}(i\omega,\vex{k})+\Sigma(i\omega,\vex{k}),
\end{equation}
where $G_0(i\omega,\vex{k})$ is the free fermion propagator,
\begin{equation}\label{self-energy-final}
  \Sigma(i\omega, \vex{k})= i \omega \gamma_0 \left(\frac{ f_1 (\Delta_M)}{\epsilon_m}\right) +
  i v_0 \gamma_j k_j \left(\frac{f_2 (\Delta_M)}{3\epsilon_m}\right),
\end{equation}
and $f_1(\Delta_M) = \Delta_V=-f_2(\Delta_M)$, focusing on potential disorder, with the dimensionless disorder coupling obtained by rescaling $\Delta_V k^{\epsilon_m}/(2\pi^2 v^2) \to \Delta_V$, where $k$ is the magnitude of the external momentum.
From the self-energy expression [Eq.~\eqref{self-energy-final}], together with the renormalization condition $G^{-1}(\omega,\vex{k})=Z_\Psi(i\gamma_0 \omega+Z_v v i\gamma_j k_j)$ and $v$ the renormalized Fermi velocity, we find the fermion field renormalization $(Z_\Psi)$ and Fermi velocity renormalization $(Z_v)$ are given by
\begin{equation}\label{eq:Zv}
  Z_\Psi=1+\frac{f_1(\Delta_j)}{\epsilon_m} \; \text{and} \;
  Z_v=1-\frac{f_1(\Delta_j)}{\epsilon_m} + \frac{f_2(\Delta_j)}{3 \epsilon_m},
\end{equation}
respectively.
The fermionic anomalous dimension is then given by
\begin{equation}\label{eq:eta-psi}
  \eta_\Psi=-\sum_j\frac{d\ln Z_\Psi}{d\Delta_j} \beta_{\Delta_j}.
\end{equation}
The renormalization condition for the Fermi velocity $Z_v v=v_0$ (bare Fermi velocity), together with Eq.~\eqref{eq:Zv} and the fact that $\beta_{\Delta_M}=-\epsilon_m\Delta_M+\mathcal{O}(\Delta_j^2)$, yields
\begin{equation}\label{eq:beta-v}
  \beta_v=-\frac{1}{3}v\left[3f_1(\Delta_j)-f_2(\Delta_j)\right] \equiv (1-z)v.
\end{equation}
The dynamic scaling exponent is thus given by
\begin{equation}\label{eq:z}
  z=1+\frac{1}{3} \left[ 3 f_1(\Delta_j)-f_2(\Delta_j) \right].
\end{equation}

The disorder-induced vertex correction [Fig.~\ref{fig:two-loop-disorder}, III(b)] yields the anomalous dimension $\eta_{V_{_M}}$ of the disorder field.
The vertex represented by the matrix $M$ receives the correction
\begin{equation}\label{eq:vertex-general}
  \Gamma_M=\sum_{M'} \left[ M'\gamma_j M \gamma_j M' \right] \: \frac{\Delta_{M'}}{3\epsilon_m},
\end{equation}
where $M'$ is also a $4 \times 4$ matrix.
The corresponding condition that determines the renormalization constant $Z_{V_{_M}}$ for the disorder field reads
\begin{equation}\label{eq:Zphi}
  Z_\Psi Z_{V_{_M}} M+\Gamma_M = M,
\end{equation}
with $Z_\Psi$ given by Eq.~\eqref{eq:Zv}.
The above condition in turn yields the anomalous dimension of the disorder field as
\begin{equation}\label{eq:etaphi}
  \eta_{V_{_M}}= -\sum_j\frac{d\ln Z_{V_{_M}}}{d\Delta_j} \beta_{\Delta_j},
\end{equation}
which is then used to write the explicit form of the $\beta$ function [Eq.~\eqref{eq:beta-function-general}] in terms of disorder couplings.

For potential disorder under consideration, explicit one-loop calculation shows that $\eta_{V}=0$, where $V \equiv V_{\gamma_0}$ is the disorder field associated with random charge impurities, resulting from the fact that the ultraviolet divergent part of the (Matsubara) frequency-dependent component of the fermionic self-energy is identical to the divergent piece of the vertex diagram.
However, such an outcome is \emph{exact}, stemming from the \emph{non-analytic} structure of the disorder field propagator and a \emph{reduced} U(1) gauge invariance of the action $S$ from Eq.~\eqref{eq:action} under the transformation $V \to V + \partial_\tau \lambda(\tau)$, $\Psi \to \exp[i \lambda(\tau)] \Psi$, and $\bar{\Psi} \to \bar{\Psi} \exp[-i \lambda(\tau)]$ in terms of an arbitrary scalar function $\lambda(\tau)$.
Therefore, $\eta_{V}=0$ is guaranteed as an exact result from the Ward-Takahashi identity.
Then Eq.~\eqref{eq:beta-function-general} becomes
\begin{equation}
  \beta_{\Delta_V}= \Delta_V [-\epsilon_m+2(z-1)].
\end{equation}
Consequently, the dynamic scaling exponent at the WSM-to-metal QCP, located at a nontrivial $\Delta_V=\Delta^\star_V \sim \epsilon_m$, is $z=1+\epsilon_m/2$, which is also an exact result due to the exact $\eta_{V}=0$ condition.

The location of the WSM-to-metal QCP ($\Delta^\star_V$) is found by substituting $z$ from Eq.~\eqref{eq:z} in $\beta_{\Delta_V}$, which, through the functional forms of $f_1(\Delta_V)$ and $f_2(\Delta_V)$, at the one-loop level yields $\Delta^\star_V=3 \epsilon_m/8$.
While the location of such a QCP (a nonuniversal quantity) changes due to the addition of higher-order corrections, $z=1+\epsilon_m/2$ remains unaffected.
In turn, we find that the dynamic scaling exponent at the WSM-metal QCP for Gaussian white noise distribution, recovered with $m \to 0$ or $\epsilon_m \to 1$, is given by $z=3/2$ in $d=3$, which is an exact result.
However, no such exactness for the correlation length exponent ($\nu$) can be asserted, which at the one-loop level is given by $\nu^{-1}=\epsilon_m \to 1$ for Gaussian white noise distribution.
A recent work has argued that $z=d/2$ at the WSM-metal QCP in any $d \geq 3$, with its numerical verifications shown up to $d=6$~\cite{LiRoy2026}.
Together $z$ and $\nu$ determine the scaling of the Fermi velocity $v\sim |\delta|^{\nu(z-1)}$, which vanishes as the WSM-to-metal QCP is approached from the semimetallic side, as $z>1$ therein.

As a final remark of this section, notice that within the framework of the $\epsilon_m$ expansion the dynamical scaling exponent near the WSM-to-metal QCP is locked to $z=3/2$, which shows good agreement with the numerically obtained scaling of the DOS (Sec.~\ref{sec:numericalCriticalDOS}), specific heat (Sec.~\ref{sec:observable-scaling-sm-metal-qcp}), and conductivity (Sec.~\ref{sec:sigma-scaling}).
By contrast, $z$ receives higher-order corrections in the $\epsilon=d-2$ expansion, which progressively get less reliable beyond the leading order (even after the Pad\'e resummation) and is far from its numerically obtained values.
Additional justification for the $\epsilon_m$ expansion comes from the scaling of single-particle Green's function, determined by $\eta_\Psi$ [Eq.~\eqref{eq:eta-psi}], discussed in Sec.~\ref{sec:observable-scaling-sm-metal-qcp} with the predictions showing excellent agreement with numerical findings~\cite{PixleyDasSarma2017}, discussed in Sec.~\ref{sec:numericalgreensfunction}.

\subsubsection{$\epsilon$-expansion in $d = 4-\epsilon$: Gross-Neveu-Yukawa field theory}

The Dirac and Weyl semimetal-to-metal and the Anderson localization QPTs share a common feature that for both transitions the lower critical spatial dimension is two.
While the latter one is believed to not have an upper critical dimension, for the semimetal-to-metal QPT it is believed to be $4$, based on recent numerical work~\cite{LiRoy2026}.
Therefore, the semimetal-to-metal QPT can also be described in terms of an effective order parameter field theory, constructed about the upper critical four spatial dimension in terms of replica fields, coupled to gapless fermionic excitations, in the spirit of the Gross-Neveu-Yukawa formalism, which we review briefly in this section.
Such an approach should complement the previously discussed field theoretic treatment of the semimetal-to-metal QPT about the lower critical dimension from Sec.~\ref{subsec:lowerciticalSMtometal}.

Within the replica formalism, we can formulate a field theory for the semimetal to diffusive metal transition in terms of a replica field theory $Q_{ab}=\langle \psi_a \psi_b^{\dag}\rangle$ where $a,b=1,2,\dots,n$ denote replicated fermionic fields.
As $\mathrm{Tr}(Q_{ab})\propto \rho(0)$, this field acts like the order parameter fluctuations of the theory in the $n\rightarrow 0$ limit, and we can derive a $Q^4$ theory that mimics the $\phi^4$ theory.
However, we cannot integrate out the gapless fermionic degrees of freedom, as this will generate non-local interactions between the replica fields.
Instead, we construct a combined order parameter theory that is Yukawa coupled to gapless Weyl or Dirac excitations.
For this, we focus on Dirac excitations taking $E=0$, following \textcite{PixleyDasSarma2016b} to obtain the Lagrangian of the effective order parameter field theory $\mathcal{L}[\Psi_a,Q_{ab}]=\mathcal{L}_D[\Psi_a]+\mathcal{L}_B[Q_{ab}]+\mathcal{L}_I[\Psi_a,Q_{ab}]$.
The Lagrangian of the Dirac fermions is given by $\mathcal{L}_D[\Psi_a]=i v\int d^3 x\Psi_a^{\dag}\vex{\alpha}\cdot \nabla \Psi_a$ where $\Psi_a^{\dag}=-i(\psi_{R,a}^{\dag},\psi^{\dag}_{A,a})$ denoting retarded (R) and advanced (A) components.
The order parameter $Q$ field theory sector is given by
\begin{equation}
  \begin{aligned}
    \mathcal{L}_B[Q_{ab}]&= \int d^3 x \Big[
    \frac{1}{2}\mathrm{Tr}(\nabla Q^{\dag} \nabla Q)+\frac{r}{2}\mathrm{Tr}(Q^{\dag} Q) \\
    &\quad + u_1 \mathrm{Tr}[( Q^{\dag}  Q)^2]
    + u_2 [\mathrm{Tr}(Q^{\dag} Q)]^2
    \Big],
  \end{aligned}
\end{equation}
which encompasses the matrix structure of the order parameter field $Q$ in a $\phi^4$-like theory, with $r=0$ marking the quantum critical point.
Lastly, these are coupled in the charge sector via the interacting part of the Lagrangian
\begin{equation}
  \mathcal{L}_I[\Psi_a,Q_{ab}]=i g \int d^3 x \Psi_a^{\dag}\Psi_b Q_{ab},
\end{equation}
where the summation of the repeated replica indices is implied.
Within a $d=4-\epsilon$ expansion, the problem is perturbatively accessible in $\epsilon$ because at $r=0$, $g^*=O(\epsilon^{1/2})$, $u_j^*=O(\epsilon)$ ($j=1,2$).

This theory provides a nice qualitative picture for the diffusive metal phase and its breakdown on approach to the transition.
For example, an estimate of the density-density correlation function in close proximity to the transition, parameterized by $\delta=|W - W_c|/W_c$ goes like
\begin{equation}
  \Pi(\omega,\vex{k})\sim \frac{\delta^{\nu(d-z)}}{i \omega - D \vex{k}^2}
\end{equation}
with a diffusion constant that scales like $D\sim \delta^{-\nu(2-z)}$, diverging at the transition.
This coincides with the vanishing of the residue of the diffusion pole that vanishes like $\sim \delta^{\nu(d-z)}$.

Such a theory was also formulated at a similar time separately in \textcite{LouvetFedorenko2016}.
In applying the $d=4-\epsilon$ limit, the authors in \textcite{LouvetFedorenko2016} predict to two-loop order the value $\nu=0.65$, which is quite close to the two-loop value $\nu\approx 0.67$ of the $d=2+\epsilon$ expansion (Sec.~\ref{sec:beyondoneloop}).

\subsection{Scaling of physical observables near the WSM-to-metal quantum critical point}~\label{sec:observable-scaling-sm-metal-qcp}

In this section, we discuss the general scaling theory of various physical observables across the WSM-to-metal QPT, which is determined in terms of the (reduced) distance from the associated QCP and the critical exponents ($z$, $\nu$, and $\eta_\Psi$) characterizing such a QPT.
Subsequently, such scaling forms are used in independent numerical calculations to extract the values of various critical exponents and compare them with the field-theoretic predictions, discussed in the previous sections.

\emph{Average density of states}.~Numerically the most widely studied quantity across the WSM-to-metal QPT is the average DOS, detailed in Sec.~\ref{sec:numericalCriticalDOS}. Here, we mention its salient features. In the thermodynamic limit ($L\to\infty$), DOS follows a universal scaling~\cite{KobayashiHerbut2014}
\begin{equation}
\rho (E) = \lvert\delta_\Delta\rvert^{(d-z)\nu} \; G_\pm \left( |E| \lvert\delta_\Delta\rvert^{-z\nu}\right),
\label{eqn:dos_scalingfunction}
\end{equation}
where $G_\pm$ are universal functions of the argument with $+$ for the metal and $-$ for the WSM, and $\delta_\Delta=(\Delta-\Delta_\star)/\Delta_\star$ is the reduced distance from the WSM-to-metal QCP, located at a disorder strength $\Delta=\Delta_\star$. In the quantum critical regime, $\rho(E) \sim E^{d/z-1} \to |E|$ for $z=3/2$, an exact result in $\epsilon_m$ expansion [Sec.~\ref{sec:epsilon-m-fixed-d3}] and as predicted from the leading order $\epsilon=d-2$ expansion [Sec.~\ref{sec:beyondoneloop}]. In the WSM phase with $z=1$, $\rho(E) \sim \lvert\delta_\Delta\rvert^{(1-z)d \nu} |E|^{2}$, while inside a metal, $\rho(0)\sim \lvert\delta_\Delta\rvert^{(d-z)\nu}$ is finite. These features are shown in Fig.~\ref{dosFig}(b), from which $z$ and $\nu$ can be extracted accurately in numerical simulations [Sec.~\ref{sec:numericalCriticalDOS}].

\emph{Residue of quasiparticle pole}.~As the WSM-metal QCP is approached from the semimetallic phase, the residue of quasiparticle pole ($Z$) vanishes following the scaling law~\cite{RoyJuriccicc2018}
\begin{equation}\label{residue}
  Z \sim \lvert\delta_\Delta\rvert^{\nu \eta_\Psi},
\end{equation}
governed by $\nu$ and the fermionic anomalous dimension $\eta_\Psi$ [Eq.~\eqref{eq:eta-psi}], where $\delta_\Delta=(\Delta-\Delta_\star)/\Delta_\star$ is the reduced distance from the WSM-to-metal QCP, located at a disorder strength $\Delta=\Delta_\star$.
In the metallic phase ($\Delta>\Delta_\star$ or $\delta_\Delta>0$) Weyl fermions cease to exist as sharp quasiparticle excitations.
Therefore, at the WSM-to-metal QCP, the quasiparticle spectrum displays \emph{a branch-cut} and it hosts a strongly coupled \emph{non-Fermi liquid}.
Therefore, $Z$ also serves as an order parameter on the semimetallic side of the QPT.
To the leading order in $\epsilon=d-2$ expansion $\eta_\Psi=0$ and one needs to account for two-loop diagrams to obtain any finite $\eta_\Psi$.
By contrast, a leading order $\epsilon_m$ expansion yields $\eta_\Psi= 3 \epsilon_m/8 \to 3/8$ for Gaussian white noise distribution ($\epsilon_m = 1$).
The predicted vanishing $Z$ can be numerically captured from the scaling of the single-particle Green's function at zero frequency, which following the general principles of scaling theory takes the form
\begin{equation}
  G(\omega=0, \vex{k}) \sim \vex{\sigma} \cdot \hat{\vex{k}}|\vex{k}|^{\eta_\Psi-z} \sim \frac{\vex{\sigma} \cdot \hat{\vex{k}}}{|\vex{k}|^{1+\eta}}.
  \label{eqn:Gcritical}
\end{equation}
Therefore, $\eta=z-\eta_\Psi-1=(1+\epsilon_m/2)-3 \epsilon_m/8-1=\epsilon_m/8$.
Hence, for Gaussian white noise distribution, one finds $\eta=1/8$ and numerical calculations obtained $\eta=0.13 \pm 0.04$~\cite{PixleyDasSarma2017}, showing good agreement.
A detailed discussion on the numerical computation of the single-particle Green's function is presented in Sec.~\ref{sec:numericalgreensfunction}.

\begin{figure}[t!]
  \includegraphics[width=1.00\linewidth]{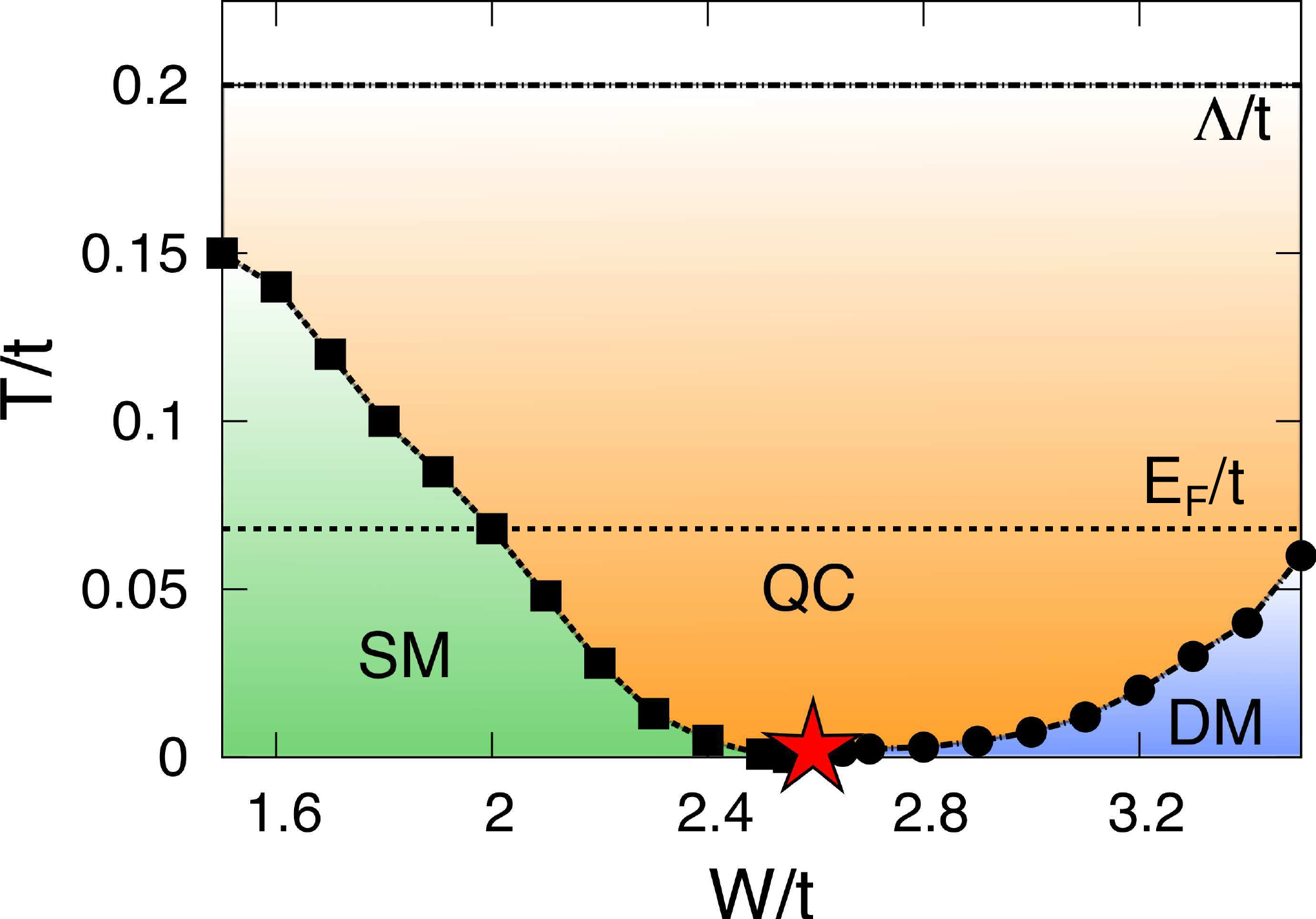}%
  \caption[]{Numerically calculated finite temperature $(T)$ phase diagram as a function of disorder $(W)$, with $t$, the hopping energy, setting the energy scale.
  The Dirac (or Weyl) semimetal (SM), the diffusive metal (DM), and the transition separating them only exist at zero temperature and there is no finite temperature phase transition.
  The squares mark the crossover out of the SM phase (green) into the quantum critical (QC) region (orange), which is anchored by the transition at the critical disorder value $W_c/t=2.55\pm0.05$ (star).
  This crossover is determined by where the specific heat fails to be described by $C_V\sim T^3$.
  The circles mark the crossover out of the DM phase (blue) into the QC region, which is marked by where the specific heat fails to be described by $C_V \sim T$.
  The dashed lines connecting the squares/circles are a guide to the eye.
  The dashed line at $\Lambda/t$ marks the high-energy cutoff above which the low-energy continuum description in terms of massless Dirac (or Weyl) fermions is inapplicable.
  Inside the quantum critical regime the specific heat manifests non-Fermi-liquid behavior $C_V \sim T^2$.
  The dashed horizontal line $E_F/t$ is a schematic for the Fermi energy associated with doping, corresponding to the low-energy cutoff only above which the Dirac theory is applicable.
  Figure from \onlinecite{PixleyDasSarma2016b} and the scaling ansatz of the specific heat is shown in Eq.~\eqref{CV_Scaling}~\cite{RoyDasSarma2014}. }~\label{fig:specificheat_pixley}
\end{figure}

\emph{Specific heat}.~The three regimes pictured in Fig.~\ref{fig:specificheat_pixley} are efficiently captured by the distinct scaling behavior of the specific heat $C_V$ in a disordered WSM.
When $T$ is much smaller than the bandwidth, $C_V$ follows the scaling ansatz~\cite{RoyDasSarma2014}
\begin{equation}\label{CV_Scaling}
  C_V(T)=\frac{T^{d/z}}{v^d} {\mathcal H}_\pm \left( T \lvert\delta_\Delta\rvert^{-\nu z} \right),
\end{equation}
where ${\mathcal H}_\pm$ is a universal scaling function.
Its limiting forms are known: ${\mathcal H}_-(x) \sim x^{d(z-1)/z}$ in the WSM phase and ${\mathcal H}_+(x) \sim x^{1-d/z}$ in the metallic phase, so that $C_V \sim \lvert\delta_\Delta\rvert^{d\nu(1-z)} T^d$ and $C_V \sim \lvert\delta_\Delta\rvert^{\nu(d-z)} T$, respectively.
The first is the $T^3$ law of 3D Weyl fermions and the second is linear in $T$, as in a Fermi liquid.
On the other hand, within the critical regime ${\mathcal H}_\pm(x) \sim x^{0}$, yielding $C_V \sim T^{3/z} \to T^2$ for $z=3/2$.
Therefore, the scaling of the specific heat is a useful quantity for pinpointing the crossovers between these three regimes.

\emph{Conductivity}.~The scaling properties of conductivity are discussed with numerical results in Sec.~\ref{sec:sigma-scaling}.
The optical conductivity ($\sigma$) at $T=0$ has a similar scaling form for frequency ($\Omega$) much smaller than the bandwidth
\begin{equation}\label{OC_Scaling}
  \sigma(\Omega)= \lvert\delta_\Delta\rvert^{\nu(d-2)} {\mathcal F}_\pm \left( \Omega \lvert\delta_\Delta\rvert^{-\nu z} \right),
\end{equation}
where ${\mathcal F}_\pm$ is an unknown universal scaling function, and can as well serve as an order parameter across the WSM-metal QPT. Kubo formalism-based perturbative corrections to the optical conductivity shows that weak random charge impurities cause an enhancement of the optical conductivity without altering $\sigma \sim \Omega$ scaling, indicating a gradual approach toward a metallicity~\cite{RoyDasSarma2016c}.

\subsection{Numerical estimates of the density of states}
\label{sec:numericalCriticalDOS}

The problem of disorder in topological band structures is modeled and well studied numerically, as the effects of disorder can be averaged over in a straightforward manner.
The problem then becomes a solution of a free fermion model without translational symmetry.
The solution can be obtained using exact diagonalization, transfer matrix approaches to the wavefunction, and iterative matrix-vector schemes such as Lanczos and the kernel polynomial method.
From this, the density of states (local and global) as well as the single particle Green's function can be estimated.
To access transport, the Kubo formula~\cite{Mahan1981} with periodic boundary conditions is commonly used in a similar manner as just described based on a double Chebyshev expansion~\cite{WeieFehske2006,GarciaRappoport2015}.
Or, instead of Kubo, a Landauer-B\"uttiker formalism can be applied to estimate the conductance from the transmission with open boundary conditions connected to metallic leads, see Sec.~\ref{sec:transportnumerics}, through the system under consideration.

Working instead in the continuum is numerically a challenge.
In particular, it is not possible to realize a single Weyl cone in a lattice model due to the fermion doubling theorem of Nielsen-Ninomiya~\cite{NielsenNinomiya1981b,NielsenNinomiya1983}.
Nonetheless, directly working with the continuum approximation is possible after discretizing the Brillouin zone into a momentum space lattice; care must be taken to eliminate the fermion doubler that arises from the discretization either through projection or by pushing it to high energy through a suitably chosen grid or a non-local potential.

\begin{figure}[t!]
  \centering
  \includegraphics[viewport=8 12 310 231,clip,width=0.94\linewidth]{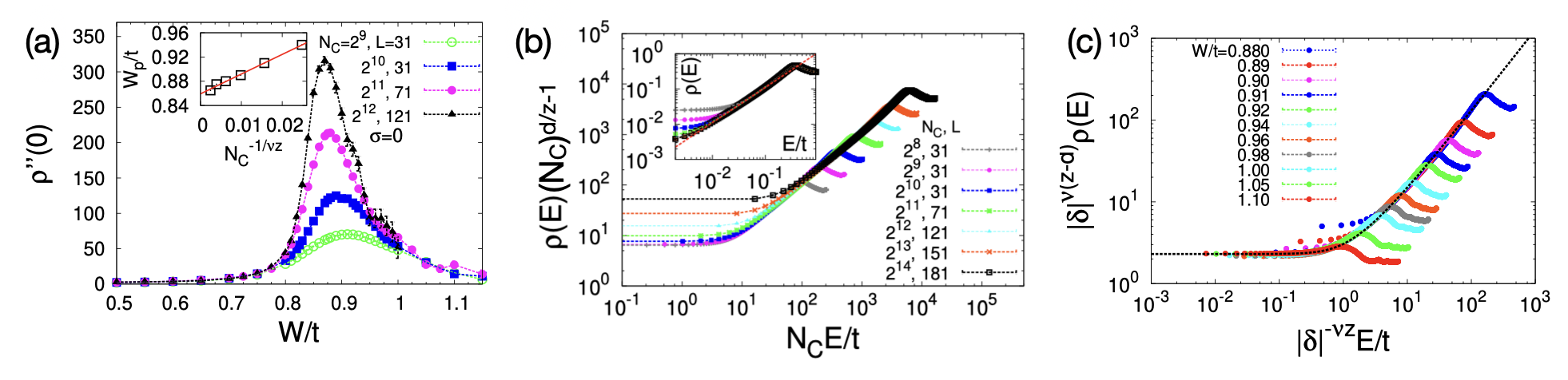}\par\vspace{4pt}
  \includegraphics[viewport=317 12 649 231,clip,width=0.94\linewidth]{figures/fig-critical-dos.png}
  \caption{Critical nature of the density of states with binary disorder using a lattice model with broken inversion and 8 Weyl cones.
  (a) The second derivative of the DOS $\rho''(0)$ with respect to energy as a function of the disorder strength $W$ in units of the tunneling strength $t$.
  The KPM expansion order and system sizes are given in the legends.
  (Inset) The peak location versus $N_C^{-1/\nu z}$ allowing an accurate estimate of the avoided transition $W_c$.
  (b) Scaling of the density of states at the critical point showing good collapse using Eq.~\eqref{eqn:critdos}.
  (Inset) Uncollapsed density of states at the transition with a red dashed line that yields $1.5\pm0.04$.}
  \label{fig:critical_DOS}
\end{figure}

Below, we describe how each of the numerical methods can be used to study disordered Dirac and Weyl fermions.
We begin by describing the use of the kernel polynomial method (KPM) and its applications for accurately computing the density of states, Green's function, and DC conductivity.
For sufficient details, we refer the interested reader to the reviews in \textcite{WeieFehske2006,FehskeWeisse2007,JoaoLopes2019} for the full details and open source packages in \textcite{JoaoFerreira2020,PixleyGroupPixleyGroup2025}.
To be concrete, we focus the discussion on the density of states, which is defined in $d$ dimensions for a volume $V$ in Eq.~\eqref{densityStates}.
To evaluate the density of states using the KPM, the energies are first rescaled to lie between $(-1,1)$ and then the rescaled density of states $\tilde\rho(E)$ is expanded with Chebyshev polynomials $T_n(x)$ up to an order $N_C$.
This allows the expansion coefficients $\mu_n$ at order $n$ to be related to
\begin{equation}
  \mu_n = \mathrm{Tr}(T_n(\tilde H))
  \label{eqn:mun}
\end{equation}
where $\tilde H$ is the rescaled Hamiltonian, and the trace is evaluated using stochastic averages over random vectors~\cite{WeieFehske2006}.
Further convergence can be achieved by filtering out Gibbs oscillations from truncating the series to an expansion order $N_C$ via a known kernel.
Commonly used kernels are the Jackson kernel that converges away from singular points like $\sim 1/N_C^2$ and the Lorentz kernel that converges like $\sim 1/N_C$~\cite{WeieFehske2006}; further modifications of the kernels have recently been introduced that can improve the scaling even further without increasing the computational complexity~\cite{YiKaye2025}.

The kernel can therefore be used to control the convergence properties of the expansion.
Regardless of the kernel used, the KPM expansion order $N_C$ now enters as an effective energy scale in the calculations, which cuts off the lowest energy scale we can reach.
This is similar to a lattice effect, which cuts off the lowest energies due to gaps not being smaller than $1/L^x$ (where $x$ depends on the problem at hand, e.g., the dispersion such as $x=1$ for Dirac and Weyl excitations) and, in turn, we have to vary system size ($L$) and the KPM expansion order ($N_C$) in simulations to reach the thermodynamic limit.
To be precise, in numerics we take the order of limits, which first tries to send $L\rightarrow \infty$ and then we take $N_C\rightarrow \infty$.

The scaling with $N_C$ and $L$ allows critical properties to be directly extracted from the density of states~\cite{PixleyDasSarma2016d}, whose evolution across the transition is shown in Fig.~\ref{dosFig}(b).
To extract critical properties, we review the results on binary disorder as it suppresses the strength of the avoidance strongly (see Sec.~\ref{sec:AQCP-tuningavoidance} and \onlinecite{PixleyDasSarma2016d}).
The scaling theory of the density of states in Sec.~\ref{scalingDoS} implies that the density of states is a nonanalytic function of energy and disorder at the transition and therefore its $m$th derivatives in energy
\begin{equation}
  \frac{d^m \rho(E)}{dE^m}\equiv \rho^{(m)}(E)
\end{equation}
must diverge at the transition like [following \onlinecite{KobayashiHerbut2014,PixleyDasSarma2016d}]
\begin{equation}
  |\rho^{(2n)}(0)|\sim |\delta|^{-(z(2n+1)-d)\nu},
\end{equation}
where $\delta = (W-W_c)/W_c$ is the distance to the transition, see Table~\ref{tab:notation}.
Using binary disorder and $z=1.5$, \textcite{PixleyDasSarma2016d} found $\nu=1.01\pm0.06$ from $\rho(0)$ for $W>W_c$ and $\nu=1.02\pm0.08$ from $\rho''(0)$ for $W<W_c$.
If a sufficiently large expansion order $N_C$ and system size are used, then they do not primarily enter the scaling collapse, and several previous studies were able to see scaling at the transition using previously presented equations~\cite{KobayashiHerbut2014,PixleyDasSarma2015,PixleyDasSarma2016b, BeraRoy2016, RoyJuriccicc2018} over some part of the parameter space.

To access finite-size scaling in KPM calculations, however, it is essential to also study the scaling with $N_C$ to reach the thermodynamic limit.
Using the fact that $1/N_C\sim \delta E$ acts like a low energy scale, \textcite{PixleyDasSarma2016d} applied the relation between $\delta \sim \xi^{-1/\nu}\sim E^{1/(\nu z)}\sim (N_C)^{ -1/(z\nu)}$ to demonstrate that $\rho''(0) \sim (N_C)^{3-d/z}$ also diverges as they took the limit $N_C\rightarrow\infty$, consistent with the growing peak in Fig.~\ref{fig:critical_DOS}(a).
Similarly, to find an accurate estimate of the avoided transition, \textcite{PixleyDasSarma2016d} used the drifting of the peak location $W_p(N_C,L)$ with varying $N_C$ at large enough $L$, in the thermodynamic limit, from $\delta \sim (N_C)^{ -1/(z\nu)}$ to obtain $|W_c-W_p|\sim (N_C)^{ -1/(z\nu)}$.
By plotting $W_p$ vs $N_C$ they extracted $W_c$ by fitting $W_p=W_c+a(N_C)^{ -1/(z\nu)}$ where $a$ and $W_c$ are fit parameters with $\nu z=1.5$ fixed, see Fig.~\ref{fig:critical_DOS}(a) (inset).
Applying this to the DOS at the transition yields
\begin{equation}
  \rho(E,W_c,N_C)\sim N_C^{1-d/z}\hat \rho(EN_C)
  \label{eqn:critdos}
\end{equation}
where $\hat \rho(x)$ is an unknown scaling function.
This is in good agreement with the results shown in Fig.~\ref{fig:critical_DOS}(b) for $z=3/2$ for two decades.
Taking the limit of $N_C\rightarrow \infty$ yields the scaling of the density of states at the semimetal-to-diffusive metal transition
\begin{equation}
  \rho(E,W_c,N_C\rightarrow \infty) \sim |E|^{d/z -1}\approx |E|
\end{equation}
as already described in Eq.~\eqref{RhoScalCrit} and is shown in the inset of Fig.~\ref{fig:critical_DOS}(b) for $z=1.5\pm 0.04$.

At $W_c$, the KPM resolution sets the energy scale in Eq.~\eqref{eqn:critdos}.
Away from $W_c$, $L$ and $N_C$ must be large enough to resolve the crossover energy $E_*(W)\sim |W-W_c|^{z\nu}$ in Eq.~\eqref{rhoScalingGeneral}~\cite{KobayashiHerbut2014}.
Using binary disorder, \textcite{PixleyDasSarma2016d} found scaling collapse over several decades on the metallic side (see their Fig.~4 for both sides).

\subsection{Numerical estimates of the single-particle Green's function}~\label{sec:numericalgreensfunction}

The KPM method can be straightforwardly generalized to compute the single particle Green's function~\cite{WeieFehske2006}.
To compute the Green's function $G(\omega,\vex{k})$ in momentum ($\vex{k}$) and energy ($\omega$) space using the KPM a complex Chebyshev expansion was used in \textcite{PixleyDasSarma2017}, where the orthogonal polynomials at order $n$ are now $e^{-in\arccos \tilde \omega}$ for a rescaled energy $\tilde \omega$.
The KPM expansion coefficients in momentum space are given by~\cite{WeieFehske2006,PixleyDasSarma2017}
\begin{equation}
  \mu_n(\vex{k},\sigma,\sigma') = \langle \sigma\vex{k}|T_n(\tilde H)|\vex{k}\sigma'\rangle,
  \label{eqn:kpmGkw}
\end{equation}
where $\sigma,\sigma'$ denote the spin (and/or sublattice) degree of freedom.
While each disorder sample will not be diagonal in momentum space, upon disorder averaging of the Green's function, translational symmetry is restored, and \textcite{PixleyDasSarma2017} then only focused on Green's functions that are diagonal in momentum space.

The critical properties of the Green's function in Eq.~\eqref{eqn:Gcritical} that is shown in Fig.~\ref{fig:Gkw_scaling} can be directly analyzed near the avoided quantum critical point.
Focusing on binary disorder to suppress rare events, \textcite{PixleyDasSarma2017} analyzed the critical scaling regime of the zero momentum Green's function at finite energy.
Focusing on the Dirac point at finite energy modifies Eq.~\eqref{eqn:Gcritical} to become $G(\omega,0)\sim 1/\omega^{(1+\eta)/z}$.
Applying the scaling with the KPM expansion order $N_C\sim 1/\omega$ as an inverse energy scale implies that the Green's function at the Weyl node ($\vex{k}=0$) has the finite expansion order scaling
\begin{equation}
  N_C^{(1+\eta)/z}G(\omega,\vex{k}=0)^{-1} \sim \hat G(\omega N_C)
  \label{eqn:Gscaling}
\end{equation}
where $\hat G$ is an arbitrary scaling function and here $G$ is purely real so this scaling applies to its real part (more generally).
\textcite{PixleyDasSarma2017} considered the tight-binding lattice model for Weyl semimetals with broken inversion with a binary disorder potential and found clear data collapse for over three decades as well as a clear power law in $\omega$ (inset) that yields $\eta=0.13\pm 0.04$. To theoretically estimate $\eta$ using RG, the standard $2+\epsilon$ expansion yields zero and instead \textcite{PixleyDasSarma2017} used the RG in Sec.~\ref{sec:epsilon-m-fixed-d3} to find $\eta=1/8\approx 0.125$ for $d=3$ in good agreement with the numerics.

\begin{figure}
  \centering
  \includegraphics[width=\linewidth]{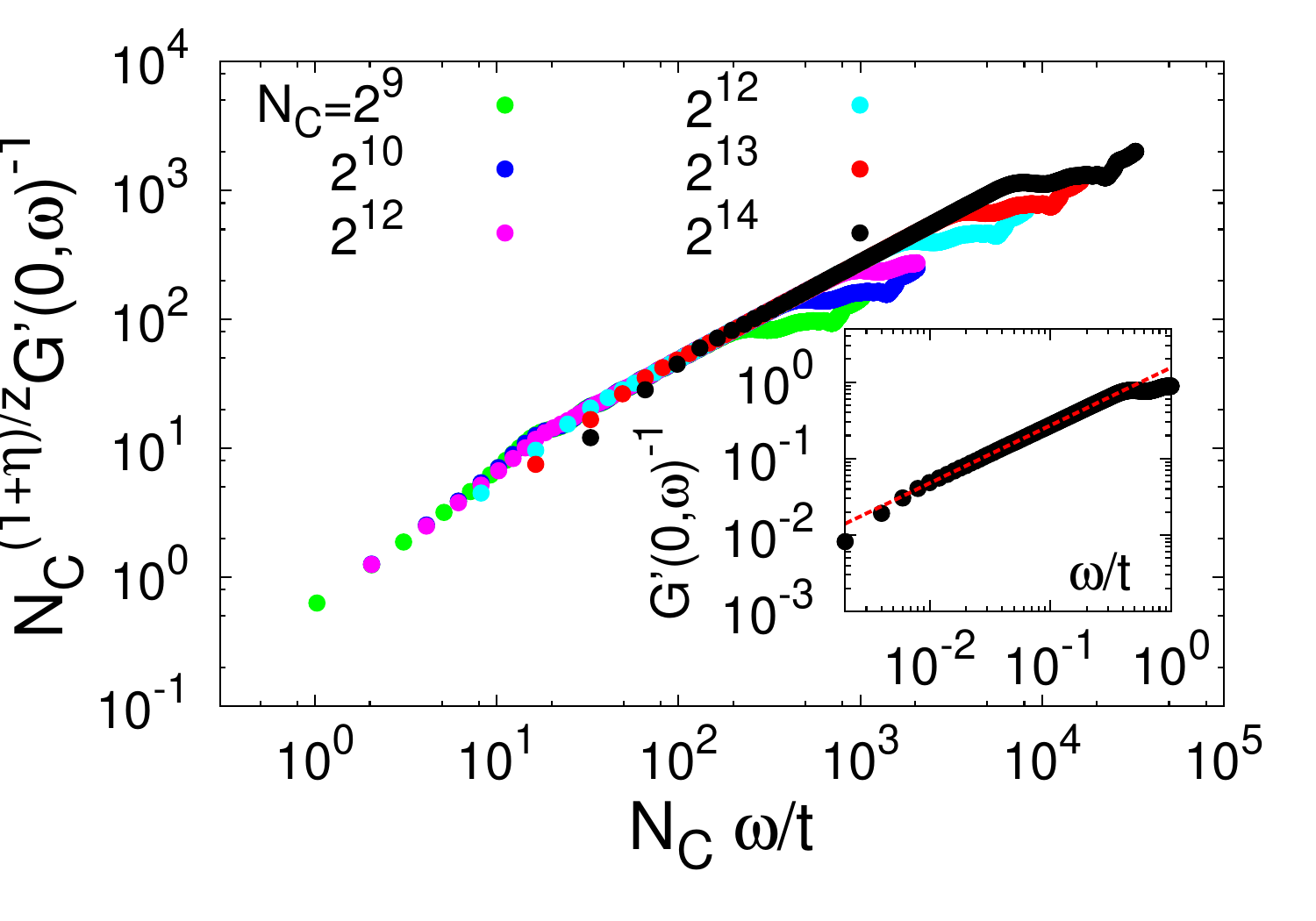}
  \caption{Scaling of the single particle Green's function at the avoided quantum critical point with binary disorder.
  This scaling yields the anomalous dimension $\eta$ at the AQCP ($W_c/t = 0.86 \pm 0.01$) for binary disorder and a system size of $L = 80$. (Inset) Fit of $1/G (\omega,0)$ to a power law in the quantum critical regime yields $\eta = 0.13\pm 0.04$.
  The data collapse in the KPM expansion order $N_C$ shows good agreement with Eq.~\eqref{eqn:Gscaling}.
  Figure taken from \onlinecite{PixleyDasSarma2017}.}
  \label{fig:Gkw_scaling}
\end{figure}

\subsection{Transport properties: Numerical methods}~\label{sec:transportnumerics}

Numerical approaches have also addressed transport properties of disordered Weyl and Dirac semimetals, such as the conductance and the shot noise power using the Landauer-B\"uttiker approach, the conductivity from the Kubo formula, the localization length from transfer matrix calculations, and wavepacket dynamics.
We now discuss the various approaches separately.

\subsubsection{Landauer-B\"uttiker approach}

The Landauer--B\"uttiker approach gives the transport properties of a finite-size sample, coupled to ideal semi-infinite leads, see Fig.~\ref{fig:geometry_LB}.
An advantage of this method is that the energy $E$ can be set equal to the nodal energy (taken to be at $E = 0$) at the start of the calculation, without the need to introduce a level broadening.
The central objects in the calculation are the transmission eigenvalues $T_j(E)$, where the index $j$ runs over the transverse channels in the ideal lead.
The transmission eigenvalues determine the dimensionless conductance $g(E)$,
\begin{equation}
  g(E) = \sum_{j} T_j(E).
\end{equation}
They can also be used to calculate other transport properties, such as the shot noise power~\cite{Lesovik1989,Buttiker1990}.
The Landauer-B\"uttiker approach can also be used to calculate the Hall conductance, which requires a setup with multiple contacts~\cite{SuWang2017}.

\begin{figure}
  \centering
  \includegraphics[width=0.6\hsize]{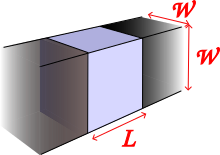}
  \caption{\small \label{fig:geometry_LB} Setup for a calculation of the conductance using the Landauer-B\"uttiker approach: A sample of width $\mathcal{W}$ and length $L$ is connected to two semi-infinite ideal leads.
  The transmission eigenvalues $T_j(E)$ relate currents of incoming modes in the source lead and outgoing modes in the drain lead.}
\end{figure}

The transmission eigenvalues can be calculated for a lattice model using standard methods~\cite{WaintalVarjas2024}.
If disorder is included in such a calculation, the spatial smoothness of the disorder potential determines the relative magnitudes of intra-node and inter-node scattering.
Calculations for a single Weyl cone can be performed within a mixed momentum-space/real-space approach~\cite{BardarsonBeenakker2007,SbierskiBrouwer2014a}.
This allows one to circumvent the fermion doubling theorem, which prohibits single nodal points in real-space models.

Calculations using the Landauer-B\"uttiker approach are always performed for a finite-size geometry.
The extrapolation to bulk properties requires that the aspect ratio $r = \mathcal{W}/L \gg 1$, see Fig.~\ref{fig:geometry_LB}, to avoid a spurious dependence on boundary conditions in the transverse direction.
Without disorder, the dimensionless zero-energy conductance $g_0(0)$ of a two-dimensional Dirac semimetal is~\cite{LudwigGrinstein1994,Ziegler1998,PeresNeto2006,Katsnelson2006,TworzydloBeenakker2006}
\begin{equation}
  \label{eq:g0d2}
  g_0(0) = \frac{r}{\pi}.
\end{equation}
The conductance $g_0(0)$ of a single, isotropic Weyl cone in three dimensions is~\cite{BaireutherTworzydo2014,SbierskiBrouwer2014a}
\begin{equation}
  \label{eq:g0}
  g_0(0) = r^2 \frac{\ln 2}{2 \pi}.
\end{equation}

In the Landauer-B\"uttiker approach, the dimensionless conductivity $\sigma(E)$ can be obtained from the relation
\begin{equation}
  \sigma(E) = \frac{L}{\mathcal{W}^{d-1}} g(E),
  \label{eq:sigmag}
\end{equation}
provided the aspect ratio $r = \mathcal{W}/L \gg 1$.
In two dimensions, one thus finds a universal conductivity $\sigma(E=0) = 1/\pi$ at the nodal point.
In three dimensions, upon taking the limit $L \to \infty$ at fixed aspect ratio $r \gg 1$, a single Weyl cone has a finite conductance $g_0(0)$, but a vanishing conductivity $\sigma(E=0) \to 0$.

\subsubsection{Conductivity from Kubo formula}

The dimensionless conductivity $\sigma(E)$ can also be computed directly using the Kubo formula,
\begin{equation}
  \sigma(E) = - \frac{4 \pi \hbar^2}{\mathcal{W}^{d-1} L}
  \operatorname{Im}
  \sum_{E_m > E}
  \sum_{E_n < E}
  \frac{|\langle m|v_{x}|n\rangle|^2}{(E_m-E_n + i 0^+)^2},
  \label{eq:kubosum}
\end{equation}
where $\vex{v}$ is the velocity operator, $|m\rangle$ and $|n\rangle$ are eigenstates of the Dirac or Weyl Hamiltonians in the presence of disorder and $0^+$ is a positive infinitesimal, which must be kept finite, but smaller than the Thouless energy $E_{\mathrm{Th}}$ in numerical calculations~\cite{NomuraMacDonald2007}.
For not too large system sizes, the evaluation of the terms in the double sum over eigenstates \eqref{eq:kubosum} can be performed using exact diagonalization~\cite{NomuraRyu2007}.
\textcite{FuPixley2024} evaluated the summation \eqref{eq:kubosum} using a double kernel polynomial expansion utilizing graphics processing units (GPUs) to reach system sizes of $L=200$.
The Kubo formula can also be used for a calculation of the Hall conductivity~\cite{ChenXie2015,ChenXu2018}.
To reach non-linear response functions the Kubo expression generalizes naturally to higher order correlation functions of the current.

\subsection{Transport properties: Results from numerical calculations}

Below, we review numerical results for the bulk conductivity of Dirac and Weyl semimetals.
We discuss the cases $d=2$ and $d=3$ separately.
In finite-size samples, there is an additional contribution to the conductivity from Fermi arc surface states, which may well dominate the overall transport for sufficiently small sample thickness~\cite{ZhangXiu2019,KaladzhyanBardarson2019,BreitkreizBrouwer2019}.

\subsubsection{Disordered Dirac semimetals}

Following initial studies indicating that the conductivity of a two-dimensional Dirac semimetal at the nodal point increases with potential disorder~\cite{Titov2007,RycerzBeenakker2007a}, the conductivity of a two-dimensional Dirac semimetal with potential disorder was studied numerically by \textcite{BardarsonBeenakker2007} using the Landauer-B\"uttiker approach and by \textcite{NomuraRyu2007} using the Kubo formula.
\textcite{BardarsonBeenakker2007} consider a Gaussian disorder potential $V(\vex{r})$ with zero mean and variance
\begin{equation}
  \overline{V(\vex{r}) V(\vex{r}')} =
  \frac{W^2}{(2 \pi \xi_U^2)^{d/2}}
  e^{-|\vex{r}-\vex{r}'|^2/2 \xi_{U}^2},
  \label{eq:UK}
\end{equation}
where we have $f(\vex{r}-\vex{r}')=\frac{1}{(2 \pi \xi_U^2)^{d/2}} e^{-|\vex{r}-\vex{r}'|^2/2 \xi_{U}^2}$ from Table~\ref{tab:notation}, $d=2$, $W$ is the disorder strength, and $\xi_U$ the correlation length (compare with Eq.~\eqref{varianceU}).
They find that the inclusion of disorder gives a conductivity that increases with the system size $L$, with an increase that is well described by a one-parameter beta function $\beta(\sigma) = d \ln \sigma/d \ln L$.
The same conclusion was reached for a disorder model with delta-function impurities, for which the role of the correlation length $\xi_{U}$ is effectively taken over by an ultraviolet cut-off for the transverse momenta.
For large $\sigma$, the numerically obtained $\beta(\sigma)$ is consistent with the large-$\sigma$ beta function $\beta(\sigma) = 1/(\pi \sigma)$ of the symplectic class~\cite{NomuraRyu2007,AdamSarma2009}, corresponding to a logarithmic increase $\sim (1/\pi) \ln(L/\xi_{U})$ of the conductivity with $L$.
Unlike the beta function for the conventional localization in the symplectic class in two dimensions, the numerically obtained beta function for the disordered Dirac semimetal is positive for all $\sigma$, contradicting a scenario previously suggested by \textcite{OstrovskyMirlin2007}.

Numerical calculations of the conductivity $\sigma(E)$ at finite energy $E$ using the Landauer-B\"uttiker approach show a sharp increase of the conductivity with carrier density for weak disorder $W \ll \hbar v_F$ and a much smoother increase for strong disorder $W \gg \hbar v_F$~\cite{AdamSarma2009}.

\subsubsection{Disordered Weyl semimetals}

\textcite{SbierskiBrouwer2014a} performed numerical simulations for the zero-energy conductance and Fano factor $F$ of a three-dimensional disordered Weyl semimetal.
(The Fano factor is the ratio of shot noise power and conductance, in units of $2 e V$, $V$ being the applied bias voltage.)
The simulations were performed for the continuum theory of a single Weyl cone and a smooth scalar potential with correlation function \eqref{eq:UK} with $d=3$.
The numerical results from \textcite{SbierskiBrouwer2014a} confirm the expectations from the scaling theory: For weak disorder, $W < W_c$, with $W_c$ the critical disorder strength, the conductance and Fano factor in the presence of disorder were found to approach the disorder-free limit in the limit of large system sizes, see Eq.~\eqref{eq:g0} for the conductance $g$.
For $W > W_c$, the conductance was found to scale $\propto \mathcal{W}^2/L$ for large $L$, consistent with a diffusive-metal phase with a finite conductivity $\sigma(0)$.
At the same time, the Fano factor $F$ was found to approach the limit $F = 1/3$ characteristic of a diffusive metal~\cite{BeenakkerButtiker1992,Nagaev1992}.
Tilted Weyl cones and type-II variants are discussed separately in Sec.~\ref{sec:tilted-weyl-cones}.

Contrasting results for the zero-energy conductivity were obtained by \textcite{LiuShindou2016} for a lattice model of a Weyl semimetal with on-site potential disorder.
Using the transfer matrix approach and the Landauer-B\"uttiker approach to calculate the conductivity, these authors report a sizable finite zero-energy conductivity $\sigma(0)$ not only in the strong-disorder diffusive-metal phase $W > W_c$, but also in the semimetallic regime $W < W_c$, whereas $\sigma(0)$ vanishes at the critical disorder strength $W_c$.
The observation of a finite zero-energy conductivity in the semimetal regime contradicts the continuum-model calculations of \textcite{SbierskiBrouwer2014a} and subsequent calculations by the same group~\cite{SbierskiBrouwer2015a}.
Unlike the calculations of \textcite{SbierskiBrouwer2014a}, which were performed for aspect ratio $r \gg 1$ large enough that the two-terminal conductance does not depend on the transverse boundary conditions, the conductance calculations of \textcite{LiuShindou2016} were performed for $r=1$ and show a strong dependence on boundary conditions in the semimetal regime, indicating that finite-size effects are still strong.

When one includes rare regions (see Sec.~\ref{sec:rare-region-conductivity}, Fig.~\ref{fig:conductivityRR}), the conductivity has been seen to be exponentially small at weak disorder~\cite{FuPixley2024}.

\subsubsection{Scaling exponents near the semimetal--diffusive metal transition}\label{sec:sigma-scaling}

Conductivity calculations were used to zoom in on the transition between the semimetallic phase for weak disorder and the diffusive-metal phase for strong disorder~\cite{SbierskiBrouwer2015a}.
Since both the zero-energy conductance $g(0)$ and the Fano factor distinguish between these two phases --- $g(0)$ is finite in the semimetallic phase and diverges in the diffusive-metal phase, whereas $F(0)$ takes different, universal values --- the conductance and Fano factor can be used to obtain the critical exponents of the transition with high precision.
Like the scaling form for the density of states, see the discussion in Sec.~\ref{scalingDoS}, the scaling forms for the conductance and the conductivity are based on the principle that the characteristic length and time scales at the transition scale as $\xi \propto |W-W_c|^{-\nu}$, $\tau \propto |W-W_c|^{-\nu z}$, see Eq.~\eqref{xitau}, where $\nu$ is the correlation length exponent and $z$ the dynamical exponent.
\textcite{RoyDasSarma2016c} propose a general scaling form for the dependence of the conductance $g$ on system size $L$ and on frequency $\omega$ or energy $E$,
\begin{equation}
  g(E,W,L) =
  \mathcal{F}_g
  (|W-W_c|^{\nu} L, |W-W_c|^{-\nu z} E),
  \label{eq:gscalinggeneral}
\end{equation}
with a scaling function ${\mathcal{F}_g}$ that in principle depends on the aspect ratio $r = \mathcal{W}/L$.
(Scaling forms for dependences on $\omega$ and $E$ are similar.
For simplicity, only the $E$-dependence is displayed here.)
Equation~\eqref{eq:gscalinggeneral} implies the conductivity scaling law
\begin{align}
  \sigma(E,W,L) =&\, |W-W_c|^{\nu(d-2)}
  \nonumber \\ &\, {} \times
  {\mathcal{F}_\sigma}(|W-W_c|^{\nu} L,|W-W_c|^{-\nu z} E),
\end{align}
where the scaling functions are related as
\begin{align}
  \lefteqn{{\mathcal{F}_g}(|W-W_c|^{\nu} L,|W-W_c|^{-\nu z} E)} \ \ \ \  \\ =&\, (|W-W_c|^{\nu} L)^{d-2} {\mathcal{F}_\sigma}(|W-W_c|^{\nu} L, |W-W_c|^{-\nu z} E). \nonumber
\end{align}
For the calculation of the conductivity $\sigma$ from the conductance $g$, one takes the limit $r \gg 1$ (width $\mathcal{W}$ much larger than length $L$), see the discussion below Eq.~\eqref{eq:sigmag}, which is why the conductivity scaling function ${\mathcal{F}_\sigma}$ carries no dependence on $r$.
At the critical point $W=W_c$, in the limit of large $L$, the conductivity should be a regular function of $E$.
This dictates that ${\mathcal{F}_\sigma}(|W-W_c|^{\nu} L,|W-W_c|^{-\nu z} E) \propto (|W-W_c|^{\nu} E^{-1/z})^{2-d}$ for large values of $|W-W_c|^{-\nu z} E$ and small values of $|W-W_c|^{\nu} L$, so that
\begin{equation}
  \sigma(E,W_c,L \to \infty) \propto E^{(d-2)/z}.
  \label{eq:sigmascaling1}
\end{equation}
In the diffusive metal phase, the zero-frequency/zero-energy conductivity follows by taking a finite limiting value for ${\mathcal{F}_\sigma}(|W-W_c|^{\nu} L,|W-W_c|^{-\nu z} E)$ for $|W-W_c|^{\nu} L \to \infty$, $|W-W_c|^{-\nu z} E \to 0$.
This gives~\cite{KobayashiHerbut2014,LiuShindou2016}
\begin{equation}
  \sigma(0,W,L \to \infty) \propto |W-W_c|^{\nu(d-2)}.
  \label{eq:sigmascaling2}
\end{equation}
To find a scaling form for the conductivity on the Weyl-semimetal side of the transition, \textcite{RoyDasSarma2016c} consider the frequency-dependent conductivity (which is why we here write $\omega$ instead of $E$).
In the clean limit, the frequency-dependent conductivity $\sigma \propto \omega^{d-2}$ (which gives $\sigma \propto \omega$ for a Weyl semimetal, a result that \onlinecite{HosurVishwanath2012} confirm also for weak disorder).
Expecting that this small-$\omega$ scaling persists near the transition, one sets ${\mathcal{F}_\sigma}(|W-W_c|^{\nu} L,|W-W_c|^{-\nu z} \omega) \propto (|W-W_c|^{-\nu z} \omega)^{d-2}$ for $|W-W_c|^{\nu} L \to \infty$, $|W-W_c|^{-\nu z} \omega \to 0$, which gives the scaling form
\begin{equation}
  \sigma(\omega,W) \propto \omega^{d-2} |W-W_c|^{\nu(1-z)(d-2)}.
  \label{eq:sigmascaling3}
\end{equation}
A different scaling form $\sigma(0,W) \propto |W-W_c|^{2\nu (z-1)}$ has been proposed by \textcite{LiuShindou2016}.
This scaling form is consistent with numerical simulations of the same authors, but inconsistent with Eq.~\eqref{eq:sigmascaling3} and with the numerical simulations of \citet{SbierskiBrouwer2014a,SbierskiBrouwer2015a}, which indicate that $\sigma(0,|W-W_c|) = 0$ on the semimetal side of the transition, ignoring rare-region effects.

Detailed calculations of the conductance and Fano factor near the transition were performed by \textcite{SbierskiBrouwer2015a} using the Landauer-B\"uttiker approach.
Unlike \textcite{SbierskiBrouwer2014a}, \textcite{SbierskiBrouwer2015a} consider a random potential with delta-function correlations, see Eq.~\eqref{varianceU}, and relied on the ultraviolet cut-off to regularize the theory at short distances, which made it possible to access larger system sizes than in \textcite{SbierskiBrouwer2014a}.
Although conductivity calculations with the random potentials \eqref{varianceU} and \eqref{eq:UK} are qualitatively similar, they differ in the precise value $W_c$ of the critical disorder strength separating the semimetal and diffusive-metal regimes.
To find the critical exponent $\nu$, \textcite{SbierskiBrouwer2015a} relied on the finite-$L$ scaling of the conductance $g(0,W,L)$, see Eq.~\eqref{eq:gscalinggeneral}.
Numerical calculations for aspect ratios $r=5$ and $r=7$ showed an excellent scaling collapse, yielding the critical exponent $\nu = 1.47 \pm 0.03$.
A similar analysis for the shot noise gave a consistent, but less accurate estimate of $\nu$.

The dynamical exponent $z$ can be obtained from a scaling analysis of the conductivity at finite energy $E$ at the critical disorder strength $W=W_c$, see Eq.~\eqref{eq:sigmascaling1}.
Such power-law scaling was observed by \textcite{SbierskiBrouwer2015a} for slightly more than one order of magnitude in $E$, leading to the critical exponent $z = 1.49 \pm 0.02$, see Fig.~\ref{fig:zscaling}.
The scaling breaks down at larger energies, indicating a departure from the critical regime and a crossover to the dependence $\sigma \propto E^2$ from Drude theory.

\begin{figure}[t!]
  \centering
  \includegraphics[width=0.38\textwidth]{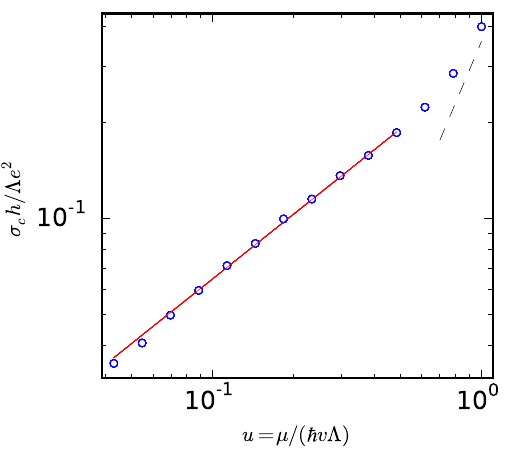}
  \caption{Scaling of the conductivity $\sigma_{c}$ for a single Weyl cone with critical disorder strength $W = W_{c}$ vs.\ chemical potential $\mu$.
  The solid line is a power-law fit to $\sigma_{c} \propto \mu^{1/z}$ with $z = 1.49 \pm 0.02$.
  The dashed line indicates a $\sigma \propto \mu^2$ power law as expected from Drude transport theory when critical scaling breaks down.
  Conductivity and energy are measured in units of an ultraviolet cut-off $\Lambda$.
  Figure taken from \onlinecite{SbierskiBrouwer2015a}.}
  \label{fig:zscaling}
\end{figure}

The value for $\nu$ found by \textcite{SbierskiBrouwer2015a} from conductivity calculations with Gaussian disorder is not consistent with values obtained from density of states calculations: \textcite{PixleyDasSarma2016d} consider binary disorder, which has the least rounding from rare regions, and find $\nu=1.01\pm 0.06$; \textcite{KobayashiHerbut2014} report $\nu = 0.92 \pm 0.13$ for $W \downarrow W_c$ and $\nu = 0.81 \pm 0.21$ for $W \uparrow W_c$ from the scaling behavior of the density of states in tight-binding models.
(Density of states calculations with a larger uncertainty are reported in \onlinecite{PixleyDasSarma2016b}, who find $\nu \in [0.9,1.5]$ for box disorder and $\nu \in [0.9,1.4]$ for Gaussian disorder.)
As discussed in Sec.~\ref{RGsec}, the exponent obtained from density-of-states calculations is consistent with the analytical result $\nu = 1$ from one-loop $\varepsilon$-expansion, but neither the exponent $\nu$ of \textcite{SbierskiBrouwer2015a} nor the exponents $\nu$ obtained from density-of-states calculations are consistent with the two-loop analytical results~\cite{SyzranovRadzihovsky2016a,RoyDasSarma2016a}.
The value for $z$ obtained by \textcite{SbierskiBrouwer2015a} is in agreement with \textcite{BeraRoy2016,KobayashiHerbut2014,LiuShindou2016,PixleyDasSarma2016b}, who find $z = 1.42 \pm 0.05$, $z = 1.5 \pm 0.1$, $z = 1.53 \pm 0.03$, $z = 1.46 \pm 0.05$, all from numerical calculations of the density of states of lattice models.

\subsubsection{Wavepacket dynamics}
A qualitatively different way to show that disorder is irrelevant in Weyl semimetals for weak disorder strengths is taken by \textcite{KobayashiOhtsuki2020}.
For lattice models of a Dirac semimetal and a Weyl semimetal, a wavepacket launched at time $t=0$ is found to have a component that travels ballistically, with a velocity that decreases upon approaching the disorder-induced semimetal--diffusive metal phase transition.
At time $t=0$, the wavepacket is launched with a well-defined spinor structure, which gives it a well-defined propagating direction.
For disorder close to the transition, the wavepacket still moves ballistically, but disperses.
Additional calculations of the momentum-resolved density of states show that the linear dispersion persists up to the transition point, where the dispersion slightly curves upwards (suggestive of $\varepsilon \propto k^{\alpha}$ with $1 < \alpha < 2$) and blurs at higher energies.

\textcite{KobayashiHerbut2014} propose a scaling function for the mean square displacement $\langle r^2(t,E) \rangle$ of a wavepacket at energy $E$,
\begin{equation}
  \langle r^2 \rangle = \xi^{2} f(\xi^{-z} t,\xi^z E).
\end{equation}
On the metallic side, wavepackets diffuse, \emph{i.e.}, $\langle r^2 \rangle = D(E) t$ for large $t$.
With $\xi \propto |W-W_c|^{-\nu}$, for a wavepacket at energy $E = 0$, one therefore finds $D(0) \propto |W-W_c|^{\nu(z-2)}$.
At the transition point, $\langle r^2(t,0) \rangle$ must be independent of $W-W_c$, which requires that $f(t \xi^{-z},E \xi^z) \propto (\xi^{-z} t)^{2/z}$ for $\xi^{-z} t \to \infty$ and $\xi^z E\to 0$.
It follows that $\langle r^2(t,0) \rangle \propto t^{2/z}$, which signals superdiffusive behavior.
The superdiffusive behavior could not be conclusively confirmed in the numerical study of \textcite{KobayashiOhtsuki2020}.

\subsection{Large disorder strength and Anderson localization}
\label{sec:III.K}

Wavefunction localization properties can be inferred from the localization length of a quasi-one-dimensional geometry, which can be calculated numerically efficiently using the transfer-matrix approach~\cite{MacKinnonKramer1981a,PichardSarma1981}.
In a quasi-one-dimensional setting (length $L$ much larger than width $\mathcal{W}$), the localization length is defined from the scaling of the largest transmission eigenvalue $T_{\mathrm{max}} = \max_{j} T_j$ with length $L$,
\begin{equation}
  T_{\mathrm{max}} = \frac{1}{\cosh^2(L/\xi_{\mathrm{loc}})}.
  \label{eq:Tmax}
\end{equation}
The scaling of the localization length $\xi_{\mathrm{loc}}$ with the sample width $\mathcal{W}$ distinguishes between localized and diffusive behavior: An increase of $\xi_{\mathrm{loc}}/\mathcal{W}$ with $\mathcal{W}$ is indicative of a diffusive metallic phase, a decrease is indicative of a localized phase, and $\xi_{\mathrm{loc}}/\mathcal{W}$ independent of $\mathcal{W}$ signals a critical phase.
For comparison: In the absence of disorder, a single Weyl node has $\xi_{\mathrm{loc}} \to \infty$ at zero energy for periodic boundary conditions, but $\xi_{\mathrm{loc}} = \mathcal{W}/(\sqrt{2} \pi)$ for antiperiodic boundary conditions in both transverse directions, reflecting the presence of a finite conductance, but no conductivity at zero energy, see Eq.~\eqref{eq:g0}.

Consistent with this scenario, \textcite{ChenXie2015} and \textcite{LiuShindou2016} both observe that the ratio $\xi_{\mathrm{loc}}/\mathcal{W}$ increases with $\mathcal{W}$ in the Weyl semimetal and diffusive metal regimes, whereas $\xi_{\mathrm{loc}}/\mathcal{W}$ is approximately constant upon increasing $\mathcal{W}$ at a critical disorder strength separating these regimes, see Fig.~\ref{fig:liu2016}.
These transfer-matrix results are obtained for a lattice model of a layered Weyl semimetal built from a stack of Chern insulators with an uncorrelated, on-site disorder potential.
Upon further increasing the disorder strength, the diffusive-metal phase gives way to an Anderson localized phase, which can be diagnosed with the same method as described above.
The transition to the Anderson localized phase was also investigated through calculations of the typical density of states on large sizes using KPM and the inverse participation ratio on small sizes using exact diagonalization in a lattice model of Weyl semimetal with broken inversion symmetry and 8 Weyl cones~\cite{PixleyDasSarma2015}.
In contrast to the scaling exponents at the semimetal-diffusive metal transition, \textcite{PixleyDasSarma2015} confirmed that the critical exponents for the transition into the Anderson localized phase are the ones known from the conventional Wigner-Dyson symmetry classes~\cite{BelitzKirkpatrick1994,EversMirlin2008}.

\begin{figure}[t!]
  \centering
  \includegraphics[width=0.38\textwidth]{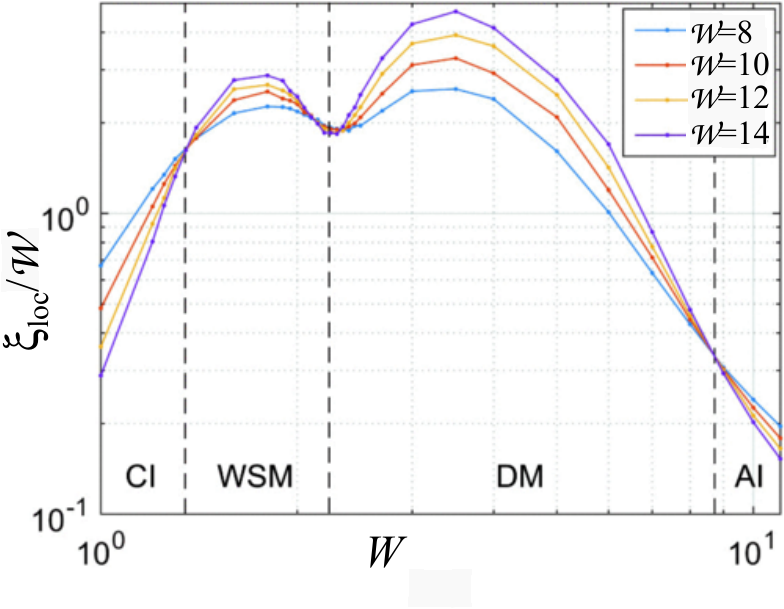}
  \caption{The ratio $\xi_{\mathrm{loc}}/\mathcal{W}$ of localization length and system width $\mathcal{W}$ for a stack of coupled Chern insulators with an uncorrelated, on-site potential uniformly distributed in $[-W/2,W/2]$.
  The ratio $\xi_{\mathrm{loc}}/\mathcal{W}$ decreases with $\mathcal{W}$ for the Chern insulator (CI) and Anderson insulator (AI) phases for weak and strong disorder, whereas $\xi_{\mathrm{loc}}/\mathcal{W}$ increases with $\mathcal{W}$ in the Weyl semimetal (WSM) and diffusive metal (DM) phases at intermediate disorder.
  Figure adapted from \onlinecite{LiuShindou2016}.
  \label{fig:liu2016}}
\end{figure}

In later work, \textcite{ShapourianHughes2016,SuWang2017,WuXie2017} observe that instead of a single critical disorder strength at which $\xi_{\mathrm{loc}}/\mathcal{W}$ is $\mathcal{W}$-independent, the transition between the Weyl semimetal and the diffusive metal contains two such fixed points, separated by a narrow range of disorder strength for which $\xi_{\mathrm{loc}}/\mathcal{W}$ shows a weak decrease with $\mathcal{W}$.
(A hint of this behavior can also be seen in the localization-length data of \onlinecite{LiuShindou2016}, see Fig.~\ref{fig:liu2016}.)
This is interpreted as an intermediate anomalous insulating state separating the semimetallic and diffusive metallic phases.
The putative insulating state has a finite, but non-quantized Hall conductivity $\sigma_{xy}$~\cite{ShapourianHughes2016}.
The existence of this intermediate insulating phase has not been confirmed using other approaches and even within the transfer matrix approach it is not seen for all models~\cite{ShapourianHughes2016,ChenXu2018}.
We note that an insulating phase is fundamentally ruled out in models without internode scattering and that a weak decrease of $\xi_{\mathrm{loc}}/\mathcal{W}$ with $\mathcal{W}$ does not necessarily imply that the conductance $g \to 0$ in the limit of large $L$ and $\mathcal{W}$, which is the necessary requirement for an insulating phase.

\subsection{Dirac semimetals realized as a topological transition}
\label{sec:3DTIs_to_DSM}
In the clean limit, it has been well understood that Dirac semimetals with an odd number of Dirac cones (even a single one) can be realized at the critical point separating trivial and topological insulating phases in two and three dimensions~\cite{Murakami2007}.
Also in the clean limit, if we then break inversion or time-reversal symmetry, this critical point can broaden into a Weyl semimetal phase~\cite{WanSavrasov2011,LiuVanderbilt2014}.

Introducing disorder to these problems is particularly interesting as perturbatively this Dirac semimetal critical point is stable and remains a line that separates topological and trivial phases.
In this case, the disorder-driven transition sits as a tricritical point linking topological and trivial insulator phases (or weak topological insulator with disorder) with a diffusive metal phase, as explored in \textcite{KobayashiImura2013,KobayashiHerbut2014,SbierskiBrouwer2014b}, see Fig.~\ref{fig:TI_phase_diagram}.
As shown in \textcite{SbierskiBrouwer2014b}, the phase boundary marking the perturbative Dirac semimetal line agrees with the perturbative self-consistent Born calculations of Sec.~\ref{sec:SCBA}, and hence is consistent with the perturbative picture of the transition.
This demonstrates the presence of insulator to metal transitions that can also be topological, as well as a realization of the disorder-driven semimetal to diffusive metal transition.
\textcite{KobayashiHerbut2014} observed universal scaling of the density of states (as described in Sec.~\ref{scalingDoS}) through KPM calculations on $200^3$ sized systems but only averaged over two samples.

\begin{figure}
  \centering
  \includegraphics[width=1.0\hsize]{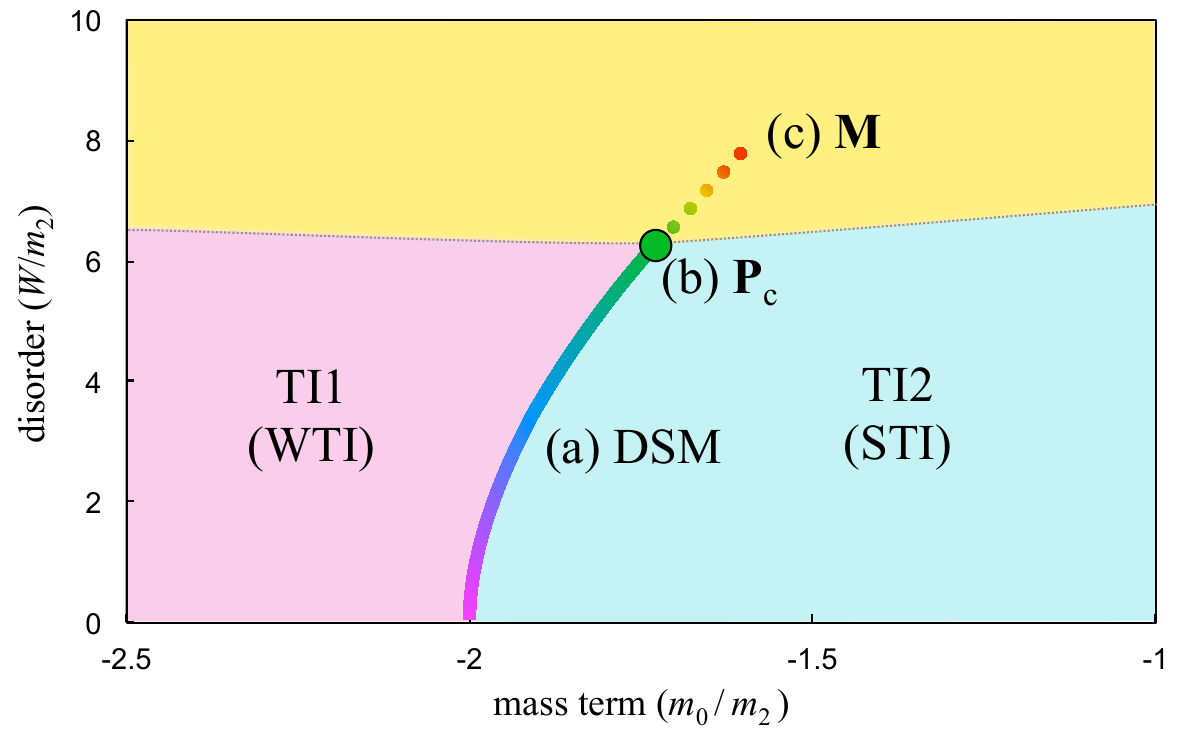}
  \caption{\small \label{fig:TI_phase_diagram} Phase diagram of disordered three-dimensional topological insulators as a function of the band ``mass'' terms ($m_0$ and $m_2$) and the disorder strength ($W$) that is consistent with a perturbatively stable Dirac semimetal (DSM) line, taken from \onlinecite{KobayashiHerbut2014} and first obtained in \textcite{KobayashiImura2013} through conductance calculations.
  The TI1 denotes a weak topological insulator in the presence of disorder, strictly speaking it is topologically trivial.
  The perturbatively stable Dirac semimetal line then ends at a tricritical point that is governed by the semimetal to diffusive metal critical point.
  See Sec.~\ref{sec:rare-region-conductivity} for the non-perturbative effects on this phase diagram.}
\end{figure}

\subsection{Vector potential disorder}

The scalar disorder potential $V(\vex{r})$ in Eq.~\eqref{H} multiplies the identity matrix $\sigma_0$.
If we focus on a single Weyl node, $\sigma_0$ and the three Pauli matrices form a basis for all Hermitian $2\times 2$ matrices.
Writing $U_0(\vex{r})=V(\vex{r})$, we can therefore express the most general local Hermitian disorder potential as
\begin{equation}
  u(\vex{r}) = U_0(\vex{r}) \sigma_0 + \sum_{i=x,y,z} U_i(\vex{r}) \sigma_i = U_\mu(\vex{r})\sigma_\mu.
  \label{eq:Uvec}
\end{equation}
Such vector-potential disorder was studied extensively in the case of a two-dimensional Dirac cone and we refer to \textcite{EversMirlin2008} for a review.
Below, we discuss vector-potential disorder in a Weyl semimetal in three dimensions and its effect on the semimetal--diffusive metal transition.

Generalizing Eq.~\eqref{varianceU}, we take each of the components $U_{\mu}(\vex{r})$ to have a Gaussian white-noise distribution with zero mean and variance $\gamma_{\mu}$,
\begin{equation}
  \overline{U_{\mu}(\vex{r}) U_{\nu}(\vex{r}')} =
  \delta_{\mu\nu} \gamma_{\mu} \delta(\vex{r}-\vex{r}').
\end{equation}

Extending the one-loop scaling analysis of \textcite{SyzranovGurarie2015} to the more general disorder of the form \eqref{eq:Uvec}, \textcite{SbierskiBrouwer2016} find coupled scaling equations for the scale-dependent disorder strengths $\hat \gamma_{\mu}(l)$ for $d=3$, generalizing Eq.~\eqref{gammaflow1} to the case of vector-potential disorder,
\begin{align}
  \partial_l \hat \gamma_0 =&\, - \hat \gamma_0 + \hat \gamma_0 \left(\hat \gamma_0 + \sum_{j=x,y,z} \hat \gamma_j\right),
  \label{eq:gammaflowvec1} \\
  \partial_l \hat \gamma_i =&\, - \hat \gamma_i - \frac{1}{3}
  \hat \gamma_i
  \left( \hat \gamma_0 + 2 \hat \gamma_i - \sum_{j=x,y,z} \hat \gamma_j \right).
  \label{eq:gammaflowvec2}
\end{align}
According to Eqs.~\eqref{eq:gammaflowvec1} and \eqref{eq:gammaflowvec2}, weak vector-potential disorder is irrelevant, just like weak scalar disorder.
Indeed, one easily verifies that the perturbative Imry-Ma scaling arguments of Sec.~\ref{scalingImryMa} directly carry over to the vector-potential case.
This does not apply to the corrections at strong disorder.
This already follows from the simple observation that a large enough scalar potential fluctuation will always generate a carrier density at the Weyl point, whereas a large but slowly varying vector potential merely shifts the location of the Weyl point, but has no effect on the density of states.
This expectation is confirmed by the scaling equations \eqref{eq:gammaflowvec1} and \eqref{eq:gammaflowvec2}: If there is vector-potential disorder with a single component $\gamma_i$ only, the perturbative scaling equation \eqref{eq:gammaflowvec2} predicts that the stability of the weak-disorder fixed point is increased at quadratic order, suggesting the absence of a disorder-induced transition to a diffusive metal phase at strong disorder.
On the other hand, for vector-potential disorder with two nonzero components, the transition to the diffusive-metal phase is governed by two-loop terms, which are not included in the scaling equations \eqref{eq:gammaflowvec1} and \eqref{eq:gammaflowvec2}, whereas vector-potential disorder with three nonzero components or disorder that contains a scalar component always comes with a transition to a diffusive-metal phase for strong disorder.

These predictions are confirmed by numerical transport and density-of-states calculations~\cite{SbierskiBrouwer2016}.
For the case of vector-potential disorder with two independent components, which could not be decided by the one-loop scaling equations, \textcite{SbierskiBrouwer2016} also observes a disorder-induced transition to a diffusive metal phase.

A lattice version of vector potential disorder was considered by Chen \emph{et al.}~\cite{ChenXu2018}, who performed localization-length calculations for a two-band lattice model with on-site disorder, which has the same long-wavelength structure as the continuum model studied by \textcite{SbierskiBrouwer2016}.
Like \textcite{SbierskiBrouwer2016}, the lattice model of \textcite{ChenXu2018} shows a qualitative difference between one, two, and three statistically independent disorder components (referred to as ``intra-orbital'' and ``inter-orbital'' disorder in \onlinecite{ChenXu2018}).
However, since the disorder in the lattice model is short-range, it also has internode scattering, so that the Weyl semimetal phase is unstable in the strong-disorder limit in all cases.

A qualitative difference between vector-potential disorder and scalar disorder was also found by \textcite{BrillauxFedorenko2019}.
These authors study disorder with power-law spatial correlations, $\overline{U(\vex{r}) U(\vex{r}')} \sim |\vex{r}-\vex{r}'|^{-a}$.
For scalar correlated disorder, \textcite{LouvetFedorenko2017} found that such correlated disorder is always relevant if $a < 2$, whereas for $2 < a < a_{\mathrm{c}} \approx 2.7$ there is a disorder-induced phase transition, but governed by a different, ``long-range'' fixed point than the fixed point that governs the disorder-induced phase transition to a diffusive metal for short-range disorder.
The renormalization-group analysis of \textcite{BrillauxFedorenko2019} finds that there is no such dependence on the correlation exponent $a$ for vector-potential disorder: weak vector-potential disorder is always irrelevant, even if it has long-range correlations.
Intuitively, this is consistent with the arguments presented above: The effect of a slowly varying scalar potential on the density of states at the Weyl point increases if its variations are slower, whereas a slowly varying vector potential can be gauged away and has little effect on physical observables.

\subsection{Multifractality \label{sec:MFC}}

In the presence of disorder, a single-particle eigenstate wave function can be characterized as extended, Anderson localized, or quantum critical.
A very useful diagnostic is multifractal analysis~\cite{EversMirlin2008}, reviewed briefly here.
For an eigenstate $\psi_a(\vex{r})$, one coarse-grains the associated probability density over a $d$-dimensional box of size $b$ chosen larger than any microscopic length scale (such as the magnetic length in a Landau level).
Then, one defines the inverse participation ratio (IPR)
\begin{equation}\label{eq:IPRDef}
  P_q \equiv \sum_{n} \mu_n^q,
  \quad
  \mu_n
  \equiv
  \int_{B_n} d^d\vex{r} \left|\psi_a(\vex{r})\right|^2,
\end{equation}
where $B_n$ denotes the $n^{\mathrm{th}}$ box.
The IPR for a particular eigenstate (in a fixed disorder realization) is expected to scale as
\begin{equation}
  P_q \sim \left({b}/{L}\right)^{\tau(q)},
\end{equation}
where $b$ is the box size, $L$ is the system size, and the \emph{multifractal spectrum} is encoded in the exponent
\begin{equation}\label{eq:tauqDef}
  \tau(q) = d_q (q - 1),
\end{equation}
where $d_q$ denotes the $q^{\mathrm{th}}$ \emph{R\'enyi dimension}, which satisfies $0 \leq d_q \leq d$.
Anderson localized (extended) states have $d_q = 0$ ($d_q = d$).
Quantum-critical eigenstates at an Anderson metal-insulator transition (e.g., mobility edge) are instead characterized by the universal set of moment-dependent exponents $\{d_q\}$.

For a weakly multifractal state (or the exactly solvable zero-energy eigenstates of certain topological phases, Sec.~\ref{sec:TSCSSE=0}), the R\'enyi dimension is linear in $q$,
\begin{equation}\label{eq:RenyiqDef}
  d_q = d - \theta \, q,
\end{equation}
where $\theta$ is a universal coefficient at the transition.
At the integer quantum Hall plateau transition, for example, the $\tau(q)$ spectrum is well approximated by a parabola with $d = 2$ and $\theta \simeq 0.25$~\cite{Huckestein1995,EversMirlin2008,PuschmannEvers2021}.
By contrast, weakly disordered 2D systems in the standard Wigner-Dyson classes appear quantum critical in finite size, with a multifractal curvature determined by the dimensionless conductance $\bar{G} \equiv G h / e^2$,
\begin{equation}\label{eq:thetaG}
  \theta(\bar{G}) = {1}/{(\beta \pi \bar{G})},
\end{equation}
where $\beta \in \{1,2,4\}$ for the orthogonal AI, unitary A, and symplectic AII classes, respectively~\cite{Efetov1999}.
Eq.~\eqref{eq:thetaG} holds for weak fractality, $\bar{G} \gg 1$.

Eigenstates near the Weyl point of a disordered Weyl semimetal tuned to the transition are also predicted to be multifractal; a two-loop $d = 2 + \epsilon$ expansion calculation gives~\cite{Foster2012,SyzranovRadzihovsky2016b}
\begin{equation}
  \theta(\epsilon) = {3 \epsilon^2}/{8}.
\end{equation}

\ifSubfilesClassLoaded{%
\bibliography{master}
}{}

\end{document}

\ifSubfilesClassLoaded{%
\setcounter{section}{3} }{}

\section{Rare Regions, Bound States, and Avoided Criticality}
\label{sec:rare-regions-avoided-criticality}

In Sec.~\ref{sec:dos-transport} we discuss perturbatively weak disorder, considering only its typical configurations and thereby neglecting rare regions of the random potential, which show up as non-perturbative effects.
There is a long history of studying rare, atypical disorder configurations in the context of conventional two- and three-dimensional semiconductors; these rare configurations naturally appear in the density of states as ``Lifshitz tails'' ($\rho_{\text{Lifshitz}}(E)\sim\exp(-c|E|^{2-d/2})$~\cite{VanMieghem1992,ZittartzLanger1966,SyzranovRadzihovsky2018}), localized states that principally lie outside of a band~\cite{Lifshitz1964,ZittartzLanger1966,HalperinLax1966}.
These further arise as instanton configurations in a field-theoretic description~\cite{Cardy1978,Yaida2016}.
As one tunes the energy from within a Lifshitz tail up to the band, in 3D one goes through a mobility edge.
At this mobility edge the typical size of an exponentially localized state diverges and asymptotic methods used to compute Lifshitz tails fail.

Rare regions of the random potential induce bound states of electrons in the regions with atypical potential wells.
The classic lesson from a bound-state problem is simple: a sufficiently deep potential well can pull a localized level out of the continuum.
In a gapped material, this places a state inside the gap, and disorder can create rare spatial regions that look like such wells.
Given an extensive system, these rare regions occur at nonzero density, even when they are exponentially unlikely locally.

Lifshitz observed that the spectral edge of a disordered system is controlled by these non-perturbative rare fluctuations, rather than by typical disorder configurations.
The resulting density of states is exponentially small and \emph{nonanalytic} in the disorder strength, and therefore cannot be accounted for using the perturbative methods used in \cref{sec:dos-transport}.
Instead, it is naturally described by non-perturbative bound-state methods, instanton field theory, and exact numerical methods.
In this case, the resulting wavefunction is exponentially bound, $\sim e^{-|\mathbf{r}-\mathbf{r}_0|/\xi_{\mathrm{loc}}(E)}$, to a location $\mathbf{r}_0$, where the disorder potential is strong.
Such states are Anderson-localized and do not contribute to transport, inducing a mobility edge that separates localized and delocalized states as depicted in Fig.~\ref{fig:lifshitz-weyl-tail-placeholder}(a).

A gapless Weyl system is quite distinct, as there is no full band gap, only a nodal point, where the clean density of states vanishes in a power law fashion.
The schematic comparison in Fig.~\ref{fig:lifshitz-weyl-tail-placeholder}(b) is meant to make this connection explicit: each side of the Weyl node behaves like a spectral edge with $\rho(E)\propto |E|^2$, while disorder fills in the nominally empty side with an exponentially small density of states.
However, in this case, due to the absence of a gap these low energy states are power-law quasi-localized, falling off from the rare region like $|\psi(\mathbf{r})|\sim 1/|\mathbf{r}-\mathbf{r}_0|^2$.
As a result, these states are \emph{not} Anderson localized, and their overlap allows tunneling between rare regions with an amplitude that scales like $\sim 1/|\mathbf{r}_1-\mathbf{r}_2|^2$.
These quasi-localized, low-energy states have eigenvalues that follow random matrix theory level statistics at weak disorder~\cite{PixleyDasSarma2016c}, consistent with their not being Anderson localized.
In a related model, on the Dirac semimetal line of a 3D topological insulator, the rare states give a finite DC conductivity~\cite{FuPixley2024}.

The standard derivation of Lifshitz tails~\cite{Lifshitz1964,HalperinLax1966} relies on two assumptions that fail at a Weyl node: (i) $n$ distinct wells give $n$ localized trial wave functions and hence, variationally, $n$ states below the band edge (requiring a bounded-from-below spectrum), but a Weyl node lies inside a spectrum that is unbounded on both sides; (ii) these must die off fast enough to be approximately orthogonal, whereas at a Weyl node the $1/r^2$ tails~\cite{NandkishoreSondhi2014} decay too slowly for the states to be considered independent.
Nonetheless rare regions do fill in the density of states~\cite{NandkishoreSondhi2014,SyzranovRadzihovsky2018}, through a fine-tuned zero mode (Sec.~\ref{sec:boundstates}) and an instanton saddle (Sec.~\ref{sec:instanton_fluctuations}).

In Sec.~\ref{sec:dos-transport}, RG, SCBA, and the Imry-Ma argument (Secs.~\ref{RGsec}, \ref{sec:SCBA}, and \ref{scalingImryMa}) predict a disorder-driven critical point at finite disorder.
However, for short-range scalar disorder with an unbounded distribution, rare regions make the nodal density of states nonzero for arbitrarily weak disorder.
This was first predicted at the saddle-point level, Eq.~\eqref{eq:theory_rare_rho0}~\cite{NandkishoreSondhi2014}, and it survives fluctuations about the instanton, Eq.~\eqref{eq:raredos_fluc}~\cite{WilsonInPrep2026}.
A nonzero $\rho(0)$ cuts off the diverging correlation length~\cite{Gurarie2017} and sets a crossover scale $E^*$ (Sec.~\ref{sec:AQCP}), above which the critical scaling of Sec.~\ref{sec:dos-transport} remains visible.
The quantum critical point is thus avoided, as first seen numerically~\cite{PixleyDasSarma2016c,PixleyDasSarma2016d}.
What remains to be shown analytically is the fate of the typical density of states and of the nodal conductivity (numerics find the latter nonzero~\cite{FuPixley2024}), and avoidance for bounded distributions, where numerics suggest it can be tuned but not eliminated~\cite{PixleyDasSarma2016d}.
Arguments that $\rho(0)$ instead vanishes~\cite{BuchholdAltland2018b,BuchholdAltland2018a} are addressed in Secs.~\ref{sec:levinson}, \ref{sec:two_impurities}, and~\ref{sec:instanton_fluctuations}.
For long-range or Coulomb disorder (Sec.~\ref{sec:long-range-coulomb-disorder}) the density of states is nonzero even without rare states~\cite{Skinner2014}.

\begin{figure}[t!]
  \centering
  \includegraphics{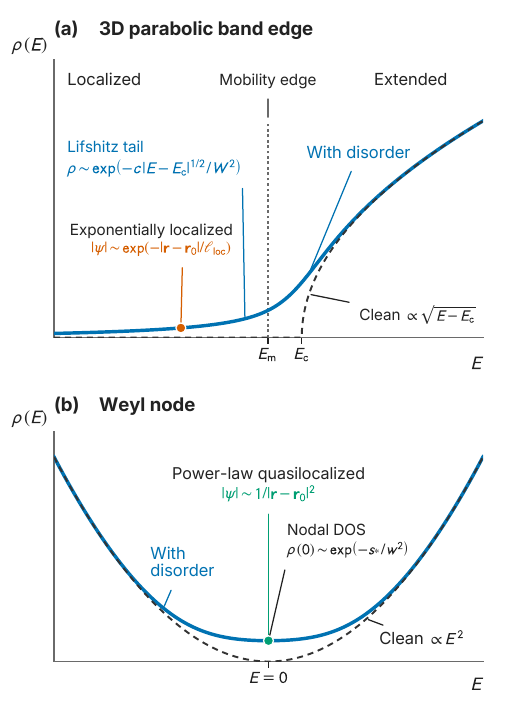}
  \caption{(a) At a conventional three-dimensional band edge, disorder produces an exponentially small Lifshitz tail of exponentially localized states, separated from the extended states by a mobility edge $E_m$.
  (b) At a Weyl node the clean density of states vanishes as $E^2$ (dashed); rare regions produce a nonzero nodal density of states, $\rho(0)\sim e^{-s^*/w^2}$, from power-law quasilocalized states that are not Anderson localized, and there is no mobility edge.}
  \label{fig:lifshitz-weyl-tail-placeholder}
\end{figure}

The implications of non-perturbative effects on Fermi arc surface states are discussed in Sec.~\ref{sec:Fermiarcs_non-perturbative}, and the stability of rare eigenstates in a weak magnetic field and their effect on the chiral anomaly in Sec.~\ref{sec:RRanomaly}.

\subsection{Nodal bound states, resonances, and Levinson's theorem}
\label{sec:boundstates}

The inclusion of an impurity potential and its effects on the density of states are naturally captured by the Green's function.
Given a clean, lattice Hamiltonian $H_0$, the free (retarded) Green's function is $G_0 = (\omega + i 0^+ - H_0)^{-1}$, and the inclusion of an impurity potential $H = H_0 + V$ leads to the Dyson equation
\begin{equation}
  G = G_0 + G_0 V G, \label{eq:dyson}
\end{equation}
which we formally simplify with the $T$-matrix
\begin{equation}
  T = V(1 - G_0 V)^{-1}, \label{eq:tmatrix}
\end{equation}
so that $G = G_0 + G_0 T G_0$.
In this formulation, $T$ becomes the object which contains the poles associated with impurity states and resonances: if those poles obtain an imaginary part, that is their inverse lifetime.

This formulation is useful for impurity calculations~\cite{BalatskyZhu2006}, and for a point impurity $V = V_0 \delta(\mathbf r)$ we obtain
\begin{equation}
  T(\omega) = V_0 (\openone - V_0 g_0(\omega))^{-1}, \quad g_0(\omega) = \sum_{\mathbf{k}} G_0(\omega, \mathbf k),
\end{equation}
along with the pole condition $g_0(E_b) = 1/V_0$.
This story will not change for Weyl and Dirac semimetals (aside from $T$ and $g_0$ having spinor structure).

With this machinery in place, the following subsections show how the poles of $T$ are impurity bound states or resonances in two and three dimensions, and how they are counted.

\subsubsection{Two dimensions}

The two-dimensional Dirac cone has a local Green's function
\begin{equation}
  g_0(\omega) = -\frac{\omega}{2\pi v^2}\left[\ln\frac{v\Lambda}{|\omega|} + \frac{i\pi}{2}\,\mathrm{sgn}\,\omega\right],
\end{equation}
with $\Lambda$ an ultraviolet momentum cutoff, so the pole condition $g_0(\Omega) = 1/V_0$ implies a resonance at an energy $\Omega$ such that $\Omega\ln(v \Lambda/|\Omega|) = -2\pi v^2/V_0$ with a half-width $\Gamma \simeq \pi |\Omega|/ [2\ln(v\Lambda/|\Omega|)]$~\cite{BalatskyZhu2006,WehlingBalatsky2014}.
In the limit $V_0\rightarrow\infty$ the resonance approaches the node, $\Omega\rightarrow 0$, and the relative width $\Gamma/|\Omega|$ vanishes only logarithmically.
At $\Omega = 0$, the state decays as $1/r$ and is hence not normalizable.
A vacancy in graphene can realize this limit~\cite{PereiraCastroNeto2006,UgedaGomezRodriguez2010}.
However, as we will see, the three-dimensional case differs and a well of finite depth can bind a normalizable zero mode.

\subsubsection{Three dimensions}
\label{sec:boundstates3D}

We now consider the bound state problem for Weyl fermions in three dimensions.
We follow \textcite{NandkishoreSondhi2014}, which studied the effect of a spherical potential well given by $V(\vex{r})=V_0\Theta(R-r)$ of depth $V_0$ and radius $R$.
Thanks to the spherical symmetry, angular momentum remains a good quantum number and we can label the states in terms of energy $E$, total angular momentum $j$ and the projection $j_z$ along the $z$-axis.
The bound state solutions are given by
\begin{equation}
  \psi_{E; n,j,j_z}(r,\theta,\phi) = f_{E,j}(r) \chi^+_{j,j_z}(\theta,\phi) + i g_{E,j}(r) \chi^-_{j,j_z}(\theta,\phi)
\end{equation}
where we introduced the Weyl spinors $\chi^\pm_{j,j_z}$ that are eigenstates of $ \bm \sigma \cdot \vex{L}$, and the orbital angular momentum quantum numbers $\ell^\pm = j \mp \tfrac12$.
For the spherical well, the complete solution demonstrates that bound states will appear at zero energy $E=0$ in each channel $j$ provided the potential well satisfies $J_j(V_0R/\hbar v)=0$, with $J_j$ the Bessel function; for $j=1/2$ this is $V_0R=p\pi\hbar v$ with $p$ a nonzero integer.
In the limit of $r\gg R$, $f_{0,j}(r>R)=0$ and $g_{0,j}(r)\sim 1/r^{j+3/2}$, which leads to the prediction for the leading low energy rare-region induced bound wavefunction $|\psi_{RR}(\vex{r})|\equiv \sqrt{\psi_{E=0,1/2,1/2}(\vex{r})^{\dag}\psi_{E=0,1/2,1/2}(\vex{r})}$ with
\begin{equation}
  |\psi_{RR}(\vex{r})|\sim \frac{1}{r^2},
  \label{eq:RRWF}
\end{equation}
which is normalizable in three dimensions.
These bound state solutions persist when the potential is deformed from a spherical well to a more generic form.
When the bound state condition is not satisfied exactly they become resonances, which keep the $1/r^2$ form for $r\ll\hbar v/|E|$.
\subsubsection{Examples of exact Weyl and Dirac zero modes}

One of the first examples of a bound state at the nodal point of a Weyl problem was provided by Loss and Yau, in work motivated by the stability of the one-electron atom in a magnetic field~\cite{FrohlichLoss1986,LossYau1986}. In this construction the potential $V(r) = -3/(1+r^2)$ admits a zero-energy solution

\begin{equation}
  \left[-i\bm \sigma \cdot \nabla + V(r)\right]\psi
  =
  \left(-i\bm \sigma \cdot \nabla - \frac{3}{1+r^2}\right)\psi
  =
  0,
\end{equation}
with
\begin{equation}
  \psi = \frac{1 + i \bm \sigma \cdot \vex{r}}{(1+ r^2)^{3/2}} \phi_0,
\end{equation}
where $\phi_0$ is a constant, normalized spinor.
For our purposes, the important point is the asymptotic form
\begin{equation}
  \psi \sim i\frac{\bm \sigma \cdot \hat{\vex{r}}}{r^2} \phi_0,
  \label{eqn:exactRRWF}
\end{equation}
which is a \emph{normalizable} power-law tail.

The same zero mode can also be phrased in terms of a vector potential~\cite{LossYau1986,SaitoUmeda2012,FrankLoss2022b}. Defining $\vex{s} = \phi_0^\dagger \bm \sigma \phi_0$,
\begin{equation}
  \vex{A}(\vex{r}) = 3\frac{(1 - r^2) \vex{s} + 2 (\vex{s} \cdot \vex{r}) \vex{r} + 2 \vex{s} \times \vex{r} }{(1+r^2)^2},
\end{equation}
such that
\[
  \bm \sigma \cdot (-i\nabla - \vex{A}(\vex{r})) \psi = 0,
\]
gives a magnetic-field configuration that supports a zero-energy state.\footnote{Since $\psi$ is an eigenvector of $\bm \sigma \cdot \vex{A}(\vex{r})$ with eigenvalue $3/(1+r^2)$, this is the same equation as $[-i\bm \sigma \cdot \nabla + V(r)]\psi = 0$.}
Such fields have been studied further and shown to require fine tuning~\cite{BalinskyEvans2001}.

\subsubsection{Levinson theorem and density-of-states accounting}
\label{sec:levinson}

With a localized impurity one can determine the change in the number of states from the argument of the T-matrix determinant,
\begin{equation}
  \Delta N_u(E) = -\frac{1}{\pi}\,\mathrm{Im}\,\ln\det\big[1 - G_0(E+i0^+)\,V_u\big].
\end{equation}
The change in the density of states is its energy derivative, $\Delta\rho_u(E) = \partial_E \Delta N_u(E)$, and for a central well this splits into partial-wave phase shifts, given by the Friedel sum rule~\cite{Friedel1952,Lin2006}
\begin{equation}
  \Delta\rho_u(E) = \frac{1}{\pi}\sum_j (2j+1)\,\partial_E\delta_j(E,u), \label{eq:friedel_dirac}
\end{equation}
where $\delta_j(E,u)$ is the phase shift in the total-angular-momentum channel $j$ for a well of dimensionless strength $u = V_0R/\hbar v$, per Weyl node, with $\delta_j(E,u) = -\arg D_j(E+i0^+,u)$.
Here $D_j$ is the determinant of $1 - G_0V_u$ restricted to a single channel $(j,j_z)$, so that $\det[1-G_0V_u] = \prod_j D_j^{2j+1}$.

There is a particular value of the well depth, $u_c$, with $u_c \neq 0$, such that a zero mode exists (signed, with $u_c > 0$ being barriers and $u_c < 0$ being wells).
\begin{itemize}
  \item At $j = 1/2$, $u_c = \pm\pi, \pm2\pi, \ldots$~\cite{NandkishoreSondhi2014},
  \item At $j = 3/2$, $u_c = \pm 4.4934, \pm 7.7253, \ldots$,
  \item For $j = 5/2$, $u_c = \pm 5.7635, \ldots$.
\end{itemize}
Each root has $2j+1$ states per Weyl node, with $|\psi| \sim r^{-(j+3/2)}$ normalizable states~\cite{PiresLopes2021,Pires2022}.

The key feature at $E = 0$ is that if $u = u_c$ (any of the values above), then the two signed-energy branches of the phase are discontinuous,
\begin{gather}
  \label{eq:levinson_jump}
  \delta_j(0^+,u)-\delta_j(0^-,u) = \begin{cases}\pi, & u = u_c,\\ 0, & \text{otherwise},\end{cases}
  \\
  N_j^{0} = \frac{2j+1}{\pi}\big[\delta_j(0^+,u)-\delta_j(0^-,u)\big].
\end{gather}
This is Levinson's theorem for the massless case and $N_j^{0}$ counts states at $E = 0$~\cite{Lin2006,Pires2022}.

However, most wells are off-critical, with $u = u_c + \Delta u$, and therefore, by Eq.~\eqref{eq:levinson_jump}, contribute nothing to the density of states at $E = 0$.
Each instead forms a resonance of width proportional to $(E_{\mathrm{res}}R/\hbar v)^{2j+1}$ at an energy $E_{\mathrm{res}} \approx (\hbar v/R)\,[2j/(2j+1)]\,\Delta u$.
As $\Delta u$ crosses through zero and changes sign, the width of the resonance tends to zero and the number of states within that width tends to $2j+1$, and the density of states at $E\to0$ tends to a delta function in the coupling and not in the energy,
\begin{equation}
  \frac{2j+1}{\pi}\,\partial_E\delta_j(E,u)\;\xrightarrow[E\to0]{}\;\frac{R}{\hbar v}\,\frac{(2j+1)^2}{2j}\,\delta(u-u_c).
\end{equation}
By Hellmann--Feynman, the resonance slope $2j/(2j+1)$ is the fraction of the zero mode's norm inside the well.

Consider now a dilute collection of spherical wells as in \textcite{PiresLopes2021,Pires2022}, at some density $n_W$ and strength sampled from a distribution $P(u)$, then at first order in $n_W$, we obtain
\begin{equation}
  \delta \rho(0) = n_W \, \frac{R}{\hbar v} \sum_j \frac{(2j+1)^2}{2j} \sum_{u_c^{(j)}} P\big( u_c^{(j)}\big),
\end{equation}
and in the case of the $j=1/2$ root alone, $\delta\rho(0) = 4n_W \frac{R}{\hbar v} P(u_c)$\footnote{\textcite{PiresLopes2021,Pires2022} quote the coefficient $2j+1$ per Weyl node.
The additional factor $(2j+1)/(2j)$ is the Jacobian between the resonance energy and the coupling, $dE_{\mathrm{res}}/du = (\hbar v/R)\,2j/(2j+1)$.}.
This is \emph{non-universal}, depending strongly on the probability of finding wells of the critical depth.
Arriving at this expression requires considering the infinite volume limit before taking the limit of the finite energy smearing to zero; inverting those limits will cause this expression to appear to vanish~\cite{PiresLopes2021}.
This incorrect ordering of limits was done in \textcite{BuchholdAltland2018b,BuchholdAltland2018a} arriving at $\delta \rho(0) = 0$; the argument rests on the claim that an average over well depths does not describe single samples.
However, in the thermodynamic limit wells of every depth occur at a finite density and the number of states in a given energy window is extensive.
This limit will be captured as well for Gaussian correlated disorder when we compute the instanton and its fluctuations (Secs.~\ref{sec:instantons} and~\ref{sec:instanton_fluctuations}).

\subsubsection{Two impurities and the order of limits}
\label{sec:two_impurities}
An example with two point impurities in \textcite{BuchholdAltland2018a} further argues that $\delta \rho(0)=0$.
There, a zero-energy state forms only on the surface $U_1U_2=r^4$ for impurities of strength $U_{1,2}$ separated by $r$, an ``event of measure zero''~\cite{BuchholdAltland2018b}.
However, as with the single well, this is true point-wise and behaves similarly to the above: the finite-energy resonance of the two impurities crosses zero and narrows in width as the couplings cross this surface, giving a delta function when $U_1U_2 = r^4$ rather than in the energy.
As such, averaging over a distribution of $U_1$ and $U_2$ with a finite energy window before shrinking it to zero produces a finite and non-universal $\rho(0)$, for the reason given at the end of Sec.~\ref{sec:levinson}.
On a lattice, a positive lower bound on $\rho(0)$ is rigorous~\cite{ZieglerSinner2018}.

\begin{figure}
  \centering
  \includegraphics[width=0.62\linewidth,viewport=0 0 159 106,clip]{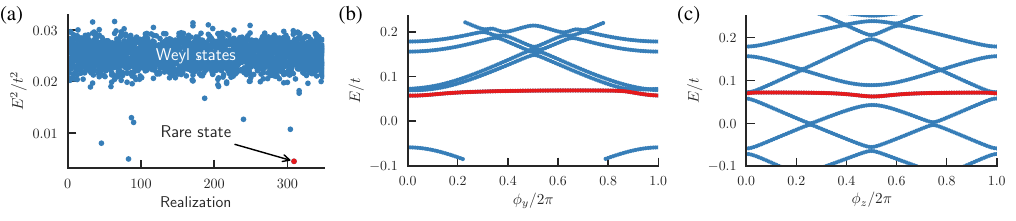}\\
  \includegraphics[width=0.495\linewidth,viewport=159 0 322.5 106,clip]{figures/RareStateBulk.pdf}\hfill
  \includegraphics[width=0.495\linewidth,viewport=322.5 0 487.5 106,clip]{figures/RareStateBulk.pdf}
  \caption{\textbf{Finding rare states in the Weyl model in Eq.~\eqref{two-band-WSM}}: (a) Twisting the boundary conditions using Lanczos on $H^2$ puts the first low energy state at a finite value, which after considering a large number of samples (labeled realizations) allows one to identify the perturbative states and the rare states.
  (b) and (c) Twisting the boundary conditions in the $y$ and $z$ directions respectively.
  The rare state (red) appears at an energy $E/t\approx 0.067$ for the sample indicated in (a) and weakly disperses in both $y$ and $z$ directions.
  Figure taken from \onlinecite{WilsonDasSarma2018}.}
  \label{fig:dispersingrarestates}
\end{figure}
\subsubsection{Finding rare eigenstates and computing their dispersion}
\label{sec:twist_and_raredispersions}
To find a rare eigenstate, we use the methods described below in Sec.~\ref{sec:numericalDOS} to remove leading perturbative corrections, optimize the average over random vectors in the stochastic evaluation of the trace, and twist the boundary conditions.
To describe how we twist the boundary conditions, we focus on one of the dimensions with others following naturally.
For a system with twisted boundary conditions, $\theta$, the wavefunction satisfies $\psi(x+L)=e^{i\theta}\psi(x)$, the phase can be absorbed into the gauge transformation $\tilde \psi(x)=e^{-i\theta x/L}\psi(x)$, where $\tilde \psi(x+L)=\tilde \psi(x)$.
In terms of these gauge-transformed states, the hopping between sites $i$ and $j$ for a lattice model then becomes $t_{ij}=te^{i(x_i-x_j)\theta/L}$.

We sample these eigenstates over a large number of samples at weak disorder.
Most samples yield perturbatively dressed states that are well described by Sec.~\ref{sec:perturbationtheory} and exhibit a peak in their distribution.
The rare eigenstates then land in the tail of this distribution, as clearly seen in Fig.~\ref{fig:dispersingrarestates}.
The dispersion of rare eigenstates can be numerically computed by studying how the energy eigenstates evolve under a twist of the boundary condition.
As shown in Fig.~\ref{fig:dispersingrarestates} when we twist the boundary conditions in either the $y$ or $z$ direction for the Weyl lattice model in Eq.~\eqref{two-band-WSM}, the rare state (red line) appears at low energy and weakly disperses in all directions.

\subsection{Rare region contribution to the low-energy density of states}

\subsubsection{Rare potential fluctuation arguments}

Here we are interested in a contribution to the density of states $\rho(E)$ at energy $E$ that arises from states due to a large random potential fluctuation $V_\ell=\ell^{-d}\int V(\vex{r}) d^d r$, averaged over a scale $\ell$, to be optimized below.
With $V_\ell$ controlled by a Gaussian distribution with variance $W^2(a/\ell)^d$ (set by Eq.~\eqref{varianceU}), $\rho(E)$ is determined by the corresponding probability distribution for $E$, obtained via a sum of kinetic and potential energy balance relation, $\varepsilon_0 a/\ell + V_\ell = E$,
\begin{equation}
  P_{\ell}(E) \propto e^{-\frac{1}{2}(|E|+\varepsilon_0 a/\ell)^2\ell^d/(W^2 a^d)}\;.
  \label{PMaximise}
\end{equation}
The dominant contribution to the density of states $\rho(E)$ is given by \eqref{PMaximise}, with the optimum length scale $\ell_*$ that maximizes $P_{\ell}(E)$, in competition between large scales $\ell$, that lower the zero-point kinetic energy $\varepsilon_0 a/\ell$ and small scales $\ell$, for which potential fluctuations are more probable.

Extending the classic Lifshitz $\varepsilon_k\sim k^2$ (nonrelativistic semiconductor dispersion) analysis to that of linear Dirac dispersion in \textit{subcritical} dimensions, $d < d^{\text{Dirac}}_{lc} = 2$ ($\epsilon\equiv d-2<0$), one finds that the maximum is set by $\varepsilon_0 a/\ell_* =|E|d/|\epsilon|$.
For $d < 2$ this leads to a generalization of the Lifshitz-like form,~\cite{Lifshitz1964,ZittartzLanger1966,HalperinLax1966}
\begin{equation}
  \rho^{d < 2}_{\text{Dirac}}(E) \propto e^{-|E/E_*|^{2-d}},\;\;d<2,
  \label{rhoLowD}
\end{equation}
where $E_*^{2-d} = (|\epsilon|^{|\epsilon|}d^d/2) W^2/\varepsilon_0^{d}$ is a constant, with $E_*$ setting the energy scale of strong disorder~\cite{SyzranovRadzihovsky2015}.
From above we note that $\ell_*(E) = [(2-d)/d]a\varepsilon_0/|E|$ vanishes as the critical dimension $d_{lc} = 2$ is approached from below, indicating a breakdown of the Lifshitz-like regime and that the optimum length scale for $d > 2$ is controlled by the UV cutoff $a$.

In contrast, in \textit{high} dimensions, $d > d_{lc} = 2$, as observed by Syzranov, Gurarie and Radzihovsky (SGR)~\cite{SyzranovRadzihovsky2015}, the DOS behavior is qualitatively distinct from that in the $d<2$ regime~\cite{Lifshitz1964,ZittartzLanger1966,HalperinLax1966}.
The optimum scale $\ell_* = a$ in \eqref{PMaximise} is set by the UV cutoff $a$, that we take to be the disorder correlation length.
This echoes the importance of the critical dimension $d^{\text{Dirac}}_{lc} = 2$ that also appeared in the perturbative analysis of Sec.~\ref{sec:dos-transport}.
In these higher dimensions one thus finds
\begin{equation}
  \rho^{d> 2}_{\text{Dirac}}(0) \propto e^{-\frac{1}{2}\varepsilon_0^2/W^2}\;,\;\; d>2,
  \label{rhoHighD}
\end{equation}
where $\varepsilon_0\sim\hbar v/a$ is a nonuniversal energy scale; the exponent is computed in Sec.~\ref{sec:instanton_calculus}.
This applies to 3D Dirac and Weyl materials, where only the $E=0$ contribution is relevant.

For $E=0$, this nonzero density of states is supported by a microscopic analysis of the DOS for a single Weyl node, first predicted by Nandkishore, Huse and Sondhi (NHS)~\cite{NandkishoreSondhi2014} and its zero energy form has been confirmed in several models numerically~\cite{PixleyWilson2021}.
The extension of Eq.~\eqref{rhoHighD} to finite energy remains an interesting and open question discussed in Sec.~\ref{sec:openQenergy}.

\begin{figure}
  \centering
  \includegraphics[width=0.33\linewidth,angle=-90]{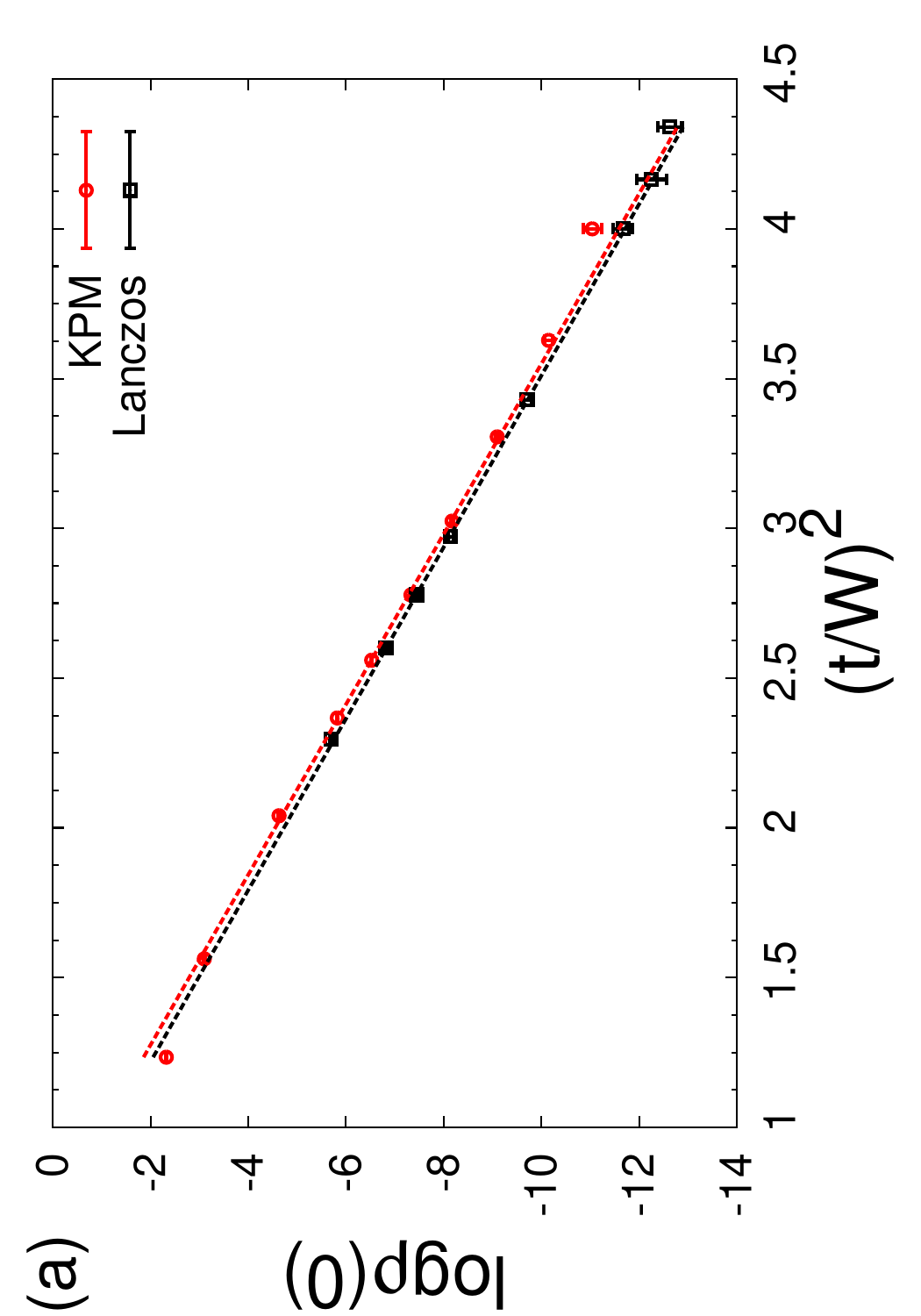}\includegraphics[width=0.33\linewidth,angle=-90]{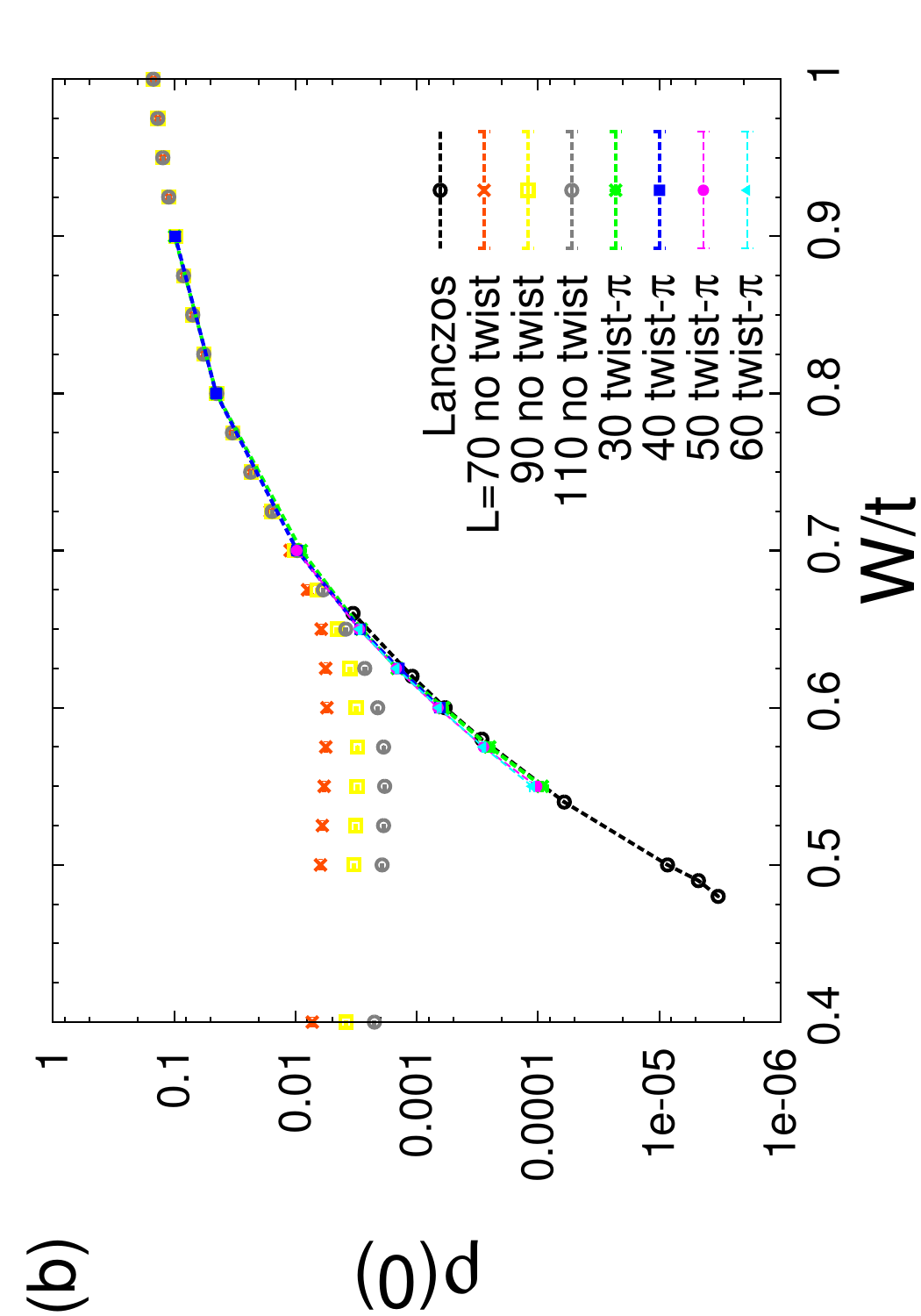}
  \caption{\textbf{Numerical demonstration of exponentially small density of states}.
  (a) The converged zero energy density of states follows the rare region form in Eq.~\eqref{eqn:rarerho0} for over four orders of magnitude, finding good agreement between the KPM and Lanczos estimates.
  Figures from \onlinecite{PixleyDasSarma2016c}.
  (b) The density of states at the Weyl node energy ($E=0$) as a function of disorder strength $W/t$ in units of the hopping strength for an inversion broken Weyl semimetal in Eq.~\eqref{eqn:weylTR}.
  We compare results from KPM with an expansion order $N_C=2048$ with periodic boundary conditions, with a twist of $\pi$ in each direction, and with a Lanczos estimate by computing the lowest four eigen-energies of $(H-E_0)^2$, where $E_0$ is the lowest energy eigenvalue in the clean limit with twisted boundary conditions.}
  \label{fig:DOSexponentiallysmall}
\end{figure}

\subsection{Instantons and the rare-region density of states}
\label{sec:instantons}

\subsubsection{Instanton calculus for the Weyl and Dirac problem}
\label{sec:instanton_calculus}

We now review the instanton calculus of Weyl and Dirac fermions that captures rare fluctuations of the random potential as a saddle point.
We focus on the continuum limit of a single Weyl cone governed by the equation $(-i v \bm \sigma \cdot \nabla + V(\vex{r}))\psi_n = E_n[V] \psi_n$ in the presence of a Gaussian disorder distribution for the potential.

The density of states for a given potential $V$ in a volume $L^3$ is
\begin{equation}
  \label{eq:dosdef}
  \begin{aligned}
    \rho_V(E) & = \frac{1}{L^3}\sum_n \delta(E-E_n[V]) \\
    & = -\frac{1}{\pi L^3} \int d^3r \, \mathrm{Im} \operatorname{tr} G_R(E;\vex{r}, \vex{r}),
  \end{aligned}
\end{equation}
with $G_R$ the retarded Green's function for that potential, and the density of states averaged over disorder $V(\vex{r})$ is given by
\begin{equation}
  \rho(E) \equiv \overline{\rho_V(E)} = \int \mathcal DV \, P[V]\, \rho_V(E).
\end{equation}
Assuming Gaussian correlated disorder along with $\overline{V(\vex{r}) V(\vex{r}')} = W^2 K(\vex{r} - \vex{r}')$, gives us
\[
  P[V] = \mathcal N \exp\Big( -\frac1{2W^2} \int d^3 r\, d^3 r' \, V(\vex{r}) K^{-1}(\vex{r} - \vex{r}') V(\vex{r}')\Big),
\]
where $K^{-1}$ is the inverse kernel, $\int d^3 r' K^{-1}(\vex{r}- \vex{r}') K(\vex{r}'-\vex{r}'') = \delta^3(\vex{r}-\vex{r}'')$, and $K(0) = 1$ so that $W$ is the root-mean-square potential.
With $\xi$ the correlation length of $K$, the dimensionless disorder strength is $w \equiv W\xi/v$ ($\hbar = 1$).
On scales much longer than $\xi$ this is the short-range disorder of Eq.~\eqref{varianceU}, $W^2 a^3 \delta(\vex{r})$, with $a^3 = \int d^3 r\, K(\vex{r}) \sim \xi^3$.

The $\delta$-function in \eqref{eq:dosdef} restricts the $V$ potentials to those with an eigenstate at $E$, and for $w\ll 1$ the integral will be dominated by the least costly such potential~\cite{HalperinLax1966,ZittartzLanger1966,Yaida2016}; at $E=0$ this holds a normalizable state as we have seen in previous sections.
To find such a potential, the eigenvalue equation and normalization are imposed via Lagrange multipliers $\chi(\vex{r})$ and $\lambda$ respectively such that we can minimize the cost function to find the optimal potential
\begin{equation}
  \begin{aligned}
    I[V,\psi,\chi,\lambda] = & \frac1{2W^2} \int d^3 r \, d^3 r' \, V(\vex{r})\, K^{-1}(\vex{r} - \vex{r}') \, V(\vex{r}')  \\
    & - \int d^3 r\, \big[\chi^\dagger (E + i v\bm \sigma \cdot \nabla - V) \, \psi + \mathrm{c.c.}\big] \\
    & + \lambda \Big[\int d^3 r \, \psi^\dagger \psi - 1 \Big].
  \end{aligned}
  \label{eq:cost_functional}
\end{equation}
Varying $\psi^\dagger$ gives $(E + i v\bm \sigma \cdot \nabla - V)\chi = \lambda \psi$, and projecting onto $\psi$ gives $\lambda = 0$.
Then $\chi$ obeys the same equation as $\psi$ and is proportional to it, $\chi(\vex{r}) = (\chi_0/2W) \psi(\vex{r})$ with $\chi_0$ real.
Varying $V$ then gives the optimal potential $V_{\mathrm{cl}}(\vex{r}) = -\chi_0 W \int d^3 r' K(\vex{r} - \vex{r}') \psi^\dagger(\vex{r}') \psi(\vex{r}')$ and, at $E=0$, a non-linear integro-differential equation for the normalized $\psi$,
\begin{equation}
  \left[-i v \bm \sigma \cdot \nabla - \chi_0 W \int d^3 r' K(\vex{r}-\vex{r}')\psi^\dagger(\vex{r}') \psi(\vex{r}') \right]\psi(\vex{r}) = 0. \label{eq:instanton_eqn}
\end{equation}
In \textcite{NandkishoreSondhi2014} two kinds of solutions were found, the perturbative plane wave states $\psi(\vex{r})\sim e^{i\vex{k}\cdot \vex{r}}$ as well as power law bound state solutions to \eqref{eq:instanton_eqn} that resemble the rare resonances previously discussed in Sec.~\ref{sec:boundstates} (see \onlinecite{NandkishoreSondhi2014} for the full analysis).
The bound states exist only for discrete values of $\chi_0 w$, and the smallest of these dominates the integral.
Since $V_{\mathrm{cl}}$ must bind a zero mode, its depth is of order $v/\xi$ independent of $W$, and its cost is
\begin{equation}
  I_{\mathrm{cl}} = \frac{\chi_0^2}2 \int d^3 r \, d^3 r' \, \psi^\dagger(\vex{r}) \psi(\vex{r}) K(\vex{r} - \vex{r}') \psi^\dagger(\vex{r}') \psi(\vex{r}') = \frac{s^*}{w^2},
\end{equation}
where $s^*$ is a pure number fixed by the instanton solution [$s^* = 6.4163(2)$ for the Gaussian correlator, see Sec.~\ref{sec:instanton_fluctuations}].

A \emph{single} rare region at a fixed position therefore enters $\rho(0)$ with weight $e^{-s^*/w^2}/L^3$.
Summing over its position removes the factor of $1/L^3$, and in the thermodynamic limit the rare regions contribute
\begin{equation}
  \delta \rho(0) \sim \frac{1}{v \xi^2} \, e^{-s^*/w^2},\label{eq:theory_rare_rho0}
\end{equation}
at the level of the saddle-point approximation.
The integral over potentials near $V_{\mathrm{cl}}$ supplies the prefactor, a power of $w$ with a finite and nonzero coefficient (Sec.~\ref{sec:instanton_fluctuations}).
No replicas or supersymmetry are needed for the exponent, because $\rho_V$ is averaged directly and carries no potential dependent normalization $1/Z_V$; the replica and supersymmetric formulations have the same saddle point~\cite{Cardy1978,Yaida2016}.

\subsubsection{Numerically extracting the rare region contribution to the density of states}
\label{sec:numericalDOS}
At the Weyl node energy (here fixed at $E=0$) and weak disorder strength, we expect that the zero energy density of states is due to rare regions contributing an exponentially small density of states.
Following the previous section, it suggests that for a lattice model simulation the density of states at zero energy will scale like
\begin{equation}
  \log \rho(0) \sim -(t/W)^2,
  \label{eqn:rarerho0}
\end{equation}
as displayed clearly over several orders of magnitude in Fig.~\ref{fig:DOSexponentiallysmall}.
When searching for exponentially small contributions to the density of states in numerical simulations, it is essential to reduce any forms of noise as much as possible.
First, the correct choice of random vectors used in the stochastic evaluation of the trace in Eq.~\eqref{eqn:mun} is essential to significantly reduce the noise, where random phase vectors or random vectors with a fixed norm can greatly reduce the error~\cite{HamsDeRaedt2000,IitakaEbisuzaki2004}.
Second, perturbative corrections to the energy should be systematically removed to get a clearer rare region contribution to the density of states.
Following \textcite{PixleyDasSarma2016d} the leading order (in disorder strength) perturbative correction to the energy $E^{(1)}$, as discussed in Sec.~\ref{sec:perturbationtheory} and given by Eq.~\eqref{eqn:firstorderPT}, is subtracted off the potential $V(\vex{r})-E^{(1)}$ and this does not affect the disorder distribution for the case of a Gaussian.
This can be continued to remove higher order effects, in principle, to likely obtain even better data; though this has not yet been utilized to the best of our knowledge.

Lastly, to push the finite size Dirac points as far away from zero energy as possible, it is essential to utilize twisted boundary conditions, reviewed in Sec.~\ref{sec:twist_and_raredispersions}.
The ideal value of the twist places these states as far away from zero as possible and depends on the model; for the Weyl semimetal model in Eq.~\eqref{eqn:weylTR}, this amounts to a twist of $\pi$ in the $x$, $y$, and $z$ directions.
As shown in Fig.~\ref{fig:DOSexponentiallysmall}(b) without the twisted boundary condition a large finite size effect appears in the density of states due to putting all of the 8 Weyl states precisely at zero energy.
Whereas, twisting the boundaries pushes these states to finite energy and allows for an accurate estimate of the exponentially small density of states to be obtained (see Fig.~\ref{fig:DOSexponentiallysmall}(a)), which follows the rare region form in Eq.~\eqref{eqn:rarerho0} for over four orders of magnitude in \textcite{PixleyDasSarma2016c}.
The results from \textcite{PixleyDasSarma2016c} include only keeping a few low energy states with Lanczos on $(H-E_0)^2$ ($E_0$ is the lowest energy eigenvalue at finite twist in the clean limit) as well as using the KPM at a large enough KPM expansion order (in the results shown here $N_C=2048$).

\subsubsection{T-matrix approach to rare regions: Green's functions and transport}
\label{sec:tmatrixRR}
The local resonances induced by rare regions can systematically be captured, and resummed, via a $T$-matrix approach to the scattering process.
In \textcite{PixleyDasSarma2017,HolderOstrovsky2017} the contribution of rare resonances to the scattering lifetime and the conductivity was computed.
The disorder is modeled as a dilute set of the spherical wells of Sec.~\ref{sec:boundstates3D}, with radius $R$ and density $n_{\text{imp}}$, each with a depth $V_0$ drawn from a distribution $\tilde P[V_0]$ (distinct from the disorder strength $W$).
The $T$-matrix formalism is based on the scattering theory of impurities and is clearly presented in several many-body texts, e.g.\ \textcite{Mahan1981}.
Therefore, we focus on its application to the present problem of disordered Weyl and Dirac fermions.
This is based upon the Green's function that is disorder averaged over both impurity position and strength is given by
\begin{align}
  \nonumber\left[G_{\alpha\beta}\left(\bk,\omega\right)\right]
  \approx & G^{(0)}_{\alpha\beta}\left(\bk,\omega\right)\\
  \label{Eq:dis_ave_G}&+n_{\text{imp}}G^{(0)}_{\alpha\delta}\left(\bk,\omega\right)\!
  \left[\Gamma^{(V_0)}_{\delta \delta'}(\omega;\vex{k},\vex{k})\right]\!
  G^{(0)}_{\delta'\beta}\left(\bk,\omega\right),
\end{align}
where we have used the Einstein summation convention, the Green's function in the clean limit is denoted $G^{(0)}$,  the vertex function $\Gamma^{(V_0)}$ after averaging over the  position of the impurity at a fixed strength $V_0$, and $[\dots]$ indicates an average over $V_0$ with probability $\tilde P[V_0]$.
In the dilute impurity limit ($n_{\text{imp}}R^3\ll 1$) the vertex is known~\cite{Mahan1981} to be identical to the $T$-matrix of the single impurity well with the strength $V_0$.
Using the Dyson equation for the averaged Green's function, we can extract the self energy $\Sigma_{\alpha\beta}(\bk,\omega)$ through $ G_{\alpha\beta}\left(\bk,\omega\right)^{-1}= G^{(0)}_{\alpha\beta}\left(\bk,\omega\right)^{-1}- \Sigma_{\alpha\beta}(\bk,\omega) $, which, in the dilute impurity limit, was shown in \textcite{PixleyDasSarma2017} to be given by
\begin{equation}
  \Sigma_{\alpha\beta}(E)=\delta_{\alpha\beta}n_{\text{imp}} \int dV_0 \tilde P[V_0] T^{(V_0)}(\vex{k},\vex{k})\big|_{|\vex{k}|=E/(\hbar v)}.
\end{equation}
Here, $T^{(V_0)}$ is the $T$-matrix for scattering off a single impurity well with strength $V_0$.

To proceed, \textcite{PixleyDasSarma2017} solved for the $T$-matrix analytically, by solving the model with a single potential well.
In this limit, the phase shift $\delta_j$ for total angular momentum $j$ of the scattering problem is known exactly~\cite{NandkishoreSondhi2014}
\begin{equation}\label{Eq:phase_shift}
  \tan \delta_{j}
  =\frac{\sgn(q/k)J_{j}(|k|R)J_{j+1}(|q|R)-J_{j}(|q|R)J_{j+1}(|k|R)}{\sgn(q/k)Y_{j}(|k|R)J_{j+1}(|q|R)-J_{j}(|q|R)Y_{j+1}(|k|R)},
\end{equation}
where $q=k-\frac{V_0}{\hbar v}$, $J_n$ ($Y_n$) is the Bessel function of the first (second) kind with order $n$.
The diagonal part of the $T$-matrix for the scattering of Weyl fermions can be expressed in terms of the phase shift through $T^{(V_0)}(\vex{k},\vex{k})=-\frac{2\pi \hbar v}{k}f^{(V_0)}(\vex{k},\vex{k})$ where $ f^{(V_0)}(\vex{k},\vex{k})=\sum_{j}(2j+1)\frac{e^{i2\delta_j}-1}{2ik}, $ where $f^{(V_0)}(\vex{k},\vex{k}')$ is the scattering amplitude of the scattering problem from a single impurity with a strength $V_0$.
This decomposition allows for a major simplification~\cite{PixleyDasSarma2017} in the long wavelength limit, as the $j=1/2$ sector is the only one to contribute due to the $j \geq 3/2$-sectors contributing higher powers of $|\mathbf{k}|$.

\textcite{PixleyDasSarma2017} used this approach to compute properties of the single particle excitations as described below in Sec.~\ref{sec:RRexcitations} and Eq.~\eqref{eqn:G_Ek}.
This method was extended in \textcite{HolderOstrovsky2017} to a fully self consistent procedure that they used to compute transport properties, see Sec.~\ref{sec:rare-region-conductivity}.

\subsubsection{Interacting instanton gas}
\label{sec:interacting_instantons}

A more systematic and complete description of the strong disorder contribution to the density of states is through a field theoretic formulation, corresponding to instantons, \cite{ZittartzLanger1966,HalperinLax1966,ColemanMartin1978,Cardy1978,Yaida2016} as was studied for Dirac systems by NHS~\cite{NandkishoreSondhi2014}, and more recently extended to multi-instanton analysis~\cite{Gurarie2017}.

To this end, one can use the replica (or, equivalently, supersymmetry or Keldysh) method to integrate out disorder $V(\vex{r})$, obtaining a translationally-invariant nonlinear field theory, described by a quartic action \eqref{Action}.
The contribution of rare regions of strong disorder to the density of states can then be obtained by finding the instanton saddle-point solution $\psi_\text{inst}(r)$ of the action, with
\begin{equation}
  \rho^{d > 2}_\text{Dirac}\sim e^{-S[\psi_{\text{inst}}]}.
\end{equation}

A detailed analysis~\cite{Gurarie2017,NandkishoreSondhi2014} shows that on scales much longer than the disorder correlation length $a$, the instanton form satisfies $v\bsigma\cdot\bnabla\psi_\text{inst}(r) \approx 0$, i.e., given by the Green's function of the kinetic energy operator, leading to
\begin{equation}
  \psi_\text{inst}(r) \sim
  \left(\frac{\varepsilon_0}{W^2 a^d}\right)^{1/2}  \left(\frac{a}{r}\right)^{d-1}
  \;,\;\;\; \text{for}\; r\gg a.
  \label{psi_inst}
\end{equation}
The quartic nonlinearity in \eqref{Action} regularizes this instanton solution on short scales, $r\ll a$, below UV cutoff $a$.
For Dirac/Weyl electrons the solution is given by \eqref{psi_inst} with the spinor structure (inessential here) detailed in \textcite{NandkishoreSondhi2014}.

For a single instanton contribution to $\rho_{\text{Dirac}}$ this gives,
\begin{equation}
  \rho^{d > 2}_{\text{Dirac}}(E=0)\sim e^{-c_1\varepsilon_0^2/W^2}\;,
  \label{rho1}
\end{equation}
consistent with the scaling result in \eqref{rhoHighD}, with $c_1$ a constant of order $1$.

For the full treatment one must include many-instanton contributions~\cite{Gurarie2017}.
In a gas of $N$ instantons, the two-body interaction arises from $\gamma\int d^dr|\psi_{\text{inst}}|^4$ in \eqref{Action}, that is given by the $N$-instanton action,
\begin{equation}
  S^{(N)}_{\text{inst}}\sim  \frac{c_0}{2\hat\gamma}
  \sum_{ij}^N\left(\frac{a}{|\vex{r}_i - \vex{r}_j|}\right)^{d-1} n_i n_j
  + N S_{\text{inst}}^{(1)}\;,
  \label{SNinstanton}
\end{equation}
where $n_i\in \mathbb{Z}$ is the integer charge of the $i$-th instanton, $1/\hat\gamma =\varepsilon_0^2a^d/(W^2 a^d)=\varepsilon^2_0/W^2$, and $S^{(1)} = c_1\varepsilon_0^2/W^2 = c_1/\hat\gamma$ its ``core'' 1-instanton action from \eqref{rho1}, with $c_i$ constants of $O(1)$.
For nonrelativistic electrons in a nondegenerate disordered semiconductor, this is simply a Coulomb instanton gas.

Standard analysis~\cite{Villain1975,Polyakov1977,Gurarie2017} of summing over instanton configurations (most transparently done in a grand-canonical ensemble) leads to an effective sine-Gordon field theory for auxiliary field $\chi(\vex{r})$,
\begin{equation}
  S_{\text{inst}}[\chi]\sim
  \int d^d(r/a)\left[ \frac{\hat\gamma a}{2c_0}\chi \hat\Gamma\chi
  - g\cos\chi\right]\;,
  \label{SGchi}
\end{equation}
where $g \sim e^{-c_1/\hat\gamma}$ is the instanton fugacity and $\hat\Gamma$ is the inverse of the instanton gas interaction kernel in \eqref{SNinstanton}, with Fourier transform scaling as $\Gamma_k\sim |k|$.
For $d > 1$, $\cos\chi$ is relevant and leads to an effective ``mass'' for field $\chi$, namely $\chi$ correlations are characterized by a finite correlation length
\begin{equation}
  \xi \sim  a \left(\hat\gamma/g\right)
  =a \hat\gamma  e^{c_1/\hat\gamma}.
  \label{correlationChi}
\end{equation}

Using the corresponding $\chi$ correlator to calculate the density of states one finds~\cite{Gurarie2017}, $\rho_\text{inst}(0) \sim g \sim e^{-c_1/\hat\gamma}$ and concomitantly deduces the key relation
\begin{equation}
  \xi \sim  a \hat\gamma/\rho_{\text{inst}}(0)\;.
  \label{correlationRho}
\end{equation}
This then demonstrates (within above derivation) that the nonzero density of states (generated by these strong disorder effects) is concomitant to a nondivergent correlation length and therefore an absence of a critical point, in contrast to the perturbative treatment of disorder in Sec.~\ref{sec:dos-transport}.

\subsubsection{Mapping to QED$_3$}
In recent work \textcite{YiBurkov2025} derived the non-perturbative exponentially small density of states at weak disorder (e.g.\ Eq.~\eqref{eqn:rarerho0}) by mapping the problem to a replicated version of quantum electrodynamics in 2+1 dimensions (QED$_3$)~\cite{AppelquistWijewardhana1986}.
In particular, \textcite{YiBurkov2025} exactly mapped magnetic (i.e.\ time reversal broken) Weyl semimetals to an array of coupled and replicated Hubbard chains where the Hubbard interaction is given by the variance of the disorder potential.
This insight was achieved by generalizing the mappings from describing the 2D integer quantum Hall plateau transition onto a 1D Hubbard chain~\cite{Lee1994,Lee1996,Kim1996,BalentsZirnbauer1997}, to viewing the Weyl semimetal as a stack of such 2D quantum anomalous Hall states, which can each be mapped to a Hubbard chain.
It is important to note that this mapping does require particle-hole symmetry and the disorder average has introduced a replica index with the limit of the number of replicas going to zero required at the end.

In this limit, the opening of the Mott gap of the replicated Hubbard model is non-perturbative and the resulting magnetization corresponds to the finite density of states appearing in the original disordered Weyl semimetal.
This strong coupling theory was described by \textcite{YiBurkov2025} through a parton description using a charged holon and a spinon, upon integrating out the holons they mapped the model to QED$_3$.
In the replica limit, they demonstrated that the magnetization generated, which corresponds to the zero energy density of states follows Eq.~\eqref{eqn:rarerho0}.

\subsection{The avoided quantum critical point}
\label{sec:AQCP}

Thus, based on the above analysis we conclude that these rare strong-disorder regions lead to a nonzero density of states $\rho(0)>0$ and thereby turn the perturbative transition of Sec.~\ref{sec:dos-transport} into a crossover (an avoided quantum critical point).
Multiple interacting instantons (Sec.~\ref{sec:interacting_instantons}) also show that a finite DOS at the Weyl node implies a finite correlation length as well as an analytic density of states~\cite{Gurarie2017}.
The zero-energy density of states therefore cannot be the order parameter distinguishing the low- and high-disorder phases.
This is probed through the even derivatives of the density of states, converged in system size.
The remainder of this section covers the effect of nonperturbative states on single-particle excitations and transport, and their survival in the presence of particle-hole symmetry.

\begin{figure}
  \centering
  \includegraphics[width=\linewidth]{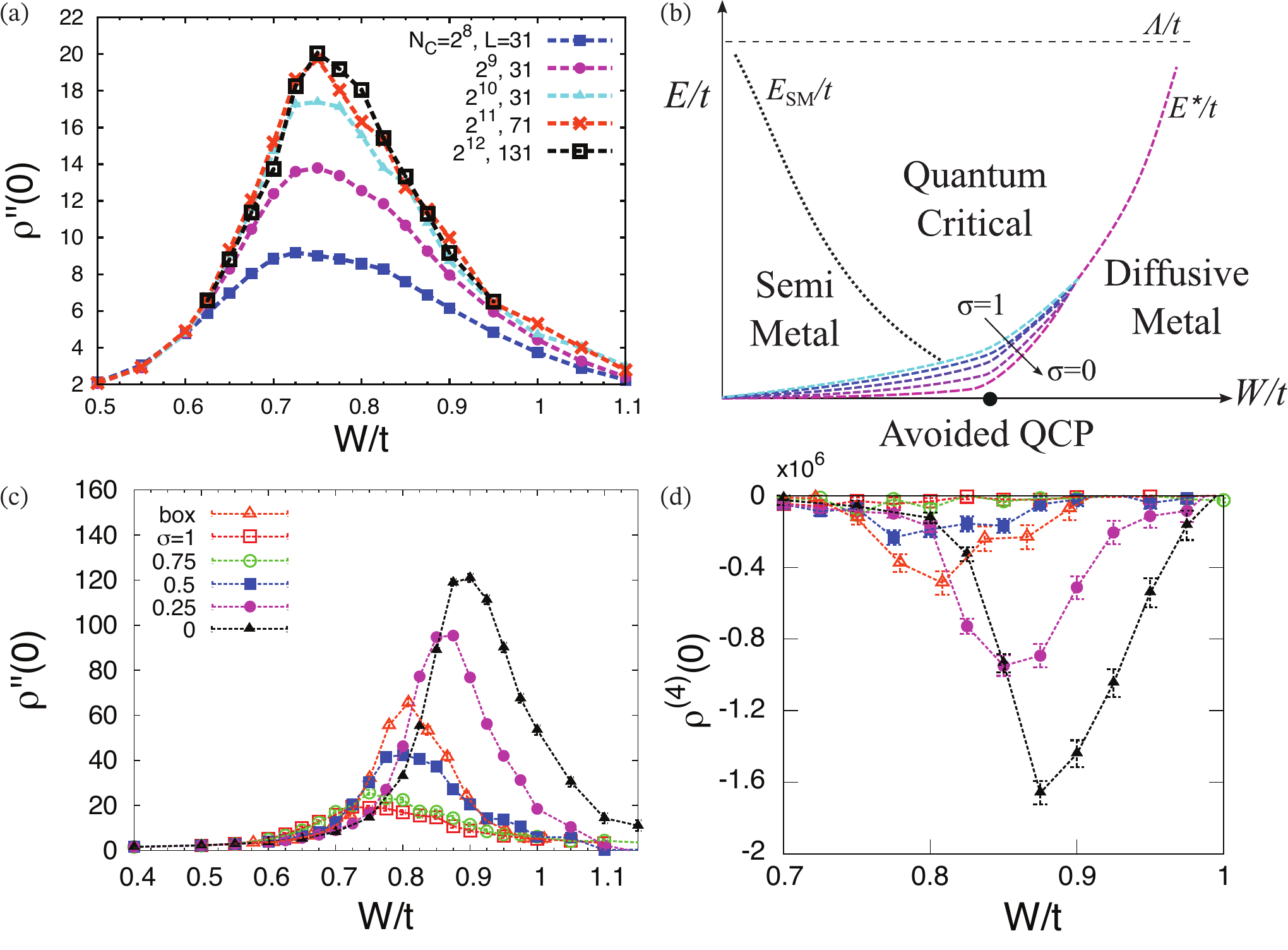}
  \caption{\textbf{Quantifying and tuning the strength of the avoidance}: (a) Converged peak in $\rho''(0)$ for Gaussian disorder distribution $P_{\mathrm{Gauss}}[V]$ for increasing system size ($L$) and KPM expansion order ($N_C$), clearly demonstrating that there is no transition in the average density of states, i.e.\ it remains analytic in this regime~\cite{PixleyDasSarma2016c, PixleyDasSarma2016d}.
  (b) Schematic crossover diagram of the avoided quantum critical point and the dependence of the crossover scale $E^*>0$ on the strength of the avoidance due to rare regions.
  The semimetal crossover scale is labeled $E_{SM}$ and the UV lattice scale is marked by $\Lambda$.
  By tuning the distribution from Gaussian ($\sigma=1$) to binary ($\sigma=0$), $E^*$ decreases.
  (c) The peak in $\rho''(0)$ diagnosing avoidance as $\sigma$ is tuned from $\sigma=1$ (Gaussian) to $\sigma=0$ (binary disorder).
  A pronounced, unsaturated peak is seen for binary.
  This demonstrates how to tune the avoidance and hence the crossover scale that hides the transition.
  A box distribution $P_{\mathrm{box}}[V]$ is also plotted.
  (d) Same as (c) for $\rho^{(4)}(0)$.
  Figure from \onlinecite{PixleyDasSarma2016d}.}
  \label{fig:tuneaqcp}
\end{figure}

\subsubsection{Quantifying the avoidance}
\label{subsec:avoidance}
As shown above, a finite density of states at the Weyl node energy cuts off the divergence of the correlation length, leading to a crossover that rounds out the transition.
To numerically demonstrate that the transition is rounded out and avoided in the thermodynamic limit, it is necessary to show that the density of states remains an analytic function of energy and disorder strength in the vicinity of the Weyl node.
To investigate this \textcite{PixleyDasSarma2016c,PixleyDasSarma2016d,WilsonDasSarma2017,WilsonPixley2020a} assumed the DOS is analytic and expanded the density of states in a Taylor series, which yields
\begin{equation}
  \rho(E)=\rho(0)+\frac{1}{2}\rho''(0)E^2+\frac{1}{4!}\rho^{(4)}(0)E^4+\dots.
  \label{eqn:dos_analytic}
\end{equation}
If this assumption were incorrect $\rho''(0), \rho^{(4)}(0)$, and higher derivatives would diverge as the DOS becomes non-analytic in the thermodynamic limit.
In contrast, if the transition is avoided and the DOS remains analytic the even derivatives of the DOS with respect to energy will remain finite in the thermodynamic limit (i.e.\ as we take the system size $L$ and the KPM expansion order $N_C$ to $\infty$).

Therefore, the even derivatives of the density of states with respect to energy, can be used to estimate the strength of the avoidance.
To study the lack of a divergence in these quantities it is important to not artificially round it out by fitting the data to estimate the numerical derivative.
Instead, to handle this, \textcite{PixleyDasSarma2016d} introduced analytically evaluating derivatives of the KPM expansion of the density of states to arrive at exact analytic expressions for $\rho''(E)$ and $\rho^{(4)}(E)$ in \textcite{PixleyDasSarma2016d} (see its Supplemental material) that are used to \emph{directly} compute these derivatives.
The systematics of their convergence with system size and expansion order are given in the supplemental material of \textcite{PixleyDasSarma2016d}, which shows one must first converge each derivative in system size (i.e.\ taking $L$ to be large) and then take the large $N_C$ limit, to get the most accurate data.

This is demonstrated in Fig.~\ref{fig:tuneaqcp}(a) for a Gaussian disorder distribution, which shows a weak peak in $\rho''(0)$ that converges in both linear system size at $L=71$ and KPM expansion order at $N_C=2^{11}$, thus $\rho''(0)$ remains finite and the perturbative transition (discussed in detail in Sec.~\ref{sec:dos-transport}) is rounded into a crossover.
The putative phase diagram in Fig.~\ref{fig:specificheat_pixley} is then modified so that the transition is avoided and rounded into a crossover as shown in Fig.~\ref{fig:tuneaqcp}(b).
The crossover scale, denoted as $E^*$, that is generated by rare regions is always finite and turns the transition into an avoided quantum critical point.
This crossover energy scale is directly set by the value of $\rho(0)$, consistent with Eq.~\eqref{correlationRho} in Sec.~\ref{sec:interacting_instantons}.
Importantly, the location of the peak in $\rho''(0)$ provides an unbiased estimate of the location of the avoided quantum critical point.
The density of states therefore \textit{cannot} be separated into a regular and a critical piece, as it remains an analytic function of energy and disorder strength.

\subsubsection{Tuning the avoidance}
\label{sec:AQCP-tuningavoidance}
Detecting rare region effects in numerical simulations is subtle and challenging.
It requires making the rare regions as likely as possible on available system sizes through the appropriate choice of the disorder distribution.
This can be achieved by using unbounded distributions with a prominent tail, such as the Gaussian distribution used in Fig.~\ref{fig:tuneaqcp}(a), producing strong avoidance.
Observing these states also requires the techniques described in Sec.~\ref{sec:numericalDOS}.
This section discusses how to tune the avoidance by the design of the disorder distribution $P[V]$ (see Table~\ref{tab:notation}); doing so, one can go from strong to weak avoidance, as depicted in Fig.~\ref{fig:tuneaqcp}(b).

Since rare events come from local configurations that include single large fluctuations, disorder distributions with unbounded tails are nearly guaranteed to produce one with large enough system sizes.
On the other hand, bounded disorder distributions require large rare clusters to bind a state, and as a result suppress the probability of finding rare events.
Here we show the strength of avoidance is controlled by the tails of the disorder distribution, quantified using $\rho''(0)$ (Sec.~\ref{subsec:avoidance} and \onlinecite{PixleyDasSarma2016d}).
In contrast, the long-wavelength component of the disorder does not significantly affect the avoidance~\cite{PixleyDasSarma2016d}.

Turning to the distributions, box disorder follows the distribution $P_{\mathrm{box}}[V]$, where $V\in[-W/2,W/2]$ with equal probability, is bounded and commonly used in the literature.
A binary distribution produces more extreme results and the least amount of avoidance.
In this distribution, $P_{\mathrm{binary}}[V]$ describes $V$ taking values $\pm W$ with equal probability.
Intuitively, this has a much lower chance of producing an optimal cluster to bind a zero-energy state.
\textcite{PixleyDasSarma2016d} introduced a distribution to interpolate between binary and Gaussian distributions via the use of two Gaussians, $P_{\mathrm{2Gauss}}[V;\sigma]$, with standard deviation $W\sigma$ and means $\pm W\sqrt{1-\sigma^2}$.
This allows the strength of avoidance to be controlled by $\sigma$, from $\sigma=0$ (binary distribution) to $\sigma=1$ (Gaussian distribution).
Figure~\ref{fig:tuneaqcp}(c) demonstrates this effect for $\rho''(0)$, and Fig.~\ref{fig:tuneaqcp}(d) for $\rho^{(4)}(0)$, showing a weak peak for Gaussian disorder that becomes strongly renormalized to a large peak in the case of binary disorder.
Box disorder is intermediate between these two cases.
The binary distribution can therefore be used to get the best quality data on the perturbative transition as the peak cannot be converged on the numerically accessible system sizes and expansion orders (see Sec.~\ref{sec:numericalCriticalDOS} and Fig.~\ref{fig:critical_DOS}(a)), and near the avoided transition the model displays data collapse and scaling over several decades.

\subsubsection{Effect of rare regions on single particle excitations}
\label{sec:RRexcitations}
The effects of rare bound states on the single-particle Green's function and excitation spectrum were investigated in \textcite{PixleyDasSarma2017}.
The critical scaling nature of the Green's function is presented in Sec.~\ref{sec:observable-scaling-sm-metal-qcp}; here the focus is on the weak disorder regime by expanding near the poles of the Green's function, $\omega=\pm E(\vex{k})-i\gamma(\vex{k})$:
\begin{equation}
  G_{\pm}(\omega,\vex{k}) \approx \frac{Z(\vex{k})}{\omega\mp E(\vex{k})+i\gamma(\vex{k})}.
  \label{eqn:G_Ek}
\end{equation}
The quasiparticle residue is given by $1/Z(\vex{k}) = \partial_{\omega}\mathrm{Re}\left[G_{\pm}(\vex{k}, \omega)^{-1}\right]\big|_{\omega = \pm E(\vex{k})}$, and the damping rate by $\gamma(\vex{k}) =Z(\vex{k})\,\mathrm{Im}\left[G_{\pm}(\vex{k}, \pm E(\vex{k}))^{-1}\right]$.
Here $\vex{k}$ labels the disorder-averaged Green's function, for which translation invariance is restored, and $\gamma$ is an elastic broadening.

\begin{figure}
  \centering
  \includegraphics[width=0.75\linewidth, angle=-90]{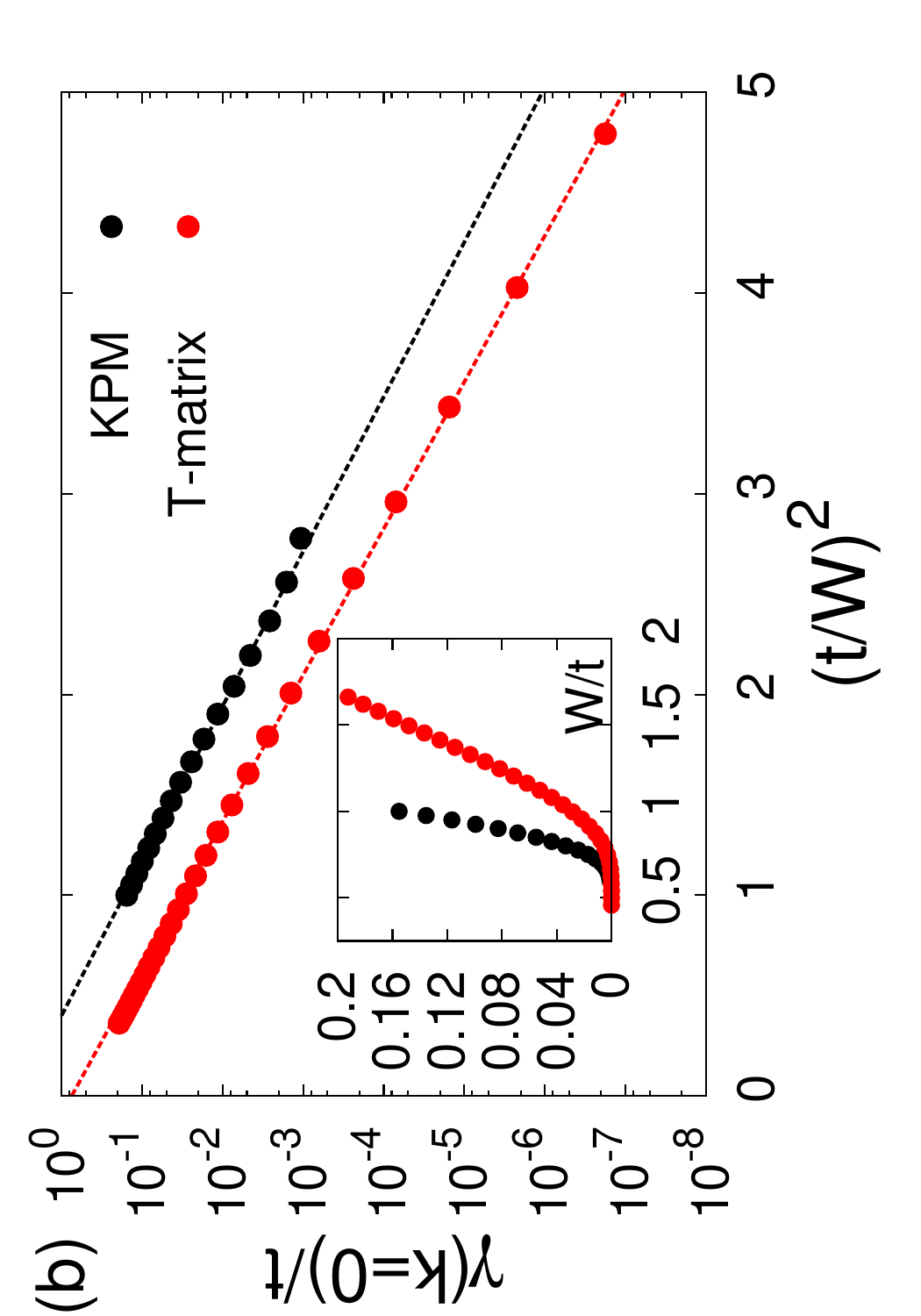}
  \caption{The rare region contribution to the quasiparticle damping rate at the Weyl node energy $\gamma(\vex{k}=0)$ computed from a $T$-matrix approximation and the KPM.
  The KPM data is presented for a system size $L=176$ and expansion order $N_C=16384$ showing convergence to the rare region form in Eq.~\eqref{eqn:rrdamping}.
  Reproduced from \onlinecite{PixleyDasSarma2017}. }
  \label{fig:gamma_RR}
\end{figure}

Similar to the DOS, rare regions produce a damping rate that is exponentially small in the disorder strength,
\begin{equation}
  \log \gamma(\vex{k}=0) \sim -(t/W)^2,
  \label{eqn:rrdamping}
\end{equation}
and the quasiparticles remain long-lived at weak disorder, but $\gamma$ becomes of order one near the avoided transition.
This result was obtained numerically using the KPM and analytically within a $T$-matrix approach in \textcite{PixleyDasSarma2017} and described in subsection~\ref{sec:tmatrixRR}.

While the perturbative transition predicts that the Green's function will become non-analytic (through the vanishing of the quasiparticle residue at the Weyl node $Z(\vex{k}=0)$), the contribution from rare states is to round this out and keep the residue smooth and finite across the avoided transition.
Similar then to $\rho''(0)$ the minimum value of $Z(0)$ represents a measure of avoidance, with binary reaching a smaller value than for a Gaussian disorder distribution~\cite{PixleyDasSarma2017}.

\subsubsection{Conductivity from rare regions and the fate of the phase diagram of disordered 3D TIs}
\label{sec:rare-region-conductivity}
Since the disorder-induced transition between semimetal and diffusive-metal phases is an avoided transition, the scaling relations at the critical disorder strength should in principle break down in the immediate vicinity of the putative critical point.
Such a breakdown of the scaling relations due to rare events has not been observed in the numerical calculations of the conductance reviewed in Sec.~\ref{sec:dos-transport}.
In the numerical analysis of \textcite{SbierskiBrouwer2015a}, rare events were explicitly excluded by focusing on the median of the statistical distribution rather than on a disorder average.
In a dedicated numerical study aimed at observing rare-region effects, \textcite{FuPixley2024} calculated the density of states $\rho(0)$ and the conductivity $\sigma(0)$ of a lattice model of a three-dimensional topological insulator that has a Dirac semimetal as its critical point (in the clean limit) with Gaussian-distributed on-site disorder at zero energy.
After correcting for leading finite-size effects following the methodology described in Sec.~\ref{sec:numericalDOS}, they identified a breakdown of the scaling relation \eqref{eq:sigmascaling1} at small energies $\varepsilon$ and a nonzero limit $\sigma(0)$ for $W < W_c$.
Within numerical accuracy, \textcite{FuPixley2024} find
\begin{equation}
  \sigma(0) \propto \rho(0)^2 \propto e^{-a/W^2},
\end{equation}
which is exponentially small in the weak-disorder limit $W \to 0$ ($a$ is a numerical constant), as shown in Fig.~\ref{fig:conductivityRR}.

Within the self-consistent $T$-matrix approximation of Sec.~\ref{sec:tmatrixRR}, \textcite{HolderOstrovsky2017} also find a nonzero conductivity at the node, proportional to the scattering rate from resonant impurities.

\begin{figure}
  \centering
  \includegraphics[width=\linewidth,trim=0 0 0 19,clip]{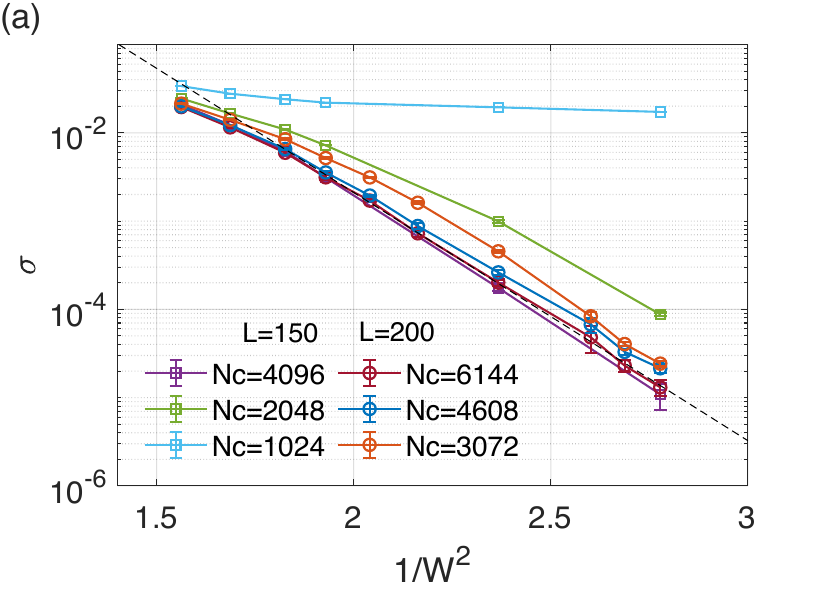}
  \includegraphics[width=\linewidth]{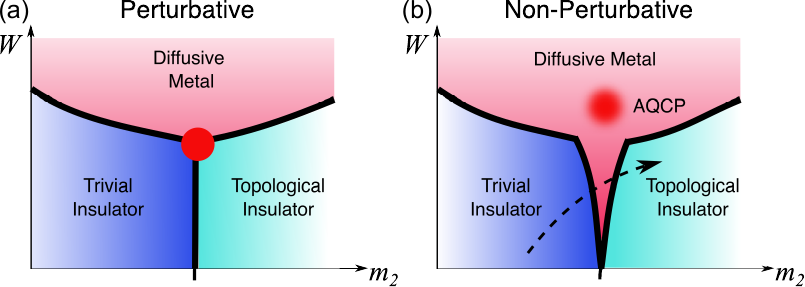}
  \caption{\textbf{The rare region contribution to the conductivity}.
  Top: This result is for a model of a three-dimensional topological insulator along the perturbative semimetal line that separates a topological and trivial insulator in the clean limit.
  This is computed using the KPM evaluation of the Kubo formula through a double Chebyshev expansion on graphics processing units with a twist of $\pi$ in each direction (system sizes and KPM expansion orders are in the legend).
  Bottom: Schematic phase diagram of the disordered transition between topological and non-topological insulators (a) within perturbation theory and (b) with rare regions, where the semimetallic line becomes a diffusive metal phase of finite width with an avoided quantum critical point (AQCP).
  Reproduced from \onlinecite{FuPixley2024}.}
  \label{fig:conductivityRR}
\end{figure}

\subsubsection{Particle-hole symmetry}

These non-perturbative effects persist in the presence of particle-hole symmetry.
Detailed studies of superconducting Majorana-Weyl fermions~\cite{WilsonDasSarma2017} (class D in the Cartan classification; see Table~\ref{Table:10foldway}) and of a random hopping model~\cite{PixleyWilson2021} (class BDI) demonstrate the same rare region phenomenon at weak disorder.
At large disorder strength, when the DOS at the node becomes of order one, antilocalization effects become prominent; they are absent at weak disorder, when the DOS is exponentially small.
This suggests that the random matrix theory description of the problem only applies for sufficiently large density of states.

\subsection{Beyond the saddle point: fluctuations}
\label{sec:instanton_fluctuations}

The saddle-point fluctuations for the instanton are a subtle issue.
Initially they were not considered in \textcite{NandkishoreSondhi2014}; they were taken up in \textcite{BuchholdAltland2018b,BuchholdAltland2018a} with the supersymmetric formulation~\cite{Efetov1983}, but only recently resolved in \textcite{WilsonInPrep2026}.
The point in dispute is the fluctuation determinant (the prefactor of $e^{-s^*/w^2}$): \textcite{BuchholdAltland2018b,BuchholdAltland2018a} find that it vanishes, while \textcite{WilsonInPrep2026} finds it finite and nonzero.
Under the supersymmetric formulation, fermionic zero modes of the fluctuation action can still make the density of states vanish: since $\int d\chi \, 1 = 0$ for a Grassmann number $\chi$, any such mode left unsaturated gives $\rho(0) = 0$, despite the instanton weight $e^{-s^*/w^2}$ of Eq.~\eqref{eq:theory_rare_rho0}.
Given a correlation length $\xi$ for the disorder and a perfectly linear Weyl cone, Eq.~\eqref{H}, along with the disorder correlator $\overline{V(\vex{r})V(\vex{r}')} = W^2 K(\vex{r}-\vex{r}')$ of Sec.~\ref{sec:instantons} (assumed Gaussian in that the two-point correlator defines all correlators), the result is~\cite{WilsonInPrep2026}
\begin{equation}
  \label{eq:raredos_fluc}
  \rho(0) = \frac{\mathcal A}{v \xi^2} \, w^{-4} \, e^{-s^*/w^2} \left(1 + O(w^2)\right),
\end{equation}
where in the case of Gaussian disorder $K(\vex{r} - \vex{r}') = e^{-|\vex{r} - \vex{r}'|^2/\xi^2}$, $\mathcal A = 27.47(8)$ and $s^* = 6.4163(2)$.
This result fits the existing numerics surprisingly well, confirming the instanton and prefactor to a large degree (see Fig.~\ref{fig:rho0_fluctuation_prefactor}).

\begin{figure}[t!]
  \includegraphics[width=1.00\linewidth]{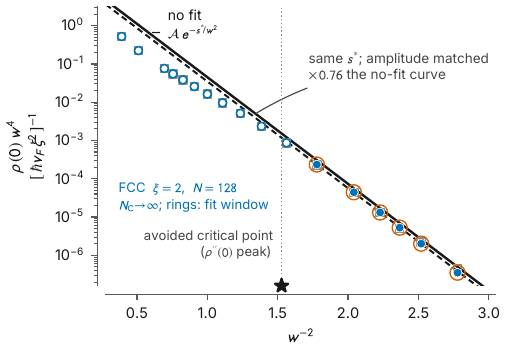}
  \caption{ Zero-energy density of states from the instanton with fluctuations.
  $\rho(0)\,w^4$ with $w = W\xi/v$ and $\rho$ in units of $1/v\xi^2$; data points are the single-cone calculations of \textcite{WilsonPixley2020a} ($k$-space fcc discretization, $\xi = 2a$, $N = 128$, Chebyshev order extrapolated $N_{\mathrm C}\to\infty$).
  Eq.~\eqref{eq:raredos_fluc} is the solid line with slope $-s^*$ and no fitted parameters; the dashed line fits the amplitude alone to the six weakest-disorder points (rings).
  Open symbols lie at or beyond the avoided quantum critical point (star and dotted line).
  Adapted from \onlinecite{WilsonInPrep2026}.}
  \label{fig:rho0_fluctuation_prefactor}
\end{figure}

In the supersymmetric formulation, the density of states is obtained through the Green's function, defined as an integral over a superfield $\psi = (\phi, \chi)^T$, with bosonic field $\phi$ and fermionic field $\chi$.
Once $V$ is averaged over, the instanton equation, Eq.~\eqref{eq:instanton_eqn}, holds for the superfields, and $W^2$ plays the role of $\hbar$ in a semiclassical expansion~\cite{CallanColeman1977,Coleman1985} controlled by $w \ll 1$.

We choose a bosonic saddle-point $\psi_I = (\phi_I, 0)^T$, but the ground state of the instanton action is actually doubly degenerate (the $j=1/2$ manifold is doubly degenerate which is a manifestation of a time-reversal symmetry that squares to $-1$ implying Kramers doublets).
Both instantons (or a linear combination of them) lead to precisely the same density $n_I(\vex{r}) = |\phi_I(\vex{r})|^2$ and hence the same self-consistent potential $U(\vex{r}) = \int d^3r' \, K(\vex{r}-\vex{r}') n_I(\vex{r}')$.
This choice of a bosonic saddle point is a form of spontaneous supersymmetry breaking.
In a covariant treatment, the instanton can be given a collective coordinate over the zero-mode manifold, a supermatrix that covers rotations, phase, and super-rotations.
A careful treatment performs the integral over it separately from the fluctuation integral~\cite{WilsonInPrep2026}.
With that in mind, writing $\phi = \phi_I + W \delta\phi$ with overlap density $\delta n_1 \equiv \bar\phi_I\,\delta\phi + \delta\bar\phi\,\phi_I$, the fluctuation action can be broken up into a bosonic part
\begin{align}
  S_{\mathrm{b}} ={}& \int d^3r \, \delta\bar \phi \left(i v \bm \sigma \cdot \nabla - U(\vex{r})\right) \delta\phi \nonumber \\
  &- \frac12 \int d^3r \, d^3r' \, K(\vex{r}-\vex{r}') \, \delta n_1(\vex{r}) \, \delta n_1(\vex{r}')
\end{align}
and a fermionic part (with $W \chi$ as the fermionic rescaled field)
\begin{equation}
  S_{\mathrm{f}} = \int d^3r \, \bar \chi \left(i v \bm \sigma \cdot \nabla - U(\vex{r})\right) \chi .
\end{equation}
These two actions are amenable to zero-mode counting: The bosonic action is that of a condensed bosonic field and so its zero modes associated with its broken symmetries are 1 phase, 2 rotations, and 3 translations.
Each can be accounted for in the computation of the full calculation~\cite{WilsonInPrep2026}.

$S_{\mathrm{f}}$ is the ``dangerous'' sector of the action, but it should be clear from its form that we already know what the two fermionic zero modes are: the two instanton solutions associated with $j=1/2$.
A careful analysis confirms that is all there is, and that no other mode, or near-zero fermionic mode contributes.
Both zero modes must still be saturated to satisfy the Grassmann calculus.
Supersymmetry guarantees a fluctuating bosonic mass term coupled to the zero-mode fermionic fields, which, along with the two fermionic fields from the Green's function insertion, leads to a \emph{finite} result at lowest order.
The power of $w$ in the prefactor follows from this accounting: each of the six bosonic zero modes contributes a factor of $w^{-1}$, and saturating the fermionic zero modes with the fluctuating bosonic mass costs a factor of $w^2$, giving the $w^{-4}$ prefactor.

In \textcite{BuchholdAltland2018b,BuchholdAltland2018a} $S_{\mathrm{f}}$ is analyzed in a way that reveals what appears to be an extensive set of zero modes which, if present \emph{without} a bosonic counterpart, would significantly suppress $\rho(0)$.
Only two exact fermionic zero modes exist, and any near-zero band must have weight away from the instanton core, where bosonic and fermionic actions are approximately equal.
Therefore, near-zero modes in one action balance the near-zero modes in the other by supersymmetry.
The analysis of \textcite{WilsonInPrep2026} implies that it is this bosonic sector that \textcite{BuchholdAltland2018b,BuchholdAltland2018a} do not retain; direct computation there shows that the bosonic and fermionic fluctuation determinants cancel up to an $O(1)$ number.

\subsection{Open questions}
\label{sec:openquestions}
There are three obvious open questions: the energy dependence of the rare-region density of states, the origin of the diffusion constant, and the coupling of rare regions to the perturbative critical fluctuations.
We discuss these in \cref{sec:outlook-open-questions}.

\ifSubfilesClassLoaded{%
\bibliography{master}
}{}

\end{document}

\ifSubfilesClassLoaded{%
\setcounter{section}{4} }{}

\section{Magnetic Fields and Electromagnetic Response}
\label{sec:magnetic-fields-response}

\subsection{Transport for parallel electric and magnetic fields \label{sec:parallel_fields}}

In a magnetic field $B$, the motion perpendicular to the field direction is quantized.
For a Dirac node in two dimensions, this leads to a discrete Landau level structure with energies $E_n = \operatorname{sign}(n) v_F \sqrt{2 e \hbar B |n|/c}$ if the field is perpendicular to the plane, with $n = 0, \pm 1, \pm 2, \ldots$.
The degeneracy of the Landau levels is $e B/h c$ per unit cross sectional area.
In three dimensions, the Landau levels of a Weyl node with chirality $\chi \in \{-1,1\}$ acquire a dispersion with respect to the momentum component $k_\parallel$ parallel to the applied field~\cite{Aji2012},
\begin{equation}
  E_n(k_{\parallel}) =
  \begin{cases}
    \operatorname{sign}(n) v_F \sqrt{2 e \hbar B |n|/c + \hbar^2 k_{\parallel}^2} & \text{if $n \neq 0$}, \\
    \chi \hbar v_F k_{\parallel} & \text{if $n = 0$},
  \end{cases}
\end{equation}
while keeping the same degeneracy as in two dimensions, see Fig.~\ref{fig:LL}.
The ``zeroth'' Landau level with index $n=0$ is a chiral state, which propagates parallel or antiparallel to the direction of the applied magnetic field, depending on the chirality $\chi$ of the Weyl node.
The existence of the anomalous zeroth Landau level is responsible for the \emph{chiral} (or Adler-Bell-Jackiw~\cite{Adler1969,BellJackiw1969}) anomaly in a Weyl semimetal: Application of an electric field $\vex{E}$ parallel to $\vex{B}$ leads to a net increase or decrease of the particle density $n_{\chi}$ at a Weyl node, which depends on its chirality $\chi$~\cite{NielsenNinomiya1983},
\begin{equation}
  \dot n_{\chi} = \chi \frac{e \vex{E}}{2 \pi \hbar} \cdot \frac{e \vex{B}}{h c}.
  \label{eq:nchi}
\end{equation}
In multi-Weyl systems (Sec.~\ref{subsec:multiweyl}), the above equation remains valid, with the monopole charge appearing as an additional integer prefactor on the right-hand side~\cite{LiDasSarma2016}; a family of systems that can also exhibit a non-Abelian anomaly~\cite{DantasSurowka2020}.

\begin{figure}
  \centering
  \includegraphics[width=0.8\linewidth]{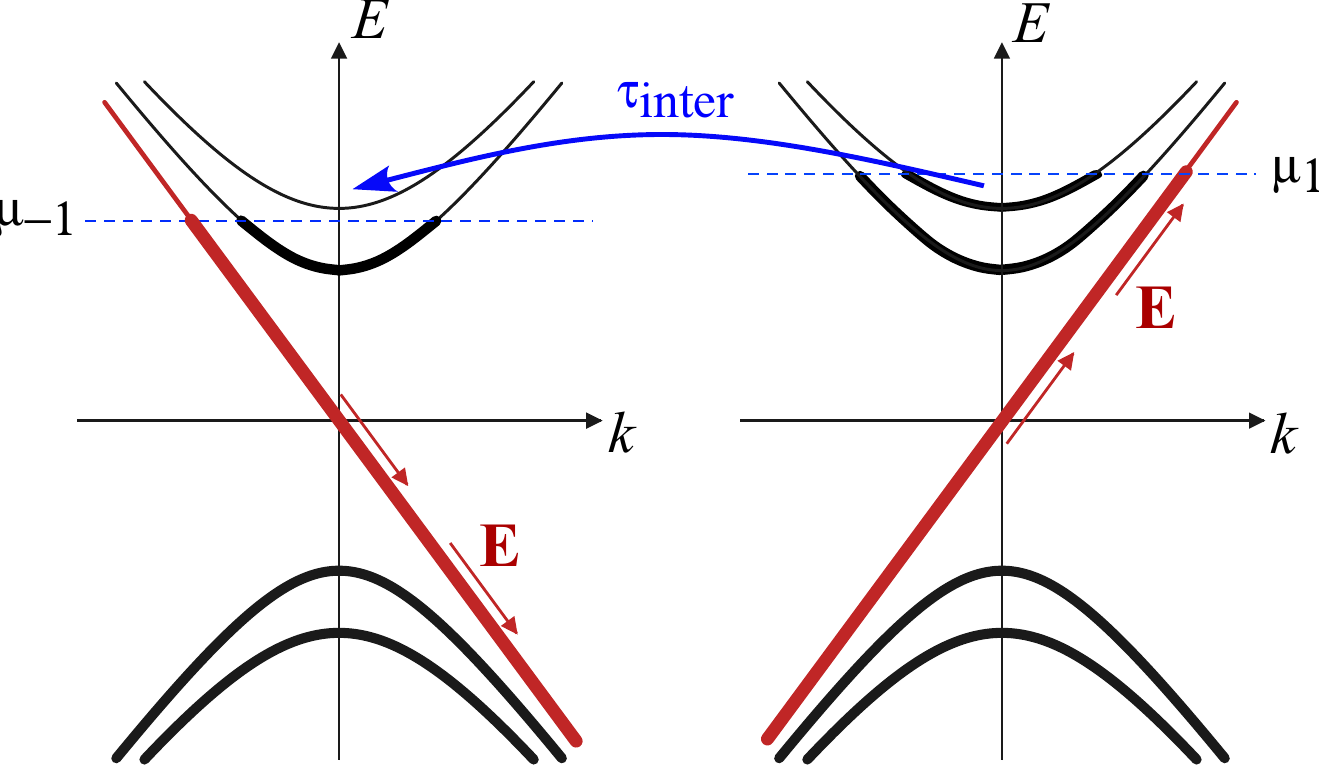}
  \caption{Landau levels at a pair of Weyl nodes with chirality $\chi = -1$ (left) and $1$ (right).
  Application of an electric field $\vex{E}$ parallel to the magnetic field $\vex{B}$ leads to an imbalance of the populations of the two Weyl nodes, which is relaxed by internode scattering.}
  \label{fig:LL}
\end{figure}

The effect of disorder on the conductance for parallel magnetic and electric fields is profoundly different for disorder that scatters between Weyl nodes and disorder that scatters within a Weyl node only~\cite{ParameswaranVishwanath2014}.
The latter affects the current carried by the non-anomalous Landau levels, but not the current carried by the anomalous chiral Landau level, whereas the former suppresses all contributions to the current.

If there is intra-node scattering only, the contribution from the anomalous chiral Landau levels to the current is robust to the disorder, so that in the limit $L \to \infty$ the (dimensionless) conductance per Weyl node saturates at
\begin{equation}
  g_{\infty}(\varepsilon) = \frac{e B}{2 h c} \mathcal{W}^2,
  \label{eq:gasymp}
\end{equation}
independent of the energy $\varepsilon$.
\textcite{AltlandBagrets2016} considered how the asymptotic value \eqref{eq:gasymp} is reached upon increasing $L$.
Using a field-theoretic approach, which allows one to map the transport problem in a Weyl cone with parallel electric and magnetic fields to a drift-diffusion equation, they found that the dimensionless conductance $g_L(\varepsilon)$ at system size $L$ is given by
\begin{equation}
  g_L(\varepsilon) = g_{\infty}(\varepsilon) \coth \frac{L}{2 l_{\mathrm{m}}},
  \label{eq:gL}
\end{equation}
where the crossover length $l_{\mathrm{m}} = h c \sigma_0/e B$ separates the small-$L$ diffusive regime with the zero-field conductivity $\sigma_0$, which is determined by the intra-node scattering time $\tau_{\mathrm{intra}}$, and the pseudoballistic regime at large $L$.
\textcite{AltlandBagrets2016} also consider the shot noise and show that the Fano factor $F(\varepsilon) \to 0$ for $L \gg l_{\mathrm{m}}$, consistent with a genuinely ballistic transport regime.
Equation~\eqref{eq:gL} is derived under the condition that $g_{\infty}(\varepsilon) \gg 1$.
\textcite{KhalafOstrovsky2017} consider corrections to Eq.~\eqref{eq:gL} for the case that $g_{\infty}(\varepsilon)$ is not large, which is the case for narrow cross sections or low magnetic fields.
Having a small number of anomalous modes requires a nonperturbative field-theoretic analysis, unlike Eq.~\eqref{eq:gL}, which essentially remains inside the semiclassical regime.

If the inter-node scattering rate is nonzero but still much weaker than the intra-node scattering rate, the pseudoballistic regime described by Eq.~\eqref{eq:gasymp} is destabilized at sufficiently large $L$ and replaced by a reentrant diffusive regime with a strongly magnetic-field dependent conductivity $\sigma_{\infty}$.
To find $\sigma_{\infty}$, \textcite{SonSpivak2013} point out that for $L \gg l_{\mathrm{m}}$ one may describe the electron distribution by separate chemical potentials $\mu_{\chi}$ for each Weyl node, as shown schematically in Fig.~\ref{fig:LL}.
The anomalous contribution to the current density at each Weyl node is directly proportional to the density of electrons in the anomalous Landau level, cf.\ Eq.~\eqref{eq:gasymp},
\begin{equation}
  \vex{j}_{\chi} = \chi \mu_{\chi} \frac{e}{h} \frac{e \vex{B}}{h c}.
  \label{eq:jchi}
\end{equation}
Describing the effect of inter-node scattering on the difference $\Delta \mu = \mu_+ - \mu_-$ of the chemical potentials for the two chiralities by the simple \emph{Ansatz}
\begin{equation}
  \left. \frac{d}{d t} \Delta \mu \right|_{\mathrm{inter}} = - \frac{\Delta \mu}{\tau_{\mathrm{inter}}},
\end{equation}
one then finds the reentrant dimensionless conductivity per Weyl node~\cite{SonSpivak2013}
\begin{equation}
  \sigma_{\infty}(\varepsilon)
  = \left( \frac{e B}{h c} \right)^2 \frac{\tau_{\mathrm{inter}}}{h \rho}
  \label{eq:sigmaEB}
\end{equation}
for parallel electric and magnetic fields, where $\rho = dn_{\chi}/d\mu_{\chi} = \mu_{\chi}^2/2 \pi^2 \hbar^3 v_F^3$ is the density of states per Weyl node.
The crossover between the pseudoballistic limit \eqref{eq:gasymp} and the reentrant diffusive regime described by Eq.~\eqref{eq:sigmaEB} takes place for system size $\sim l_{*} = (e B/hc)(\tau_{\mathrm{inter}}/h \rho)$~\cite{AltlandBagrets2016}.
For large magnetic fields, this leaves a large window of system sizes $l_{\mathrm{m}} \ll L \ll l_*$ in which the pseudoballistic transport of Eq.~\eqref{eq:gasymp} can be observed.
For a magnetic field small enough that the inequality $l_{\mathrm{m}} \ll l_*$ no longer holds, there is a single diffusive regime with conductivity $\sigma_0 + \sigma_{\infty}$~\cite{Burkov2014b,Burkov2015}.
The negative magnetoresistance associated with the quadratic $B$-dependence of $\sigma_{\infty}$ is considered a hallmark of the chiral anomaly in Weyl semimetals~\cite{NielsenNinomiya1983,Aji2012,SonSpivak2013,Burkov2014b,Burkov2015}.

\begin{figure}
  \centering
  \includegraphics[width=\linewidth]{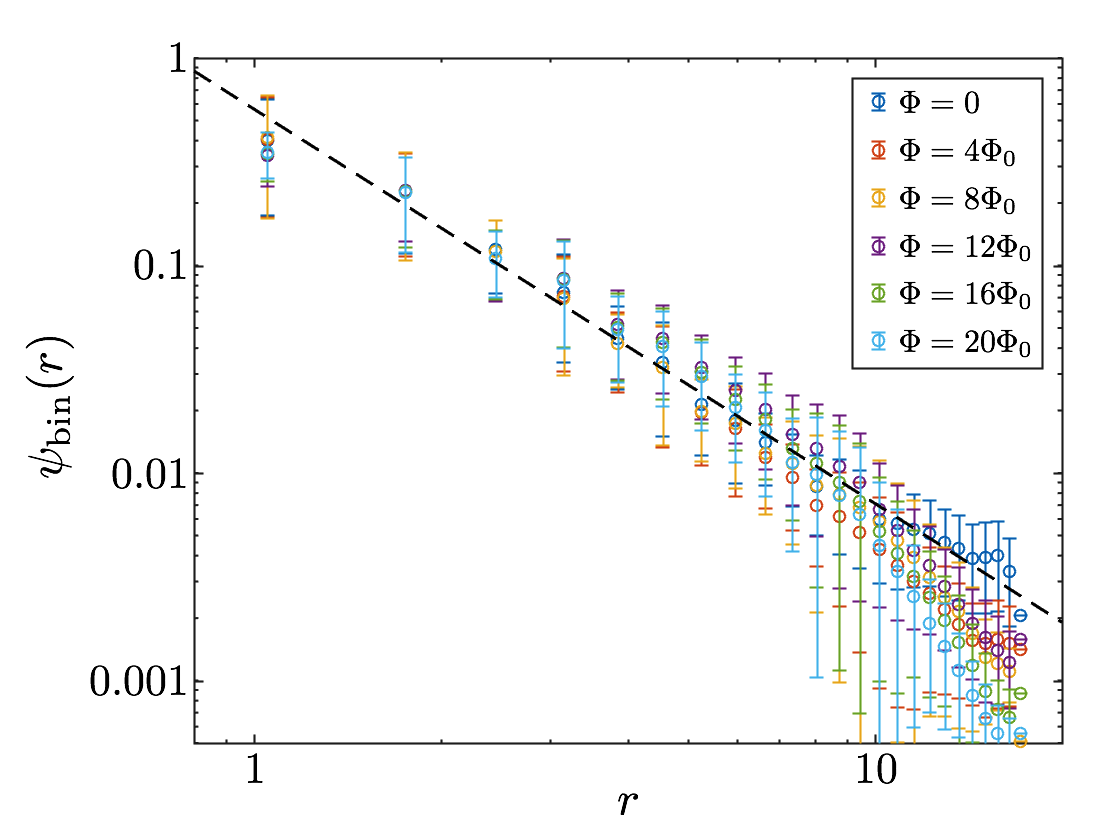}
  \caption{Rare eigenstates of the model in Eq.~\eqref{eq:NvectorWeyllattice} for various values of the magnetic flux, as a function of distance to its maximal value (the rare region of the potential).
  The rare eigenstates have the quintessential $ \sim 1/r^2$ decay (black dashed line) over a range of magnetic field strengths.}
  \label{fig:rarestate_inBfield}
\end{figure}

\subsubsection{Rare regions and the anomaly}
\label{sec:RRanomaly}

The chiral anomaly discussed in the previous section remains robust to rare regions in the limit of a single Weyl cone~\cite{LeeSau2018}.
First, as rare eigenstates are quasilocal, they remain good solutions in the presence of a magnetic field.
This is displayed clearly in Fig.~\ref{fig:rarestate_inBfield} for varying magnetic flux values, all showing the characteristic $\sim 1/r^2$ [see Eq.~\eqref{eq:RRWF} quasi-localized power law form].
Second, in the case of a single Weyl cone, the charge pumping process due to the chiral anomaly is not destroyed by a rare non-dispersing state; instead, the chiral Landau level and the rare state hybridize, allowing the charge pumping process to proceed through the rare state thanks to a non-zero average level velocity, see Fig.~\ref{fig:chiralLLRR}(b),(c).
At larger disorder, in the diffusive regime, where Landau levels are no longer sharp, the Chern--Simons term in the nonlinear sigma model as derived in \textcite{AltlandBagrets2016} gives rise to the same charge-pumping signature.
Last, in the physical situation of multiple Weyl cones and in the presence of internode scattering the charge pumping process relaxes due to both non-perturbative and perturbative contributions, see Fig.~\ref{fig:chiralLLRR}(d).
Interestingly, when the magnetic flux is increased from $\Phi_0$ to $2\Phi_0$ within the same disorder realization, charge pumping is restored in one of the two pairs of chiral Landau levels (since the rare state can only destroy the chirality of a single pair)~\cite[Fig.~3(b)]{LeeSau2018}.

\begin{figure}[t!]
  \centering
  \begingroup \setlength{\unitlength}{\dimexpr(\linewidth-0.01pt)/1000\relax}%
  \begin{picture}(1000,770)
    \put(0,395){\includegraphics[viewport=0 840 1120 1680,clip,width=.5\linewidth]{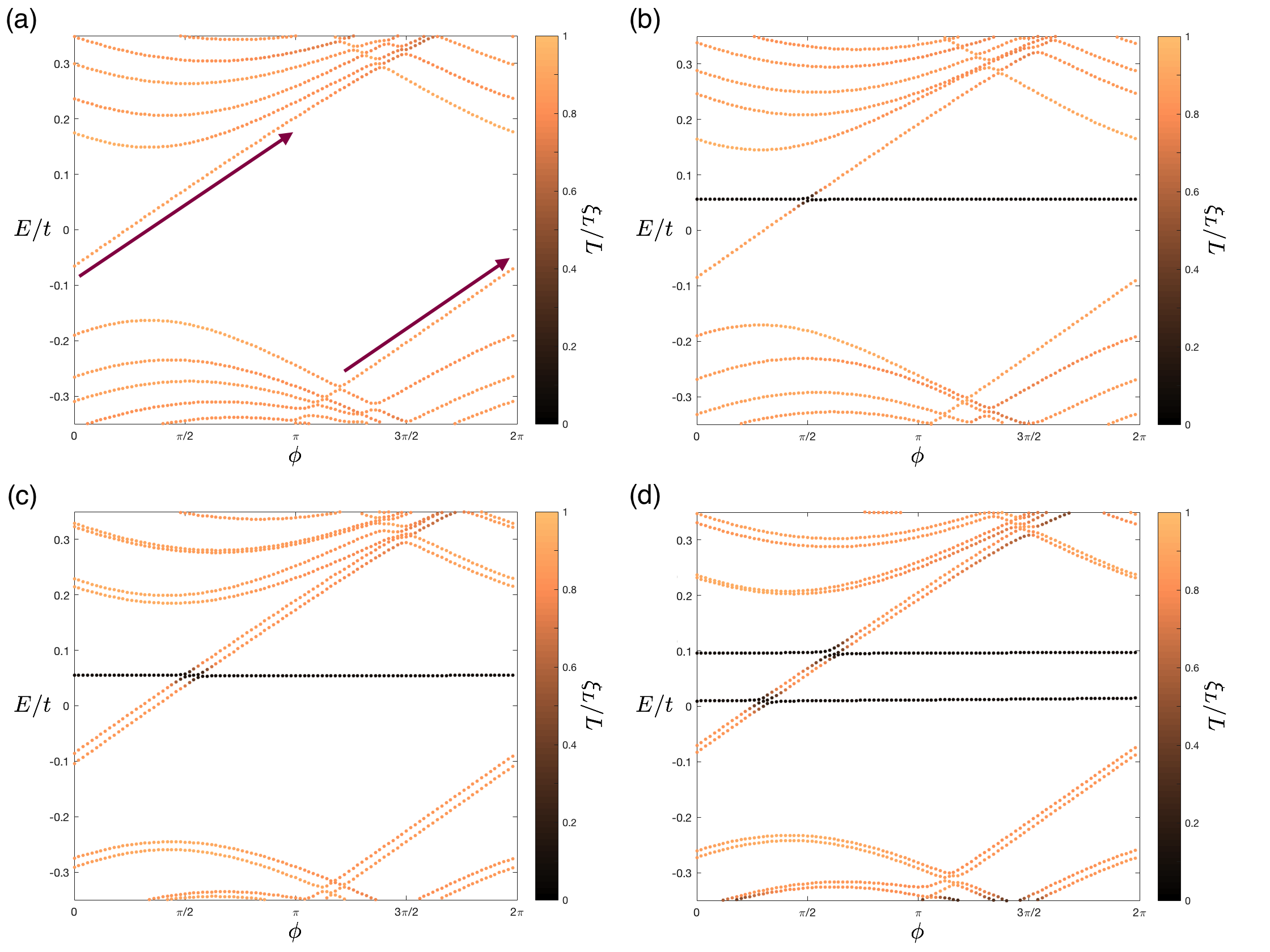}} \put(500,395){\includegraphics[viewport=0 0 1100 840,clip,height=.375\linewidth]{figures/chiral_charge_pumping_RR.png}} \put(0,7){\includegraphics[viewport=1120 0 2240 840,clip,width=.5\linewidth]{figures/chiral_charge_pumping_RR.png}} \put(500,0){\includegraphics[viewport=0 840 1100 1680,clip,width=.5\linewidth]{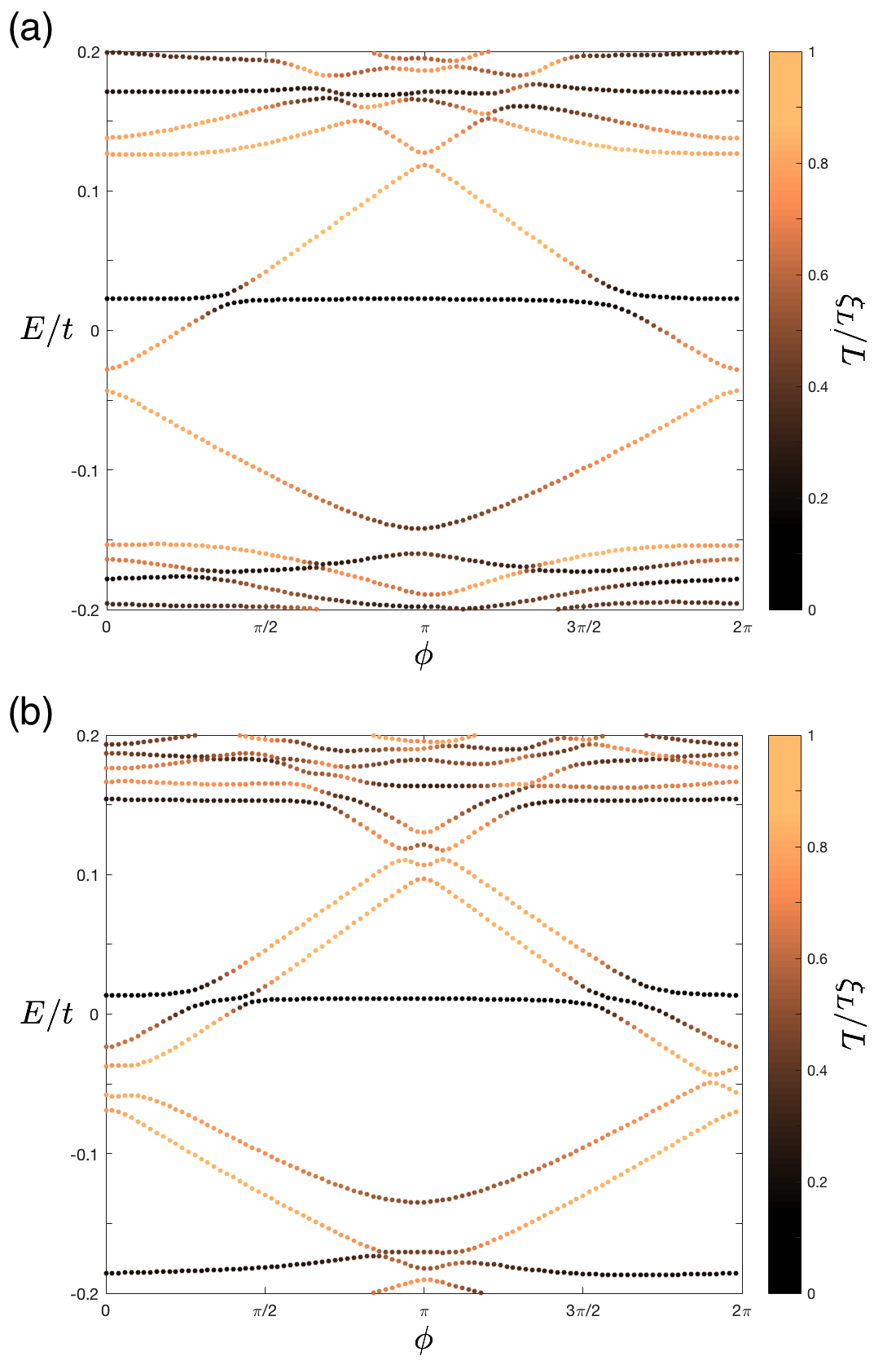}} \sffamily\fontsize{6}{7}\selectfont
    \newcommand{\pumplabel}[3]{\put(#1,#2){\makebox(35,30){\colorbox{white}{\makebox(55,30){(#3)}}}}}
    \setlength{\fboxsep}{0pt} \pumplabel{0}{740}{a} \pumplabel{500}{740}{b} \pumplabel{0}{352}{c} \put(500,352){\colorbox{white}{\makebox(35,30){(d)}}}
  \end{picture}%
  \endgroup
  \caption{Chiral Landau levels of the lattice model in Eq.~\eqref{eq:NvectorWeyllattice} with $W=0.7t$.
  In (a)--(c), a non-local potential puts one Weyl cone at much higher energies, allowing for weak disorder to produce an effective model with a single cone at zero energy.
  (a) A perturbative state with $\Phi=\Phi_0$.
  Arrows depict the direction of the level velocity.
  With $\Phi=2\Phi_0$, (b) one rare state and (c) two rare states.
  In (b) and (c), charge pumping continues through the rare states.
  (d) Two Weyl cones with internode scattering and one rare state at $\Phi=\Phi_0$.
  Adapted from \onlinecite{LeeSau2018}.}
  \label{fig:chiralLLRR}
\end{figure}

\subsection{The circular photogalvanic effect}

The circular photogalvanic effect, which is a DC photocurrent ($\mathbf{j}$) induced by circularly polarized light at second order in the electric field
\begin{equation}
  \frac{\mathrm{d}\mathbf{j}}{\mathrm{d}t}=i\beta(\omega)\mathbf{E_\omega}\times\mathbf{E_{-\omega}},
\end{equation}
was found in \textcite{deJuanMoore2017} for clean non-interacting chiral Weyl semimetals to be quantized over a range of frequencies that encompasses pumping across a single Weyl node and given by $\beta(\omega)= \frac{\pi e^3}{3h^2}C=\beta_0C$, with the electron charge $e$, the Planck constant $h$, and $C$ is the integer-valued chirality (or topological ``charge'') of the two Weyl nodes.
In chiral Weyl semimetals, pairs of Weyl nodes do not appear at the same location in energy due to broken mirror symmetries.
As a result, in the circular photogalvanic response if the Fermi energy is above one node, excitations only access the Weyl node above the Fermi energy allowing a single monopole charge to be estimated.
It was then shown that this quantization does not survive disorder, and \textcite{KonigLevchenko2017} demonstrated using a kinetic equation approach that impurity relaxation, internode scattering, and tilting the Weyl cones modify the photogalvanic response so that it is no longer quantized and disorder dependent.
When this was explored experimentally, it became clear there is an overall scale in the circular photogalvanic effect that is unknown a priori and is sample dependent~\cite{ReesOrenstein2020}.
The lack of quantization due to Coulomb interactions was shown diagrammatically in \textcite{AvdoshkinMoore2020} and the perturbative destabilization of the quantization due to disorder was shown to agree well with numerical calculations in \textcite{WuGuerciFuWilsonPixley2024} using KPM for non-linear response~\cite{JoaoLopes2019}.

\subsection{Quantum oscillations driven by disorder}
\label{sec:log-periodic-oscillations}

Disorder can also lead to quantum oscillations.
Ordinary Shubnikov-de Haas oscillations are periodic in $1/B$ and intrinsic to the band structure.
Above the quantum limit, where only the lowest Landau level is occupied, oscillations periodic in $\ln B$ have been observed~\cite{WangWang2018,LiuWang2020}.
These come from Coulomb impurities~\cite{LiuXie2025}.
A massless Dirac or Weyl fermion is scale free, and a charged impurity with potential $V(r) = -Ze^2/\kappa r$ provides no scale.
Above the threshold $\alpha = Ze^2/\kappa\hbar v_F > 1$, the impurity is supercritical and holds quasibound states with discrete scale invariance.
The magnetic field provides an infrared cutoff.
As it grows, the quasibound states cross the Fermi energy one at a time, at fields that form a geometric series,
\begin{equation}
  \frac{B_n}{B_{n+1}} = \exp\left(\frac{2\pi}{\sqrt{\alpha^2-1}}\right).
  \label{eq:logperiodic_ratio}
\end{equation}
Bulk ZrTe$_5$ shows up to five oscillations in the longitudinal magnetoresistance beyond the quantum limit (about $0.2$~T), with successive fields in a ratio of about $3.2$~\cite{WangWang2018}.
In the theory, the amplitude scales with the density of Coulomb impurities, and Thomas-Fermi screening sets the lowest field and the number of oscillations but not the ratio.

\ifSubfilesClassLoaded{%
\bibliography{master}
}{}

\end{document}

\ifSubfilesClassLoaded{%
\setcounter{section}{5} }{}

\section{Surface States, Boundary Criticality, and Topological Transitions}
\label{sec:surface-states-boundary-criticality}

So far the review has been about the bulk.
Bulk-boundary correspondence implies that topological materials have states on the boundary.
This section considers what disorder does to those states.
Do they localize, broaden, or are they robust?

The single Dirac cone on the surface of a strong topological insulator, with potential disorder, flows to a symplectic metal, never localizing~\cite{BardarsonBeenakker2007} (\cref{sec:SpecFlowLoc,sec:dos-transport}).
In the Bi$_2$Se$_3$ family the surface states survive doping disorder and remain tunable~\cite{HsiehHasan2009,XuHasan2011}, and persist to strong disorder while the bulk gap stays open~\cite{SchubertVojta2012}.

In a weak topological insulator, the topology is protected by a lattice symmetry, which disorder generically breaks.
The surface still avoids localization due to the restoration of the symmetry on average~\cite{RingelStern2012,FulgaAkhmerov2014}.
In the non-Wigner-Dyson classes of topological superconductors, surface states away from zero energy can be detached from the bulk and localize~\cite{AltlandTrifunovic2024}, yet can stay critical when the disorder has a statistical symmetry~\cite{GhorashiFoster2018,SbierskiFoster2020,KarcherFoster2021}.
When the bulk is gapless, as for Fermi arcs, boundary states appear at the same energy as bulk states and mix with them, broadening at any disorder strength~\cite{GorbarSukhachov2016,WilsonDasSarma2018}.

The section begins with Fermi arcs in \cref{sec:bulk-to-surface}, showing how they hybridize with rare states yet retain experimental signatures.
It then turns in \cref{sec:hinge-states} to their counterpart in higher-order semimetals, the hinge states.
Section~\ref{sec:SWQC} discusses Dirac surface states in classes CI, AIII, and DIII, covering the exact theory at zero energy, the finite-energy states where spectrum-wide quantum criticality (SWQC) is seen, and how those states can be detached.
Section~\ref{sec:TSC-surfaces} closes with the quantized surface thermal and spin conductances of topological superconductors and their interaction instabilities.

\subsection{Stability and fate of Fermi arcs in the presence of disorder}~\label{sec:bulk-to-surface}

In 3D topological Weyl semimetals, the surface states are chiral Fermi arc surface states (Sec.~\ref{sec:FermiarcCleanWSM}).
Perturbative effects of disorder renormalize the nature of such surface bound states from exponential to a power law~\cite{GorbarSukhachov2016} and selective disorder (i.e.\ spatially disordered in certain directions only) also allows for a sense of stability of the Fermi arcs~\cite{SlagerRoy2017}.
However, non-perturbative effects of disorder destabilize the Fermi arcs due to an extensive number of hybridized surface and bulk modes, and in summary the Fermi arcs are not robust against weak bulk disorder~\cite{WilsonDasSarma2018}.
Next we review these three aspects of Fermi arc surface states in dirty Weyl semimetals.

\begin{figure}[t]
  \definecolor{arcyellow}{RGB}{251,248,19}%
  \setlength{\unitlength}{0.0012594\linewidth}%
  \begin{picture}(794,702)
    \put(0,349.5){\includegraphics[width=359.5\unitlength,viewport=0 394.5 359.5 747,clip]{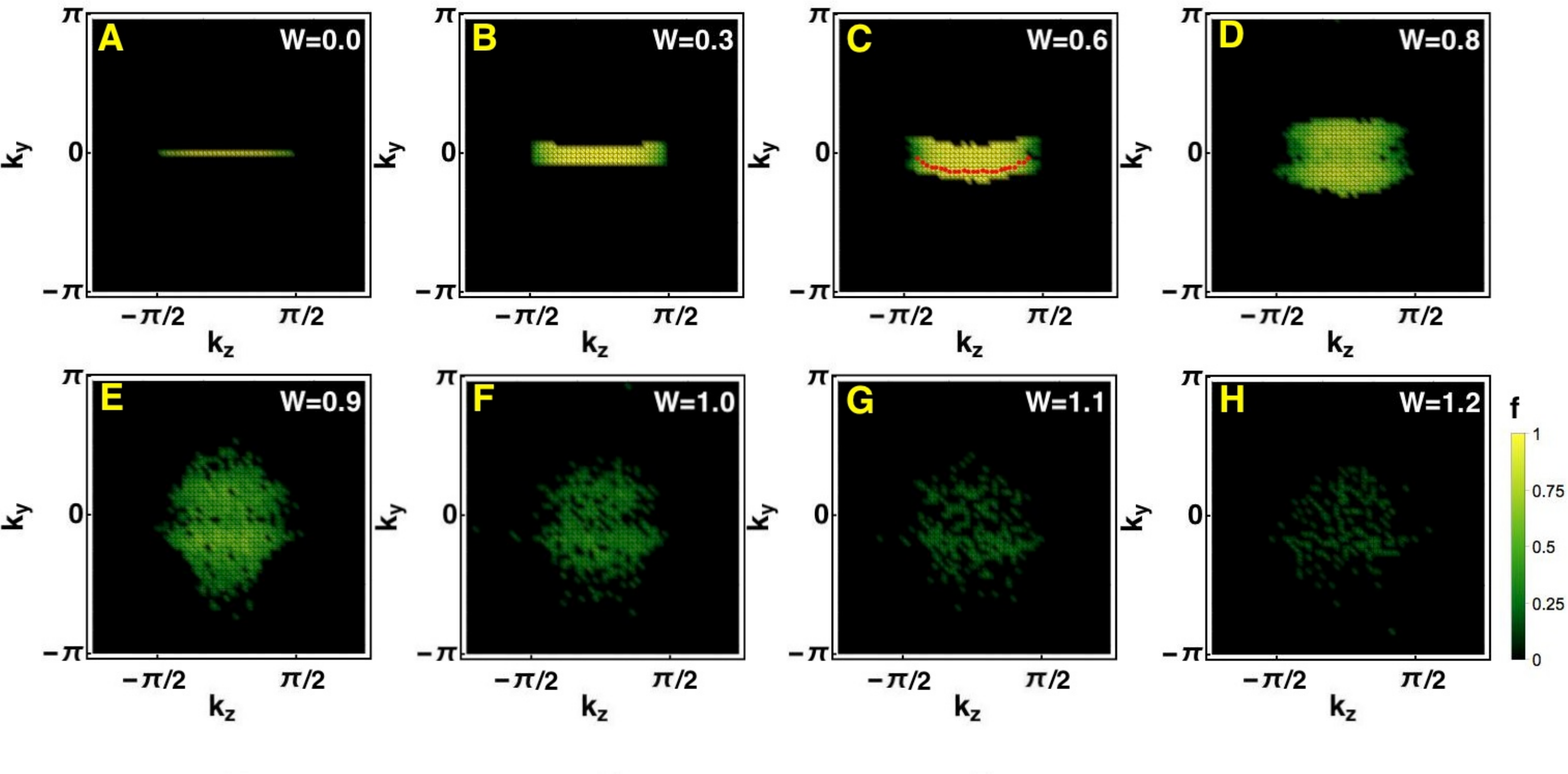}} \put(359.5,349.5){\includegraphics[width=360.5\unitlength,viewport=720.5 394.5 1081 747,clip]{figures/FermiArc_Melting.pdf}} \put(0,0){\includegraphics[width=361\unitlength,viewport=1082 394.5 1443 747,clip]{figures/FermiArc_Melting.pdf}} \put(361,0){\includegraphics[width=432\unitlength,viewport=1082 45 1514 394.5,clip]{figures/FermiArc_Melting.pdf}} \put(456.5,650.5){\color{black}\rule{26\unitlength}{30\unitlength}}%
    \put(469.5,665.5){\makebox(0,0){\color{arcyellow}\fontsize{11}{11}\fontfamily{phv}\fontseries{b}\selectfont B}}%
    \put(96,305){\color{black}\rule{26\unitlength}{27.5\unitlength}}%
    \put(109,320){\makebox(0,0){\color{arcyellow}\fontsize{11}{11}\fontfamily{phv}\fontseries{b}\selectfont C}}%
    \put(457,303){\color{black}\rule{26\unitlength}{28\unitlength}}%
    \put(470,317){\makebox(0,0){\color{arcyellow}\fontsize{11}{11}\fontfamily{phv}\fontseries{b}\selectfont D}}%
  \end{picture}
  \caption{Fraction of the Fermi arc wave-function ($f$) associated with the one-dimensional chiral edge modes as a function of increasing correlated disorder ($W$) that is random along one direction of the system separating the top and bottom surfaces, see Sec.~\ref{sec:correlatdisorder}.
  This is investigated in the lattice Weyl semimetal model in Eq.~\eqref{eq:NvectorWeyllattice} (with open boundary conditions along the $x$-direction), within a fixed energy window of $-0.1 \leq E/t \leq 0.1$ focusing on the top surface (the opposite surface is its opposite chiral partner, see Fig.~\ref{fig:FermiArc}).
  Starting from the clean limit, where the Fermi arc is a straight line, see Fig.~\ref{fig:WeylFermiarcdispersion}(b), which smears out at weak disorder around the average Fermi arc that remains relatively sharp [red dotted line in \textbf{B}], it gradually hybridizes with the emerging metallic bulk for stronger disorder.
  Thus, the disappearance of the Fermi arc promotes a bulk-boundary correspondence across the WSM-to-metal QPT, occurring at a critical disorder strength $W=W_c=1.0 \pm 0.1$.
  The results are obtained in a system with $L=300$ (thickness in the $x$ direction).
  Adapted from \onlinecite{SlagerRoy2017}. }~\label{fig:Fermiarc_Melting}
\end{figure}

\subsubsection{Perturbation theory}

The gapless nature of Weyl Fermi arcs and their connection to gapless bulk modes make them particularly susceptible to disorder.
In \textcite{GorbarSukhachov2016}, the authors demonstrated that due to the perturbative effects of disorder, the surface wavefunction is no longer exponentially bound to the surface [as it is in Eq.~\eqref{eq:FermiarcSS}] but instead decays like $1/x^2$ into the bulk a distance $x$.
These states also developed a finite lifetime on the surface and broadened as a function of energy and $k_z$, which produces dissipative Fermi arc states.
The power-law decay makes it so that even at weak disorder the wavefunctions from the two surfaces will strongly mix, inevitably.

\subsubsection{Correlated disorder}
\label{sec:correlatdisorder}

In order to suppress the perturbative contribution that endows the states with a power law bound nature and see a clear stability of the Fermi arcs, an effective correlated disorder potential can be used.
In \textcite{SlagerRoy2017} an effective one-dimensional disorder potential that only acts along the direction with open boundary conditions was introduced.
Figure~\ref{fig:Fermiarc_Melting} displays the fraction $f$ of the arc wave function associated with the one-dimensional chiral edge states within the energy window $-0.1 \leq E/t \leq 0.1$, as a function of increasing disorder $W$.
As disorder increases, the renormalized Fermi velocity $v$ in the bulk decreases, so more chiral edge states are allowed within the same energy window, while their surface localization gets weaker due to emerging metallicity in the system.
Close to the WSM-to-metal transition, occurring at $W=W_c = 1.0 \pm 0.1$, the wave functions become mostly bulk, with only a small fraction localized on the surface, consistent with the loss of topological protection for the Fermi arcs when the bulk becomes a metal.

In \textcite{SlagerRoy2017} it was found that the Fermi arcs dissolve for $W=W_\ast<W_c$, where $W_\ast \approx 0.8$ (Fig.~\ref{fig:Fermiarc_Melting}) is approximately independent of system size.
For a finite system there is hybridization between surface states on opposite sides of the sample, set by their overlap, which grows with the localization length $\ell$ at a given $k_z$; $\ell$ is inversely proportional to the band gap of the underlying quantum anomalous Hall insulator layer.
As a result, in the clean system $\ell$ diverges as we approach a Weyl node, and the two arcs are connected through the Weyl nodes, creating one complete Fermi surface.
This length is in addition to the correlation length $\xi$ associated with disorder, which diverges as $\xi \sim |\delta|^{-\nu}$ near the transition, where $\delta=(W-W_c)/W_c$, as described in Sec.~\ref{sec:dos-transport} when ignoring non-perturbative effects of Sec.~\ref{sec:rare-regions-avoided-criticality}.
When $\xi \sim L$ (system size in the $x$ direction), all points along the Fermi arc hybridize significantly and gain support within the bulk; this naturally occurs for $W<W_c$ in any finite system, dissolving the Fermi arc into the bulk metallic states.
Furthermore, this happens first near the end points of the Fermi arc, where weaker disorder ($W<W_\ast$) can already facilitate such hybridization.
In this way, the dissolution of the well-defined Fermi arc with increasing disorder foreshadows the WSM-to-metal QPT.
This destruction of the boundary states highlights the topological nature of the transition through the bulk-boundary correspondence.
These observations extend to finite temperature and chemical potential, where shorter but still well-defined Fermi arcs remain~\cite{SlagerRoy2017} in clean systems, which then dissolve with increasing disorder via the mechanism discussed above.

\begin{figure}
  \centering
  \leavevmode\llap{\raisebox{-10pt}[0pt][0pt]{(a)}\hspace{2pt}}\includegraphics[width=0.47\linewidth,angle=-90]{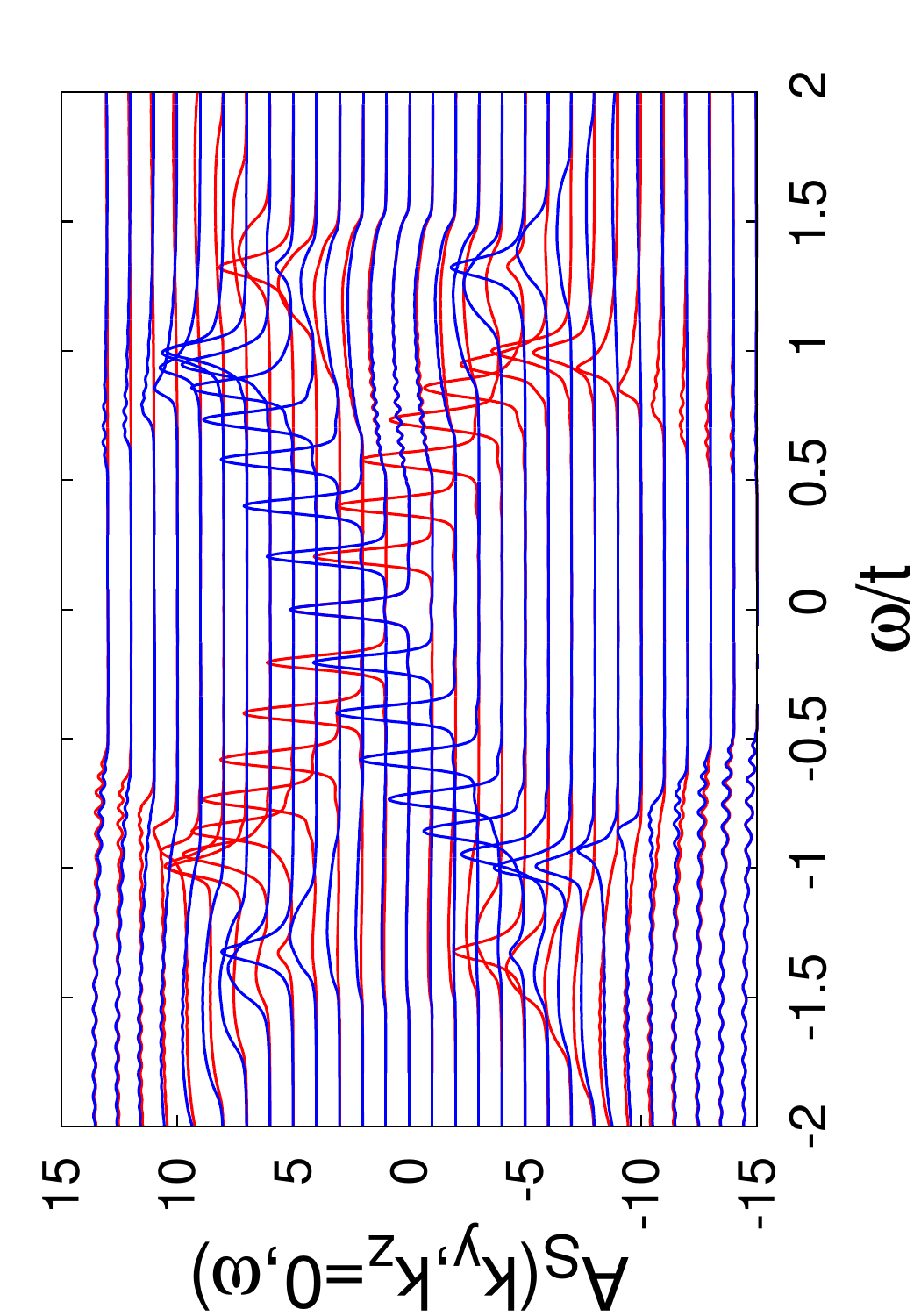}\par \leavevmode\llap{\raisebox{-10pt}[0pt][0pt]{(b)}\hspace{2pt}}\includegraphics[width=0.47\linewidth,angle=-90]{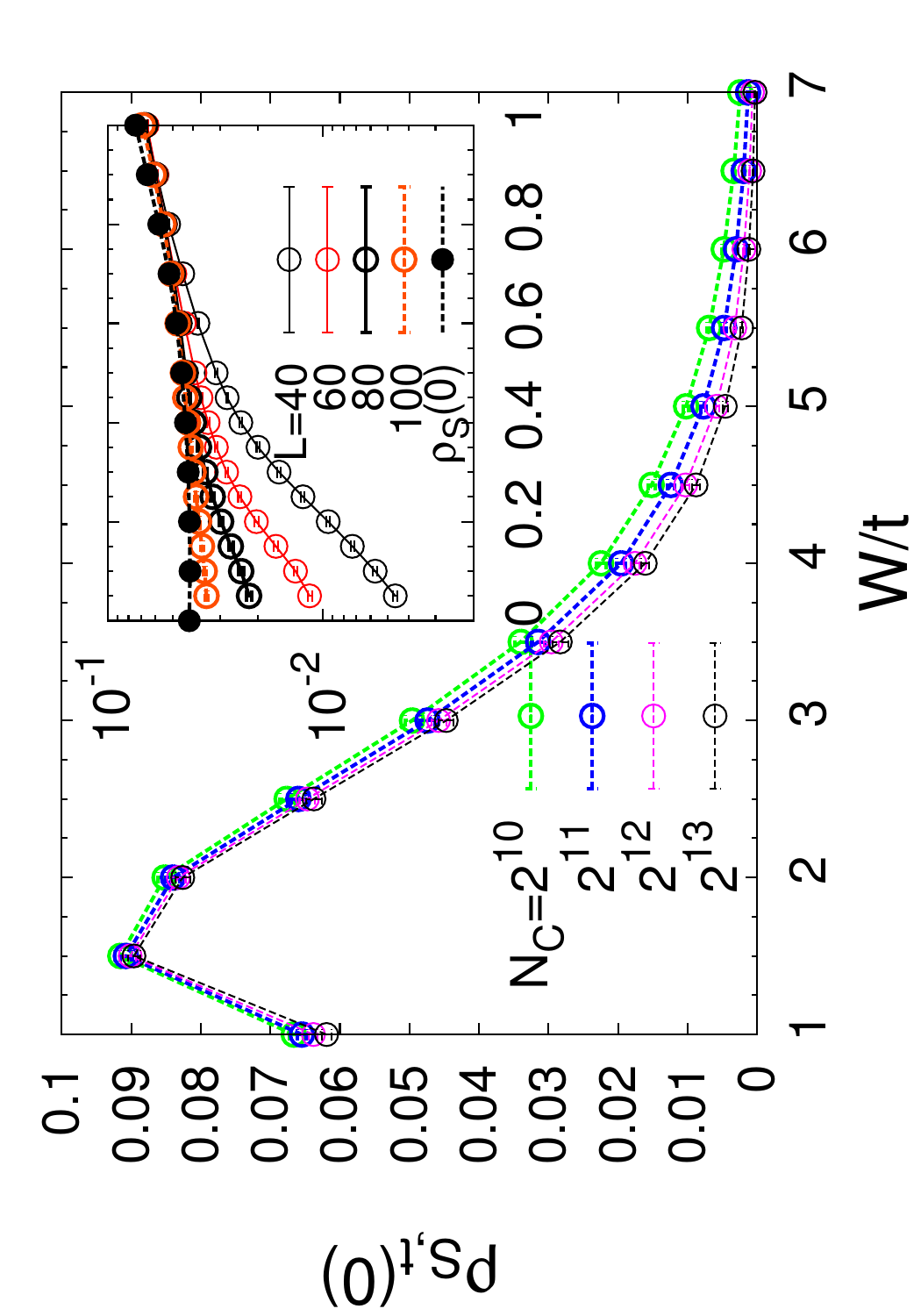}
  \caption{Disorder broadening the surface spectral function of Weyl Fermi arcs for an uncorrelated random potential for the lattice model of \textcite{WilsonDasSarma2018}.
  (a) Surface electronic dispersion curves from the two surfaces (blue is the top and red is the bottom) showing the surface Fermi arc ``bands'' from Fig.~\ref{fig:FermiArc} broadened into Lorentzians that come from and emerge into the bulk bands.
  (b) The typical density of states for various Chebyshev expansion orders $N_C$, which goes to zero at large disorder strength showing that this is the only regime that localizes.
  (Inset) Comparing the typical and average density of states at weak disorder showing that they converge to one another in the limit of large system size, displaying metallic behavior.
  Taken from \onlinecite{WilsonDasSarma2018}.}
  \label{fig:BroadenedFermiarcs}
\end{figure}

We now turn to how this picture is modified when taking into account the full random potential that is uncorrelated and acts in all three directions, equally.

\subsubsection{Uncorrelated disorder and rare region effects}
\label{sec:Fermiarcs_non-perturbative}

The full effects of a disorder potential on the Weyl Fermi arcs were considered in \textcite{WilsonDasSarma2018}.
The perturbative broadening dominates the contribution to the lifetime of Fermi arc states, which become intrinsically broadened Lorentzian like line shapes as displayed in Fig.~\ref{fig:BroadenedFermiarcs}(a).
In particular, the broadening is non-zero for any disorder strength and rises smoothly with increasing disorder~\cite{WilsonDasSarma2018}.
The clear bulk surface hybridization can also be observed by studying the spatial dependence of the spectral functions along the open boundary direction (perpendicular to the arcs)~\cite{WilsonDasSarma2018}.

While the average spectral function displays mainly perturbative behavior, it is important to first ensure that the Fermi arcs do not localize at weak disorder.
Naive symmetry arguments that ignore the topological nature of the problem would treat them as an effective 1D system without time reversal symmetry and imply localization at any disorder; however, as these are edge modes of QAHI layers, these arguments do not apply and they remain delocalized.
To detect Anderson localization, \textcite{WilsonDasSarma2018} studied the typical density of states, the geometric mean of the local density of states $\rho_{\mathbf{r}}(E)$, defined as $\rho_{\mathrm{typical}}\equiv \exp(\overline{\log \rho_{\mathbf{r}}})$.
The typical density of states on the surface is shown to coincide with the average density of states in Fig.~\ref{fig:BroadenedFermiarcs}(b), which demonstrates that the surface states are not localized for weak disorder.
At larger disorder strengths, on the order of the bandwidth, the Fermi arcs do localize, which coincides with the localization of the bulk states as shown in \textcite{WilsonDasSarma2018} by looking at the typical density of states in the bulk and the level statistics with periodic and open boundary conditions.

To understand the fate of Fermi arcs in the presence of the non-perturbative effects of disorder, both perturbative and rare non-dispersing eigenstates hybridize with the surface states~\cite{WilsonDasSarma2018}.
In particular, non-dispersing rare states directly hybridize with the surface states and hybridize the two surfaces, pulling their spectral weight into the bulk (Fig.~\ref{fig:rarestates_Fermiarcs}).
As the bulk rare states arise from the exponentially small contribution to the density of states (Sec.~\ref{sec:rare-regions-avoided-criticality}), their number grows like $\sim L^3$.
In contrast, the number of metallic Fermi arc surface states grows like $\sim L^2$, which can all hybridize with bulk rare states, thus destabilizing them.

\begin{figure}
  \centering
  \setlength{\unitlength}{0.0042\linewidth}%
  \begin{picture}(201,100)
    \put(0,0){\includegraphics[width=201\unitlength,viewport=40 0 241 100,clip]{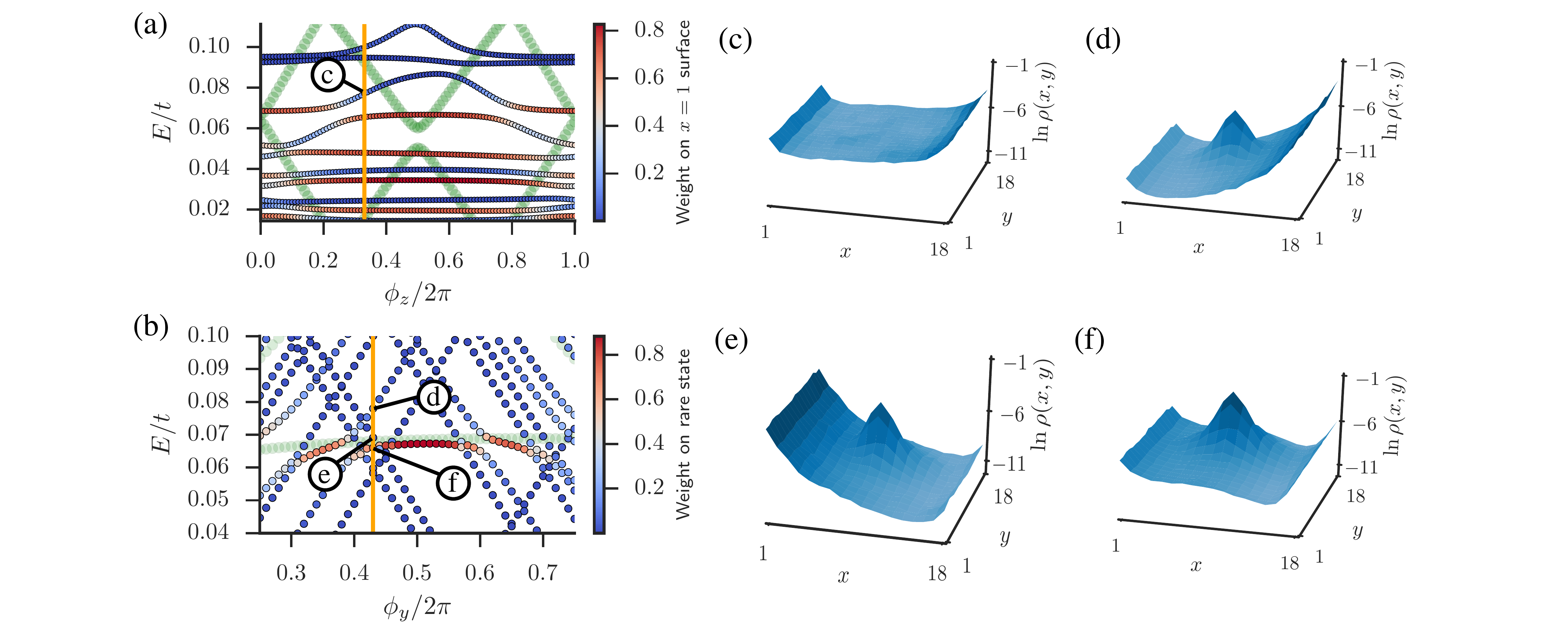}} \put(2,85.5){\color{white}\rule{13\unitlength}{14.5\unitlength}}%
    \put(187,85.5){\color{white}\rule{14\unitlength}{11\unitlength}}%
    \put(2.8,91){\makebox(0,0)[bl]{(a)}}%
    \put(97.9,72.4){\color{white}\circle*{7.6}}\put(97.9,72.4){\makebox(0,0){b}}%
    \put(63.5,48.3){\color{white}\circle*{7.6}}\put(63.5,48.3){\makebox(0,0){c}}%
    \put(104.2,45.4){\color{white}\circle*{7.6}}\put(104.2,45.4){\makebox(0,0){d}}%
  \end{picture}\par
  \setlength{\unitlength}{0.00478\linewidth}%
  \begin{picture}(209,101.5)
    \put(0,0){\includegraphics[width=111\unitlength,viewport=338 95.5 449 197,clip]{figures/hybridization-twistDisperions.png}} \put(111,0){\includegraphics[width=98\unitlength,viewport=240 0 338 101.5,clip]{figures/hybridization-twistDisperions.png}} \put(7,85.5){\color{white}\rule{12.5\unitlength}{10.5\unitlength}}%
    \put(4,87){\makebox(0,0)[bl]{\footnotesize (b)}}%
    \put(115,87){\makebox(0,0)[bl]{\footnotesize (c)}}%
  \end{picture}\par
  \begin{picture}(111,101.5)
    \put(0,0){\includegraphics[width=111\unitlength,viewport=338 0 449 101.5,clip]{figures/hybridization-twistDisperions.png}} \put(3.5,85.5){\color{white}\rule{12\unitlength}{10.5\unitlength}}%
    \put(4,87){\makebox(0,0)[bl]{\footnotesize (d)}}%
  \end{picture}
  \caption{Hybridization between Fermi arcs and rare states in the Weyl lattice model in Eq.~\eqref{eq:NvectorWeyllattice}~\cite{WilsonDasSarma2018} with an uncorrelated random potential.
  (a) Twist dispersion, see Sec.~\ref{sec:twist_and_raredispersions}, for a rare non-dispersing state that is hybridized with several Fermi arc surface states; green is the dispersion with periodic boundary conditions in all directions.
  (b)-(d) Wavefunction probability distribution projected into the $x-y$ plane corresponding to hybridized bands in (a).}
  \label{fig:rarestates_Fermiarcs}
\end{figure}

Signatures of Fermi arcs also show up in the entanglement spectrum. In a clean Weyl semimetal cut in real space, the reduced correlation matrix has eigenvalues $\xi=1/2$ along a line connecting the projections of the Weyl nodes~\cite{WangXing2014}. With uncorrelated random potential disorder, exact diagonalization shows that these eigenvalues are no longer pinned for any finite $W$: their distribution keeps a broadened peak at $1/2$ that merges into the background near the avoided transition at $W_c$ (Sec.~\ref{sec:rare-regions-avoided-criticality})~\cite{MohrSzabo2026}.
The entanglement entropy evolves smoothly across $W_c$, consistent with the area law of conventional diffusive metals~\cite{Potter2014,BurmistrovMirlin2017}.

\subsubsection{Fermi arcs and the anomalous Hall response}
Because of their chiral nature, Fermi arcs also play an important role for the anomalous Hall response $\sigma_{xy}$ of a Weyl semimetal~\cite{BurkovBalents2011,Burkov2014a,ChenXie2015,SuWang2017,ShapourianHughes2016,ChenXu2018,BreitkreizBrouwer2019}.
\textcite{Burkov2014a} calculates $\sigma_{xy}$ in the presence of disorder using the Born approximation and finds that disorder does not significantly alter $\sigma_{xy}$.
\textcite{ChenXie2015} and \textcite{ChenXu2018} report numerical calculations of $\sigma_{xy}$ for a lattice model with broken time-reversal symmetry.
These authors find that the anomalous Hall effect persists through the transition to the diffusive metal phase and decays at strong disorder.

\subsubsection{Observation of Fermi arcs in experiment}
Fermi arcs have been detected in experiments through several diagnostics.
One indication came through magneto-transport~\cite{MollAnalytis2016} that was described as wavepacket transport along the Fermi arcs and through the bulk~\cite{PotterVishwanath2014}.
Fermi arcs were detected directly in ARPES measurements~\cite{XuHasan2015b,LvDing2015a} and scanning tunneling microscopy experiments~\cite{InoueYazdani2016}.
In each case, the Fermi arcs have been seen in a broadened form, consistent with the perturbative picture of generating a finite lifetime for any disorder strength.
A detailed recent experimental study in the inversion broken Weyl semimetal NdAlSi systematically increased the disorder on the surface.
Through ARPES measurements, the systematic suppression of the surface Fermi arcs was observed~\cite{LiTjernberg2025} in qualitative agreement with the theoretical picture put forth in this section.

\subsection{Hinge states of higher-order semimetals}
\label{sec:hinge-states}

As discussed in Sec.~\ref{sec:FermiarcCleanWSM}, the Fermi-arc surface states of a Weyl semimetal are the boundary manifestation of the nontrivial topological charge of the Weyl cone.
Symmetry-protected 3D Dirac semimetals and nodal-line semimetals (Sec.~\ref{sec:nodal-line-semimetals}), which have no such topological charge, can have boundary states on hinges of the crystal instead of on a full surface.
Such ``higher-order'' boundary states are well-known from the theory of topological gapped band structures~\cite{BenalcazarHughes2017a,BenalcazarHughes2017b,SongFang2017,LangbehnBrouwer2017,TrifunovicBrouwer2019,Schindler2018,TrifunovicBrouwer2020}.
For a higher-order semimetal, the hinge states are non-dispersing bands or dispersing states with a protected crossing at a time-reversal or particle-hole invariant momentum~\cite{Ezawa2018,LinHughes2018,CalugaruRoy2019,WangZhao2020,WiederBernevig2020,SimonBrouwer2022}.
For a strict topological protection, an antisymmetry (chiral symmetry or particle-hole symmetry) is required, which pins the flat band or the level crossing to zero energy, together with a crystalline symmetry, such as rotation, mirror, or inversion~\cite{SimonBrouwer2022}.
In contrast, whether the nodal points are of Dirac or nodal-line type is typically determined by the crystalline symmetries alone and does not depend on the presence of an additional antisymmetry.

The effect of disorder on the nodal points in the bulk dispersion has been discussed extensively in Secs.~\ref{sec:dos-transport} and \ref{sec:rare-regions-avoided-criticality}.
Since it depends on local properties of reciprocal space only (in contrast to the topology, which is a global property of the band structure), this phenomenology is unaffected by the presence of higher-order topology.
Indeed, \textcite{SzaboRoy2020} showed that a model of a higher-order Dirac semimetal exhibits a semimetal--diffusive metal transition at a finite disorder strength with critical exponents that are the same as those in semimetals without protected hinge states.
Since the bulk density of states vanishes at the nodes, weak disorder acts on the hinge states mainly by mixing zero-energy states with each other~\cite{IkegayaYasuhiro2017,SimonBrouwer2022}.
(An exception is when symmetries of the band structure and the disorder forbid mixing of hinge states with themselves, see \onlinecite{SimonBrouwer2022,DingChen2024}.)
As a consequence, the hinge states are expected to gradually melt upon approaching the transition to the diffusive metal, when the bulk density of states becomes finite~\cite{SzaboRoy2020}.
Since they are no longer pinned at zero energy, the absence of topological protection of hinge states in semimetals without particle-hole or chiral symmetry also implies an increased susceptibility to disorder.

\subsection{Dirac surface states and spectrum-wide quantum criticality (SWQC)
\label{sec:SWQC}}

The distinction between non-localizable and localizable bulk topological phases was reviewed in Sec.~\ref{sec:SpecFlowLoc} and Table~\ref{Table:10foldwayRev}.
In this subsection and the next, we consider the protection (or not) of topological surface states from Anderson localization in the localizable classes CI and AIII.
\emph{Quasiperiodic} versions of these effective surface theories have been studied in the context of fractality-enhanced superconductivity in twisted trilayer graphene~\cite{ZhangFoster2025,ZhangFoster2026}, see Sec.~\ref{sec:TTG} for a review.

Surface states of bulk class-CI and AIII phases are generically expected to manifest as $|w|$ ``colors'' (or valleys) of 2D Dirac fermions, where $w$ is the integer-valued bulk winding number.
Classes CI, AIII and DIII can be ``naturally'' realized\footnote{Here the notion of naturalness is that no artificial constraints are required to realize non-Wigner-Dyson classes as superconductors.
Particle-hole symmetry is ``automatic'' in a superconductor~\cite{Zirnbauer1996,AltlandZirnbauer1997,Foster10fold}.
Combinations of physical time-reversal $T$ and continuous SU(2) or U(1) spin symmetries yield a panoply of different symmetry classes including CI, AIII, DIII (with $T$) and C, A, and D (without $T$)~\cite{SchnyderLudwig2008,RyuLudwig2010}.
By contrast, schemes for realizing non-Wigner-Dyson classes in normal-fermion bands typically rely upon engineered hopping so as to preserve a lattice particle-hole or chiral symmetry.
The challenge for topological superconductors is that one needs an exotic (non-$s$-wave) bulk pairing symmetry (likely induced via strong electron correlations) that preserves a full bulk quasiparticle gap~\cite{QiZhang2011,Mizushima2016}. } as 3D bulk topological superconductors with time-reversal symmetry~\cite{SchnyderLudwig2008}.
The charge-neutral fermionic topological superfluid $^3$He-$B$ exemplifies class DIII.
At the time of writing, the only candidate solid-state material that has survived some scrutiny as a possible solid-state topological superconductor (again in class DIII) is UTe$_2$~\cite{SuetsuguMatsuda2024,GuLee2025}.
See \textcite{SchnyderLudwig2009a,XieFoster2015,AltlandTrifunovic2024} for examples of mean-field Bogoliubov-de Gennes class-CI and AIII lattice models.

\subsubsection{Surface-state Dirac models and $E = 0$ conformal field theory \label{sec:TSCSSE=0}}

Physical time-reversal symmetry manifests as an anomalous chiral $S$ condition (Table~\ref{Table:10foldway}) in 2D Dirac surface-state realizations of classes CI, AIII, and DIII.
The chiral symmetry is anomalous in that it cannot (exactly) arise in any 2D crystal, owing to the presence of a Wess-Zumino-Witten term in the effective field theory of the dirty surface~\cite{BernardLeClair2002,SchnyderLudwig2008,RyuLudwig2010}.
This chiral symmetry dictates that any physical perturbation that preserves defining symmetries (such as time-reversal) \emph{must} enter to leading order as coupling to synthetic color, U(1), or gravitational gauge potentials.

The generic surface Dirac Hamiltonian takes the form
\begin{equation}\label{eq:hWZNW}
  {h} = - i v \, \sigb \cdot \left[\vex{\nabla} + i \, \vex{A}^a(\vex{r}) \, \kah^a\right],
\end{equation}
where $\sigb = \{\sigh^{x,y}\}$ are Pauli matrices and $\{\kah^a\}$ are Hermitian $|w| \times |w|$ matrices that generate U($|w|$) (class AIII) or Sp($|w|$) (class CI) color-space rotations.
The key chiral symmetry is
\begin{equation}\label{eq:WZNWChiral}
  - \sigh^3 \, {h} \, \sigh^3 = {h},
\end{equation}
which forbids mass terms that could open up a gap at the surface Dirac point.
We note that the chiral limit of twisted multilayer graphene in the $K$ valley takes exactly the same form as Eq.~\eqref{eq:hWZNW}, see Eq.~\eqref{eq:BM} and Sec.~\ref{sec:TTG}.

Here we ignore spatial modulation of the Fermi velocity $v(\vex{r})$, although this is the \emph{only} way that symmetry-preserving external perturbations can manifest at the surface of a class-DIII solid-state $^3$He-$B$ analog.
In that case, the single surface Majorana cone conserves only energy, so the coupling to outside perturbations occurs via its stress tensor [quenched gravitational disorder, equivalent to a spatial variation of the pairing amplitude $\Delta(\vex{r})$ at the surface~\cite{GhorashiFoster2020,DavisFoster2022}].

In order to deal with the vector potential disorder, we can write a replicated 2+0-D path integral designed to calculate wave-function properties at energy $E$.
The resulting action can be cast as a Euclidean spacetime integral for fermions in 1+1-D,
\begin{equation}\label{eq:SEuc}
  S
  =
  \int
  d^2\vex{r}
  \left\{
  \begin{aligned}
    -
    &
    i \, E \,
    \left(
    \bar{R} \, L + \bar{L} \, R
    \right)
    \\
    +
    &
    \bar{R}_{c,i}
    \left[
    \delta_{c,c'} \, \partial - A^a \left(\kah^a\right)_{c,c'}
    \right]
    R_{c',i}
    \\
    +
    &
    \bar{L}_{c,i}
    \left[
    \delta_{c,c'} \, \bar{\partial} - \bar{A}^a \left(\kah^a\right)_{c,c'}
    \right]
    L_{c',i}
  \end{aligned}
  \right\}\!,
  \!
\end{equation}
where repeated indices are summed, $\{z,\bar{z}\} \equiv x \pm i y$, $\{\partial,\bar{\partial}\} \equiv \{\partial/\partial z,\partial/\partial \bar{z}\}$, and $\{A^a,\bar{A}^a\} \equiv i \left(A_{x}^a \mp i \, A_{y}^a\right)$.
The ``right-moving'' $R_{c,i}$ and ``left-moving'' $L_{c,i}$ fermion fields carry color $c \in \{1,\ldots,|w|\}$ and replica $i \in \{1,2,\ldots,n\}$ indices.
Eq.~\eqref{eq:SEuc} follows from the decomposition $ \psi^{\mathsf{T}} \rightarrow [ L \, R ], $ $ \psi^\dagger \rightarrow [ \bar{R} \, \bar{L} ]. $ Finally, we note that the single-particle energy $E$ formally enters the 1+1-D action as a ``tachyonic'' (purely imaginary) mass.

The disorder $\{A,\bar{A}\}$ in Eq.~\eqref{eq:SEuc} couples separately to the left- and right-color Kac-Moody currents.
Averaging over these produces a four-fermion effective ``interaction'' with a marginally relevant coupling.
For $E = 0$, each chiral sector \emph{fractionalizes} [a non-abelian version of spin-charge separation~\cite{TsvelikBook1995,FosterChou2014}].
The unperturbed replica sector forms a \emph{conformal remnant}, with which physical observables (at zero energy) can be computed.
This fractionalization is formally encoded by the conformal embedding rules~\cite{FosterChou2014}
\begin{equation}\label{eq:Embed}
  \begin{array}{llll}
    \textrm{Class } & \textrm{Embedding} & |{w}|  & \\
    \hline
    \textrm{CI} & \textrm{SO}(4 n k)_1 \supset \textrm{Sp}(2 n)_k \oplus \textrm{Sp}(2 k)_n \; & 2 k &(k \geq 1) \\
    \textrm{AIII} & \textrm{U}(n k)_1 \supset \textrm{U}(n)_k \oplus \textrm{SU}(k)_n \; & k &(k \geq 2) \\
    \textrm{DIII} & \textrm{SO}(n k)_1 \supset \textrm{SO}(n)_k \oplus \textrm{SO}(k)_n \; & k  &(k \geq 3)\\
    \hline
  \end{array}
\end{equation}
so that the conformal remnant theory for class CI, AIII, or DIII is $\textrm{Sp}(2 n)_k$, $\textrm{U}(n)_k$, or $\textrm{SO}(n)_k$.
Using these current algebras and taking the $n \rightarrow 0$ limit, one can prove that the $E = 0$ state is quantum-critical with universal multifractal statistics.
The multifractal spectrum of wave function fluctuations is exactly parabolic and encoded in the parameter $\theta$ [Eqs.~\eqref{eq:tauqDef} and \eqref{eq:RenyiqDef}], and given by~\cite{LudwigGrinstein1994,MudryWen1996,CauxTsvelik1996,FosterYuzbashyan2012,FosterChou2014}
\begin{equation}\label{eq:WZNW-MFCDim}
  \begin{array}{lllll}
    \text{Class} &\quad & |{w}| &\quad & \;\;\; \theta_k \\
    \hline
    \text{CI} & &  2 k & & {{   {1}/{[2(k+1)]}    }}
    \\[1pt]
    \text{AIII} & &  k \geq 1 & & {{ {(k-1)}/{k^2} + \lambda_A       }}
    \\[1pt]
    \text{DIII} & &  k \geq 3 & & {{  {1}/{(k - 2)}      }}
  \end{array}
\end{equation}
Unlike disordered metals, the density of states is also critical for these WZNW surface states, and scales with energy as in Eq.~\eqref{RhoScalCrit}, with
\begin{equation}\label{eq:WZNW-DoSExp}
  \begin{array}{lllll}
    \text{Class} &\, & |{w}| &\, & 2/z - 1 \\
    \hline
    \text{CI} & &  2 k & & {{{1}/{(4 k + 3)}}}
    \\[1pt]
    \text{AIII} & &  k \geq 1 & & {{{(1 - k^2 \, \lambda_A)}/{(2 k^2 - 1 + k^2 \, \lambda_A)}}}
    \\[1pt]
    \text{DIII} & &  k \geq 3 & & {{- {1}/{(2 k - 3)}}}
  \end{array}
\end{equation}
In Eqs.~\eqref{eq:WZNW-MFCDim} and \eqref{eq:WZNW-DoSExp}, $\lambda_A$ denotes the variance of \emph{Abelian} vector potential disorder, a purely marginal perturbation that is allowed in symmetry class AIII only.

\subsubsection{$E \neq 0$ surface states and the SWQC phenomenology \label{sec:SWQCNum}}

The exact results encapsulated by Eqs.~\eqref{eq:WZNW-MFCDim} and \eqref{eq:WZNW-DoSExp} obtain from Eqs.~\eqref{eq:Embed} and \eqref{eq:SEuc} with $E = 0$.
(The critical behavior of the density of states is inferred from the scaling dimension of the associated operator in the zero-energy theory.)
Nonzero $E$ couples the chiral sectors together, and destabilizes the WZNW fixed point.
This means that finite-energy surface states require a separate analysis.

This subsection deals with a phenomenology called ``spectrum-wide quantum criticality'' (SWQC), whereby \emph{all} 2D surface states of bulk class CI, AIII, and DIII topological phases avoid Anderson localization.
It is now understood that SWQC is not generically robust at the boundary of a bulk topological phase, but can arise with a certain statistical symmetry of the disorder~\cite{AltlandTrifunovic2024}.
This is intimately related to the localizability of classes CI and AIII (and DIII for even winding numbers), as reviewed in Sec.~\ref{sec:SpecFlowLoc}.
Evidence for the failure of SWQC is presented in the subsequent Sec.~\ref{sec:fragile}.
Here we introduce the idea and also demonstrate that continuum 2D Dirac models \emph{exhibit robust SWQC}.
This fact resurfaces in the physics of 2D quasiperiodic moir\'e materials such as twisted trilayer graphene, see Secs.~\ref{sec:TTG} and \ref{sec:QPInst}.

We review SWQC for finite-energy surface states of classes CI and AIII phases~\cite{GhorashiFoster2018,SbierskiFoster2020,KarcherFoster2021}.
[Class DIII, involving quenched gravitational disorder, is a more intricate story~\cite{GhorashiFoster2020}.] In the SWQC scenario, surface states remain quantum-critical (multifractal), and exhibit universal, energy-independent statistics.
These statistics are tied to particular \emph{topological quantum phase transitions} in 2D. In particular, class-CI surface states are predicted to exhibit fractal statistics associated to the class-C \emph{spin} quantum Hall plateau transition~\cite{Kagalovsky1999,Gruzberg1999,SenthilMarstonFisher1999,Cardy2000,Beamond2002,EversMirlin2003}, a spin-transport analog of the integer quantum Hall plateau transition that can occur in principle in a $d+id$ superconductor.
Class-AIII surface states are predicted to exhibit statistics associated to the ordinary (class-A) quantum Hall plateau transition.

The SWQC phenomenology can be partially justified on the basis of target manifold symmetry in the corresponding replica nonlinear sigma models for classes CI and AIII~\cite{GhorashiFoster2018,SbierskiFoster2020}; as an example, we consider the latter.
The disordered AIII surface encoded by the $\textrm{U}(n)_k$ conformal field theory is represented by the following nonlinear sigma model~\cite{FosterChou2014}
\begin{align}
  S
  =&\,
  \frac{\sigma_{xx}}{8}
  \int
  d^2\vex{r}
  \,
  \mathsf{tr}
  \!\left[
  \vex{\nabla} \hat{Q}^\dagger
  \cdot
  \vex{\nabla} \hat{Q}
  \right]
  \nonumber\\
  &\,
  -
  \frac{\lambda_A \, k^2}{8 \pi^2}
  \int
  d^2\vex{r}
  \,
  \mathsf{tr}
  \!\left[
  \hat{Q}^\dagger
  \vex{\nabla}
  \hat{Q}
  \right]
  \cdot
  \mathsf{tr}
  \!\left[
  \hat{Q}^\dagger
  \vex{\nabla}
  \hat{Q}
  \right]
  \nonumber\\
  &\,
  -
  \frac{i k}{12 \pi}
  \int
  d^2\vex{r}
  \,
  d \mathcal{R}
  \,
  \epsilon^{a b c}
  \,
  \mathsf{tr}
  \!\left[
  (\hat{Q}^\dagger \partial_a \hat{Q})
  (\hat{Q}^\dagger \partial_b \hat{Q})
  (\hat{Q}^\dagger \partial_c \hat{Q})
  \right]
  \nonumber\\
  &\,
  +
  \frac{i \omega}{2}
  \int
  d^2\vex{r}
  \,
  \mathsf{tr}
  \!\left[
  \hat{\Lambda}
  \left(
  \hat{Q} + \hat{Q}^\dagger
  \right)
  \right].
  \label{eq:WZNW}
\end{align}
Here $\hat{Q}$ is a U($2n$) unitary matrix acting on replica $\otimes$ retarded-advanced spaces, $\sigma_{xx} = k / \pi$ is the universal Landauer conductance of the $E = 0$ topological surface state~\cite{LudwigGrinstein1994,SchnyderLudwig2008,XieFoster2015}, $k$ is the modulus of the bulk winding number (equal to the number of surface Dirac cones), and $\omega$ denotes the ac frequency of the conductivity, used to probe surface states at nonzero energies.
The matrix $\hat{\Lambda}$ sets the saddle point, but can be absorbed into $\hat{Q}$.
The WZNW term appears on the third line, and requires extending the domain of definition ``into the bulk'' \cite{KonigMirlin2012} via the radial coordinate $\mathcal{R}$.

At $\omega = 0$, Eq.~\eqref{eq:WZNW} possesses U($2n$) $\times$ U($2n$) symmetry (corresponding to independent left- and right-group multiplications on $\hat{Q}$), and represents the conformal field theory encoding the critical properties of the $E = 0$ state.
For $\omega \neq 0$, the symmetry is broken down to the diagonal U($2n$), and the coupling $\omega$ is relevant (flows to strong coupling under the RG).
The finite-energy states should preserve the diagonal U($2n$) symmetry (class A).
This is obtained by imposing the additional constraint $\hat{Q} = \hat{Q}^\dagger$.
Then Eq.~\eqref{eq:WZNW} deforms to~\cite{SbierskiFoster2020}
\begin{align}
  S
  \rightarrow
  &\,
  \frac{\sigma_{xx}}{8}
  \int
  d^2\vex{r}
  \,
  \mathsf{tr}
  \!\left[
  \vex{\nabla} \hat{Q}
  \cdot
  \vex{\nabla} \hat{Q}
  \right]
  \nonumber\\&\,
  -
  \frac{\sigma_{xy}}{8}
  \int
  d^2\vex{r}
  \,
  \epsilon^{i j}
  \mathsf{tr}
  \!\left[
  \hat{Q}
  \,
  \partial_i \hat{Q}
  \,
  \partial_j \hat{Q}
  \right]\!.
  \label{Pruisken}
\end{align}
This is the standard Pruisken sigma model for the integer quantum Hall effect, with a Hall conductivity $\sigma_{xy} = k/2$; the WZNW term becomes the topological theta term.
Half-integer values of $\sigma_{xy}$ correspond to the topological angle $\pi$, where the Pruisken model is supposed to encode the critical behavior at the plateau transition \cite{AltlandSimons2023}.
This suggests that \emph{all} finite-energy surface states of a class AIII topological phase with odd winding numbers $k$ should exhibit IQH plateau transition criticality.
At the same time, even winding numbers are predicted to Anderson localize.

\begin{figure}[b!]
  \centering
  \includegraphics[width=0.46\textwidth]{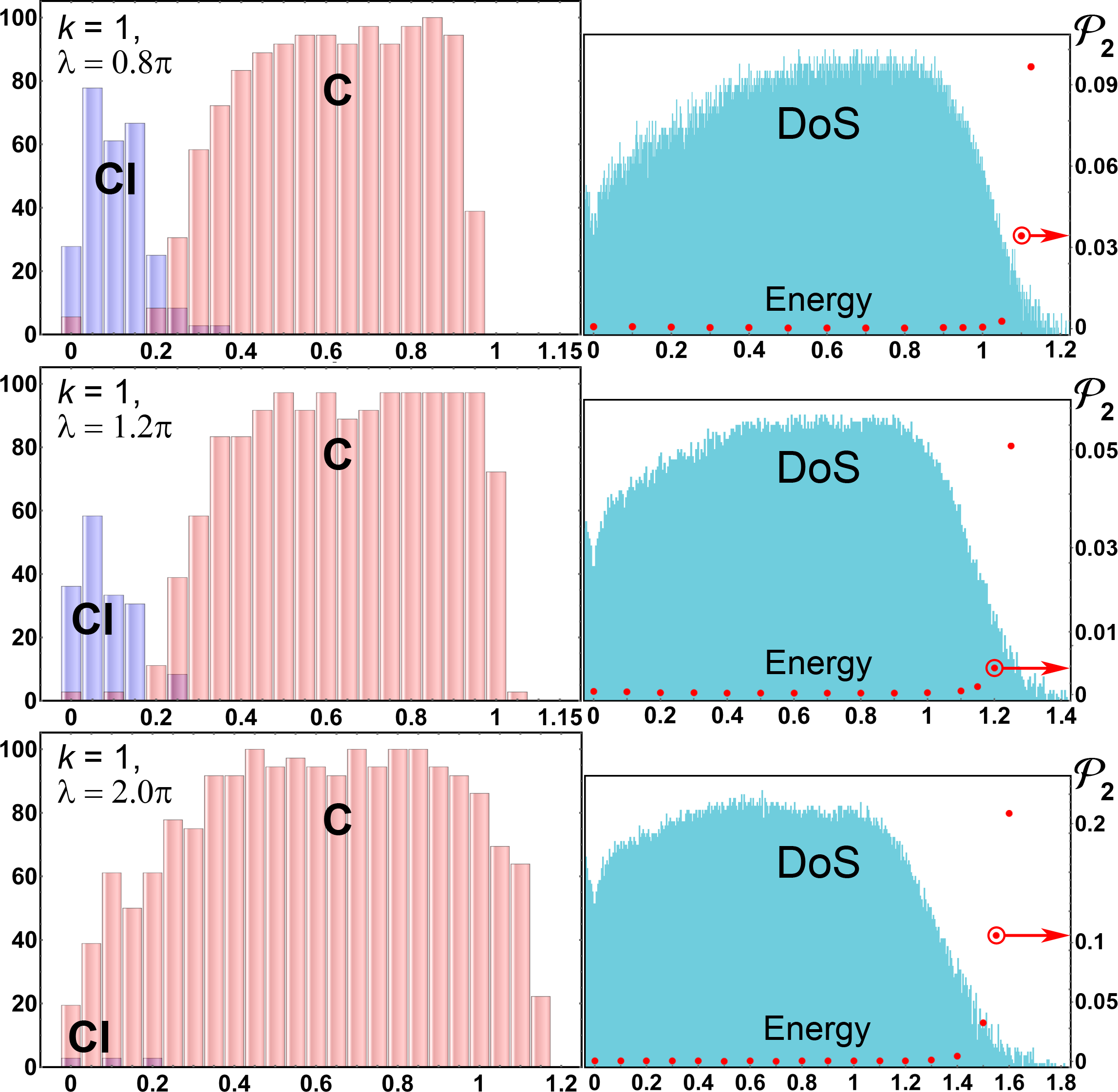}
  \caption{Numerical evidence for spectrum-wide quantum criticality for class-CI Dirac surface states.
  Results obtained from momentum-space exact diagonalization of the Dirac Hamiltonian in Eq.~\eqref{eq:hWZNW} with a hard momentum cutoff.
  The left panels show population statistics comparing eigenstate multifractal spectra to the expected results for zero-energy class-CI WZNW and finite-energy class-C spin quantum-Hall plateau transition states; $\lambda$ is a dimensionless measure of the disorder strength.
  The right panels show the corresponding density of states (cyan) and the raw second inverse participation ratio $P_2$ [Eq.~\eqref{eq:IPRDef}] (red dots)~\cite{GhorashiFoster2018}. }
  \label{Fig--CI_SWQC}
\end{figure}

\begin{figure}[t!]
  \centering
  \includegraphics[width=0.35\textwidth]{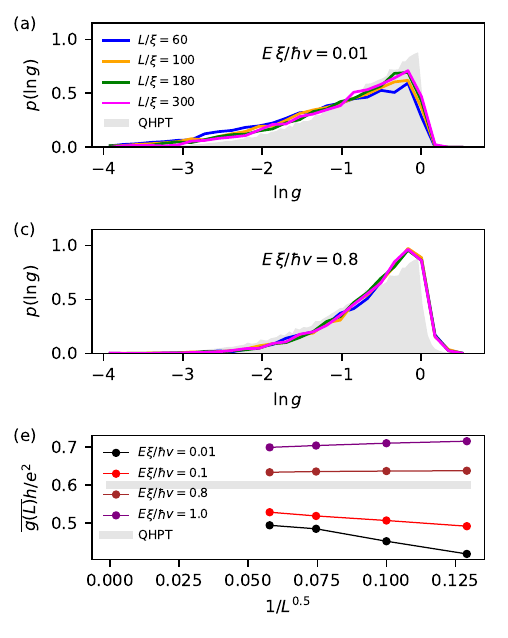}
  \caption{Numerical evidence for spectrum-wide quantum criticality for class-AIII Dirac surface states.
  The Landauer conductance is computed in different disorder realizations for the Dirac Hamiltonian in Eq.~\eqref{eq:hWZNW}.
  Results are shown for both small and finite energies, expressed in terms of the natural scale $\hbar v / \xi$, where $v$ is the Fermi velocity and $\xi$ the correlation length of the disorder~\cite{SbierskiFoster2020}.
  The resulting conductance distributions are compared to previous results for the integer quantum Hall plateau transition (gray shaded region)~\cite{Schweitzer2005}. }
  \label{Fig--AIII_Cond_Dist}
\end{figure}

It is now understood that spectral flow is the key to protecting surface states at all energies (see Secs.~\ref{sec:SpecFlowLoc} and \ref{sec:fragile}), and the localizable phases CI and AIII (Table~\ref{Table:10foldwayRev}) do not possess a spectral flow principle.
Interestingly, however, the SWQC phenomenology can still be realized at the surface of class CI and AIII topological phases for both odd and even nonzero winding numbers, via the preservation of a statistical symmetry or in the absence of additional (trivial) degrees of freedom, as discussed below in Sec.~\ref{sec:fragile}.
A more surprising result is that the continuum surface Dirac theory in Eq.~\eqref{eq:hWZNW} appears to \emph{always} show SWQC, with class-C (class-A) critical plateau-transition states at finite energy.
This problem has been investigated numerically~\cite{GhorashiFoster2018,SbierskiFoster2020,KarcherFoster2021}, using momentum-space calculations to avoid fermion doubling.

Fig.~\ref{Fig--CI_SWQC} shows \emph{population statistics} for eigenstates computed for a class-CI Dirac Hamiltonian with winding number 2.
The anomalous part of the multifractal exponent $\tau(q) - 2(q-1)$ [Eqs.~\eqref{eq:tauqDef} and \eqref{eq:RenyiqDef}] is computed from a set of states selected from narrow energy bins sampled across the energy spectrum (results are collected in a fixed disorder realization).
The spectrum is compared to (a) the class-CI WZNW-CFT prediction for the zero-energy state with $\theta = 1/4$ [Eq.~\eqref{eq:WZNW-MFCDim}, $k = 1$] and (b) the class-C spin quantum-Hall plateau transition with $\theta \simeq 1/8$~\cite{EversMirlin2003,EversMirlin2008}.
According to an arbitrary but fixed fitness criterion, states are labeled ``CI'' or ``C'' depending on whether they match the corresponding predictions to the desired accuracy.
Results are shown in Fig.~\ref{Fig--CI_SWQC} for three different disorder strengths.
Except at high energies (beyond the ultraviolet cutoff for the clean spectrum), the main effect of increasing the disorder is to push more and more of the spectrum towards (what appears to be) class-C criticality.
Similar trends are observed for fixed disorder and increasing system size~\cite{KarcherFoster2021,Niwazuki2026}.

Results from another study are shown in Fig.~\ref{Fig--AIII_Cond_Dist}.
Here, the Landauer conductance is computed for the minimal winding-number one class-AIII Dirac Hamiltonian (abelian vector potential disorder only) at different energies.
The results are random and depend upon the disorder realization.
The distribution of conductances is compared to previous numerical results for the class-A integer quantum Hall plateau transition.
Good agreement is seen for a window of energies up to a scale set by the correlation length $\xi$ of the disorder.
The same results obtain for winding number ${w} = 2$ (not shown), contradicting the (heuristic) derivation of Eq.~\eqref{Pruisken} from \eqref{eq:WZNW}.

\subsubsection{%
Anderson localization of fragile surface states in localizable classes
\label{sec:fragile} }

As discussed in Sec.~\ref{sec:SpecFlowLoc}, topological phases in classes CI and AIII are localizable in three dimensions.
This means that surface states can be \emph{detached} from the bulk by a suitable symmetry-preserving perturbation, as shown in Fig.~\ref{Fig--UFOBS}.
The Wannier (Anderson) localizability of bulk (surface) states in class AIII was explored extensively in \textcite{AltlandTrifunovic2024}.
Here we summarize the key points of this study.

\begin{figure}[t!]
  \centering
  \includegraphics[width=0.45\textwidth]{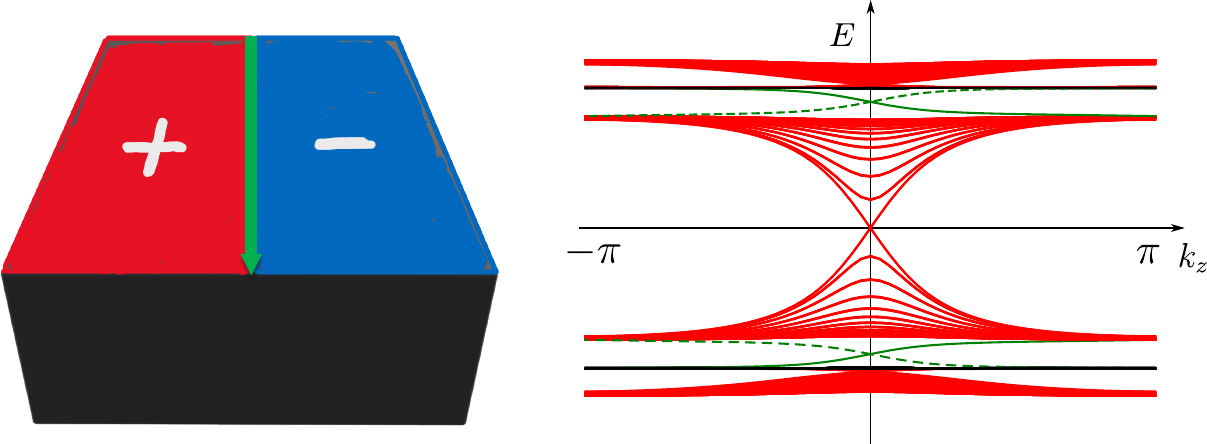}
  \caption{Effects of the fragmenting potential (FP) applied to the surface of a class-AIII topological slab.
  The potential pushes Berry curvature into the surface states, opening up a surface-bulk energy gap as shown in Fig.~\ref{Fig--UFOBS}.
  Here, the potential is applied with opposite signs in adjacent regions (left), inducing a chiral edge mode ``in the sky'' (the surface-bulk gap), right.
  In the right panel, the bulk spectrum has been flattened~\cite{AltlandTrifunovic2024}. }
  \label{Fig--Chiral_Mode_UFO}
\end{figure}

\textcite{AltlandTrifunovic2024} argue that in class AIII Berry curvature plays the key role in enabling surface-state detachment and surface-state localization.
In particular, it was observed that, whereas the surface states of the minimal lattice models showing SWQC~\cite{GhorashiFoster2018,KarcherFoster2021,SbierskiFoster2020} show no Berry curvature, Berry curvature can be introduced by a suitably chosen perturbation at the surface that preserves the symmetries of class AIII.
This perturbation was called the ``fragmenting potential (FP)'' $u_{\mathrm{f}}$ in \textcite{AltlandTrifunovic2024}.
A sufficiently strong FP causes complete separation of the surface and bulk states in energy.
Once separated from the bulk, the surface band spans the entire surface Brillouin zone and carries a well-defined Chern number.
Like any Chern band, it has a delocalized state, which, by the spectral symmetry of the AIII symmetry class, is pinned to the band center at $E=0$, thus providing an alternative explanation of the robust topological protection of the zero-energy surface state against localization.
All $E \neq 0$ surface states however become fragile to the effects of weak disorder.

The effects of the FP for class AIII are illustrated in Figures \ref{Fig--Chiral_Mode_UFO} and \ref{Fig--UFO_Localization}.
Figure~\ref{Fig--Chiral_Mode_UFO} shows the band structure of a clean slab, for which the FP is applied with opposite signs across two sections of the surface.
The band structure shown in Fig.~\ref{Fig--Chiral_Mode_UFO} shows the induced spectral gap between surface and bulk states as well as chiral modes spanning the surface-bulk gap at the domain wall.
Figure~\ref{Fig--UFO_Localization} demonstrates the fragility of class AIII surface states in a lattice model with symmetry-preserving disorder.
The multifractal curvature is plotted as a function of energy for three different scenarios: no FP (black data), homogeneous FP (blue data), and spatially random FP with zero average (green data).
The black data supports SWQC, with finite-energy surface states exhibiting class-A plateau-transition criticality.
The blue data instead indicates a trend towards Anderson localization, enabled by the FP.
Finally, the green data indicates a restoration of SWQC via the statistical symmetry of a vanishing average FP.
These results reveal the physical origin of SWQC: the ``multifractal metal'' that obtains with critical plateau-transition states at all energies can be viewed as the percolation of chiral edge modes in the random FP with zero average.
A nonzero average instead pushes all states except those near $E = 0$ into the topological Anderson insulator of the quantum-Hall plateau.

\begin{figure}[t!]
  \centering
  \includegraphics[width=0.28\textwidth]{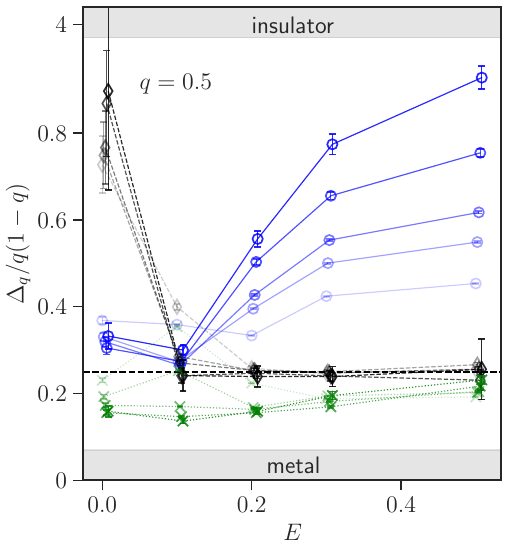}
  \caption{Fragility of class-AIII surface states.
  These panels show results for the multifractal curvature $\theta = \Delta(q)/q(1-q)$ [$\Delta(q) = \tau(q) - 2(q-1)$, see Eqs.~\eqref{eq:IPRDef}--\eqref{eq:RenyiqDef} for the definitions of multifractality] extracted numerically for $q = 0.5$, from the surface-state wave functions at different energies $E$ at the boundary of a dirty class-AIII topological lattice model.
  Results are shown for three different situations: Black data exhibits SWQC, with finite-energy states converging to the integer quantum Hall plateau value $\theta \sim 0.25$.
  Blue data incorporates a nonzero, but spatially homogeneous FP perturbation that pushes Berry curvature into the surface states.
  The drift up with increasing system size indicates a trend towards Anderson localization.
  Green data incorporates a \emph{spatially random} FP, with zero average.
  In this case, the SWQC phenomenology appears to be restored~\cite{AltlandTrifunovic2024}. }
  \label{Fig--UFO_Localization}
\end{figure}

The injection of Berry curvature, combined with the spectral detachment of surface and bulk states, is particularly striking from the point-of-view of the effective low-energy Dirac theory of the surface states.
Continuum calculations based on the two-dimensional Dirac surface theory for classes CI and AIII robustly exhibit SWQC, see Figs.~\ref{Fig--CI_SWQC} and \ref{Fig--AIII_Cond_Dist}.
For the minimal $2 \times 2$ Dirac theory, the symmetry constraints imposed by class AIII not only prohibit localization at $E=0$, as discussed in the previous subsection, but they also rule out any Berry curvature for arbitrary $E$.
Instead, to inject Berry curvature, one needs additional, external degrees of freedom, which are not contained in the original field theory.
In the case of the FP in the bulk lattice model, the Berry curvature injected by the FP manifests in the structure of the \emph{lattice-spinor} surface wave functions, which carry twice as many components as the field theory (because the latter obtains from a projection onto the surface band).
However, these degrees of freedom and the Berry curvature they carry with them are \emph{invisible} from the point-of-view of the continuum Dirac field theory.
In other words, whether the 2+1-dimensional surface is localized and insulating or whether it is critical and conducting \emph{cannot be determined by the effective field theory for that surface!}
Instead, the 2+1-D surface physics at arbitrarily low, but nonzero energies is determined by a higher-dimensional ultraviolet completion: the bulk lattice model.

\begin{figure}
  \centering
  \includegraphics[width=0.3\textwidth]{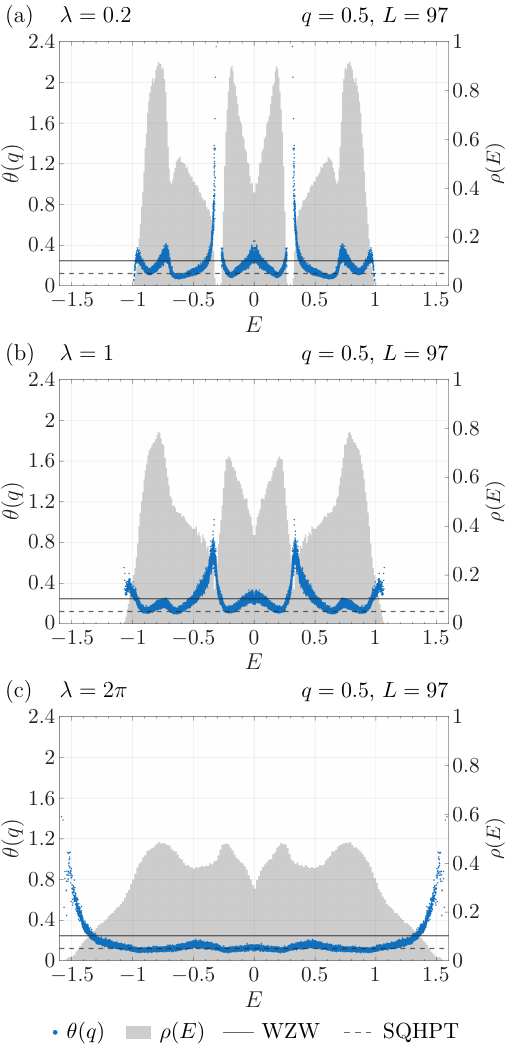}
  \caption{Trivializing proximity effect and 2D Dirac surface states in class CI.
  In a bulk lattice model, hybridizing the boundary of a bulk class-CI topological lattice model with a trivial 2D flat-band superconductor in the same class allows Anderson localization of surface states with disorder.
  Here, the same effect is observed for \emph{weak} disorder (a) in the 2D surface Dirac field theory, hybridized with a 2D trivial flat band~\cite{Niwazuki2026}.
  With increasing disorder (b,c), however, the band gaps fill in, and the SWQC phenomenology for class CI recovers.
  The multifractal curvature parameter $\theta$ and the global density of states ${\rho}(E)$ are plotted versus energy $E$.
  The dashed line is $\theta = 1/8$, which is the SWQC value for class CI, cf.\ Fig.~\ref{Fig--CI_SWQC}.
  \label{Fig--CITPE}
  }
\end{figure}

Surface states of a bulk lattice topological class-CI superconductor can be Anderson localized when coupled to additional, trivial degrees of freedom (such as a 2D trivial flat band in the same class)~\cite{Niwazuki2026}.
This trivializing proximity effect is observed for \emph{weak} disorder in a continuum Dirac model, but disappears as disorder is increased suggesting a further divergence between surface states and effective field theory, see Fig.~\ref{Fig--CITPE}.

\subsection{Surface states of bulk topological superconductors}
\label{sec:TSC-surfaces}

Part of this review deals with single-particle properties of disordered or quasiperiodic 2D Dirac fermions in classes CI, AIII, and DIII.
These arise as surface-state effective field theories for bulk topological superconductors (Sec.~\ref{sec:SWQC}) and quasiperiodic Bistritzer-MacDonald-type models for twisted multilayer graphene (Sec.~\ref{sec:TTG}).
Here we briefly summarize theoretical results for transport and interaction effects in these systems.

\subsubsection{Quantized surface thermal and spin conductivities}

The Landauer conductance at the Dirac point for the CI, AIII, DIII surface-state Dirac Hamiltonian in Eq.~\eqref{eq:hWZNW} is precisely quantized~\cite{LudwigGrinstein1994,SchnyderLudwig2008}, and equal to $|w|/\pi$ in units of the appropriate conductance quantum.
This result holds in every fixed disorder realization, and can be proven using only the anomalous chiral symmetry in Eq.~\eqref{eq:WZNWChiral}~\cite{OstrovskyMirlin2006}.

At the surface of a topological superconductor, bulk electrical transport is shorted-out and long-range Coulomb interactions are screened by the bulk superfluid.
The gapless surface quasiparticle fluid can still transport heat and (if conserved) spin; the former is measured in units of the thermal conductance quantum $\pi^2 k_B^2 T / 3 \gamma h$, where $\gamma = 1$ ($2$) for classes CI and AIII (DIII).

Although there are no interference corrections to the universal Landauer result for the surface thermal conductivity, short-ranged interactions could in principle mediate additional Altshuler-Aronov corrections~\cite{AltshulerAronov1985}.
However, it can be shown that these corrections vanish exactly in every disorder realization, exploiting only the chiral symmetry and the Ward identity~\cite{XieFoster2015}.
These results imply that bulk topological superconductors would provide a sharp analog of the quantum Hall effect in 3D with quantized surface transport, independent of \emph{both} disorder and (short-ranged) interactions.

\subsubsection{Multifractal-enabled interaction instabilities}

In Sec.~\ref{sec:TTG}, we review the idea that wave-function multifractality can enhance short-ranged interactions.
This question was explored in the context of class CI, AIII, and DIII surface states in \textcite{FosterYuzbashyan2012,FosterChou2014}.
It was found that short-range interactions generically \emph{destabilize} CI surface states at zero temperature, typically inducing spontaneous time-reversal symmetry breaking at the surface.
The mechanism is multifractal enhancement of interaction matrix elements, similar to the BCS enhancement in Eq.~\eqref{eq:BCS-Chalker}.
In fact, the main instability is to \emph{surface superconductivity}~\cite{FosterYuzbashyan2012}, consistent with the results for quasiperiodic moir\'e graphene~\cite{ZhangFoster2026}, reviewed in Sec.~\ref{sec:QPInst}.
Class DIII is by contrast generically stable, while AIII can be stable or host an interacting fixed point.

\ifSubfilesClassLoaded{%
\bibliography{master}
}{}

\end{document}

\ifSubfilesClassLoaded{%
\setcounter{section}{6} }{}

\section{Extended Dirac--Weyl Family}
\label{sec:beyond-minimal-model}

There has been substantial work on models that extend Dirac and Weyl systems and on their response to disorder.
As in \cref{sec:dos-transport,sec:rare-regions-avoided-criticality}, the clean density of states helps decide if weak disorder is irrelevant, marginal, or relevant.
Nodal-line semimetals, multi-Weyl semimetals, and $k^\alpha$ dispersions with $d<2\alpha$ show marginal or relevant disorder, giving a diffusive metal at any disorder strength.
Tilted Weyl cones, the Weyl semimetal to band insulator critical point, and $k^\alpha$ dispersions with $d>2\alpha$ show a perturbative transition at finite disorder, where rare regions play an important role.
A quasiperiodic potential has no rare regions, so the Weyl semimetal is stable at weak potential and has a sharp transition, as verified numerically (\cref{sec:qp}).
The section closes with interactions (\cref{sec:interactions--instabilities}).

\subsection{Nodal-line semimetals}
\label{sec:nodal-line-semimetals}

So far, we reviewed the stability of gapless phases supporting nodal excitations around isolated points in the Brillouin zone against disorder.
In this section, we extend this discussion to gapless systems in which nodal excitations take place across a one-dimensional nodal ring living on a high symmetry plane in a 3D Brillouin zone~\cite{Roy2017, WangNandkishore2017, GoncalvesArauo2020, LuoShindou2020, XiaoShindou2023, SilveMiguel2025}.
As there is already a currently available Reviews of Modern Physics article on this topic in clean systems~\cite{ChiuRyu2016}, we only briefly review their properties here.
Such 3D systems are known as nodal-loop (or nodal line) semimetals and they can be found in various weak and strong spin-orbit coupled materials, as well as in various magnetically ordered systems, such as Ca$_3$P$_2$~\cite{ChanSchnyder2016, XieCava2015}, CaAgP and CaAgAs~\cite{YamakageOkamoto2016}, rare-earth monopnictides La$X$ ($X$= N, P, As, Sb, Bi)~\cite{ZengFu2015}, orthorhombic perovskite iridates~\cite{ChenKee2015}, Cu$_3$N~\cite{KimRappe2015}, Cu$_3$PdN~\cite{YuHu2015}.

Consider the following two-band Bloch Hamiltonian in a system of spinless fermions~\cite{Roy2017, LuoShindou2020} $h(\vex{k})= \tau_1 d_1(\vex{k}) + \tau_2 d_2(\vex{k})$, where $d_2(\vex{k})=t \sin(k_z a)$ and
\begin{equation}\label{eq:dvecNLSM}
  d_1(\vex{k})= m_0 + t_0 \cos(k_z a) + \sum_{j=x,y} t^j_\perp \cos(k_j a),
\end{equation}
with $\{ \tau_\mu \}$ as the set of Pauli matrices, operative over the orbital or sublattice degrees of freedom.
When stacking along the $x$ and $y$ directions is neglected by setting $t_{\perp}^{x}=t_{\perp}^{y}=0$, the system reduces to a one-dimensional Su-Schrieffer-Heeger chain in the $z$ direction~\cite{SuHeeger1979, SuHeeger1980, HeegerSu1988}, which realizes a topological insulator (TI) for $|\bar m_{0}|<1$ and a trivial or normal insulator (NI) for $|\bar m_{0}|>1$, where $\bar m_{0}=m_{0}/t_{0}$~\cite{RyuLudwig2010}.

With $t^x_\perp= t^y_\perp=t_\perp$ (say), the system can support an unconventional gapless topological phase in which the filled valence and empty conduction bands touch each other over an extended 1D ring, residing on the $(k_x,k_y)$ plane, known as a nodal-loop semimetal, besides weak topological and normal insulators.
Both gapless and gapped weak topological phases host flat drumhead states localized on the top and bottom surfaces in the $z$ direction~\cite{BurkovBalents2011a, ChanSchnyder2016}.

The quasiparticle dispersion in the radial and $z$ directions scales linearly with the corresponding component of the momentum in a nodal-loop semimetal that can be appreciated from its low-energy model~\cite{Roy2017, WangNandkishore2017}, which when the nodal ring is centered at the $\Gamma$ point reads
\begin{equation}
  H= v_z k_z \tau_2 + \left( \frac{k^2_\perp -k^2_F}{2 m} \right) \tau_1
  \approx v_z k_z \tau_2 + v_r k_r \tau_1,
\end{equation}
where $v_z=t a$ (Fermi velocity in the $z$ direction), $k^2_\perp=k^2_x +k^2_y$, $m=(t_\perp a^2)^{-1}$, $k_F= \sqrt{2(\bar{m}_0+2 \bar{t}_\perp+1)/\bar{t}_\perp} \; a^{-1}$, with $\bar{t}_\perp=t_\perp/t_0$, is the Fermi momentum that determines the radius of the nodal ring, and while arriving at the final expression we made the approximation $(k^2_\perp-k^2_F)/(2m) \approx v_r k_r$, where $k_r$ is the radial component of momentum and $v_r =k_F/m$ is the corresponding Fermi velocity.
The DOS in a nodal-loop semimetal, therefore, vanishes linearly with energy
\begin{equation}
  \rho(E) \sim |E|,
\end{equation}
similar to the situation in a 2D Dirac semimetal.

Following Sec.~\ref{sec:dos-transport}, the linearly vanishing scaling of the DOS implies that disorder is a marginally relevant perturbation as it is in graphene.
Within the self-consistent Born approximation (Sec.~\ref{sec:SCBA}), the scattering lifetime ($\tau_s$) at zero energy is obtained from the following relation
\begin{equation}\label{eq:SCBANLSM}
  W \int^{E_\Lambda}_0 \: \frac{\rho(E)}{\tau^{-2}_s+E^2} \; dE=1,
\end{equation}
where $E_\Lambda$ is the ultraviolet energy cutoff up to which the DOS scales as $|E|$ and $W$ is the disorder strength.
Readers can immediately confirm that $1/\tau_s$ becomes finite for infinitesimal strength of disorder according to
\begin{equation}\label{eq:BCSNLSM}
  \tau^{-1}_s \sim \exp\left( - E_\Lambda/ W \right)
\end{equation}
for weak disorder $W \ll E_\Lambda$~\cite{LuoShindou2020}.
Hence, a 3D nodal-loop semimetal becomes unstable toward the formation of a compressible diffusive metal for infinitesimal strength of disorder of arbitrary nature.
The same conclusion was also reported from a leading-order RG calculation~\cite{WangNandkishore2017}.
We stress that the marginal relevance gives rise to exponential dependence that looks like the theory of ``BCS'' whereas the non-perturbative rare region contribution to the DOS in Eq.~\eqref{eqn:rarerho0} has a distinct $1/W^2$ exponential dependence.

So far, numerical results are available with disorder that preserves the chiral symmetry of this system and keeps it in class BDI.
Then the system immediately becomes a metal for infinitesimal disorder, which subsequently undergoes the Anderson metal-to-insulator transition at sufficiently strong disorder~\cite{LuoShindou2020, XiaoShindou2023, SilveMiguel2025}.
By contrast, from the multifractal analyses, it was concluded in \textcite{GoncalvesArauo2020} that there exists a transition between a nodal-loop semimetal and a metal at finite disorder, which is inconsistent with analytical predictions~\cite{WangNandkishore2017} and numerical findings~\cite{LuoShindou2020, XiaoShindou2023}.

Due to the onset of a metal for infinitesimal disorder, the drumhead surface states are also expected to be unstable for sufficiently weak disorder and melt into the metallic bulk, similar to the situation we observed for Fermi arc surface states in disordered Weyl semimetal, across the semimetal-to-metal QPT.
Explicit numerical calculations, however, suggest that drumhead surface states remain exponentially localized for small disorder, while developing multifractal structure~\cite{SilveMiguel2025}.

\subsection{Tilted Weyl cones}
\label{sec:tilted-weyl-cones}

Tilted Weyl cones provide a simple extension of the minimal Weyl fixed point.
For a type-I tilted Weyl semimetal, the nodal density of states still vanishes at the Weyl point, and the disorder-driven transport phenomenology remains close to that of an untilted Weyl cone.
In particular, \textcite{TrescherBergholtz2017} found that the conductance and Fano factor $F$ approach the disorder-free Weyl-semimetal limit at weak disorder, while the strong-disorder phase has diffusive-metal scaling and $F=1/3$.

The fate of tilted cones depends on model details that are absent in the single-cone continuum description.
Transfer-matrix calculations for a lattice model with on-site disorder by \textcite{WuXie2017} found that the Weyl-semimetal phase becomes unresolved already for subcritical tilt, while near critical tilt angles only an Anderson-localized normal insulator remains.
A metallic phase reappears only deep in the type-II regime of strong overtilt.
A likely reason for the difference is that \textcite{TrescherBergholtz2017} consider a model without internode scattering, so Anderson localization is excluded a priori.
The two calculations also probe different geometries: in \textcite{TrescherBergholtz2017} the tilt direction is perpendicular to the transport direction, whereas \textcite{WuXie2017} extract the localization length along the tilt direction.

\subsection{Multi-Weyl semimetals}~\label{subsec:multiweyl}

Disorder effects on Weyl semimetals featuring Weyl nodes of monopole charges $\pm n$ with $n \geq 2$ have been studied from self-consistent Born approximation~\cite{GoswamiNevidomskyy2015, RoyNevidomskyy2019}, RG approach~\cite{BeraRoy2016}, and the scaling of DOS~\cite{BeraRoy2016} and conductance~\cite{SbierskiBrouwer2017}.
Three-dimensional conventional Weyl systems feature linear dispersion along three momentum directions around the Weyl nodes in the Brillouin zone, where the non-degenerate valence and conduction bands touch.
These nodes act as sources and sinks of Abelian Berry curvature with unit strength, and thus carry monopole charges of $\pm 1$.
Nonetheless, there exists an entire family of Weyl systems in which the Weyl nodes are characterized by the integer monopole charge $|n|>1$, also known as multi-Weyl semimetals, belonging to the family of \emph{multi-fold fermions}.
The low-energy Bloch Hamiltonian of such systems takes the form $H (\vex{k})=H_+(\vex{k}) \oplus H_-(\vex{k})$, where $H_\tau (\vex{k})$ is the Hamiltonian near the Weyl node with monopole charge $\tau n$ for $\tau=\pm 1$ with, for example~\cite{XuFang2011, FangBernevig2012, HuangHasan2016, LiuZunger2017, YangNagaosa2014a}
\begin{equation}\label{eq:HamilMultiWeyl}
  H^n_\tau(\vex{k})= \alpha_n k^n_\perp \left[ \cos (n \phi_{\vex{k}}) \tau_x + \sin (n \phi_{\vex{k}}) \tau_y \right] + \tau \tau_z v_z k_z,
\end{equation}
where $k_\perp=\sqrt{k^2_x +k^2_y}$, $\phi_{\vex{k}}=\tan^{-1}(k_y/k_x)$, and we have set the lattice spacing $a=1$ and the reduced Planck constant $\hbar=1$.
Then, $\alpha_1$ and $\alpha_2$ bear the dimension of the Fermi velocity and inverse mass, respectively, so that $H_\tau(\vex{k})$ bears the dimension of energy.
Therefore, in a multi-Weyl semimetal, the energy dispersion scales linearly, but only along the direction connecting the Weyl nodes ($k_z$), while it scales with the $n$th power of momentum on the perpendicular plane.
The energy spectra near each Weyl node are $\pm E_{\vex{k}}$, where $E_{\vex{k}}= \sqrt{\alpha^2_n k^{2n}_\perp + v^2_z k^2_z}$ and $+$ ($-$) corresponds to conduction (valence) band.
The DOS near such a band touching point scales as
\begin{equation}\label{eq:DOSMultiWeyl}
  \rho(E) \sim |E|^{2/n}.
\end{equation}
As a result, for $n=2$ disorder is a marginally relevant perturbation, while for $n>2$ disorder becomes a relevant perturbation following the discussion in Sec.~\ref{sec:dos-transport}.

To compute the monopole charge of the Weyl nodes, we introduce a new set of parameters $v_z k_z/E_{\vex{k}}= \cos \theta_{\vex{k}}$ and $\alpha_n k^n_\perp/E_{\vex{k}}= \sin \theta_{\vex{k}}$.
Then the low-energy Hamiltonian from Eq.~\eqref{eq:HamilMultiWeyl} can be cast as $H^n_\tau(\vex{k})= {\boldsymbol {\mathcal N}}^\tau_{\vex{k}} \cdot {\boldsymbol \tau}$, where ${\boldsymbol {\mathcal N}}^\tau_{\vex{k}}$ is the pseudospin vector and its associated unit vector $\vex{n}^\tau_{\vex{k}}={\boldsymbol {\mathcal N}}^\tau_{\vex{k}} /|{\boldsymbol {\mathcal N}}^\tau_{\vex{k}} |$ is given by~\cite{RoyJuricic2016}
\begin{equation}
  \vex{n}^\tau_{\vex{k}}= \left[ \sin \theta_{\vex{k}} \cos \left( n \phi_{{\vex{k}}} \right), \sin \theta_{{\vex{k}}} \sin \left( n \phi_{\vex{k}} \right), \tau \cos \theta_{\vex{k}} \right].
\end{equation}
The monopole number of the Weyl nodes is given by
\begin{equation}
  \frac{1}{4 \pi} \int^{2 \pi}_0 d \phi_{\vex{k}} \int^{\pi}_0 d \theta_{\vex{k}} \left[ \vex{n}^\tau_{\vex{k}} \cdot
  \left( \frac{\partial \vex{n}^\tau_{\vex{k}}}{\partial \theta_{\vex{k}}}
  \times \frac{\partial \vex{n}^\tau_{\vex{k}}}{\partial \phi_{\vex{k}}} \right) \right]= \tau n.
\end{equation}

Effects of disorder ($W$) on multi-Weyl nodes can be estimated from the solution of the scattering lifetime ($\tau_s$) at zero energy within the self-consistent Born approximation, given in Eq.~\eqref{eq:SCBANLSM}, where $E_\Lambda$ is the ultraviolet energy cutoff, up to which the DOS scales as $|E|^{2/n}$.
Readers can immediately confirm that $1/\tau_s$ becomes finite only above a critical disorder strength for $n=1$, while it is finite for arbitrarily weak disorder for any $n \geq 2$, indicating the onset of a diffusive metal for infinitesimal disorder in multi-Weyl semimetals and for $n=2$ (double Weyl semimetals) $\tau_s$ follows Eq.~\eqref{eq:BCSNLSM} for weak disorder~\cite{GoswamiNevidomskyy2015, RoyNevidomskyy2019}.

To show the (in)stability of such nodal topological systems within the framework of scaling theory and RG we consider the imaginary time ($\tau$) replicated Euclidean action $\bar{S}=\bar{S}_0 - \bar{S}_{\mathrm{dis}}$ (obtained after disorder averaging over Gaussian white noise distribution with zero mean) with~\cite{BeraRoy2016}
\begin{equation}\label{eq:disorderactionmultiweyl}
  \begin{aligned}
    \bar{S}_0 &= \int d^3\vex{r} d\tau \left\{ \Psi^\dagger_a \left[ \partial_\tau + H^n_\tau (\vex{k} \to - i{\boldsymbol \nabla})\right] \Psi_a \right\}_{(\vex{r}, \tau)} \: \text{and} \\
    \bar{S}_{\mathrm{dis}} &= \sum^{3}_{\mu=0} \frac{\Delta_\mu}{2} \int d^3\vex{r} d\tau d\tau^\prime
    \left( \Psi^\dagger_a \tau_\mu \Psi_a \right)_{(\vex{r}, \tau)} \left( \Psi^\dagger_b \tau_\mu \Psi_b \right)_{(\vex{r}, \tau^\prime)},
  \end{aligned}
\end{equation}
where $a$ and $b$ are replica indices, $\Delta_\mu$ is the disorder coupling, and $\Psi^\dagger_a$ and $\Psi_a$ are two independent Grassmann variables.
The scale invariance of $\bar{S}_0$ dictates the space-imaginary time ansatz $(x,y) \to \exp(\ell/n) (x,y)$, $(z,\tau) \to \exp(\ell) (z,\tau)$, accompanied by the rescaling of the fermionic fields $(\Psi^\dagger_a, \Psi_a) \to \exp[-\ell (1/n+1/2)] (\Psi^\dagger_a, \Psi_a)$, where $\ell \sim \ln(L/a)$ is the logarithm of the RG scale with $L$ as the system size and $a$ as lattice spacing.
The scaling dimension of the disorder coupling is $[\Delta_\mu]=1-2/n$ for any $\mu$.
Hence, pointlike disorder is perturbatively irrelevant only in simple Weyl semimetals with $|n|=1$ (a result we have discussed in detail so far), marginal in double Weyl semimetals with $|n|=2$, while it is a relevant coupling at any clean multi-Weyl fixed point when $|n| \geq 3$.
Therefore, multi-Weyl systems with $|n| \geq 3$ are expected to be unstable even in the presence of sufficiently weak disorder, in agreement with the scaling of the quasiparticle scattering lifetime ($\tau_s$), obtained from the self-consistent Born approximation.

Marginal \emph{relevance} of disorder for $n=2$ manifests from the RG flow equations of disorder couplings, taking a schematic form $d\Delta_\mu/d\ell= a_{\mu \nu} \Delta_\mu \Delta_\nu$, where all the coefficients $a_{\mu \nu}$ are positive for $\mu,\nu=0, \cdots, 3$~\cite{BeraRoy2016}, obtained after computing the Feynman diagrams from Fig.~\ref{fig:SCBA-selfenergy}.
Therefore, disorder in any channel is a marginally relevant perturbation at the clean double Weyl semimetal fixed point, and the system becomes a diffusive metal for arbitrarily weak disorder where $\overline{\rho}(0)$ is finite.

Such an outcome has also been verified numerically from the computation of the average zero-energy density of states and transport properties of a lattice-regularized version of the Hamiltonian of Eq.~\eqref{eq:HamilMultiWeyl} with $n=2$~\cite{BeraRoy2016, SbierskiBrouwer2017}.
Since disorder is marginally relevant here, the non-perturbative effects of Sec.~\ref{sec:rare-regions-avoided-criticality} are subleading to these effects.

Identifying disorder effects in a double-Weyl semimetal from transport calculations is more subtle, because unlike the usual Weyl cone with unit topological charge, a clean double-Weyl cone has a finite zero-energy conductivity and Fano factor $F_0(0) = 1/3$ already in the absence of disorder.
The origin of this pseudodiffusive behavior lies in the density of evanescent transport modes --- similar to Dirac electrons in two dimensions~\cite{TworzydloBeenakker2006}.
A calculation of the conductance or Fano factor alone therefore cannot distinguish the diffusive metal from the clean double Weyl node.
To separate pseudodiffusive transport at zero disorder from diffusive transport at weak but finite disorder, \textcite{SbierskiBrouwer2017} considered the conditional probability $P_t$ that a transmitted electron exits in the same transverse mode in which it entered.
Since there is no inter-mode scattering without disorder, $P_t = 1$ in the clean system, whereas one expects $P_t \to 0$ in the presence of disorder once the system size exceeds the mean free path.
Figure~\ref{fig:transportDWSM} shows that this behavior was confirmed in numerical transport calculations of a lattice regularization of Eq.~\eqref{eq:HamilMultiWeyl}.

\begin{figure}[t!]
  \includegraphics[width=1.0\linewidth]{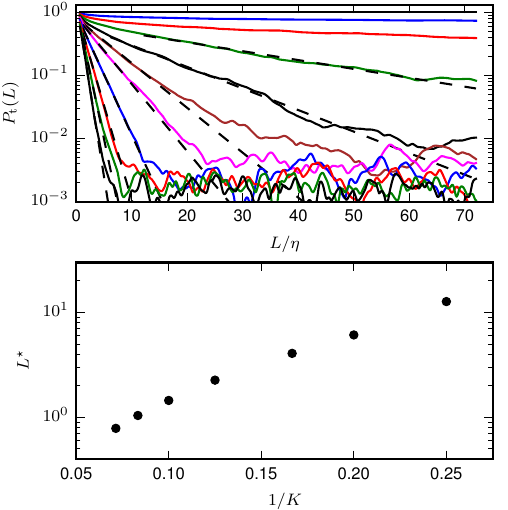}
  \caption{Top: Conditional same-mode transmission probability $P_t(L)$ for double-Weyl semimetal with Hamiltonian $H = (\hbar v \eta/a^2)[\sigma_x (\cos k_x a - \cos k_y a) + \sigma_y \sin k_x a \sin k_y a] - (\hbar v/a) \sigma_z \cos k_z a$ and an additional on-site random potential $V(\vex{r})$ with $\langle V(\vex{r}) \rangle = 0$ and $\langle V(\vex{r}) V(\vex{r}') \rangle = K (2 \hbar v/\eta)^2 (2 \pi)^{-3/2} e^{-2 |\vex{r}-\vex{r}'|^2/\eta^2}$.
  In the absence of disorder, this model has four double-Weyl nodes centered at $k_z = \pm \pi/2a$ and $(k_x,k_y) = (0,0)$ and $(\pi/a,\pi/a)$.
  The disorder correlation length has been set at $\eta = 5.8 a$, so that internode scattering is effectively suppressed.
  From top to bottom, the curves in the upper panel are for $K = 0$, $1$, $2$, $3$, $4$, $5$, $6$, $8$, $10$, $12$, and $14$.
  Dashed lines denote fits to the form $P_t(L) \propto e^{-L/L^*}$.
  Bottom: Effective mean free path $L^*$ vs.\ $1/K$.
  Figure taken from \onlinecite{SbierskiBrouwer2017}.}~\label{fig:transportDWSM}
\end{figure}

It should, however, be noted that the valence and conduction band touching points in the momentum space can be accompanied by a monopole charge $|n|>1$ even in the presence of linear dispersion, when the bands transform under higher half-integer spin representations $s=(2m-1)/2$ with $m \in {\mathbb Z}$ (integers).
Such systems also belong to the multi-fold fermion family, and the monopole charge of the band touching points in such systems is $|n|=2 m-1$, featuring a \emph{linear} touching of $(2s+1)/2$ number of valence and conduction bands~\cite{BradlynBernevig2016}.
Due to linear touching between $(2s+1)/2$ number of valence and conduction bands, the DOS in such a set of multi-fold fermions scales as $\rho(E) \sim |E|^2$.
Consequently, a collection of ballistic fermions in such a family of multi-fold fermions in the presence of sufficiently weak pointlike charge impurities are expected to be stable (at least perturbatively) and display a semimetal-to-metal QPT at intermediate strength of disorder, irrespective of $s$.
However, detailed field-theoretic, numerical analysis, and a study of non-perturbative effects in this problem have not been studied yet and remain as open problems.

\subsection{Weyl semimetal to band-insulator QCP}

Previously we have shown that only simple Weyl semimetals, constituted by pairs of Weyl nodes with monopole charges $\pm 1$, around which dispersion scales linearly with momentum in all three directions, are stable against weak disorder, while multi-Weyl semimetals with higher integer monopole charges are unstable against sufficiently weak disorder.
As described in Sec.~\ref{sec:sym_top_anom} and Fig.~\ref{TB_PD}, the model for a Weyl semimetal in Eqs.~\eqref{two-band-WSM} and~\eqref{eq:NvectorWeyllattice} is a phase ``sitting'' between a trivial and Chern insulator.
In the close proximity to quantum critical point, separating a Weyl semimetal and a band insulator (topological or trivial), the effective low energy model is given by
\begin{equation}\label{eq:Ins_WSM_QCP}
  H(\vex{k}, M_{\mathrm{W}})= v \left( \tau_1 k_x + \tau_2 k_y \right) + \tau_3 \left( b k^2_z -M_{\mathrm{W}} \right),
\end{equation}
obtained by expanding the Bloch Hamiltonian around the $\Gamma=(0,0,0)$ point with $v=t a$ as the Fermi velocity in the $xy$ plane, $b=t_z a^2/2$ bearing the dimension of inverse mass, and $M_{\mathrm{W}}=t_z-m_z$~\cite{RoyJuricic2016}.
For $M_{\mathrm{W}}>0$, the above Hamiltonian describes a Weyl semimetal with a pair of Weyl nodes located at $\vex{k}=(0,0,\pm \sqrt{M_{\mathrm{W}}/b})$.
By contrast, the system becomes a band insulator when $M_{\mathrm{W}}<0$.
Therefore, the QCP between these two phases is located at $M_{\mathrm{W}}=0$, and the Hamiltonian $H(\vex{k}, 0)$ captures the universality class of the QPT between them with the characteristic DOS
\begin{equation}\label{eqn:DOSbandedge}
  \rho(E) \sim |E|^{3/2}.
\end{equation}
Next, from the scaling theory we show that a collection of such anisotropic gapless excitations is stable against sufficiently weak disorder and undergoes a QPT into a metal at strong disorder~\cite{RoyJuriccicc2018}.

\subsubsection{Perturbative results: SCBA and RG analysis}~\label{subsec:WSMBIPerturbation}

Stability of such a QCP can be assessed from the self-consistent solution of the quasiparticle scattering lifetime ($\tau_s$), which within the Born approximation is given by Eq.~\eqref{eq:SCBANLSM}, where $E_\Lambda$ is the ultraviolet energy cutoff up to which the DOS scales as in Eq.~\eqref{eqn:DOSbandedge} and $W$ denotes the disorder strength.
Following Sec.~\ref{sec:SCBA} on the self-consistent Born approximation, immediately implies that $\tau^{-1}_s$ is finite when $W>W_c$, given by
\begin{equation}
  1/\sqrt{\tau_s}= \sqrt{2}\; \delta/\pi,
\end{equation}
and for $W<W_c$ we get $\tau^{-1}_s=0$, where the critical disorder strength $W_c$ is obtained by setting $1/\tau_s =0$ in Eq.~\eqref{eq:SCBANLSM} and $\delta=W^{-1}_c-W^{-1}$.
Therefore, ballistic quasiparticles residing at the QCP separating a WSM and a band insulator are perturbatively stable against sufficiently weak disorder, while they undergo a QPT into a metal at strong disorder.
Next we review the associated quantum critical behavior from an RG analysis.

\begin{figure}[t!]
  \includegraphics[width=1.0\linewidth]{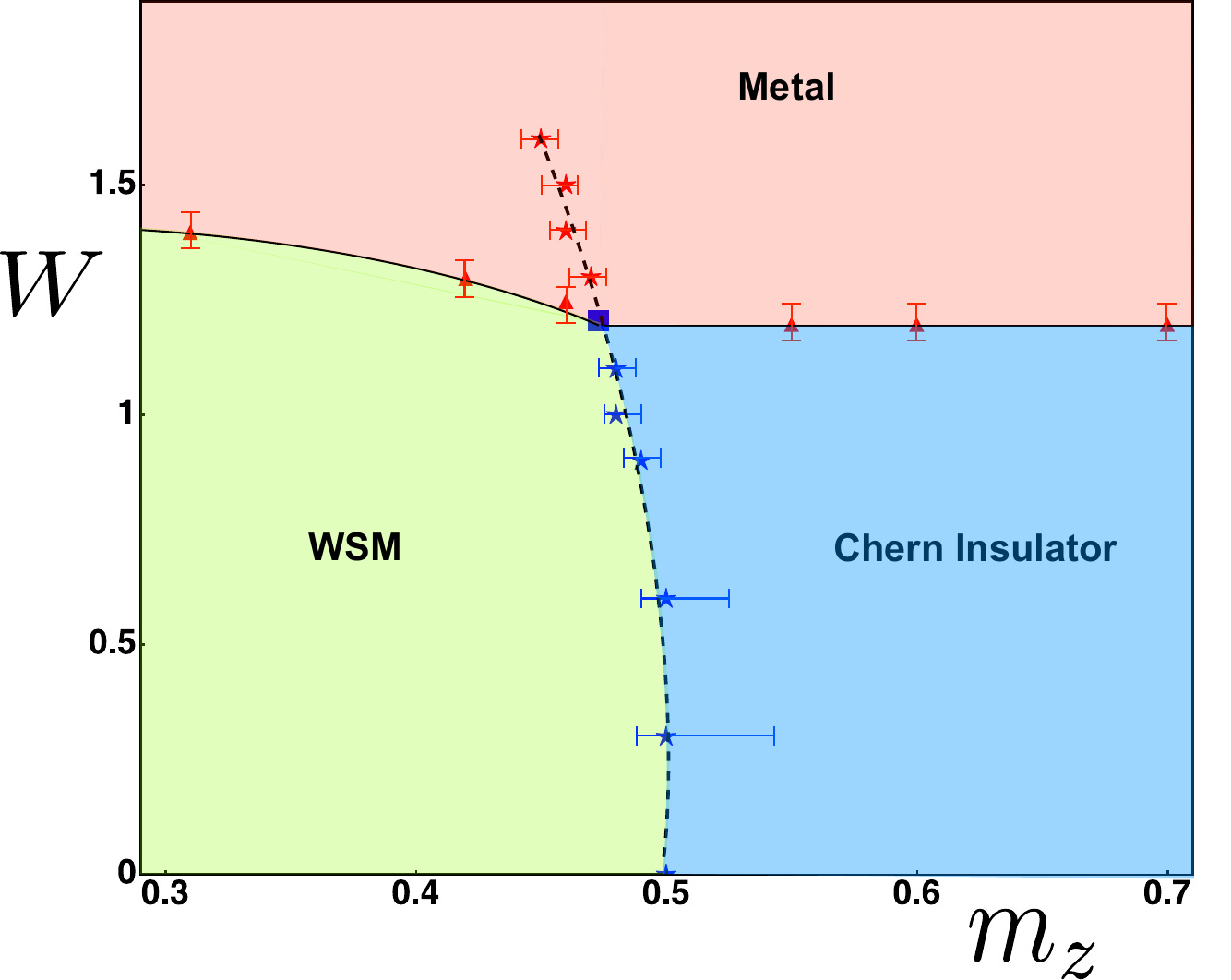}
  \caption{Numerically obtained phase diagram of the lattice-regularized model [Eqs.~\eqref{two-band-WSM} and~\eqref{eq:NvectorWeyllattice}] near the Weyl semimetal-insulator critical point (blue dot for $W=0$) in the presence of random charge impurities ($W$).
  See Fig.~\ref{TB_PD}.
  The black dashed line represents the phase boundary between these two phases along which the density of states scales as $\rho(E) \sim |E|^{1.5}$ [Eq.~\eqref{eqn:DOSbandedge}].
  The blue square is the multi-critical point where $\rho(E) \sim |E|$, and the Weyl semimetal, a Chern insulator, and a metal meet.
  For discussion, see Sec.~\ref{subsec:WSMBIPerturbation}.
  The figure is taken from \onlinecite{RoyJuriccicc2018}, where numerical extraction of $z$ and $\nu$, and corresponding data collapses are shown explicitly. }~\label{fig:WSMBIQCP}
\end{figure}

To capture the effects of disorder within the framework of a controlled $\epsilon$ expansion, we take $b k^2_z \to b_n k^n_z$ in $H(\vex{k},0)$ [Eq.~\eqref{eq:Ins_WSM_QCP}] with the constraint that $n$ must be an even integer.
Then the total replicated action after disorder averaging (for a Gaussian white noise distribution with zero mean) becomes $\bar{S}_0 -\bar{S}_{\mathrm{dis}}$, where
\begin{equation}
  \bar{S}_0 =  \int d\tau d^3\vex{r} \left\{ \psi^\dagger_a \big[ \partial_\tau - H \left( \vex{k} \to - i {\boldsymbol \nabla}, M_{\mathrm{W}} \right) \big] \psi_a \right\}_{(\vex{r}, \tau)},
\end{equation}
and $\bar{S}_{\mathrm{dis}}$ is given in Eq.~\eqref{eq:disorderactionmultiweyl}.
The scale invariance of $\bar{S}_0$ is accomplished with the space and imaginary time rescaling $x \to e^{\ell} x$, $y \to e^{\ell} y$, $z \to e^{\ell/n} z$, and $\tau \to e^{z \ell} \tau$, respectively, yielding the field renormalization factor $Z_\Psi=\exp[-(2+1/n)\ell]$ such that $\Psi \to Z^{1/2}_\Psi \Psi$, rendering an effective dimensionality $d_\star=2+1/n$ of the system under coarse grain.
Here $\ell$ is the logarithm of the RG scale.
Then the scale invariance of $\bar{S}^\mu_{\mathrm{dis}}$ leads to $[\Delta_\mu]=-1/n$ for $\mu=0,\cdots, 3$.
Therefore, disorder couplings are marginal when $ n \to \infty$, which effectively corresponds to a 2D WSM, and are irrelevant for any finite $n$.
A perturbative RG analysis, capturing the disorder effects at the 3D WSM-to-insulator QCP, can thus be addressed by an $\epsilon_n$ expansion with $\epsilon_n=1/n$~\cite{RoyJuriccicc2018}.

\allowdisplaybreaks[4] Besides the clean Weyl semimetal-to-insulator QCP, the RG flow equations also support a multi-critical point where the WSM, the band insulator, and a diffusive metal meet, see Fig.~\ref{fig:WSMBIQCP}.
At this multi-critical point the dynamic scaling exponent is $z \approx 1+ (1/2-0.02/n)\epsilon_n$ and the correlation length exponent ($\nu$) is determined from the relation $\nu^{-1}=\epsilon_n$, yielding $z=1.245$ and $\nu=2$ for the physically relevant case ($\epsilon_n=1/2$ and $n=2$), which are reasonably close to ones obtained numerically ($z=1.26 \pm 0.05$, $\nu=1.97 \pm 0.05$; \onlinecite{RoyJuriccicc2018}) from the scaling behavior of average DOS~\cite{RoyJuriccicc2018, LuoShindou2018a}.

The same QPT can also be studied by an alternative $\epsilon$ expansion about a lower critical $d=5/2$ dimension with an expansion parameter $\epsilon_d=d-5/2$.
The critical exponents at the multi-critical point in this approach at one-loop order read as $z=1+0.48 \epsilon_d$ and $\nu^{-1}=\epsilon_d$, giving $z=1.24$ and $\nu=2$ for $\epsilon_d=1/2$ from the leading order $\epsilon_d$ expansion, respectively; close to the ones found from one-loop $\epsilon_n$ expansion~\cite{RoyJuriccicc2018}.

\subsubsection{Rounding of the transition in the average DOS}
Now that we have reviewed the critical nature of the insulator to semimetal quantum phase transition using the perturbative techniques reviewed in Sec.~\ref{sec:dos-transport}, we now turn to non-perturbative effects following Sec.~\ref{sec:rare-regions-avoided-criticality}.
While a careful rare region analysis of almost bound state resonances has not been conducted in this parameter space, the nature of the rounding of the clean singularity in the DOS can be studied through the analytic properties of the DOS.
Wilson et al.\ investigated this question in detail in \textcite{WilsonDasSarma2017} in a disordered superconducting Weyl lattice model.
To understand how this transition into a disordered band insulator does not have a non-analytic average density of states (instead the typical density of states is putatively non-analytic) \textcite{WilsonDasSarma2017} applied Subsec.~\ref{subsec:avoidance} and are able to study the second derivative of the density of states at the band center $\rho''(0).$ In particular, Wilson et al.\ used the fact that in the clean limit the critical point separating the band (or Chern) insulator with the Weyl semimetal that is tuned by the chemical potential $\mu$ with critical value $\mu_I$ goes from a zero DOS to a vanishing density of states following Eq.~\eqref{eqn:DOSbandedge} implies that $\rho''(0)\sim |\mu-\mu_I|^{-1/2}$ at the critical point between band insulators and Weyl semimetals.
In other words, in the clean limit this transition does produce a non-analytic DOS and the question then becomes does it remain non-analytic in the presence of disorder.

As demonstrated by Wilson et al., this non-analyticity is rounded into a crossover as the $\rho(0)$ is finite in the band insulating phases as well as the Weyl semimetal, and the non-analytic behavior of the DOS at the band center is rounded into a crossover.
This is shown in Fig.~\ref{fig:roundedbandedge}, where \textcite{WilsonDasSarma2017} analyzed the effects of different system sizes and KPM expansion orders for a Gaussian disorder potential.
The results clearly show that the singularity in the clean limit is rounded out into a crossover.
Nonetheless, the transition now becomes between a disordered band insulator and a diffusive metal, which remains sharp as it appears in non-self-averaging quantities such as transport or the typical DOS.

\begin{figure}
  \centering
  \includegraphics[width=\linewidth,trim={0 317 0 0},clip]{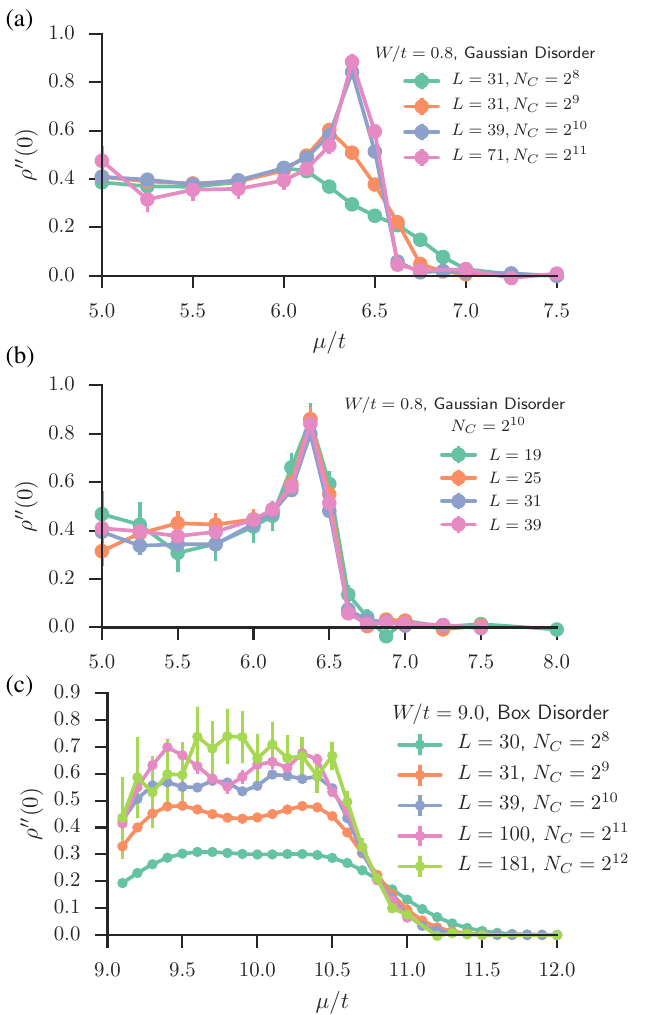}\llap{\makebox[\linewidth][l]{\textcolor{white}{\rule[-0.01\linewidth]{0.07\linewidth}{0.03\linewidth}}}}%
  \caption{Rounding the average DOS of the Weyl semimetal to band insulator transition into a crossover.
  Following tuning the avoided transition in Sec.~\ref{sec:rare-regions-avoided-criticality}, \textcite{WilsonDasSarma2017} were able to show that even though at $W=0$ in the DOS this peak is non-analytic it becomes analytic at finite disorder.
  (a) The peak in $\rho''(0)$ (see Eq.~\eqref{eqn:dos_analytic}) saturates as we increase $N_C$ and $L$.}
  \label{fig:roundedbandedge}
\end{figure}

\subsection{Generalization to $k^\alpha$ single-particle dispersion}
\label{Sec:kalphaDisperson}
\label{generalizeSec}

Although the focus of this review is on Weyl and Dirac materials, we note that much of the physics of the disorder-driven transition in Secs.~\ref{sec:dos-transport}--\ref{sec:rare-regions-avoided-criticality} extends more broadly to other low-density semimetals, such as nondegenerate semiconductors, graphene bilayers, and photon-coupled arrays of ions trapped in a cavity, controlled by interplay of disorder and vanishing density of states~\cite{SyzranovGurarie2015,SyzranovRadzihovsky2018}.
Thus, it is enlightening to extend our analysis of random Weyl and Dirac semimetals to a broader class of disordered semimetals, by considering a class of single-particle random Hamiltonians, where disorder-free dispersion is generalized to
\begin{equation}
  \varepsilon_k = \varepsilon_0 (k a)^\alpha
  \label{epsilonkalpha}
\end{equation}
with $\alpha$ the dispersion exponent (with $\alpha = 1$ for Dirac/Weyl systems) and potentially pseudo-spin structure, for simplicity omitted here.
We also note that the replicated action, with disorder integrated out, formally resembles a number of other problems, such as for example a familiar field theory of a self-avoiding polymer in $d$ dimensions corresponding to $\varepsilon_{\vex{k}} \sim k^2$~\cite{deGennes1979}, with interaction strength $g = -W^2 a^d$ and lower-critical dimension of $d_{lc} = 4$.
The analysis is also related to dilute weakly interacting~\cite{Singh1975a,Singh1978a,Uzunov1981a}, Feshbach-resonant Bose gases~\cite{RadzihovskyWeichman2004b,RomansStoof2004}, as well as to a fermionic gas near unitarity~\cite{NikoliccSachdev2007,VeilletteRadzihovsky2007,GurarieRadzihovsky2007} and arrays of optically or magnetically trapped ions where $\alpha$ can be tuned~\cite{GarttnerRadzihovsky2015} to realize arbitrarily small values of $\epsilon$.

\subsubsection{Perturbative transition}

The earlier scaling Imry-Ma-like analysis can then be directly extended to Eq.~\eqref{epsilonkalpha}, predicting that disorder is perturbatively irrelevant above the lower-critical dimension, $d > d_{lc} = 2\alpha$ and relevant for $d<d_{lc}$.

In the RG language this translates into generalization of Eqs.~\eqref{RGeq}, \eqref{lambdaflow1}, \eqref{gammaflow1}, with $\epsilon = 2\alpha - d$, and $\alpha$-dependent constants in the nonlinear terms
\begin{equation}
  \partial_\ell\hat\gamma=(2\alpha-d)\hat\gamma+c\hat\gamma^2+\ldots,
  \label{alphaRGeq}
\end{equation}
where $c$ is a positive constant determined by a detailed calculation.

For nondegenerate semiconductors and semimetals with a more conventional quadratic (Schr\"odinger) dispersion, $\alpha = 2$, $d^{\text{Sch}}_{lc} = 2\alpha_{\text{Sch}} = 4$.
In the physical dimensions, this then predicts that even weak disorder is strongly relevant at low energy, consistent with the strong localization of states at the bottom of the band of conventional 2D and 3D semiconductors.

Within the SCBA, the scattering rate is determined by
\begin{equation}
  \Gamma_E=W^2 a^d\int\frac{d^dk}{(2\pi)^d}\frac{\Gamma_E}
  {(E- \varepsilon_0 (k a)^\alpha)^2+\Gamma_E^2/4}.
  \label{SCBAeq_alpha}
\end{equation}
At zero energy, below the critical dimension $d < d_{lc}$, $\Gamma_0$ is straightforwardly computed to be,
\begin{equation}
  \Gamma_0
  = c\varepsilon_0\left(\frac{W^2}{\varepsilon_0^2}\right)^{\alpha/(2\alpha -d)}.
  \label{Gamma0strong}
\end{equation}
In contrast to Dirac/Weyl systems, in dirty semiconductors there is no particle-hole symmetry protecting invariance of the band-edge and thus the energy $E$ is measured from the renormalized band edge, determined by the real part of the self-energy.

For subcritical disorder, $\gamma<\gamma_c$, random potential is perturbatively irrelevant (but see Sec.~\ref{sec:rare-regions-avoided-criticality} for effects of rare regions of strong disorder), at long scales corresponding to the semi-metallic phase controlled by the Gaussian fixed point.
The resulting energy dependence of the density of states must therefore be given by the disorder-free expression $\propto E^{d/\alpha-1}$.

For super-critical disorder, $\gamma > \gamma_c$ the density of states has the same form as in \eqref{RhoScalCrit}, \eqref{RhoScalStr}, but with exponents $\nu$ and $z$ dependent on $\alpha$.
The behavior of a variety of systems as a function of dimension $d$ and dispersion exponent $\alpha$ is illustrated in Fig.~\ref{dalphaFig}.
\begin{figure}[h]
  \centering
  \includegraphics[width=0.45\textwidth]{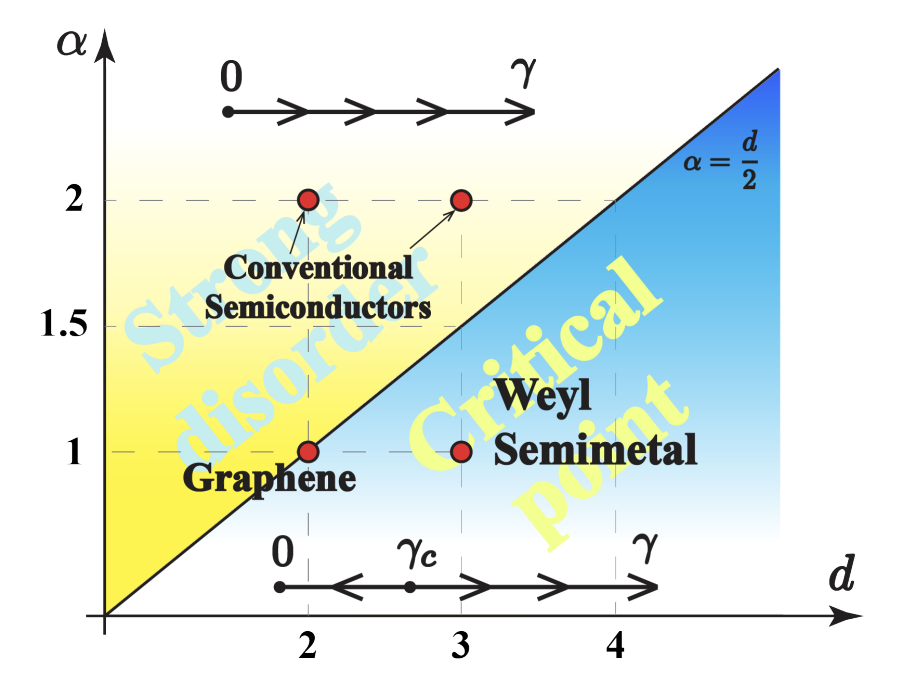}
  \caption{ Summary of a variety of systems characterized by spatial dimension $d$ and dispersion exponent $\alpha$.
  Above the $\alpha = d/2$ line the effective strength of disorder grows at low energies (the strong-disorder regime).
  Systems below this critical line exhibit a critical point between the weak disorder and strong-disorder regimes.
  (Adapted from \onlinecite{SyzranovGurarie2015})}
  \label{dalphaFig}
\end{figure}

\subsubsection{Non-perturbative effects of rare regions}

Effects of rare regions of strong disorder can also be extended to $k^\alpha$.
In \textit{subcritical} dimensions, $d < d_{lc} = 2\alpha$, one finds the generalized Lifshitz form~\cite{Lifshitz1963,ZittartzLanger1966,HalperinLax1966},
\begin{equation}
  \rho_{\text{Lifshitz}} \propto e^{-|E/E_*|^{(2\alpha-d)/\alpha}},\;\;d<2\alpha,
  \label{rhoLowDAlpha}
\end{equation}
with $E_*$ setting the energy scale of strong disorder.

In contrast, in \textit{high} dimensions, $d > d_{lc} \equiv 2\alpha$, as observed by Syzranov, Gurarie and Radzihovsky (SGR)~\cite{SyzranovRadzihovsky2015}, the strong-disorder tail of the density of states is $\alpha$-independent, form that we found for Dirac/Weyl case in Eq.~\eqref{rhoHighD}.

A detailed analysis by \textcite{Gurarie2017} for general dispersion $\varepsilon_k = \varepsilon_0(k a)^\alpha$, including multi-instanton effects supports the $\alpha$-independent form in Eq.~\eqref{rho1}.
This then implies, as we found for Dirac/Weyl case, that the nonzero zero-energy density of states (generated by these strong disorder effects) corresponds to a finite (nondivergent) correlation length and therefore an absence of a critical point.
However, caveats discussed in Sec.~\ref{caveatesSec} apply here as well.

\subsubsection{Mobility threshold}
It is of interest to contemplate above disorder-driven density-of-states criticality in relation to the more familiar Anderson transition.
The latter is driven by coherent impurity backscattering, that leads to a change in the character of single-particle states across the mobility threshold $E_m(\gamma)$ from localized to extended, accompanied by a localization length $\xi_{\text{loc}}\propto|E-E_m|^{-\nu_A}$ diverging at $E_m$.
A priori, the correlation length $\xi$ and energy scale $E_*(\gamma)$ of the former are unrelated to $\xi_{\text{loc}}$ and $E_m(\gamma)$, and the associated transitions are distinct, in fact allowing one without the other or both to take place: (i) a single helical Dirac fermion with time-reversal symmetry does not Anderson-localize, but admits above non-Anderson DOS transition for $d>d_{lc} = 2\alpha$ ($=2$, for Dirac/Weyl).
\footnote{That is, if strong disorder effects of Sec.~\ref{sec:rare-regions-avoided-criticality} are neglected} (ii) a conventional Anderson transition for $d > d_{lc}^A = 2$, but no non-Anderson DOS transition for $d < d_{lc} = 2\alpha$, for $\alpha > 1$.
We note that for case (ii) of Anderson transition, the mobility edge $E_m(\gamma)$ is a smooth function of disorder strength that only vanishes at the band edge (or, more accurately, disappears inside the Lifshitz tails below the band edge) for $\gamma \rightarrow 0$.
In striking contrast, the non-Anderson DOS transition for $d > d_{lc}$ and $\gamma > \gamma_c$, the crossover energy scale $E_*(\gamma)$\footnote{In the case when Anderson transition is also allowed, $E_*(\gamma)$ is naturally interpreted as the mobility edge, since for $E < E_*(\gamma)$ disorder becomes strong, dominating over kinetic energy.} is singular at $\gamma_c$, vanishing at this nonzero critical strength of disorder (more accurately, entering the Lifshitz tails for $\gamma < \gamma_c$).

\subsection{Quasiperiodicity}
\label{sec:qp}

Quasiperiodic potentials offer an interesting avenue to remove non-perturbative effects while maintaining single particle level detuning.
In Pixley et al., by replacing the random potential in Eq.~\eqref{eqn:weylTR} with a quasiperiodic one given by
\begin{equation}
  V_{QP}(\mathbf{r})=w\sum_{r=x,y,z}\cos (Qr+\phi_{r})
  \label{eqn:VQP3D}
\end{equation}
of strength $w$, random phases $\phi_x,\phi_y,\phi_z\in [0,2\pi]$ and having an incommensurate (quasiperiodic) wavevector $Q/2\pi=2/(\sqrt{5}+1)$.
This stabilized a bona fide transition from a Weyl semimetal to a diffusive metal, signaled through singular $\rho''(0)$.
There is a great deal of structure in this problem that is introduced by the quasiperiodicity, which, at strong potential strengths (of order the single particle band-width), causes the electrons to localize, while at weaker potentials this structure produces moir\'e physics, which becomes more clear when focused on two dimensions that we now turn to shortly.
For now, we note that the symmetries of this potential can be varied to also include hopping and superconducting pairing terms to access the 10 allowed symmetry classes, which have been studied in the context of Anderson localization that we review in Subsec.~\ref{sec:qplocd} below.

\subsubsection{Quasiperiodic and moir\'e 2D Dirac}
The explosion of activity in 2D moir\'e materials is due to the experimental control over the band structure thanks to precise control over the twist angle (to within $0.1^\circ)$ and hBN substrates.
This control was first clearly demonstrated in twisted bilayer graphene~\cite{LiAndrei2010} on samples grown with chemical vapor deposition on SiO$_2$ substrates, that are now known to trap lots of charged disorder~\cite{ZhangCrommie2009} and obscure the Dirac point physics.
The discovery of high quality hexagonal boron nitride (hBN) as a substrate~\cite{DeanHone2010} removed these effects.
The subsequent development of the tear and stack approach~\cite{KimTutuc2016} opened the door to make high quality moir\'e heterostructures that led to the discovery of correlated insulators~\cite{CaoJarriloHerrero2018a} and superconductors~\cite{CaoJarriloHerrero2018b} in twisted bilayer graphene.
For more material details see Sec.~\ref{sec:materials-platforms}.

Perhaps one of the most important and yet surprising facts about twisted bilayer graphene is that it can be described in terms of \emph{bands}, with the twist angle $\theta_{\mathsf{tw}}$ a tuning parameter that allows adjustable band-flattening.
The small-angle rotation induces triangular-lattice tunneling functions with a moir\'e spatial period $2 \pi / k_{\theta_{\mathsf{tw}}} \propto a / \theta_{\mathsf{tw}}$ ($|\theta_{\mathsf{tw}}| \ll 1$), where $a$ is the monolayer honeycomb lattice constant.
Since $\theta_{\mathsf{tw}}$ is in general irrational, the mismatch between $a$ and the moir\'e lattice period produces an incommensurate structure at the lattice scale.

\begin{figure}
  \centering
  \includegraphics[width=\linewidth,trim={0 182 0 0},clip]{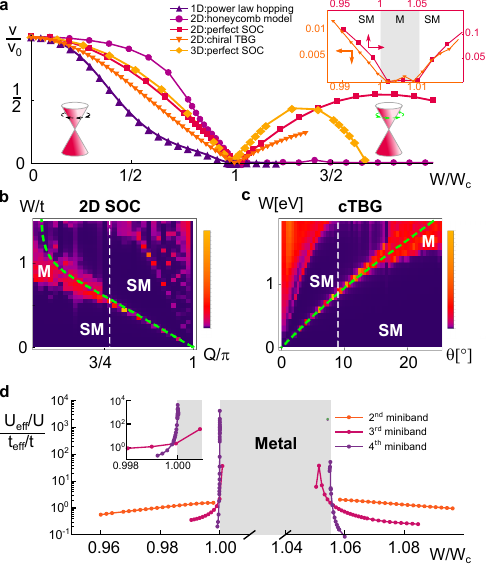}%
  \caption{ Vanishing of the velocity on approach to the magic-angle transition $(W_c)$ in various models across one, two, and three dimensions from \textcite{FuPixley2020}.
  }
  \label{fig:magicanglevelocity}
\end{figure}

The Dirac carriers in the uncoupled layers provide the key simplification: because these arise only in small loci of the 2D Brillouin zone near the $K$ and $K'$ valleys, the scale $a$ effectively drops out.
Formally, one retains momenta up to some cutoff $\Lambda$ measured relative to the Dirac point(s), with $\Lambda \ll \pi / a$; see Fig.~\ref{Fig--GrapheneBZ} in Sec.~\ref{sec:10graphene}.
Small-angle twisted systems with extended (non-circular) Fermi surfaces would instead incorporate true quasiperiodicity, similar to the 1D Aubry-Andr\'e model~\cite{AubryAndre1980,Sokoloff1985}.
The latter is known to exhibit ballistic and Anderson-localized phases as a function of a tuning parameter, with ``spectrum-wide quantum criticality (SWQC)'' (Sec.~\ref{sec:SWQC}) at the metal-insulator transition (MIT) quantum critical point.

The low energy theory of twisted bilayer graphene ~\cite{dosSantos2007, Bistritzer2011, LopesdosSantosCastroNeto2012} treats the interlayer tunneling perturbatively and reaches a continuum model with periodically modulated tunneling amplitude on the moir\'e scale, which is set by the twist angle.
At the so-called magic twist angle,~\cite{Bistritzer2011} or the ``magic-angle'' more colloquially, is where the velocity of 2D massless Dirac excitations in the bilayers vanishes.

Reducing the quasiperiodic problem to two dimensions can be achieved by generalizing the potential in Eq.~\eqref{eqn:VQP3D} to only sum over $x$ and $y$.
Distinct from disorder, quasiperiodicity allows for metallic phases to exist all the way down to one dimension.
As a result, in the limit of a weak quasiperiodic potential or tunneling (relative to the bare tunneling strength) the low energy massless Dirac excitations remain, consistent with expectations from twisted bilayer graphene.
This connection with quasiperiodicity was made explicit in \textcite{FuPixley2020} where the existence of magic-angles was demonstrated in models in two and three dimensions with Weyl and Dirac cones and long-range hopping models in one dimension (Fig.~\ref{fig:magicanglevelocity}).
\textcite{VolkovPixley2023,VolkovPixley2023b} and \textcite{PixleyVolkov2026} extended the notion of a magic-angle to twisted nodal superconductors.
The general expression to leading order in the dimensionless coupling ratio $\alpha$ that depends on symmetries and the form of the potential reads
\begin{equation}
  v/v_0 = \frac{1-c_1 \alpha^2}{1+c_2\alpha^2},
  \label{eqn:magic-angle}
\end{equation}
where $v_0$ is the Fermi velocity without a potential.
For the case of TBG, $c_1=3$, $c_2=6$, and $\alpha=\frac{w}{(4\pi/\sqrt{3})t_g\sin\theta/2}$ which has a $C_3$ symmetry, in contrast the model in Eq.~\eqref{eqn:weylTR} generalized to two dimensions (realizing two copies of the $\pi$-flux model) has $c_1=2(1-\cos Q)(\approx 4$ for $Q\approx \pi)$, $c_2=4$, and $\alpha=w/(2t\sin Q)$ with C$_4$ symmetry.

In the limit of incommensurate twists or potentials, this magic-angle condition is accompanied by a critical change in the energy eigenstates that Anderson delocalize in momentum space.
This was first shown numerically in three dimensions by \textcite{PixleyGopalakrishnan2018}, and extended to two dimensions by \textcite{FuPixley2020} and \textcite{ChouPixley2020} who made the general connection to the magic-angle explicit.

{
\subsubsection{Twisted multilayer graphene: Momentum mixing by quasiperiodicity instead of disorder \label{sec:TTG}}

Quasiperiodicity becomes ubiquitous in \emph{multilayer} moir\'e materials such as twisted trilayer graphene (TTG)~\cite{Ren2024,Zhang2021,Xia2025}, where each layer is twisted relative to the previous one.
These give rise to interference effects due to the beating of multiple moir\'e periods.
Mechanical relaxation can drive reconstruction into single-moir\'e domains separated by domain walls~\cite{Devakul2023}, while fine-tuned twist combinations can produce effectively periodic structures and magic angles~\cite{Mao2023,Guerci2024}.
However, generic small twist angles produce genuinely quasiperiodic structures~\cite{Zhu2020,Yang2024}.
Experiments have demonstrated robust superconductivity in TTG~\cite{Uri2023,XiaJarillo-Herrero2025,Hoke2025}.

\begin{figure}[t!]
  \centering
  \includegraphics[width=0.48\textwidth]{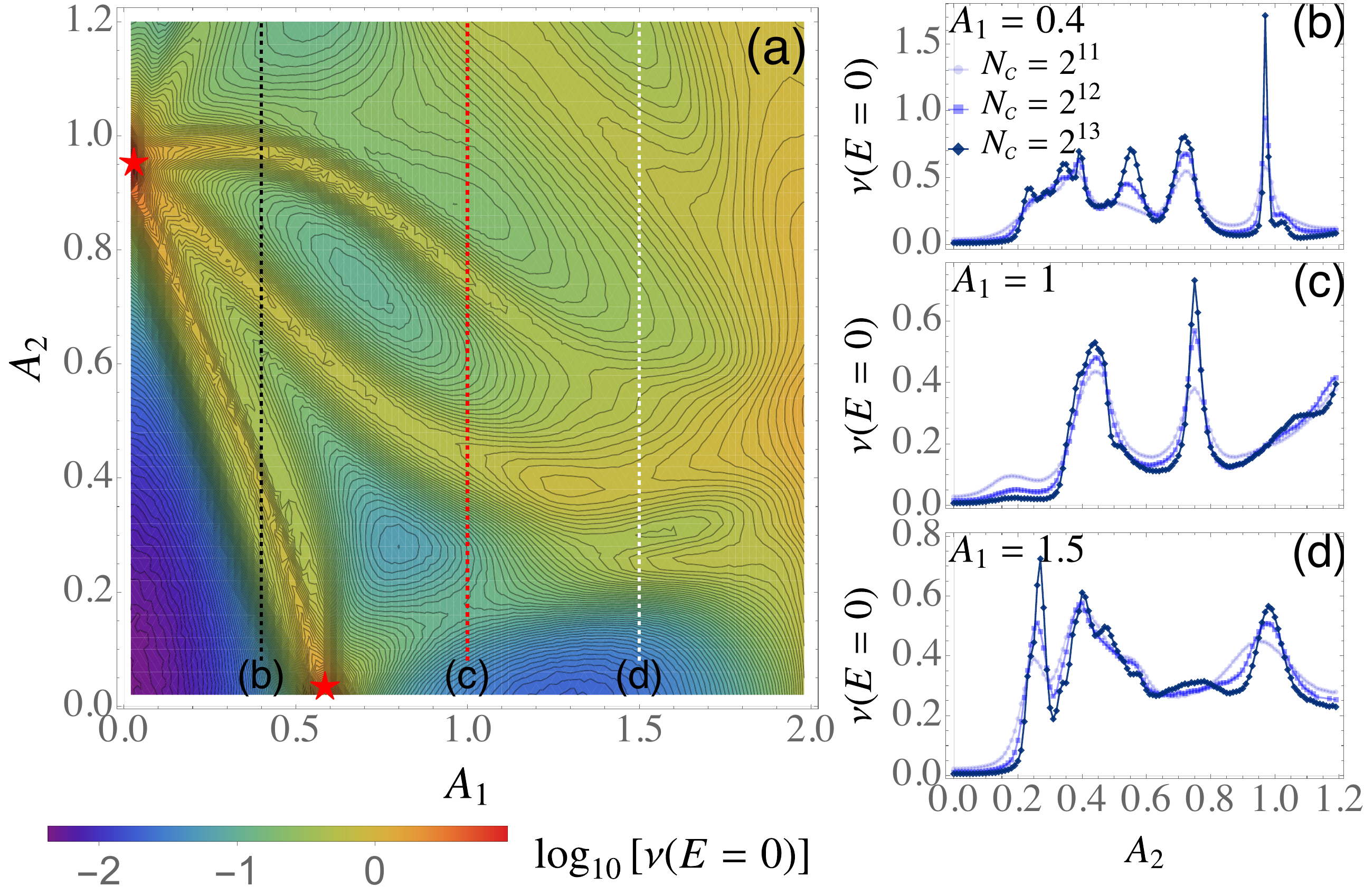}
  \caption{``Filaments'' in the density of states in the quasiperiodic TBG model~\cite{ZhangFoster2025}.
  The parameters $A_1$ and $A_2$ control the strength of two incommensurate BM potentials in the chiral limit.
  The first magic angle for each potential is marked with a red star on the $A_{1,2}$ axes. }
  \label{Fig--CI_TBG_Filaments}
\end{figure}

In Sec.~\ref{sec:TBGex} we noted that the chiral limit of the BM model for TBG resides in symmetry class CI, and moreover the matrix-valued tunneling potential in Eq.~\eqref{eq:BM} takes the form of a non-Abelian SU(2) vector potential when $AA$ tunneling is neglected.
This has the same structure as the topological surface theory of a class-CI bulk topological superconductor~\cite{SchnyderLudwig2008}, with the periodic moir\'e potential a symmetry-allowed surface perturbation.

In \textcite{ZhangFoster2025}, a quasiperiodic variant of TBG was studied as a toy version of TTG.
The model possesses two chiral potentials $U_{1,2}(\vex{r})$ as in Eq.~\eqref{eq:BM}, with independent amplitudes $A_{1,2}$ and two sets of moir\'e lattice vectors $\vex{q}_i$ and $\vex{q}_i'$.
The latter were related through $\vex{q}_i' = \vex{q}_i / \beta$, with $\beta$ the ratio of successive Fibonacci numbers such that $\beta \rightarrow (\sqrt{5} - 1)/2$ (the inverse Golden ratio) in the infinite system-size limit.
It was shown that the density of states exhibits enhanced ``filaments'' linking magic angles of the two potentials, see Fig.~\ref{Fig--CI_TBG_Filaments}.
For strong $A_{1,2}$, numerically computed eigenstates exhibited ``spectrum-wide quantum criticality'' for class CI (described in detail in Sec.~\ref{sec:SWQC}).
Thus states avoid Anderson localization, and instead show the same quantum-critical statistical features due to quasiperiodicity as previously seen in disordered surface-state systems~\cite{GhorashiFoster2018}.

The interplay between quasiperiodicity and topology can produce robust superconductivity in multilayer moir\'e materials like twisted trilayer, as reviewed in Sec.~\ref{sec:QPInst} below.

}

\subsubsection{Quasiperiodic 3D Dirac}
The Weyl semimetal phase being stable to the 3D quasiperiodic potential in Eq.~\eqref{eqn:VQP3D} was first demonstrated numerically by \textcite{PixleyGopalakrishnan2018} and then rigorously proven by \textcite{Mastropietro2020}.
At a larger quasiperiodic potential strength, the model transitions into a diffusive metal phase through the second derivative of the density of states $\rho''(0)$ in Eq.~\eqref{eqn:dos_analytic} becoming truly singular, reaching values greater than $\sim 10^6 $ in units of $1/t^3$ where $t$ is the bare tunneling strength, see Fig.~\ref{fig:3DQP}.
At this transition, since $\rho''(0)\sim 1/v^3$ in the stable semimetal phase, then the divergent $\rho''(0)$ demonstrates that this is in fact a magic-angle and perturbatively occurs following Eq.~\eqref{eqn:magic-angle} with $c_1=3(1-\cos Q)$, $c_2=6$, and $\alpha =w/(2t \sin Q)$.
In the diffusive metal regime, the wavefunctions Anderson delocalize from plane wave states and the spectrum satisfies random matrix theory statistics and diffusive wavepacket dynamics.
With the notion of magic-angle semimetals introduced by \textcite{FuPixley2020}, it realizes a rather deep connection between the avoided quantum critical point that has been a big focus of this review and the magic-angle in twisted bilayer graphene.

\subsubsection{Disorder and quasiperiodicity}
In \textcite{PixleyWilson2024} the authors considered the effect of a 3D disorder and quasiperiodic potential.
By introducing a superlattice (or quasiperiodic) potential it is possible to tune the velocity of the Weyl excitations, which modified the effective low energy density of states.
More precisely, the rare region form of the density of states in the presence of a weak quasiperiodic potential scales as $\log \rho(0)\sim -\left(\frac{\hbar v_F(Q,w)}{aW}\right)^2$, where $a$ is the lattice spacing, $v_F(Q,w)$ is the renormalized Fermi velocity of the Weyl cones that survive in the presence of a weak quasiperiodic potential~\cite{Mastropietro2020}, which is characterized by a wave-vector $Q$ and potential strength $w$, e.g.\ the perturbative expression for $v(Q,w)$ is given by Eq.~\eqref{eqn:magic-angle}.

\begin{figure}
  \centering
  \includegraphics[width=1.0\linewidth]{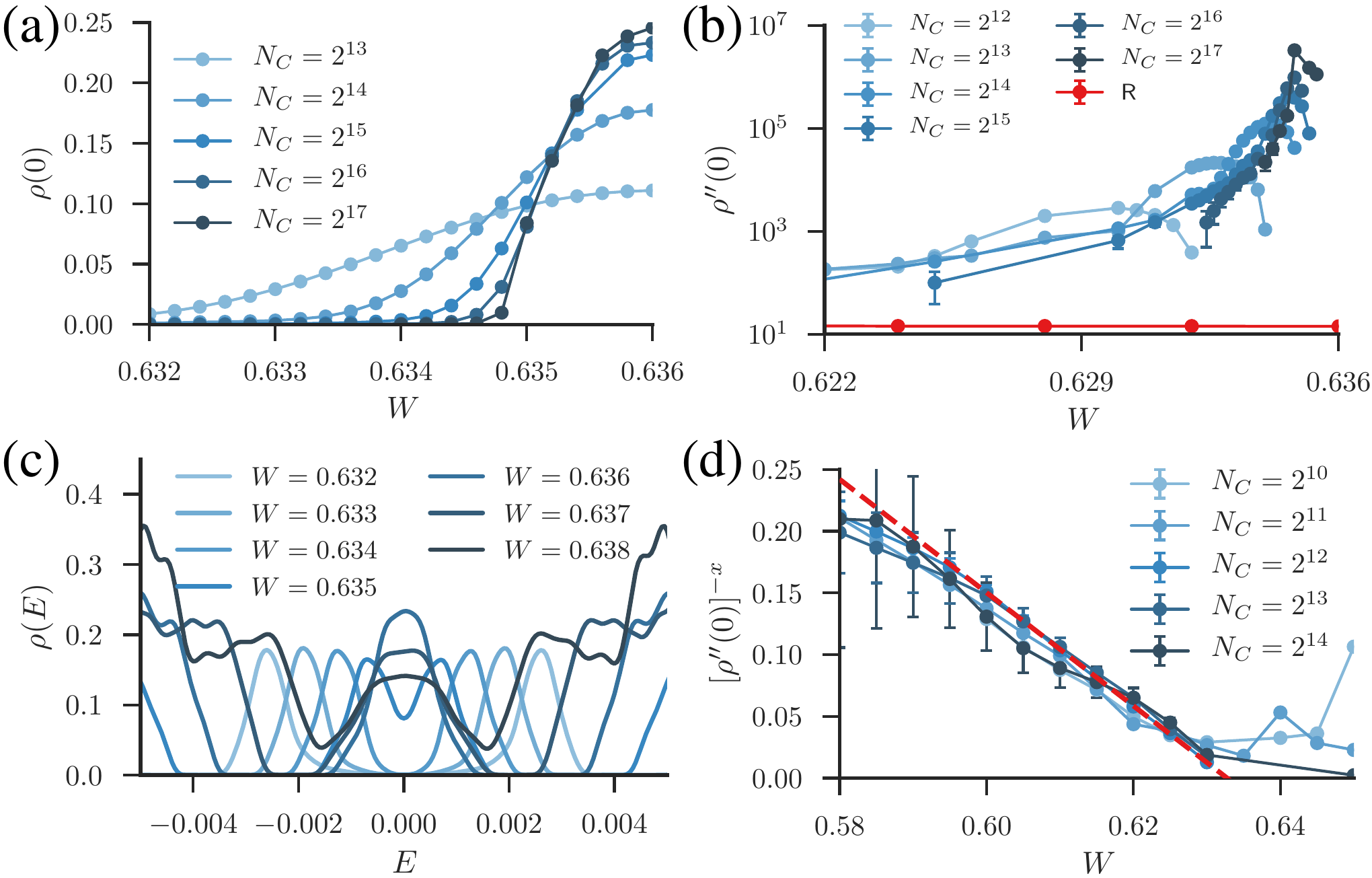}
  \caption{Demonstration of a bona fide semimetal to diffusive metal transition driven by the 3D quasiperiodic potential in Eq.~\eqref{eqn:VQP3D} using the band structure from Eq.~\eqref{eqn:weylTR} from \textcite{PixleyGopalakrishnan2018} on a linear system size of $L=55$.
  (a) The zero energy DOS computed with KPM for various KPM expansion orders $N_C$, demonstrating the DOS is becoming finite and converged in $N_C$.
  (b) The second derivative of the DOS at zero energy $\rho''(0)$ becoming singular at the transition as the expansion order grows.
  The red data labeled ``R'' denotes the random limit of the model, which makes the phases in the QP potential in Eq.~\eqref{eqn:VQP3D} random at every site, i.e.\ $\phi_i \rightarrow \phi_i(\mathbf{r}).$ (c) The energy dependence of the DOS as it goes through the quasiperiodic driven semimetal to diffusive metal phase transition.
  (d) $[\rho''(0)]^{-x}$ goes to zero linearly on approach to the transition for $x \approx 1/2$ (red dashed line), indicating $\rho''(0)\sim (W_c-W)^{-2}$.}
  \label{fig:3DQP}
\end{figure}

\subsubsection{Quasiperiodic localization transitions in $d>1$}
\label{sec:qplocd}
The role of quasiperiodicity on Anderson localization transitions in dimensions $d>1$ has been the subject of recent numerical investigations.
\textcite{DevakulHuse2017} demonstrated that 3D quasiperiodic potentials in the Wigner-Dyson symmetry classes are in the same universality class as the corresponding disorder problem, which was also further verified in later work~\cite{LuoOtsuki2022}.
Devakul and Huse also provided evidence that the Gaussian symplectic class in 2D is within a distinct universality class.

\subsection{Interactions and instabilities}
\label{sec:interactions--instabilities}

\subsubsection{Impact of Coulomb and short-range interactions}

Electronic interactions in three-dimensional Weyl semimetals lead to fascinating phenomena, including the emergence of marginal Fermi liquids due to long-range Coulomb interactions and various broken-symmetry phases through continuous QPTs driven by short-range or local Hubbard-like interactions.
We exclusively focus on intrinsic Weyl semimetals, in which the Fermi level or chemical potential is pinned at the Weyl nodes.

In simple Weyl semimetals, with linear energy-momentum dispersion along all three spatial directions, the long-range Coulomb interaction is a \emph{marginally} irrelevant perturbation that logarithmically suppresses the fine-structure constant $\alpha=e^2/v_{_{\mathrm{F}}}$ and enhances the Fermi velocity $v_{_{\mathrm{F}}}$~\cite{GoswamiChakravarty2011, HosurVishwanath2012}.
This leads to a \emph{marginal Fermi liquid} in the infrared regime, where the quasiparticle pole loses its sharpness only logarithmically, with $e$ denoting the electronic charge.
The long-range Coulomb interaction also enhances the optical conductivity of interacting simple Weyl semimetals~\cite{RoyJuricic2017}.
Although the resulting logarithmic growth of the Fermi velocity due to the instantaneous Coulomb interaction is \emph{unbounded}, the retarded current-current interaction eventually becomes important as $v_{_{\mathrm{F}}}$ increases.
This effect is typically negligible in quantum materials, where the \emph{bare} Fermi velocity is much smaller than the speed of light.
Including the full photon-fermion interaction, however, limits the Fermi velocity to the speed of light in the medium (which is smaller than its vacuum value) in the deep infrared, signaling an emergent Lorentz symmetry~\cite{IsobeNagaosa2012, RoyJuricic2016a}.
Although the fine-structure constant in multi-Weyl semimetals also vanishes logarithmically, dynamic screening allows the long-range Coulomb interaction to inherit the intrinsic power-law anisotropy of the quasiparticle spectrum~\cite{JianYao2015, YangNagaosa2014, ZhangYao2017}.
This gives rise to an emergent \emph{anisotropic} marginal Fermi liquid, with distinct directional scalings of physical observables such as optical conductivity and shear viscosity~\cite{MalveJuricic2026}.
Whether emergent Lorentz symmetry also arises in multi-Weyl semimetals upon including retarded current-current interactions remains an open question.
Nevertheless, as in graphene~\cite{TupitsynProkofev2017}, long-range Coulomb interactions do not destabilize Weyl semimetals toward broken-symmetry phases, which instead originate from finite-range components of the electronic interactions.

Due to the vanishing DOS, $\rho(E) \sim |E|^{2/n}$, all members of the multi-Weyl semimetal family remain stable against sufficiently weak local or short-range interactions.
Strong Hubbard-like interactions, however, can trigger spontaneous symmetry breaking in several channels.
Among these, translational-symmetry-breaking density-wave order, which couples two Weyl nodes of opposite chirality, is energetically favored because it opens a uniform and isotropic mass gap in the quasiparticle spectrum~\cite{RoyJuricic2016}.
The resulting gapped phase is an example of an \emph{axionic} insulator, in which the sliding (Goldstone) mode of the density-wave order couples directly to $\vex{E}\cdot \vex{B}$~\cite{WangZhang2013, RoyJuricic2016}.
Owing to the coupling between gapless fermionic excitations and bosonic order-parameter fluctuations, the associated QPT is Gaussian (mean-field) in nature, with an exact correlation-length exponent $\nu=1/2$, irrespective of $n$~\cite{MalveRoy2025}.

Application of strong external magnetic fields, on the other hand, quenches the kinetic energy into a discrete set of Landau levels and yields a \emph{constant} DOS, including that of the chiral zeroth Landau level.
The resulting Landau-level formation can trigger the nucleation of an axionic insulator for arbitrarily weak interactions, a mechanism known as \emph{magnetic catalysis}~\cite{RoySau2015}.

Besides the axionic insulator, another energetically favored channel of spontaneous symmetry breaking in interacting Weyl semimetals is the nematic phase, which breaks rotational symmetry in the $xy$ plane.
In simple Weyl semimetals with $|n|=1$, nematicity merely shifts the locations of the Weyl nodes.
By contrast, in multi-Weyl semimetals with $|n|\geq 2$, it splits each Weyl node into $n$ simple Weyl nodes, around which the energy dispersion becomes linear in momentum along all three spatial directions.
Consequently, the DOS exhibits a power-law suppression from $|E|^{2/n}$ to $|E|^2$~\cite{RoyJuricic2016}.
The quantum critical properties of the transitions into these nematic phases, however, remain unexplored.

In the spirit of this review, understanding the fate of these interacting QCPs in the presence of disorder is therefore of paramount importance.
The exact exponent $\nu=1/2<2/d$, with $d=3$, at the axionic QCP suggests that it may be unstable to arbitrarily weak disorder, according to the Harris criterion~\cite{Harris1974}.
By contrast, a weak-coupling RG calculation, controlled by a \emph{double} $\epsilon$ expansion in $\epsilon_1=d-1$ and $\epsilon_2=d-2$, which respectively capture the effects of interactions and disorder, suggests that the axionic QPT in simple Weyl semimetals is stable against infinitesimal disorder~\cite{RoyDasSarma2016b}.
The stability of axionic QCPs in multi-Weyl semimetals, as well as that of nematic QCPs across the entire Weyl semimetal family, nevertheless remains unexplored.

While existing literature has focused primarily on interaction effects in intrinsic Weyl semimetals, doping these materials away from the Weyl nodes can promote various superconducting phases.
Exploring possible pairing instabilities, including monopole superconductivity~\cite{LiHaldane2018}, arising from repulsive electronic interactions, and impact of disorder on such pairing orders, constitute fascinating directions for future research.

\subsubsection{Quasiperiodicity and superconductivity \label{sec:QPInst}}

Quasiperiodicity provides a deterministic route to momentum mixing without invoking a random disorder ensemble.
In moir\'e Dirac systems, especially twisted multilayers, quasiperiodic tunneling can generate spectrum-wide critical wave functions, as discussed in Sec.~\ref{sec:TTG}.
Here we discuss the possibility of quasiperiodic multifractality enabling robust superconductivity in systems such as TTG~\cite{Uri2023,XiaJarillo-Herrero2025,Hoke2025}.

Quantum-critical multifractal wave functions that arise near an Anderson MIT~\cite{EversMirlin2008} can \emph{enhance the amplitude} of Cooper pairing, due to the phenomenon of Chalker scaling~\cite{Chalker1990}.
The self-consistent BCS equation for pairing in fractal normal states is~\cite{Feigelman2007,Feigelman2010}
\begin{equation}\label{eq:BCS-Chalker}
  \Delta_\alpha
  =
  \sum_{\beta}
  M_{\alpha \beta}
  \,
  \tanh\left(\frac{E_\beta}{2 T}\right)
  \,
  \frac{\Delta_\beta}{2 E_\beta},
\end{equation}
where $\alpha$ labels an exact single-particle eigenstate $\{\psi_{\alpha}\}$ with normal eigenenergy $\tilde{\varepsilon}_\alpha$, $E_{\beta} = \sqrt{\tilde{\varepsilon}_\beta^2 + |\Delta_\beta|^2}$, and matrix elements are determined by the Chalker correlator
\begin{equation}
  M_{\alpha \beta}
  =
  {g_p}
  \sum_{\vex{r}}
  |\psi_\alpha(\vex{r})|^2
  |\psi_\beta(\vex{r})|^2,
\end{equation}
where ${g_p} > 0$ is the effective pairing interaction coupling strength.
For a disordered system near a mobility edge, the Chalker ansatz is $ M_{\alpha \beta} \sim 1/|\tilde{\varepsilon}_\alpha - \tilde{\varepsilon}_\beta|^\gamma, $ where $\gamma = (d - d_2)/z$, $d$ is the spatial dimension, $z$ is the dynamic critical exponent (typically equal to $d$), and $0 \leq d_2 \leq d$ is the second R\'enyi dimension that characterizes the fractal structure of single-particle eigenstates (see Sec.~\ref{sec:MFC} for a review).
At an Anderson MIT, $\gamma > 0$ becomes a universal exponent determined only by the spatial dimensionality and the 10-fold way class.
Then a simple estimate of Eq.~\eqref{eq:BCS-Chalker} neglecting energy cutoffs gives $|\Delta| \sim {g_p}^{1/\gamma}$, which can be much larger than the usual BCS result $\Delta \propto e^{-1/[\rho(E_F)\, g_p]}$ [${\rho(E_F)}$ denotes the average density of states at the Fermi level].

\begin{figure}[t!]
  \centering
  \includegraphics[width=0.4\textwidth]{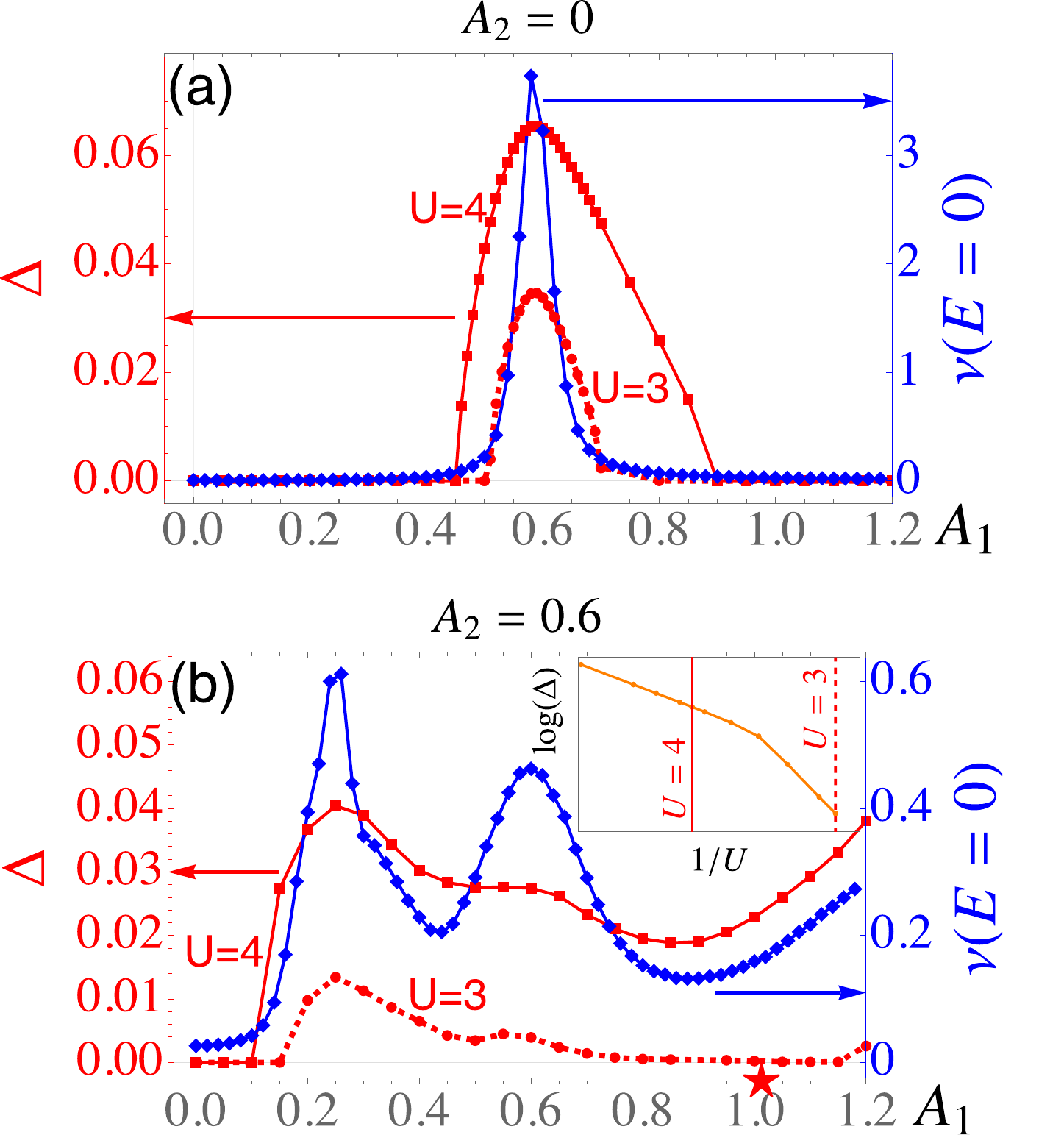}
  \caption{This figure compares the spatial average of the BCS superconducting amplitude $\Delta$ and the global density of states at the Dirac point ${\rho(E = 0)}$ for the Bistritzer MacDonald model of twisted bilayer graphene (a), compared to a quasiperiodic variant of this model that incorporates a second moir\'e potential (b)~\cite{ZhangFoster2025}.
  The quasiperiodic model is a toy (two-layer) version of twisted trilayer graphene.
  $A_{1}$ and $A_2$ denote the strength of the first and second moir\'e potentials, respectively, with larger values corresponding to smaller twist angles.
  Results presented here are obtained from the self-consistent BCS solution of the continuum Dirac model with an attractive Hubbard $U$; the latter is measured in units of the kinetic energy.
  (a) shows that superconductivity arises only in the vicinity of the magic angle $A_1 \sim 0.586$ in ordinary TBG for $U = 3,4$.
  By contrast, the quasiperiodic case in (b) exhibits superconductivity for the same $U$ values over a wide range of second moir\'e potential strengths $A_2$.
  The inset shows that the resulting $\Delta \sim e^{- c / U}$, i.e.\ BCS-like scaling for $A_1 = 1$ and $A_2 = 0.6$.
  The 2D Dirac semimetal [e.g.\ (a) tuned away from the magic angle] instead exhibits \emph{threshold behavior}, with zero pairing below a finite pairing strength. }
  \label{Fig--QBM_SC}
\end{figure}

In \textcite{ZhangFoster2025}, a quasiperiodic variant of TBG was studied as a toy version of TTG, as described in Sec.~\ref{sec:TTG}.
For strong moir\'e potentials (corresponding to small twist angles), the quasiperiodic TBG model exhibits robust spectrum-wide quantum criticality, with single-particle states characterized by universal multifractal spectra associated with the spin quantum Hall plateau transition (see Fig.~\ref{Fig--CI_SWQC} for the disordered case).

Compared to a single moir\'e potential, the quasiperiodic BM model shows robust superconductivity over a wide range of moir\'e potential strengths (equivalent to a range of relative twist angles in twisted trilayer graphene), see Fig.~\ref{Fig--QBM_SC}.
The most important observation is the robust superfluid stiffness $D_s/\pi \sim k \Delta / \pi$, where $k = 2$ is the number of layers~\cite{ZhangFoster2025}.
This is a crucial aspect, as the transition temperature (e.g.) is determined by the \emph{minimum} of the average pairing amplitude or stiffness~\cite{Trivedi1996}.
The result $D_s/\pi \sim k \, \Delta / \pi$ can be interpreted as a ``topological'' version of Mattis-Bardeen, where the normal-state Drude conductivity is replaced by the \emph{universal} longitudinal Landauer Dirac-point conductivity of class CI, AIII, DIII topological phases ${\sigma_w = |w|/\pi}$~\cite{LudwigGrinstein1994,OstrovskyMirlin2006,SchnyderLudwig2008,XieFoster2015}, where ${w}$ is the bulk winding number.
Based on the same approach as~\cite{ZhangFoster2025}, robust spectrum-wide quantum criticality, superconductivity, and superfluid stiffness were recently predicted for twisted trilayer graphene~\cite{ZhangFoster2026}.

\ifSubfilesClassLoaded{%
\bibliography{master}
}{}

\end{document}

\ifSubfilesClassLoaded{%
\setcounter{section}{7} }{}

\section{Materials, Disorder Landscapes, and Engineered Platforms}
\label{sec:materials-platforms}

This review has focused on theoretical models of disorder, which allow universality and robustness to be understood.
However, the motivation for disorder comes from the experimental reality of materials and synthetic systems.
Section~\ref{sec:materials-platforms} surveys that landscape.
Disorder can be short-range neutral defects such as vacancies or adatoms, whose resonances are the rare-region states of \cref{sec:rare-regions-avoided-criticality}.
It can be long-range charged impurities and puddles (\cref{sec:long-range-coulomb-disorder}), and in twisted materials it can be disorder in geometric quantities like the twist angle (\cref{sec:moiredisorder}).
The materials which host Dirac and Weyl fermions are in 2D, for example, graphene, TMDs, TI surfaces, correlated materials, and $d$-wave superconductors.
In 3D they are Na$_3$Bi, Cd$_3$As$_2$, transitions between topological and trivial insulators, the TaAs family, nodal superconductors, and Weyl-Kondo systems.
This further extends to engineered platforms, which include cold atoms, metamaterials, long-range hopping models, and moir\'e systems.
There disorder can be intrinsic or externally imposed, allowing for the control of disorder to isolate the relevant physics.

\subsection{Disorder in materials}

Short-range forms of disorder arise in a variety of physical settings.
These are broadly classified as short-range neutral defects that can take the form of vacancies, interstitials, and adatoms.

For the case of graphene, defects and impurities have been well studied~\cite{AraujoDresselhaus2012,YangNg2018}.
Vacancies produce a rich problem; first and somewhat surprisingly, they produce strongly correlated impurity states that are Kondo coupled to the vacancy $p$-band~\cite{ChenFuhrer2011,NandaSatpathy2012,JiangAndrei2018,MayAnders2018}, which has also been theoretically shown to arise in twisted bilayer graphene~\cite{ChangPixley2024}.
Second, vacancy states represent rare fluctuations of a disorder potential and these trap power law resonances~\cite{BalatskyZhu2006} that give rise to quasi-localized wavefunctions that fall off like $1/r$ from the impurity site and a singular local density of states that diverges like $\ln(E)$ near the resonance energy.
These impurity states are described in detail in Sec.~\ref{sec:rare-regions-avoided-criticality} and have been directly observed in STM experiments on the surface of graphite~\cite{UgedaGomezRodriguez2010} and in the van der Waals cuprate superconductor Bi$_2$Sr$_2$CaCu$_2$O$_{8+\delta}$ with Zn impurities~\cite{PanDavis2000}, see Fig.~\ref{fig:STM}.
Whereas, adatoms in graphene~\cite{NetoUchoa2009} produce qualitatively distinct effects from conventional quantum impurity problems, such as atomic collapse, the pseudo-relativistic ``fall to center'' in which the impurity captures an electron into a quasibound state and emits a hole.
Last, $sp^3$ defects (with an additional atom vertically bonded to a carbon atom in graphene) arise when graphene is hydrogenated, fluorinated, chlorinated, and oxidized, which produce local distortions in both the random potential and tunneling amplitude~\cite{YangNg2018}.
\begin{figure}
  \centering
  \includegraphics[width=0.45\linewidth]{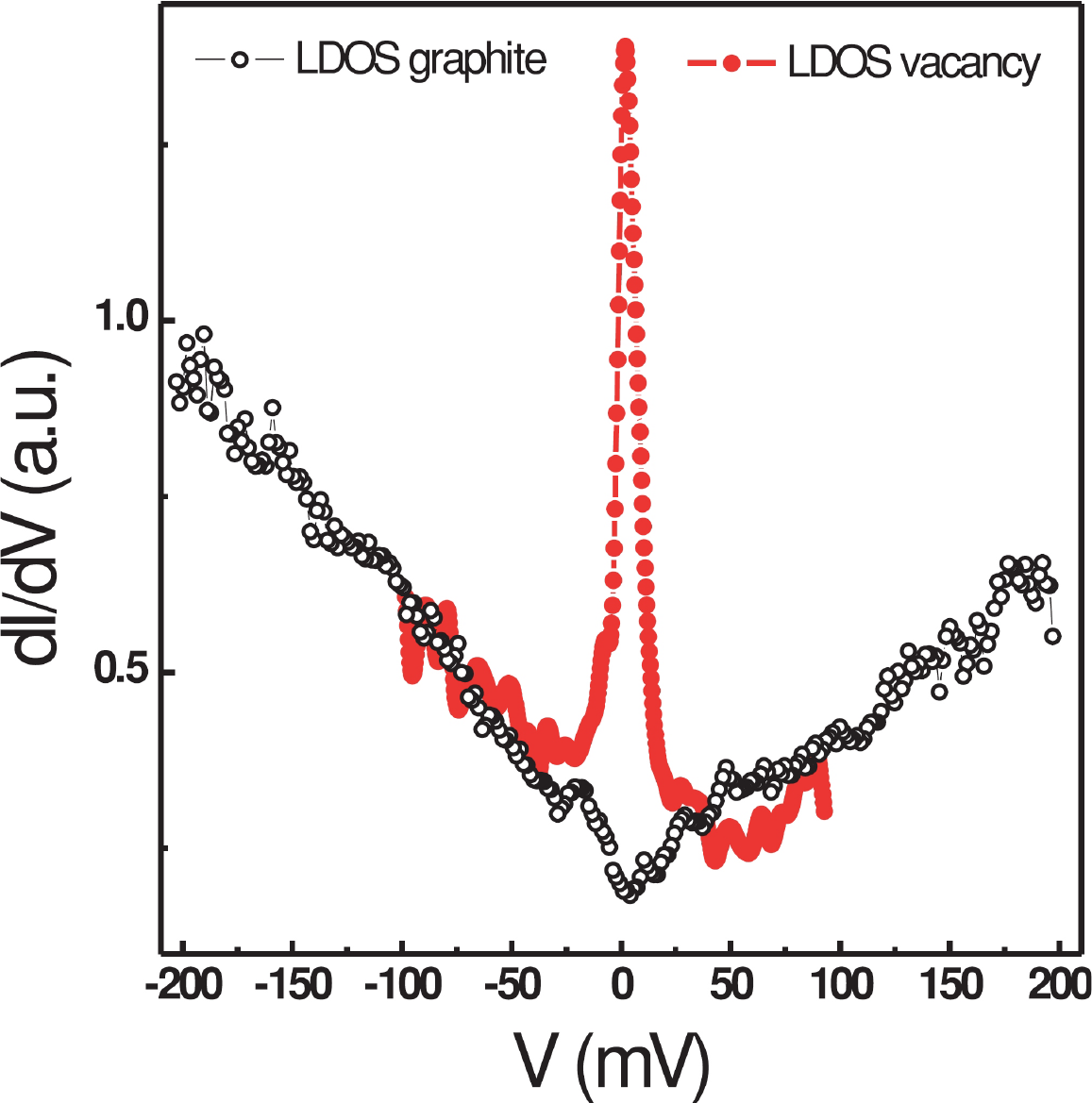}
  \raisebox{\dimexpr\fboxsep+\fboxrule\relax}{\fbox{\parbox[b][\dimexpr 0.455\linewidth-2\fboxsep-2\fboxrule\relax][c]{\dimexpr 0.45\linewidth-2\fboxsep-2\fboxrule\relax}{\centering\small See Fig.~2 of \textcite{PanDavis2000}; permission to reproduce pending.}}}
  \caption{Scanning tunneling microscopy (STM) experiments have revealed the non-perturbative resonant states of Sec.~\ref{sec:rare-regions-avoided-criticality} that produce a large response in the local density of states.
  (Left) The response of a vacancy state on the surface of graphite (red) and the response well away from the vacancy (black) measured through the $dI/dV$ response in STM as a function of bias voltage $(V)$.
  Figure taken from \onlinecite{UgedaGomezRodriguez2010}. (Right) Zn impurity in the cuprate $d$-wave superconductor Bi$_2$Sr$_2$Ca(Cu$_{1-x}$Zn$_x$)$_2$O$_{8+\delta}$ with nominal $x=0.6\%$ with STM spectra measured on the impurity and away from it.
  This panel is Fig.~2 of \onlinecite{PanDavis2000}; we are seeking permission to reproduce it here. }
  \label{fig:STM}
\end{figure}

Disorder in the 1T-TaS$_2$ TMD has also been characterized using transmission electron microscopy and has been found to include stacking faults and layer-to-layer variations in the charge-density-wave lattice distortion~\cite{HovdenF2016}.
When graphene and TMDs are used to make moir\'e materials, their large mean free paths are essential, allowing for on the order of hundreds to thousands of linear dimensions of the moire lattice.
However, the metastability of moir\'e materials always leads to the twist angle not remaining uniform across the sample~\cite{UriZeldov2020}, an effect dubbed twist angle disorder~\cite{WilsonPixley2020b}, which we discuss in subsection~\ref{sec:moiredisorder}.

In strongly correlated materials, short-range disorder can appear in many forms, both in common with and qualitatively distinct from its weakly interacting counterparts.
While doping is a common tuning parameter in these materials, it also introduces short-range disorder, which varies from sample to sample.
In cuprate superconductors, a great deal of work has gone into understanding how this selects out several of the low energy competing states (e.g.\ magnetism, pseudogap, stripes, charge density waves, superconductivity) that are all nearby in energy and it is beyond the scope of this review to provide a proper summary (we instead point the interested reader to the relevant literature~\cite{BalatskyZhu2006,AlloulHirschfeld2009,KeimerZaanen2015}).
As previously mentioned, in the superconducting state of the cuprate Bi$_2$Sr$_2$CaCu$_2$O$_{8+\delta}$, Zn impurities act as vacancy states do in graphene and induce quasilocalized resonances that have been observed in STM~\cite{PanDavis2000}, see Fig.~\ref{fig:STM}.
Vacancy states of $f$-electron atoms in heavy fermions produce a strongly correlated ``Kondo-hole'', which produces an effectively localized electronic quasiparticle at the vacancy state (due to a vanishing hybridization) that is strongly renormalized by interactions~\cite{FigginsMorr2011,HamidianDavis2011}.
These have also been observed in STM experiments on the heavy fermion compound URu$_2$Si$_2$~\cite{HamidianDavis2011}.
It would be quite interesting to study the nature of Kondo holes in topological Kondo semimetals and insulators~\cite{DzeroColeman2016,LaiSi2018}, which we suggest for future work.

\subsection{Long-range and Coulomb disorder}
\label{sec:long-range-coulomb-disorder}

Long-range disorder is distinct from the short-range scalar disorder emphasized in \cref{sec:dos-transport,sec:rare-regions-avoided-criticality}.
In Dirac and Weyl systems, charged impurities generate Coulomb potentials that are screened self-consistently and can create charge puddles, locally shifting the chemical potential away from the nodal point.

Before the use of hBN, SiO$_2$ was used as a substrate for graphene experiments~\cite{NovoselovFirsov2004,IshigamiWilliams2007}.
This led to trapping a great deal of random charge~\cite{ZhangCrommie2009} between graphene and the substrate, and the resulting ``charge puddles'' have been directly observed~\cite{SamaddarWinkelmann2016}.
This form of disorder is naturally long-ranged as it arises from the electrostatic Coulomb interaction between the valence electrons of graphene and the trapped charges.
These random charge puddles produce a spatially varying chemical potential that locally dopes the Dirac cone obscuring any ability to access the low energy physics of the Dirac point~\cite{AdamSarma2007}.
While a great deal of theoretical effort was devoted to understanding these effects, the discovery of hBN as the substrate instead of SiO$_2$ has essentially completely removed these sources of Coulomb disorder.

Extensions of this to 3D, approximately solving the self-consistent theory was naturally done in \textcite{Skinner2014} and shown to also locally dope the Dirac cone, though now the impurities arise physically from charged dopants and are not related to any substrate effects.
The self consistent theory is based on a concentration of $N$ impurities per unit volume, with random charge $\pm e$, inducing an inhomogeneous electron (hole) density $n(\vex{r})$ with $n>0$ electrons ($n<0$ holes).
The value of the electron density is related to the self consistent electrostatic potential $\phi(\vex{r})$ through the Thomas-Fermi approximation, which gives the self consistent equation
\[
  E_F[n(\vex{r})]- e \phi(\vex{r})=\mu
\]
where $E_F(n)=\hbar v k_F(n)\mathrm{sgn}(n)$ is the local Fermi energy with Fermi wavevector $k_F(n)=(6 \pi^2|n|/N_d)^{1/3}$ for $N_d$ Weyl nodes (a Dirac point counts as two) and $\mu$ is the chemical potential relative to the Dirac point energy.
This leads to the self-consistent equation for the Thomas-Fermi screening radius $r_s$ that is given by
\begin{equation}
  r_s = \sqrt{\frac{\kappa}{4\pi e^2 \overline{\rho(r_s)}}}
\end{equation}
where $\kappa$ is the dielectric constant and $\overline{\rho}$ is the density of states averaged over the disorder profile at the Fermi energy $\mu$.
Under the assumption of Thomas-Fermi screening and assuming each impurity profile is uncorrelated, the mean square of the single impurity potential $\phi_1(\vex{r})= (\pm e/\kappa r) e^{-r/r_s}$ leads to a finite density of states at the Dirac point ($\mu=0$) that is given by
\begin{equation}
  \rho_0 = \left(\frac{\alpha^3 N_d^2}{4 \pi^3}\right)^{1/3} \frac{N^{2/3}}{\hbar v}
\end{equation}
where $\alpha = e^2/(\kappa \hbar v)$ is the effective fine structure constant.
The screening radius is then $r_s=(4N_d\alpha^3)^{-1/3}N^{-1/3}$, which is the typical size of a puddle.
Hence, charge puddles locally dope the Dirac cone, which on average produce a finite density of states at the Dirac node.
Coulomb impurities are also the source of the log-periodic oscillations of \cref{sec:log-periodic-oscillations}.

These effects also play a role in 3D topological insulators, which also host a Dirac point at the transition to a trivial insulator.
Here, sufficiently close to gap closing, Coulomb disorder is predicted to smear out the topological to trivial insulator transition~\cite{HuangShklovskii2022b} into a metallic phase.
\Cref{sec:rare-region-conductivity} discusses how non-perturbative effects of short-range disorder also destabilize the topological-to-trivial three-dimensional transition~\cite{FuPixley2024}, creating a metallic phase of finite extent in the presence of disorder.

\subsection{Material examples of 2D Dirac systems}

\subsubsection{Graphene}

Graphene~\cite{CastroNetoGeim2009,Peres2010,Goerbig2011,DasSarmaRossi2011} a single sheet of graphite, that is composed of carbon atoms arranged in a honeycomb lattice, is the quintessential material platform to realize gapless Dirac cones.
The velocity of the Dirac cone has been measured to be typically in the range~\cite{CastroNetoGeim2009,Peres2010,Goerbig2011,DasSarmaRossi2011} $v_F\approx 1.2$ to $1.5 \times 10^{6} $ m/s on SiO$_2$ and hexagonal BN substrates~\cite{HwangLanzara2012} and up to $2.5 \times 10^6$ m/s for suspended graphene~\cite{EliasGeim2011}.
The tight binding model has a nearest neighbor hopping close to $t\approx 2.8$~eV and the next nearest neighbor hopping has been found to be in the range $0.02t\lesssim t' \lesssim 0.2 t$.

\subsubsection{Transition metal dichalcogenides}
A close cousin to graphene, transition metal dichalcogenides (TMDs)~\cite{KormanyosFalko2015,MakShan2016,ManzeliKis2017,WangUrbaszek2018,ReganWang2022,HovdenF2016} denoted as MX$_2$ for a metal (M) and chalcogenide X, have a similar band structure~\cite{KormanyosFalko2015}; however they have a strong AB sublattice symmetry breaking arising from the two elements in the material that is typically $\Delta_{AB}\approx 1$~eV.
An Ising spin-orbit coupling is present in these materials, and is typically on the order of $\Delta_{\mathrm{SOC}}=0.1$~eV, which induces spin-valley locking, i.e.\ the valley degree of freedom is also tied to its spin degree of freedom.
This produces a low energy band structure near the $(K,\downarrow;\tau=1)$ and $(K',\uparrow;\tau=-1)$~\cite{KormanyosFalko2015}
\begin{equation}
  \begin{aligned}
    H_{\mathrm{TMD}}(\vex{k})&= v_F[ k_x\tau_z\sigma_x+k_y\sigma_y]
    \\
    &\quad + \frac{\Delta_{AB}}{2}\sigma_z+\frac{\Delta_{\mathrm{SOC}}}{2}s_z\tau_z(\sigma_z-1).
  \end{aligned}
\end{equation}
where the $\sigma_i$ are in the sublattice space, while $s_i$ is spin space, and we have combined the two valleys $\tau=\pm1$ into the space spanned by the Pauli matrices $\tau_x,\tau_y,\tau_z$.
The energy scales of the hopping are close to those of graphene, though its Fermi velocity is not quite as fast, and typically involve $v_F\approx 3$ to $5\times 10^5$ m/s.
Upon diagonalizing the low energy (relative to the bandwidth) TMD Hamiltonian, the typical spin valley locked bands are hole like and centered around the $K$ and $K'$ points with the effective low energy dispersion
\begin{equation}
  H_{\mathrm{TMD}}(\vex{k},\tau) \approx -\frac{1}{2m^*}(\vex{k}-\tau\vex{K})^2
\end{equation}
with effective masses in the range $m^*/m_e=0.3$--$0.8$ where $m_e$ is the bare mass of the electron~\cite{KormanyosFalko2015}.

\subsubsection{Surfaces of 3D topological insulators}

The surface states of topological insulators~\cite{HasanKane2010,HasanMoore2011,QiZhang2011} offer a unique glimpse into the physics of a single Dirac cone.
While it is forbidden for such a phenomenon to exist on a lattice, as rigorously proven by \textcite{NielsenNinomiya1981c,NielsenNinomiya1981b}, each anomalous Dirac cone on the surface of a topological insulator has a corresponding partner with opposite helicity; thus, in total, there is nothing anomalous.
Distinct from graphene, the Dirac cone on the surface of topological insulators does not live across the entire surface Brillouin zone as the surface states are only defined for a limited range of surface momentum.
This, combined with the topological protection of these surface states, makes accessing them in other settings, such as via moir\'e effects through twisting or applying a superlattice distinct from other materials.
Nonetheless, recent experiments have demonstrated clear downfolding of the surface Dirac cone~\cite{Zhangothers2025} that appears as ``satellite'' Dirac peaks~\cite{CanoWilson2021}, similar to what has been seen in graphene in the presence of a dielectric superlattice potential~\cite{ForsytheDean2018}.
These states are robust to smooth changes that do not close the excitation gap, such as the surface roughness and surface defects.

\subsubsection{Strongly correlated topological materials}
It is also possible to realize topological Dirac and Weyl semimetals~\cite{PixleyParameswaran2017,ChangColeman2018,DzsaberPaschen2021}, and insulators~\cite{DzeroColeman2016,KimFisk2014,PirieHoffman2023} in the excitation spectrum of strongly correlated heavy fermion materials.
In addition, in the presence of non-symmorphic symmetries filling enforced topological Kondo semimetals have been theoretically demonstrated~\cite{PixleyParameswaran2017}.
Most recently a 2D topological Kondo insulator was observed in stacked MoTe$_2$/WSe$_2$ bilayers, while its sharp identification in three dimensions has been complicated by the nature of its quantum oscillations~\cite{TanSebastian2015}.

\subsubsection{Unconventional superconductors}
We now come to the unconventional superconductors~\cite{SigristUeda1991,Scalapino2012} in the cuprate~\cite{TsueiKirtley2000}, heavy fermions~\cite{Stewart1984,vLohneysenWolfle2007,GegenwartSteglich2008}, and organic superconductors~\cite{Kuroki2006}.
Here, we focus on the Bogoliubov de Gennes (BdG) excitations of the superconductor, which in the case of layered two-dimensional materials have a pairing $d_{x^2-y^2}$ symmetry.
This realizes four anisotropic two-dimensional Dirac cones in the BdG spectrum.
This superconducting pairing symmetry describes the cuprates, several heavy fermion materials, and some of the organics.
The local coordinate system in the vicinity of each Dirac cone disperses with the anisotropic Hamiltonian
\begin{equation}
  H_{BdG}=v_F k_{\parallel}\eta_3+v_{\Delta}k_{\perp}\eta_1
\end{equation}
where the $\eta_1,\eta_2,\eta_3$ Pauli matrices act in Nambu (particle-hole) space, $v_F$ is the Fermi velocity and $v_{\Delta}$ is related to the pairing amplitude.
This nodal BdG excitation spectrum applies to other symmetry classes including spin-triplet $p$-wave superconductors, however this setting has not yet been experimentally verified.
For these systems, the type of disorder is very material dependent and we therefore discuss each in turn in the disorder in materials section.

\subsection{3D Dirac and Weyl systems}

Having completed the review of two-dimensional Dirac systems, we now move on to the three-dimensional case.
Following theoretical predictions~\cite{WanSavrasov2011,YoungRappe2012,WangFang2012,WangFang2013} and experimental activity around 2011, it has been well established that Dirac and Weyl excitations exist in three-dimensional solids.
While there is a focused and dedicated review to the properties of these materials in \textcite{ArmitageVishwanath2018}, here we focus on what materials are available to study the nature of disordered Dirac and Weyl excitations.

\subsubsection{Dirac semimetals}

Strongly suggested by ARPES measurements, magnetotransport, and observation of surface states, the most prominent Dirac materials include Na$_3$Bi~\cite{WangFang2012, LiuChen2014b, XiongOng2015, KushwahaCava2015, LiangZhou2016}, Cd$_3$As$_2$~\cite{WangFang2013, LiuChen2014a, Neupaneothers2014, HeLi2014, BorisenkoCava2014, MollAnalytis2016, JeonYazdani2014}, PdTe$_2$~\cite{NohPark2017}, $\beta^\prime$-PtO$_2$~\cite{KimKim2019, WiederBernevig2020}, VAl$_3$~\cite{ChangHasan2017}, and PtBi$_2$~\cite{WuKaminski2019}. Other promising materials predicted to host Dirac semimetals are $\beta$-CuI~\cite{LeHu2018}, KMgBi~\cite{WiederBernevig2020, LeHu2017}, and the antiferromagnets CuMnAs~\cite{TangZhang2016} and FeSn~\cite{LinZhang2020}. Another family of materials in which Dirac semimetals can be realized involves quadratic band touching, described by the Luttinger Hamiltonian~\cite{Luttinger1956, MurakamiZhang2004} in the pristine condition. Such a family covers gray-Sn~\cite{GrovesPaul1963,RomanEwald1972}, HgTe~\cite{DornhausSchlicht1983}, half-Heuslers~\cite{LinHasan2010, LiuChen2016, YuLiu2017}, and 227 pyrochlore iridates~\cite{WanSavrasov2011, YamajiImada2014, GoswamiDasSarma2017} as observed in recent laser ARPES measurements in Nd$_2$Ir$_2$O$_7$~\cite{NakayamaShin2016} and Pr$_2$Ir$_2$O$_7$~\cite{KondoShin2015}. Namely, in quadratic band touching systems, a Dirac semimetal can be realized in the presence of uniaxial nematicity, which can be interaction-driven~\cite{HerbutJanssen2014, GoswamiDasSarma2017, SzaboRoy2021} or external strain-induced~\cite{SzaboRoy2020a}. Dirac semimetals realized in Na$_3$Bi and quadratic band touching systems have recently been argued to possess higher-order topology~\cite{SzaboRoy2020a, TynerGoswami2023, DasFacio2025}.

\subsubsection{Dirac semimetals at  3D topological transitions}
Doping the strong spin orbit insulators BiTl(S$_{1-\delta}$Se$_{\delta})_2$~\cite{XuHasan2011,SatoTakahashi2011}, (Bi$_{1-x}$In$_x$)$_2$Se$_3$~\cite{BrahlekSeongshik2012,WuArmitage2013}, and Pb$_{1-x}$Sn$_x$Te~\cite{DornhausSchlicht1983,XuHasan2012,GibsonCava2014} have been demonstrated to drive them from trivial to topological insulators (a topological crystalline insulator in the case of Pb$_{1-x}$Sn$_x$Te)~\cite{Murakami2007}.
The critical point separating the two insulating phases is described as a Dirac semimetal.
In reality, doping changes the band gap and introduces disorder.
In the perturbative limit, this transition between doping a trivial and topological insulator is a Dirac semimetal with an odd number of Dirac cones (that can even host a single Dirac cone), terminating at a tricritical point as discussed in Sec.~\ref{sec:3DTIs_to_DSM} and shown in Fig.~\ref{fig:TI_phase_diagram}.
Including the non-perturbative effects of disorder reviewed in Sec.~\ref{sec:rare-regions-avoided-criticality}, this transition (which represents a Dirac semimetal) is destabilized by rare regions.
This induces an intervening diffusive metal phase that theoretically has been found to penetrate down to vanishing disorder strength, see Sec.~\ref{sec:rare-region-conductivity} and Fig.~\ref{fig:conductivityRR}.
This has been observed through ARPES measurements of the surface 2D Dirac cone appearing in the topological phase~\cite{XuHasan2011,XuHasan2012}, which is consistent with a small metallic phase.
\\

\subsubsection{Weyl semimetals}

The realization of Weyl semimetals requires the breaking of inversion or time-reversal symmetry~\cite{ArmitageVishwanath2018}.

Weyl fermions were initially proposed to be realized in the presence of various magnetic orders (i.e.\ time reversal symmetry is broken) in 227 pyrochlore iridates, such as all-in all-out antiferromagnet~\cite{WanSavrasov2011, SavaryBalents2014, MoonBalents2013, YamajiImada2014}, itinerant two-in-two-out and three-in-one-out~\cite{GoswamiDasSarma2017}, and $T_{2u}$ multipolar orders~\cite{LadovrechisRoy2021}.
However, experimentally verifying this is challenging due to the presence of strong correlations and due to the crystal symmetry.
The defining anomalous Hall conductivity expected to be non-zero for time-reversal broken Weyl semimetals, vanishes due to the crystalline symmetry~\cite{YangYing2011}.
Thin films grown with laser pulsed deposition along the $[111]$ direction~\cite{YangNagaosa2014b} alleviated this problem by breaking the crystal symmetry and demonstrated robust evidence of a Weyl semimetal phase in Eu$_2$Ir$_2$O$_7$~\cite{LiuChakalian2021}.
Moving away from the pyrochlores, magnetic Weyl semimetals have also been experimentally demonstrated in Co$_3$Sn$_2$S$_2$~\cite{LiuChen2019,MoraliBeidenkopf2019}, CeAlSi~\cite{YangTafti2021, ChengBuckner2024}, and van der Waals (Cr,Bi)$_2$Te$_3$~\cite{BelopolskiTokura2025}.

In the presence of broken inversion symmetry, the weakly correlated transition-metal monopnictides TaAs~\cite{LvDing2015a}, NbAs~\cite{XuHasan2015}, and TaP~\cite{XuHasan2015a} were the first to be demonstrated to be Weyl semimetals by identifying the Weyl cones and the Fermi arcs in ARPES.
Later work demonstrated that NbP~\cite{LiuChen2016a}, PrAlGe~\cite{SanchezHasan2020}, and trigonal PtBi$_2$~\cite{VyratDufouleur2023} are also inversion broken Weyl semimetals.

\subsubsection{Nodal superconductors}

Candidate nodal superconductors include the B phase of UPt$_3$~\cite{BishopSmith1984, MachidaTetsuo1989, BroholmHeffner1990, SuderowFlouquet1997, RamirezBucher1995, GoswamiNevidomskyy2015} and doped YPtBi~\cite{NakajimaPaglione2015, KimPaglione2018, BrydonAgterberg2016, BoettcherHerbut2018, VenderbosFu2018, SavaryLee2017, RoyNevidomskyy2019}.

\subsubsection{Interaction-induced Weyl semimetals}

To date, there are two routes to realize strongly correlated Weyl semimetals that emerge out of local Kondo screening.
The so-called Weyl-Kondo materials, including Ce$_3$Bi$_4$Pd$_3$~\cite{DzsaberPaschen2021}, have a Weyl point in the band structure of the conduction band that is well above the Fermi energy.
Upon hybridizing with the local moments at sufficiently low energy, the effective band structure that emerges has Weyl points that appear near the Fermi energy~\cite{LaiSi2018}.
An alternate route to realize Weyl semimetals in Kondo lattice materials is starting from a three-dimensional topological Kondo insulator~\cite{DzeroColeman2016}, breaking the inversion and varying the mass until the band closes~\cite{LiuVanderbilt2014}, which has only been demonstrated theoretically so far~\cite{ChangColeman2018}.

\subsection{Engineered platforms}
\label{sec:engineered-platforms}

There are several experimentally accessible systems that can be used and controlled to study and manipulate Dirac and Weyl points, as well as the corresponding topological insulating band structures in quantum emulators.
The most prominent platforms include ultracold atoms and metamaterials, which we now discuss in detail.

\subsubsection{Ultracold atoms}
Placing trapped gases in an optical lattice is the first step to realize a band structure in cold atoms.
By placing them in a quasi two-dimensional trap (i.e.\ such that the trapping frequency in the third direction is much larger than the other two), a honeycomb optical lattice can be straightforwardly realized.
As a result, observation and control of Dirac points have been observed~\cite{TarruellEsslinger2012}.
Using a Floquet drive, the Berry curvature of the bands has been measured.
Going beyond these approaches, the past 15 years have seen a dramatic increase in the ability to introduce artificial gauge fields to create topological bands as well.
As a result, the realization of a 3D Weyl semimetal has been achieved through engineering three-dimensional artificial spin-orbit coupling~\cite{WangPan2021}.

\subsubsection{Metamaterials}
With the rise of metamaterials topological band structures can be realized in several platforms.
Here, we are only concerned with systems that can have effects of disorder present.
These include acoustic metamaterials that have realized two-dimensional Dirac points in the band structure~\cite{DuboisZhang2017} and topological insulators~\cite{XiaQiu2025} and using photonics as a critical point between trivial and topological phases~\cite{LiuZhang2020}.
Three-dimensional Weyl points have been realized in a photonic crystal~\cite{LuSoljacic2015}, and acoustic metamaterials have emulated twisted bilayer graphene~\cite{GardeziHoffman2021}.

\subsubsection{Long-range hopping models}
Another route to emulate the semimetallic density of states of Weyl semimetals is through systems that have long-range hopping that have a dispersion that goes like $k^{\alpha}$.
This can be realized using trapped ions and dilute semiconductors, which we describe in detail in Sec.~\ref{Sec:kalphaDisperson}.
Alternatively, starting from a short-range hopping model for Weyl fermions on a 3D cubic lattice one can generate long-range hopping models on its 2D and 1D subsystems by integrating out all the residual sites of the parent cubic lattice.
Such long-range hopping models show the same sequence of disorder-driven phases and phase transitions, and associated critical phenomena as the parent 3D Weyl system~\cite{TynerRoy2025}.

\subsubsection{%
Moir\'e materials}

\label{sec:moiredisorder}
Both graphene and TMDs are the building blocks of moir\'e materials.
Individually, after extensive experimental effort, they both are remarkably clean samples in the monolayer limit when using hBN as a substrate.
In contrast, older experiments used SiO$_2$ as a substrate, which unfortunately traps charge and induces puddle-like physics that ``hides'' the Dirac cone.
How clean these samples are is exemplified by transport experiments revealing mean free paths of graphene reaching on the order of 10s of micrometers~\cite{WangDean2013} and TMDs on the order of $500$~nm.

Placing a material twisted upon another is a metastable state and as a result, a great deal of reconstruction occurs when the two layers interact.
While this includes the local relaxation of the atoms that can be described with local atomic forces within density functional theory, a novel disorder effect arises due to the twist angle not being uniform throughout the sample~\cite{Padhi2020,WilsonPixley2020b}.
This effect has been measured using SQUID-on-tip experiments that have a resolution on the order of $\sim 60$~nm~\cite{UriZeldov2020}, and still requires further characterization and theoretical treatments~\cite{Shavit2023,Guerrero2025}.

\ifSubfilesClassLoaded{%
\bibliography{master}
}{}

\end{document}

\ifSubfilesClassLoaded{%
\setcounter{section}{8} }{}

\section{Conclusions}
\label{sec:conclusions}

Bringing Dirac and Weyl fermions into low-energy systems such as materials or cold-atomic systems (\cref{sec:materials-platforms}) immediately evokes questions of disorder consistent with their symmetry class (\cref{sec:sym_top_anom}).
Weak, short-range disorder is marginally relevant in 2D, producing a finite DOS, but irrelevant in 3D, where a perturbative critical point appears at finite disorder (\cref{sec:dos-transport}).
This putative semimetal-to-diffusive-metal phase transition occurs across a number of symmetry classes.
For potential disorder, $z = 3/2$ is fixed by a Ward identity, while numerical estimates of $\nu$ range from about $0.8$ to $1.5$.
The effects of this criticality are seen at finite energies and over a wide crossover window, with binary disorder showing this criticality the most vividly.
However, disorder distributions that allow for more atypical configurations can bind rare states that change this picture.

For short-range, unbounded disorder, rare regions give a nonuniversal, nonzero density of states at the node at any disorder strength, exponentially small in $1/W^2$ (\cref{sec:rare-regions-avoided-criticality}).
An instanton calculation including the prefactor~\cite{WilsonInPrep2026} agrees well with the numerics with no fit.
Combined with other numerical and analytic results, this shows that the critical point is avoided.
The density of states remains analytic through the putative critical point, turning the transition into a crossover.
It is therefore settled that the density of states does not vanish, as was previously suspected~\cite{Fradkin1986c,Fradkin1986a,BuchholdAltland2018a,BuchholdAltland2018b} (\cref{sec:instanton_fluctuations}).
As a result, transport is also finite but suppressed in a similar manner~\cite{FuPixley2024}.

The situation is different in other cases, such as quasiperiodic potentials, which have no rare regions and a sharp semimetal-to-metal transition at accessible sizes (\cref{sec:qp}).
In nodal-line and multi-Weyl semimetals, disorder is marginal or relevant and gives a diffusive metal at any strength, so rare regions are subleading.
The story is also moot for Coulomb impurities, where charge puddles give a finite density of states by a separate, classical route (\cref{sec:long-range-coulomb-disorder}).

In two dimensions, the symmetry class determines localization, antilocalization, or criticality (\cref{sec:sym_top_anom}).
The story changes when the two-dimensional theory is the surface of a bulk three-dimensional material, where spectral flow can protect boundary states (\cref{sec:SpecFlowLoc}).
At the surface of a topological superconductor in classes CI, AIII, and DIII, the topology implies a quantized thermal conductance, and a quantized spin conductance where spin is conserved, at zero energy in every disorder realization (\cref{sec:TSC-surfaces}).
In addition, Fermi arcs broaden at any disorder strength and hybridize with the rare bulk states (\cref{sec:Fermiarcs_non-perturbative}).
In experiments on 2D materials, the advent of hBN substrates removed charge puddles in graphene, which has allowed the dominant disorder effects to become short-range defects, as well as twist-angle disorder in twisted multilayers of graphene (\cref{sec:materials-platforms}).

\subsection{Outlook and open questions}
\label{sec:outlook-open-questions}

Despite significant progress over the past decade in this rich subject, many important questions remain open.

\paragraph*{Rare regions and critical fluctuations}
\label{caveatesSec}
The instanton field theory (Secs.~\ref{sec:instanton_calculus} and \ref{sec:interacting_instantons}) assumes $w \ll 1$, where the instantons are separate from the critical fluctuations.
It establishes avoidance for the average density of states.
Two things remain open: whether its finite correlation length survives coupling to the critical fluctuations, and whether typical quantities, such as the typical density of states and the nodal conductivity, still show criticality.
Two scenarios are possible.
In avoided criticality, the exponentially small rare-region fugacity multiplies $\cos\chi$, a relevant perturbation at the perturbative critical point that keeps the correlation length finite~\cite{Gurarie2017}.
In hidden criticality, the critical and rare modes decouple, and the rare modes only mask the critical point~\cite{LiRoy2026}.
Its critical value could then even lie below the perturbative one.
Varying the disorder distribution suppresses rare-region effects without changing the critical exponents~\cite{PixleyDasSarma2016d}, but a relevant perturbation with a small fugacity predicts the same, so this does not separate the two.
On the other hand, the nodal conductivity tracks the rare-region-dominated $\rho(0)$ rather than any critical form~\cite{FuPixley2024}.
The $\chi$ field theory should also include quenched disorder, with care, since the instanton is itself a disorder configuration that binds a zero-energy state.

\paragraph*{Energy dependence of the density of states}
\label{sec:openQenergy}
The rare-region density of states at zero energy follows Eq.~\eqref{eq:raredos_fluc} and $\rho''(0)$ is finite, indicating analyticity at small $E$ [see Fig.~\ref{fig:tuneaqcp}(a)], but the full energy dependence has not been  determined. However, a scaling analysis suggests that the strong-disorder component of $\rho(E)$ decreases with $E$ away from $E=0$ and crosses over to the disorder-free $E^2$ form for $E > E_*$, giving a non-monotonic $E$ dependence.
However, all available numerical data show a flat DOS near zero energy.

\paragraph*{Transport from rare regions} The rare-region conductivity is exponentially small at weak disorder (Sec.~\ref{sec:rare-region-conductivity}, Fig.~\ref{fig:conductivityRR})~\cite{FuPixley2024}.
Numerically, $\sigma(0) = D\rho(0) \propto \rho(0)^2$~\cite{FuPixley2024}, so the diffusion constant $D \propto \rho(0)$ is also exponentially small, whereas perturbative diffusion predicts $D$ of order one.
The rare states are quasi-local with a $1/r^2$ tail, so they can hybridize into a conduction channel.
Whether this explains $D \propto \rho(0)$ is unresolved, and the $\rho(0)^2$ scaling itself calls for confirmation in further numerical studies.

\paragraph*{Exponents of the perturbative critical point} Numerical evidence and field-theoretic arguments favor a dynamic exponent $z=d/2$ at the Weyl semimetal-to-metal critical point for any $d\geq 3$~\cite{LiRoy2026}.
In $d=3$, lattice estimates of the correlation-length exponent cluster near $\nu\approx 1$, within a reported range of about $0.8$ to $1.5$, close to the one-loop RG prediction.
Why the one-loop value should be this accurate is an open problem.

\paragraph*{Correlated disorder} For the Anderson metal-to-insulator transition, spatially correlated disorder, $\langle V(\vec{r}_i) V(\vec{r}_j) \rangle \sim |\vec{r}_i-\vec{r}_j|^{-\gamma}$, leaves the universality class unchanged if the correlations decay fast enough and produces a distinct class otherwise~\cite{Harris1974, WeinribHalperin1983}.
Whether a similar criterion governs the stability of the Weyl semimetal-to-metal transition is unknown.

\paragraph*{Symmetry} The rare-region density of states, with its prefactor, has been computed only for time-reversal-invariant scalar disorder~\cite{WilsonInPrep2026}.
Magnetic, gauge, axial, and mass disorder have not been treated, though in classes D and BDI there are indications of rare-region effects~\cite{PixleyWilson2021}.
For example, in class DIII there is evidence of a direct transition between topologically distinct gapped superconductors through a stable gapless thermal Dirac semimetal at weak disorder~\cite{RoySau2017}, but rare regions have not been studied there.
Further, Dirac and multifold nodes are protected by crystalline symmetries that disorder breaks in each realization and restores only on average.
What the average symmetry still protects in the bulk is open.

\paragraph*{Coulomb disorder} At the perturbative critical point, disorder enhances the density of states, e.g., from $E^2$ to $E$ for a 3D Dirac node.
Whether the resulting critical screening modifies the puddle analysis of \cref{sec:long-range-coulomb-disorder} has not been examined.

\paragraph*{2D surface states of strong bulk topological phases} Surface states of bulk topological superconductors were expected to be protected from Anderson localization, and numerical studies revealed robust spectrum-wide quantum criticality~\cite{GhorashiFoster2018,SbierskiFoster2020,KarcherFoster2021}.
In fact, surface states of localizable phases are fragile [Sec.~\ref{sec:fragile}], and the minimal Dirac theory for class AIII \emph{cannot predict} whether surface states localize~\cite{AltlandTrifunovic2024}.
The implications of this fragility to effective 2D \emph{surface-state simulators} such as twisted trilayer graphene~\cite{ZhangFoster2025,ZhangFoster2026}, as well as localization mechanisms in classes CI~\cite{Niwazuki2026} and DIII~\cite{GhorashiFoster2020} remain open.

\paragraph*{Experiment and tunable inhomogeneity} No bulk experiment has resolved the crossover from semimetal to diffusive metal; the one reported observation is confined to a few atomic layers at the surface~\cite{LiTjernberg2025}.
How rare regions would appear in a bulk measurement, for instance in the specific heat or nuclear relaxation, has not been worked out.
For topologically robust signatures more broadly, how might disorder be limiting the experimental search?
Conversely, can tunable structured inhomogeneity, such as the quasiperiodicity of multilayer moir\'e materials, provide another way to access such physics?

\begin{acknowledgments}
We are grateful to our many collaborators and colleagues whose insights, discussions, and joint research have shaped our understanding of the subjects covered in this review.
In particular, we thank Andrew A.\ Allocca, Alexander Altland, Soumya Bera, Emil Bergholtz, Maxim Breitkreiz, Michael Buchhold, Premala Chandra, Yang-Zhi Chou, Sankar Das Sarma, Sebastian Diehl, Sarang Gopalakrishnan, Pallab Goswami, Victor Gurarie, David Huse, Vladimir Juri\v ci\' c, Elio J.\ K\"onig, Christopher Leong, Yongtai Li, Rahul Nandkishore, Daniel J.\ Salib, Jay Deep Sau, Bj\"orn Sbierski, Robert-Jan Slager, Sergey Syzranov, Andr\'as L.\ Szab\'o, and Alexander C.\ Tyner.
P.W.B.\ was supported by the Deutsche Forschungsgemeinschaft (DFG, German Research Foundation) as part of the German Excellence Strategy - EXC3112/1 - 533767171 (Center for Chiral Electronics) and CRC TR 183 (Project Number 277101999, subproject A02).
J.H.P.\ was partially supported by the Alfred P. Sloan Foundation through a Sloan Research Fellowship, the Air Force Office of Scientific Research under Grant No.~FA9550-20-1-0136, the NSF CAREER Grant No.~DMR-1941569, the NSF Grant No.~DMR-2515945, and the US Department of Energy Office of Science, Basic Energy Sciences, under Award No.~DE-SC0026023.
L.R.\ was supported by the Simons Investigator award from the Simons Foundation.
B.R.\ was supported by the NSF CAREER Grant No.\ DMR-2238679.
J.H.W.\ was supported by the NSF CAREER Grant No.~DMR-2238895.
Part of this work was performed by J.H.P.\ and J.H.W.\ at the Aspen Center for Physics, which is supported by National Science Foundation Grant No.~PHY-2210452.
\end{acknowledgments}

\section*{AI Use Disclosure}
During manuscript preparation, the authors used Anthropic Claude (Fable 5.2, Opus 5.5) and OpenAI Codex (Astra 6.3) to review portions of the draft for possible technical errors, check derivations and citations against the cited sources, and suggest revisions to selected scientific explanations.
The authors evaluated the suggestions individually, checked the underlying reasoning and relevant references, and decided which changes to incorporate.
The authors take responsibility for the final text.

\ifSubfilesClassLoaded{%
\bibliography{master}
}{}

\end{document}

\bibliography{master}

\end{document}